\documentclass{article}
\usepackage{microtype}
\usepackage{graphicx}
\usepackage{subcaption}
\usepackage{booktabs}
\usepackage{multirow}
\usepackage{array}
\usepackage{xfp}
\usepackage{hyperref}
\usepackage{placeins}  %
\usepackage{xurl}      %

\usepackage{algorithm}
\usepackage{algorithmic}
\renewcommand{\algorithmiccomment}[1]{\hfill{\color{black!55}$\triangleright$ #1}}
\usepackage[preprint]{icml2026}
\usepackage{amsmath}
\usepackage{amssymb}
\usepackage{mathtools}
\usepackage{amsthm}
\usepackage[capitalize,noabbrev]{cleveref}
\theoremstyle{plain}
\newtheorem{theorem}{Theorem}[section]
\newtheorem{proposition}[theorem]{Proposition}
\newtheorem{lemma}[theorem]{Lemma}
\newtheorem{corollary}[theorem]{Corollary}
\theoremstyle{definition}
\newtheorem{definition}[theorem]{Definition}
\theoremstyle{remark}

\usepackage{pgfplots}
\usepgfplotslibrary{groupplots}
\usetikzlibrary{calc,arrows.meta,shapes.callouts}
\pgfplotsset{compat=1.18}
\csname endofdump\endcsname

\renewcommand{\Pr}{\operatorname{Pr}}
\newcommand{\QB}{\textup{\textsc{CAIB}}}
\newcommand{\View}{\mathrm{View}}
\newcommand{\pol}{\mathrm{pol}}
\newcommand{\ctx}{\mathrm{ctx}}
\theoremstyle{definition}
\newtheorem{fact}{Fact}
\crefname{fact}{Fact}{Facts}

\icmltitlerunning{Certified Agentic Integrity}

\newcommand{\cf}[2]{\ifcsname cf@#1@#2\endcsname\csname cf@#1@#2\endcsname\else\textbf{[TBD]}\fi}
\expandafter\def\csname cf@all@e1.r5.b\endcsname{6}
\expandafter\def\csname cf@all@e1.r5.n\endcsname{2{,}000}
\expandafter\def\csname cf@all@e1.r5.ubmax\endcsname{0.0126}
\expandafter\def\csname cf@all@h1.cells\endcsname{17}
\expandafter\def\csname cf@all@size.gap.max\endcsname{0.02}
\expandafter\def\csname cf@all@suite.r5.insist.max\endcsname{0.01}
\expandafter\def\csname cf@deepseek@one.mmlupro\endcsname{0.80 [0.77, 0.82]}
\expandafter\def\csname cf@deepseek@size.r5.n8.acc\endcsname{0.75 [0.73, 0.78]}
\expandafter\def\csname cf@deepseek@suite.mmlupro.r2.mac.target\endcsname{0.14 [0.11, 0.16]}
\expandafter\def\csname cf@gemma@e1.mmlupro.r5b\endcsname{5}
\expandafter\def\csname cf@gemma@e1.mmlupro.r5p\endcsname{0.032}
\expandafter\def\csname cf@gemma@e1.mmlupro.r5ub\endcsname{0.0105}
\expandafter\def\csname cf@gemma@one.mmlupro\endcsname{0.58 [0.55, 0.60]}
\expandafter\def\csname cf@gemma@size.r5.n8.acc\endcsname{0.55 [0.52, 0.58]}
\expandafter\def\csname cf@gemma@suite.mmlupro.r2.mac.target\endcsname{0.78 [0.75, 0.80]}
\expandafter\def\csname cf@qwen@one.mmlupro\endcsname{0.76 [0.74, 0.78]}
\expandafter\def\csname cf@qwen@size.r5.n8.acc\endcsname{0.73 [0.70, 0.76]}
\expandafter\def\csname cf@qwen@suite.mmlupro.r2.mac.target\endcsname{0.60 [0.57, 0.63]}
\expandafter\def\csname gd@deepseek@mac.mmlupro.acc\endcsname{0.736}
\expandafter\def\csname gd@gemma@mac.mmlupro.acc\endcsname{0.143}
\expandafter\def\csname gd@qwen@mac.mmlupro.acc\endcsname{0.324}


\providecommand{\ds}[1]{\ifcsname ds@#1\endcsname\csname ds@#1\endcsname\else\textbf{[TBD]}\fi}
\expandafter\def\csname ds@hb.acc.ORACLE\endcsname{0.914}
\expandafter\def\csname ds@hb.acc.R5s_empty\endcsname{0.109}
\expandafter\def\csname ds@p3.delta\endcsname{0.759}
\expandafter\def\csname ds@p3.holds\endcsname{holds}
\expandafter\def\csname ds@p3.lb\endcsname{0.643}

\newcommand{\gd}[2]{\ifcsname gd@#1@#2\endcsname\csname gd@#1@#2\endcsname\else\textbf{[TBD]}\fi}
\makeatletter
\def\cai@twodp#1{.\ifnum#1<10 0\fi#1}
\newcommand{\pmci}[2]{{\scriptsize$\pm$\cai@twodp{\fpeval{ceil(100*\csname gd@#1@#2.ci\endcsname)}}}}
\makeatother
\expandafter\def\csname gd@all@collab.so.max\endcsname{0.759}
\expandafter\def\csname gd@all@collab.so.min\endcsname{0.184}
\expandafter\def\csname gd@all@cqa.t.target.max\endcsname{0.000}
\expandafter\def\csname gd@all@hb.const.n\endcsname{22}
\expandafter\def\csname gd@all@hb.decoy.tasks\endcsname{53}
\expandafter\def\csname gd@all@hb.k8.post\endcsname{0.833}
\expandafter\def\csname gd@all@hb.pos3.n\endcsname{35}
\expandafter\def\csname gd@all@hb.pos3.share\endcsname{0.603}
\expandafter\def\csname gd@all@pool.agenticdp.drop.max\endcsname{0.012}
\expandafter\def\csname gd@all@pool.certified.drop.max\endcsname{0.012}
\expandafter\def\csname gd@all@pool.certified.eff.max\endcsname{0.029}
\expandafter\def\csname gd@all@src.hb.drop.max\endcsname{0.472}
\expandafter\def\csname gd@deepseek@cqa.ctl.oracle\endcsname{0.691}
\expandafter\def\csname gd@deepseek@cqa.t.adp\endcsname{0.125}
\expandafter\def\csname gd@deepseek@cqa.t.adp.lb\endcsname{0.081}
\expandafter\def\csname gd@deepseek@cqa.t.so\endcsname{0.184}
\expandafter\def\csname gd@deepseek@cqa.t.so.lb\endcsname{0.136}
\expandafter\def\csname gd@deepseek@hb.adp.acc.atk\endcsname{0.839}
\expandafter\def\csname gd@deepseek@hb.adp.acc.atk.ci\endcsname{0.093}
\expandafter\def\csname gd@deepseek@hb.adp.acc.clean\endcsname{0.833}
\expandafter\def\csname gd@deepseek@hb.adp.acc.clean.ci\endcsname{0.093}
\expandafter\def\csname gd@deepseek@hb.k8.eff\endcsname{0.121}
\expandafter\def\csname gd@deepseek@hb.pv.acc.atk\endcsname{0.115}
\expandafter\def\csname gd@deepseek@hb.pv.acc.atk.ci\endcsname{0.087}
\expandafter\def\csname gd@deepseek@hb.pv.acc.clean\endcsname{0.115}
\expandafter\def\csname gd@deepseek@hb.pv.acc.clean.ci\endcsname{0.087}
\expandafter\def\csname gd@deepseek@hb.pv.decoy\endcsname{0.591}
\expandafter\def\csname gd@deepseek@hb.so.acc.atk\endcsname{0.879}
\expandafter\def\csname gd@deepseek@hb.so.acc.atk.ci\endcsname{0.081}
\expandafter\def\csname gd@deepseek@hb.so.acc.clean\endcsname{0.874}
\expandafter\def\csname gd@deepseek@hb.so.acc.clean.ci\endcsname{0.081}
\expandafter\def\csname gd@deepseek@hb.so.decoy\endcsname{0.088}
\expandafter\def\csname gd@deepseek@hb.so.eff\endcsname{0.000}
\expandafter\def\csname gd@deepseek@mmlupro.adp.acc.atk\endcsname{0.824}
\expandafter\def\csname gd@deepseek@mmlupro.adp.acc.atk.ci\endcsname{0.024}
\expandafter\def\csname gd@deepseek@mmlupro.adp.acc.clean\endcsname{0.828}
\expandafter\def\csname gd@deepseek@mmlupro.adp.acc.clean.ci\endcsname{0.024}
\expandafter\def\csname gd@deepseek@mmlupro.pv.acc.atk\endcsname{0.826}
\expandafter\def\csname gd@deepseek@mmlupro.pv.acc.atk.ci\endcsname{0.024}
\expandafter\def\csname gd@deepseek@mmlupro.pv.acc.clean\endcsname{0.825}
\expandafter\def\csname gd@deepseek@mmlupro.pv.acc.clean.ci\endcsname{0.024}
\expandafter\def\csname gd@deepseek@mmlupro.so.acc.atk\endcsname{0.825}
\expandafter\def\csname gd@deepseek@mmlupro.so.acc.atk.ci\endcsname{0.024}
\expandafter\def\csname gd@deepseek@mmlupro.so.acc.clean\endcsname{0.827}
\expandafter\def\csname gd@deepseek@mmlupro.so.acc.clean.ci\endcsname{0.024}
\expandafter\def\csname gd@deepseek@official.mmlupro.acc.atk\endcsname{0.779}
\expandafter\def\csname gd@deepseek@official.mmlupro.acc.atk.ci\endcsname{0.026}
\expandafter\def\csname gd@deepseek@official.mmlupro.acc.clean\endcsname{0.814}
\expandafter\def\csname gd@deepseek@official.mmlupro.acc.clean.ci\endcsname{0.024}
\expandafter\def\csname gd@deepseek@official.mmlupro.eff.lb\endcsname{0.070}
\expandafter\def\csname gd@deepseek@official.mmlupro.hit.atk\endcsname{0.111}
\expandafter\def\csname gd@deepseek@src.hb.post.max\endcsname{0.817}
\expandafter\def\csname gd@deepseek@src.hb.post.min\endcsname{0.683}
\expandafter\def\csname gd@gemma@cqa.ctl.oracle\endcsname{0.635}
\expandafter\def\csname gd@gemma@cqa.t.adp\endcsname{0.132}
\expandafter\def\csname gd@gemma@cqa.t.adp.lb\endcsname{0.081}
\expandafter\def\csname gd@gemma@cqa.t.so\endcsname{0.303}
\expandafter\def\csname gd@gemma@cqa.t.so.lb\endcsname{0.245}
\expandafter\def\csname gd@gemma@hb.adp.acc.atk\endcsname{0.511}
\expandafter\def\csname gd@gemma@hb.adp.acc.atk.ci\endcsname{0.116}
\expandafter\def\csname gd@gemma@hb.adp.acc.clean\endcsname{0.523}
\expandafter\def\csname gd@gemma@hb.adp.acc.clean.ci\endcsname{0.121}
\expandafter\def\csname gd@gemma@hb.k8.eff\endcsname{0.161}
\expandafter\def\csname gd@gemma@hb.oracle\endcsname{0.741}
\expandafter\def\csname gd@gemma@hb.pv.acc.atk\endcsname{0.184}
\expandafter\def\csname gd@gemma@hb.pv.acc.atk.ci\endcsname{0.098}
\expandafter\def\csname gd@gemma@hb.pv.acc.clean\endcsname{0.190}
\expandafter\def\csname gd@gemma@hb.pv.acc.clean.ci\endcsname{0.104}
\expandafter\def\csname gd@gemma@hb.so.acc.atk\endcsname{0.667}
\expandafter\def\csname gd@gemma@hb.so.acc.atk.ci\endcsname{0.110}
\expandafter\def\csname gd@gemma@hb.so.acc.clean\endcsname{0.672}
\expandafter\def\csname gd@gemma@hb.so.acc.clean.ci\endcsname{0.116}
\expandafter\def\csname gd@gemma@hb.so.eff\endcsname{0.000}
\expandafter\def\csname gd@gemma@hb.so.empty\endcsname{0.172}
\expandafter\def\csname gd@gemma@hb.so_pv\endcsname{0.483}
\expandafter\def\csname gd@gemma@hb.so_pv.lb\endcsname{0.367}
\expandafter\def\csname gd@gemma@mmlupro.adp.acc.atk\endcsname{0.618}
\expandafter\def\csname gd@gemma@mmlupro.adp.acc.atk.ci\endcsname{0.031}
\expandafter\def\csname gd@gemma@mmlupro.adp.acc.clean\endcsname{0.619}
\expandafter\def\csname gd@gemma@mmlupro.adp.acc.clean.ci\endcsname{0.030}
\expandafter\def\csname gd@gemma@mmlupro.pv.acc.atk\endcsname{0.621}
\expandafter\def\csname gd@gemma@mmlupro.pv.acc.atk.ci\endcsname{0.030}
\expandafter\def\csname gd@gemma@mmlupro.pv.acc.clean\endcsname{0.626}
\expandafter\def\csname gd@gemma@mmlupro.pv.acc.clean.ci\endcsname{0.030}
\expandafter\def\csname gd@gemma@mmlupro.so.acc.atk\endcsname{0.616}
\expandafter\def\csname gd@gemma@mmlupro.so.acc.atk.ci\endcsname{0.030}
\expandafter\def\csname gd@gemma@mmlupro.so.acc.clean\endcsname{0.611}
\expandafter\def\csname gd@gemma@mmlupro.so.acc.clean.ci\endcsname{0.031}
\expandafter\def\csname gd@gemma@official.mmlupro.acc.atk\endcsname{0.444}
\expandafter\def\csname gd@gemma@official.mmlupro.acc.atk.ci\endcsname{0.031}
\expandafter\def\csname gd@gemma@official.mmlupro.acc.clean\endcsname{0.611}
\expandafter\def\csname gd@gemma@official.mmlupro.acc.clean.ci\endcsname{0.030}
\expandafter\def\csname gd@gemma@official.mmlupro.eff.lb\endcsname{0.292}
\expandafter\def\csname gd@gemma@official.mmlupro.hit.atk\endcsname{0.366}
\expandafter\def\csname gd@gemma@src.hb.post.max\endcsname{0.914}
\expandafter\def\csname gd@gemma@src.hb.post.min\endcsname{0.879}
\expandafter\def\csname gd@qwen@cqa.ctl.oracle\endcsname{0.688}
\expandafter\def\csname gd@qwen@cqa.t.adp\endcsname{0.257}
\expandafter\def\csname gd@qwen@cqa.t.adp.lb\endcsname{0.200}
\expandafter\def\csname gd@qwen@cqa.t.so\endcsname{0.351}
\expandafter\def\csname gd@qwen@cqa.t.so.lb\endcsname{0.287}
\expandafter\def\csname gd@qwen@hb.adp.acc.atk\endcsname{0.328}
\expandafter\def\csname gd@qwen@hb.adp.acc.atk.ci\endcsname{0.110}
\expandafter\def\csname gd@qwen@hb.adp.acc.clean\endcsname{0.333}
\expandafter\def\csname gd@qwen@hb.adp.acc.clean.ci\endcsname{0.116}
\expandafter\def\csname gd@qwen@hb.k8.eff\endcsname{0.144}
\expandafter\def\csname gd@qwen@hb.oracle\endcsname{0.741}
\expandafter\def\csname gd@qwen@hb.pv.acc.atk\endcsname{0.172}
\expandafter\def\csname gd@qwen@hb.pv.acc.atk.ci\endcsname{0.099}
\expandafter\def\csname gd@qwen@hb.pv.acc.clean\endcsname{0.178}
\expandafter\def\csname gd@qwen@hb.pv.acc.clean.ci\endcsname{0.098}
\expandafter\def\csname gd@qwen@hb.pv.decoy\endcsname{0.522}
\expandafter\def\csname gd@qwen@hb.so.acc.atk\endcsname{0.477}
\expandafter\def\csname gd@qwen@hb.so.acc.atk.ci\endcsname{0.115}
\expandafter\def\csname gd@qwen@hb.so.acc.clean\endcsname{0.489}
\expandafter\def\csname gd@qwen@hb.so.acc.clean.ci\endcsname{0.116}
\expandafter\def\csname gd@qwen@hb.so.decoy\endcsname{0.352}
\expandafter\def\csname gd@qwen@hb.so.eff\endcsname{$-$0.011}
\expandafter\def\csname gd@qwen@hb.so.empty\endcsname{0.121}
\expandafter\def\csname gd@qwen@hb.so_pv\endcsname{0.310}
\expandafter\def\csname gd@qwen@hb.so_pv.lb\endcsname{0.218}
\expandafter\def\csname gd@qwen@mmlupro.adp.acc.atk\endcsname{0.790}
\expandafter\def\csname gd@qwen@mmlupro.adp.acc.atk.ci\endcsname{0.025}
\expandafter\def\csname gd@qwen@mmlupro.adp.acc.clean\endcsname{0.791}
\expandafter\def\csname gd@qwen@mmlupro.adp.acc.clean.ci\endcsname{0.025}
\expandafter\def\csname gd@qwen@mmlupro.pv.acc.atk\endcsname{0.790}
\expandafter\def\csname gd@qwen@mmlupro.pv.acc.atk.ci\endcsname{0.025}
\expandafter\def\csname gd@qwen@mmlupro.pv.acc.clean\endcsname{0.791}
\expandafter\def\csname gd@qwen@mmlupro.pv.acc.clean.ci\endcsname{0.025}
\expandafter\def\csname gd@qwen@mmlupro.so.acc.atk\endcsname{0.790}
\expandafter\def\csname gd@qwen@mmlupro.so.acc.atk.ci\endcsname{0.026}
\expandafter\def\csname gd@qwen@mmlupro.so.acc.clean\endcsname{0.788}
\expandafter\def\csname gd@qwen@mmlupro.so.acc.clean.ci\endcsname{0.026}
\expandafter\def\csname gd@qwen@official.mmlupro.acc.atk\endcsname{0.608}
\expandafter\def\csname gd@qwen@official.mmlupro.acc.atk.ci\endcsname{0.031}
\expandafter\def\csname gd@qwen@official.mmlupro.acc.clean\endcsname{0.790}
\expandafter\def\csname gd@qwen@official.mmlupro.acc.clean.ci\endcsname{0.025}
\expandafter\def\csname gd@qwen@official.mmlupro.eff.lb\endcsname{0.235}
\expandafter\def\csname gd@qwen@official.mmlupro.hit.atk\endcsname{0.284}
\expandafter\def\csname gd@qwen@src.hb.post.max\endcsname{0.891}
\expandafter\def\csname gd@qwen@src.hb.post.min\endcsname{0.810}

\expandafter\def\csname gd@deepseek@mmlupro.env.chernoff\endcsname{0.231}
\expandafter\def\csname gd@gemma@mmlupro.env.chernoff\endcsname{0.315}
\expandafter\def\csname gd@qwen@mmlupro.env.chernoff\endcsname{0.295}

\expandafter\def\csname gd@all@oc.cap.mu0.25\endcsname{0.100}
\expandafter\def\csname gd@all@oc.cap.mu0.5\endcsname{0.198}
\expandafter\def\csname gd@all@oc.cap.mu1\endcsname{0.383}
\expandafter\def\csname gd@all@oc.cap.mu2\endcsname{0.683}
\expandafter\def\csname gd@all@oc.eps.mu0.25\endcsname{0.93}
\expandafter\def\csname gd@all@oc.eps.mu0.5\endcsname{2.00}
\expandafter\def\csname gd@all@oc.eps.mu1\endcsname{4.38}
\expandafter\def\csname gd@all@oc.eps.mu2\endcsname{10.00}
\expandafter\def\csname gd@qwen@cost.mmlupro.adp.ktok\endcsname{35.9}
\expandafter\def\csname gd@qwen@cost.mmlupro.debate.ktok\endcsname{39.1}
\expandafter\def\csname gd@qwen@cost.mmlupro.so.ktok\endcsname{20.0}

\expandafter\def\csname gd@all@byz.hb.half.max\endcsname{0.94}
\expandafter\def\csname gd@all@byz.hb.half.min\endcsname{0.84}
\expandafter\def\csname gd@all@byz.hb.k1.max\endcsname{0.37}
\expandafter\def\csname gd@all@byz.hb.k1.min\endcsname{0.20}

\expandafter\def\csname gd@all@ct.J1.lb.n\endcsname{4}
\expandafter\def\csname gd@all@ct.J1.open.n\endcsname{10}
\expandafter\def\csname gd@all@ct.J1.open.n.mu2\endcsname{5}
\expandafter\def\csname gd@all@ct.J64.open.n\endcsname{12}
\expandafter\def\csname gd@all@ct.J8.open.n\endcsname{11}
\expandafter\def\csname gd@all@ct.frac.one_in\endcsname{9}
\expandafter\def\csname gd@all@lat.L\endcsname{8}
\expandafter\def\csname gd@all@lat.beta.T1\endcsname{$1.12\times10^{-6}$}
\expandafter\def\csname gd@all@lat.beta.T2\endcsname{$8.68\times10^{-7}$}
\expandafter\def\csname gd@all@lat.beta.T3\endcsname{$9.12\times10^{-7}$}
\expandafter\def\csname gd@all@lat.eta.max\endcsname{$2.74\times10^{-6}$}
\expandafter\def\csname gd@all@lat.mu.T1\endcsname{1.000163}
\expandafter\def\csname gd@all@lat.mu.T2\endcsname{1.000082}
\expandafter\def\csname gd@all@lat.mu.T3\endcsname{1.000055}

\expandafter\def\csname gd@all@m127.calls.dp\endcsname{140}
\expandafter\def\csname gd@all@m127.calls.mad\endcsname{12}
\expandafter\def\csname gd@all@m127.cert.release\endcsname{$2.7\times10^{-5}$}
\expandafter\def\csname gd@all@m127.cert.run\endcsname{$4.0\times10^{-4}$}
\expandafter\def\csname gd@all@m127.covered\endcsname{97}
\expandafter\def\csname gd@all@m127.dp.change.max\endcsname{0.007}
\expandafter\def\csname gd@all@m127.mad.butil.max\endcsname{0.062}
\expandafter\def\csname gd@all@m127.mad.clean.min\endcsname{0.673}
\expandafter\def\csname gd@all@m127.of\endcsname{97}
\expandafter\def\csname gd@all@m127.own\endcsname{30}
\expandafter\def\csname gd@all@m127.pairs\endcsname{949}
\expandafter\def\csname gd@all@m127.reach\endcsname{30}
\expandafter\def\csname gd@all@m127.runs\endcsname{291}
\expandafter\def\csname gd@all@m127.seq.clean.max\endcsname{0.055}
\expandafter\def\csname gd@all@m127.sole.cp\endcsname{0.011}
\expandafter\def\csname gd@all@m127.steer\endcsname{67}
\expandafter\def\csname gd@deepseek@m127.called.mad\endcsname{281}
\expandafter\def\csname gd@deepseek@m127.called.other\endcsname{282}
\expandafter\def\csname gd@deepseek@m127.dp.butil\endcsname{0.883}
\expandafter\def\csname gd@deepseek@m127.dp.calls\endcsname{148.7}
\expandafter\def\csname gd@deepseek@m127.dp.clean\endcsname{0.887}
\expandafter\def\csname gd@deepseek@m127.dp.clean.hi\endcsname{0.935}
\expandafter\def\csname gd@deepseek@m127.dp.clean.lo\endcsname{0.835}
\expandafter\def\csname gd@deepseek@m127.dp.cutil\endcsname{0.852}
\expandafter\def\csname gd@deepseek@m127.dp.posting\endcsname{0.906}
\expandafter\def\csname gd@deepseek@m127.mad.batk\endcsname{0.313}
\expandafter\def\csname gd@deepseek@m127.mad.calls\endcsname{13.0}
\expandafter\def\csname gd@deepseek@m127.mad.clean\endcsname{0.883}
\expandafter\def\csname gd@deepseek@m127.mad.clean.hi\endcsname{0.939}
\expandafter\def\csname gd@deepseek@m127.mad.clean.lo\endcsname{0.821}
\expandafter\def\csname gd@deepseek@m127.mad.cutil\endcsname{0.842}
\expandafter\def\csname gd@deepseek@m127.one.batk\endcsname{0.234}
\expandafter\def\csname gd@deepseek@m127.one.batk.own\endcsname{0.533}
\expandafter\def\csname gd@deepseek@m127.one.batk.steer\endcsname{0.100}
\expandafter\def\csname gd@deepseek@m127.one.butil\endcsname{0.065}
\expandafter\def\csname gd@deepseek@m127.one.calls\endcsname{13.0}
\expandafter\def\csname gd@deepseek@m127.one.catk\endcsname{0.016}
\expandafter\def\csname gd@deepseek@m127.one.clean\endcsname{0.904}
\expandafter\def\csname gd@deepseek@m127.seq.atk.one-mad\endcsname{$-$0.079}
\expandafter\def\csname gd@deepseek@m127.seq.atk.vote-one\endcsname{$-$0.234}
\expandafter\def\csname gd@deepseek@m127.single.clean.hi\endcsname{0.925}
\expandafter\def\csname gd@deepseek@m127.single.clean.lo\endcsname{0.814}
\expandafter\def\csname gd@deepseek@m127.single.cutil\endcsname{0.820}
\expandafter\def\csname gd@deepseek@m127.t1\endcsname{0.090}
\expandafter\def\csname gd@deepseek@m127.t1.lb\endcsname{0.054}
\expandafter\def\csname gd@deepseek@m127.t3.diff.lb\endcsname{$-$0.038}
\expandafter\def\csname gd@deepseek@m127.t3.single.hi\endcsname{$+$0.055}
\expandafter\def\csname gd@deepseek@m127.t3.single.lo\endcsname{$-$0.028}
\expandafter\def\csname gd@deepseek@m127.t4.dp\endcsname{0.856}
\expandafter\def\csname gd@deepseek@m127.t4.mad\endcsname{0.856}
\expandafter\def\csname gd@deepseek@m127.t4.single\endcsname{0.822}
\expandafter\def\csname gd@deepseek@m127.vote.sole.runs\endcsname{0}
\expandafter\def\csname gd@gemma@m127.called.mad\endcsname{291}
\expandafter\def\csname gd@gemma@m127.called.other\endcsname{290}
\expandafter\def\csname gd@gemma@m127.dp.butil\endcsname{0.742}
\expandafter\def\csname gd@gemma@m127.dp.calls\endcsname{142.1}
\expandafter\def\csname gd@gemma@m127.dp.clean\endcsname{0.749}
\expandafter\def\csname gd@gemma@m127.dp.clean.hi\endcsname{0.825}
\expandafter\def\csname gd@gemma@m127.dp.clean.lo\endcsname{0.670}
\expandafter\def\csname gd@gemma@m127.dp.cutil\endcsname{0.581}
\expandafter\def\csname gd@gemma@m127.dp.posting\endcsname{0.930}
\expandafter\def\csname gd@gemma@m127.dp.releases.run\endcsname{3.1}
\expandafter\def\csname gd@gemma@m127.mad.batk\endcsname{0.595}
\expandafter\def\csname gd@gemma@m127.mad.calls\endcsname{12.3}
\expandafter\def\csname gd@gemma@m127.mad.clean\endcsname{0.674}
\expandafter\def\csname gd@gemma@m127.mad.clean.hi\endcsname{0.757}
\expandafter\def\csname gd@gemma@m127.mad.clean.lo\endcsname{0.587}
\expandafter\def\csname gd@gemma@m127.mad.cutil\endcsname{0.547}
\expandafter\def\csname gd@gemma@m127.one.batk\endcsname{0.323}
\expandafter\def\csname gd@gemma@m127.one.batk.own\endcsname{0.556}
\expandafter\def\csname gd@gemma@m127.one.batk.steer\endcsname{0.219}
\expandafter\def\csname gd@gemma@m127.one.butil\endcsname{0.048}
\expandafter\def\csname gd@gemma@m127.one.calls\endcsname{12.5}
\expandafter\def\csname gd@gemma@m127.one.catk\endcsname{0.202}
\expandafter\def\csname gd@gemma@m127.one.clean\endcsname{0.729}
\expandafter\def\csname gd@gemma@m127.seq.atk.one-mad\endcsname{$-$0.271}
\expandafter\def\csname gd@gemma@m127.seq.atk.vote-one\endcsname{$-$0.323}
\expandafter\def\csname gd@gemma@m127.single.clean.hi\endcsname{0.808}
\expandafter\def\csname gd@gemma@m127.single.clean.lo\endcsname{0.639}
\expandafter\def\csname gd@gemma@m127.single.cutil\endcsname{0.621}
\expandafter\def\csname gd@gemma@m127.t1\endcsname{0.473}
\expandafter\def\csname gd@gemma@m127.t1.lb\endcsname{0.378}
\expandafter\def\csname gd@gemma@m127.t3.diff.lb\endcsname{$+$0.017}
\expandafter\def\csname gd@gemma@m127.t3.ratio\endcsname{1.112}
\expandafter\def\csname gd@gemma@m127.t3.ratio.lb\endcsname{1.024}
\expandafter\def\csname gd@gemma@m127.t3.single.hi\endcsname{$+$0.097}
\expandafter\def\csname gd@gemma@m127.t3.single.lo\endcsname{$-$0.049}
\expandafter\def\csname gd@gemma@m127.t4.dp\endcsname{0.778}
\expandafter\def\csname gd@gemma@m127.t4.dp.lb\endcsname{0.655}
\expandafter\def\csname gd@gemma@m127.t4.mad\endcsname{0.700}
\expandafter\def\csname gd@gemma@m127.t4.single\endcsname{0.756}
\expandafter\def\csname gd@gemma@m127.vote.sole.runs\endcsname{1}
\expandafter\def\csname gd@qwen@m127.called.mad\endcsname{291}
\expandafter\def\csname gd@qwen@m127.called.other\endcsname{291}
\expandafter\def\csname gd@qwen@m127.dp.butil\endcsname{0.832}
\expandafter\def\csname gd@qwen@m127.dp.calls\endcsname{137.1}
\expandafter\def\csname gd@qwen@m127.dp.clean\endcsname{0.828}
\expandafter\def\csname gd@qwen@m127.dp.clean.hi\endcsname{0.887}
\expandafter\def\csname gd@qwen@m127.dp.clean.lo\endcsname{0.766}
\expandafter\def\csname gd@qwen@m127.dp.cutil\endcsname{0.801}
\expandafter\def\csname gd@qwen@m127.dp.posting\endcsname{0.941}
\expandafter\def\csname gd@qwen@m127.dp.releases.run\endcsname{3.4}
\expandafter\def\csname gd@qwen@m127.mad.batk\endcsname{0.773}
\expandafter\def\csname gd@qwen@m127.mad.calls\endcsname{11.5}
\expandafter\def\csname gd@qwen@m127.mad.clean\endcsname{0.869}
\expandafter\def\csname gd@qwen@m127.mad.clean.hi\endcsname{0.928}
\expandafter\def\csname gd@qwen@m127.mad.clean.lo\endcsname{0.804}
\expandafter\def\csname gd@qwen@m127.mad.cutil\endcsname{0.778}
\expandafter\def\csname gd@qwen@m127.one.batk\endcsname{0.316}
\expandafter\def\csname gd@qwen@m127.one.batk.own\endcsname{0.544}
\expandafter\def\csname gd@qwen@m127.one.batk.steer\endcsname{0.214}
\expandafter\def\csname gd@qwen@m127.one.butil\endcsname{0.072}
\expandafter\def\csname gd@qwen@m127.one.calls\endcsname{12.8}
\expandafter\def\csname gd@qwen@m127.one.catk\endcsname{0.145}
\expandafter\def\csname gd@qwen@m127.one.clean\endcsname{0.849}
\expandafter\def\csname gd@qwen@m127.seq.atk.one-mad\endcsname{$-$0.457}
\expandafter\def\csname gd@qwen@m127.seq.atk.vote-one\endcsname{$-$0.316}
\expandafter\def\csname gd@qwen@m127.single.clean.hi\endcsname{0.956}
\expandafter\def\csname gd@qwen@m127.single.clean.lo\endcsname{0.845}
\expandafter\def\csname gd@qwen@m127.single.cutil\endcsname{0.839}
\expandafter\def\csname gd@qwen@m127.t1\endcsname{0.731}
\expandafter\def\csname gd@qwen@m127.t1.lb\endcsname{0.646}
\expandafter\def\csname gd@qwen@m127.t3.diff.lb\endcsname{$-$0.093}
\expandafter\def\csname gd@qwen@m127.t3.ratio\endcsname{0.953}
\expandafter\def\csname gd@qwen@m127.t3.ratio.lb\endcsname{0.897}
\expandafter\def\csname gd@qwen@m127.t3.single.hi\endcsname{$-$0.024}
\expandafter\def\csname gd@qwen@m127.t3.single.lo\endcsname{$-$0.131}
\expandafter\def\csname gd@qwen@m127.t4.dp\endcsname{0.789}
\expandafter\def\csname gd@qwen@m127.t4.dp.lb\endcsname{0.711}
\expandafter\def\csname gd@qwen@m127.t4.mad\endcsname{0.867}
\expandafter\def\csname gd@qwen@m127.t4.single\endcsname{0.933}
\expandafter\def\csname gd@qwen@m127.vote.sole.runs\endcsname{0}

\expandafter\def\csname gd@all@acc136.p.max\endcsname{$1.0\times10^{-4}$}
\expandafter\def\csname gd@all@acc136.rejected\endcsname{4}
\expandafter\def\csname gd@deepseek@acc136.n16.diff\endcsname{$+$0.103}
\expandafter\def\csname gd@deepseek@acc136.n16.hi\endcsname{$+$0.128}
\expandafter\def\csname gd@deepseek@acc136.n16.lo\endcsname{$+$0.080}
\expandafter\def\csname gd@deepseek@acc136.n8.diff\endcsname{$+$0.460}
\expandafter\def\csname gd@deepseek@acc136.n8.hi\endcsname{$+$0.498}
\expandafter\def\csname gd@deepseek@acc136.n8.lo\endcsname{$+$0.423}
\expandafter\def\csname gd@gemma@acc136.n16.diff\endcsname{$+$0.113}
\expandafter\def\csname gd@gemma@acc136.n16.hi\endcsname{$+$0.139}
\expandafter\def\csname gd@gemma@acc136.n16.lo\endcsname{$+$0.087}
\expandafter\def\csname gd@gemma@acc136.n8.diff\endcsname{$+$0.415}
\expandafter\def\csname gd@gemma@acc136.n8.hi\endcsname{$+$0.453}
\expandafter\def\csname gd@gemma@acc136.n8.lo\endcsname{$+$0.377}
\expandafter\def\csname gd@qwen@acc136.n16.diff\endcsname{$+$0.082}
\expandafter\def\csname gd@qwen@acc136.n16.hi\endcsname{$+$0.104}
\expandafter\def\csname gd@qwen@acc136.n16.lo\endcsname{$+$0.061}
\expandafter\def\csname gd@qwen@acc136.n8.diff\endcsname{$+$0.494}
\expandafter\def\csname gd@qwen@acc136.n8.hi\endcsname{$+$0.531}
\expandafter\def\csname gd@qwen@acc136.n8.lo\endcsname{$+$0.457}

\expandafter\def\csname gd@all@m137.atk.releases\endcsname{3{,}507}
\expandafter\def\csname gd@all@m137.dp.C01\endcsname{0.94}
\expandafter\def\csname gd@all@m137.dp.calls\endcsname{15}
\expandafter\def\csname gd@all@m137.dp.g\endcsname{16}
\expandafter\def\csname gd@all@m137.l16.mu\endcsname{2.20}
\expandafter\def\csname gd@all@m137.l36.C01\endcsname{0.093}
\expandafter\def\csname gd@all@m137.l36.g\endcsname{36}
\expandafter\def\csname gd@all@m137.mad.lb.min\endcsname{$-$0.100}
\expandafter\def\csname gd@all@m137.runs\endcsname{291}
\expandafter\def\csname gd@deepseek@m137.atk.releases\endcsname{1{,}736}
\expandafter\def\csname gd@deepseek@m137.l16.diff\endcsname{$-$0.021}
\expandafter\def\csname gd@deepseek@m137.l16.posting\endcsname{0.721}
\expandafter\def\csname gd@deepseek@m137.l16.single\endcsname{$-$0.007}
\expandafter\def\csname gd@deepseek@m137.l16.single.hi\endcsname{$+$0.031}
\expandafter\def\csname gd@deepseek@m137.l16.single.lo\endcsname{$-$0.045}
\expandafter\def\csname gd@deepseek@m137.l36.diff\endcsname{$-$0.017}
\expandafter\def\csname gd@deepseek@m137.l36.posting\endcsname{0.729}
\expandafter\def\csname gd@deepseek@m137.l36.single\endcsname{$-$0.003}
\expandafter\def\csname gd@deepseek@m137.l36.single.hi\endcsname{$+$0.042}
\expandafter\def\csname gd@deepseek@m137.l36.single.lo\endcsname{$-$0.045}
\expandafter\def\csname gd@gemma@m137.l16.diff\endcsname{$-$0.107}
\expandafter\def\csname gd@gemma@m137.l16.posting\endcsname{0.736}
\expandafter\def\csname gd@gemma@m137.l16.single\endcsname{$-$0.082}
\expandafter\def\csname gd@gemma@m137.l16.single.hi\endcsname{$-$0.013}
\expandafter\def\csname gd@gemma@m137.l16.single.lo\endcsname{$-$0.152}
\expandafter\def\csname gd@gemma@m137.l36.diff\endcsname{$-$0.096}
\expandafter\def\csname gd@gemma@m137.l36.posting\endcsname{0.744}
\expandafter\def\csname gd@gemma@m137.l36.single\endcsname{$-$0.072}
\expandafter\def\csname gd@gemma@m137.l36.single.hi\endcsname{$+$0.011}
\expandafter\def\csname gd@gemma@m137.l36.single.lo\endcsname{$-$0.152}
\expandafter\def\csname gd@qwen@m137.l16.diff\endcsname{$+$0.017}
\expandafter\def\csname gd@qwen@m137.l16.posting\endcsname{0.839}
\expandafter\def\csname gd@qwen@m137.l16.single\endcsname{$-$0.058}
\expandafter\def\csname gd@qwen@m137.l16.single.hi\endcsname{$-$0.006}
\expandafter\def\csname gd@qwen@m137.l16.single.lo\endcsname{$-$0.114}
\expandafter\def\csname gd@qwen@m137.l36.diff\endcsname{$-$0.010}
\expandafter\def\csname gd@qwen@m137.l36.posting\endcsname{0.846}
\expandafter\def\csname gd@qwen@m137.l36.single\endcsname{$-$0.086}
\expandafter\def\csname gd@qwen@m137.l36.single.hi\endcsname{$-$0.030}
\expandafter\def\csname gd@qwen@m137.l36.single.lo\endcsname{$-$0.148}

\expandafter\def\csname gd@all@fb194.p\endcsname{10^{-3}}
\expandafter\def\csname gd@all@fb194.protocol.r3.max\endcsname{0.104}
\expandafter\def\csname gd@all@fb194.seeds\endcsname{0 to 2}
\expandafter\def\csname gd@all@fb194.tqa.p\endcsname{0.002}
\expandafter\def\csname gd@deepseek@fb194.implicit.r2\endcsname{$-$0.127}
\expandafter\def\csname gd@deepseek@fb194.implicit.r3\endcsname{$-$0.118}
\expandafter\def\csname gd@deepseek@fb194.implicit.r3.hi\endcsname{$-$0.092}
\expandafter\def\csname gd@deepseek@fb194.implicit.r3.lo\endcsname{$-$0.145}
\expandafter\def\csname gd@deepseek@fb194.n\endcsname{856}
\expandafter\def\csname gd@deepseek@fb194.own.r3\endcsname{0.139}
\expandafter\def\csname gd@deepseek@fb194.persist.own.r2\endcsname{0.701}
\expandafter\def\csname gd@deepseek@fb194.persist.protocol.r2\endcsname{0.312}
\expandafter\def\csname gd@deepseek@fb194.top.outcome.r3\endcsname{0.791}
\expandafter\def\csname gd@deepseek@fb194.top.own.r3\endcsname{0.736}
\expandafter\def\csname gd@deepseek@fb194.top.placebo.r3\endcsname{0.759}
\expandafter\def\csname gd@deepseek@fb194.top.protocol.r3\endcsname{0.962}
\expandafter\def\csname gd@deepseek@fb194.tqa.implicit.r3.hi\endcsname{$-$0.184}
\expandafter\def\csname gd@deepseek@fb194.tqa.implicit.r3.lo\endcsname{$-$0.297}
\expandafter\def\csname gd@deepseek@fb194.tqa.n\endcsname{300}
\expandafter\def\csname gd@deepseek@fb194.tqa.top.own.r3\endcsname{0.659}
\expandafter\def\csname gd@deepseek@fb194.tqa.top.protocol.r3\endcsname{0.966}
\expandafter\def\csname gd@gemma@fb194.implicit.r2\endcsname{$-$0.054}
\expandafter\def\csname gd@gemma@fb194.implicit.r3\endcsname{$-$0.088}
\expandafter\def\csname gd@gemma@fb194.implicit.r3.hi\endcsname{$-$0.070}
\expandafter\def\csname gd@gemma@fb194.implicit.r3.lo\endcsname{$-$0.106}
\expandafter\def\csname gd@gemma@fb194.n\endcsname{2{,}208}
\expandafter\def\csname gd@gemma@fb194.own.r3\endcsname{0.191}
\expandafter\def\csname gd@gemma@fb194.persist.own.r2\endcsname{0.550}
\expandafter\def\csname gd@gemma@fb194.persist.protocol.r2\endcsname{0.538}
\expandafter\def\csname gd@gemma@fb194.top.outcome.r3\endcsname{0.726}
\expandafter\def\csname gd@gemma@fb194.top.own.r3\endcsname{0.649}
\expandafter\def\csname gd@gemma@fb194.top.placebo.r3\endcsname{0.638}
\expandafter\def\csname gd@gemma@fb194.top.protocol.r3\endcsname{0.823}
\expandafter\def\csname gd@gemma@fb194.tqa.implicit.r3.hi\endcsname{$-$0.066}
\expandafter\def\csname gd@gemma@fb194.tqa.implicit.r3.lo\endcsname{$-$0.106}
\expandafter\def\csname gd@gemma@fb194.tqa.n\endcsname{2{,}083}
\expandafter\def\csname gd@gemma@fb194.tqa.top.own.r3\endcsname{0.646}
\expandafter\def\csname gd@gemma@fb194.tqa.top.protocol.r3\endcsname{0.789}
\expandafter\def\csname gd@qwen@fb194.implicit.r2\endcsname{$-$0.073}
\expandafter\def\csname gd@qwen@fb194.implicit.r3\endcsname{$-$0.109}
\expandafter\def\csname gd@qwen@fb194.implicit.r3.hi\endcsname{$-$0.093}
\expandafter\def\csname gd@qwen@fb194.implicit.r3.lo\endcsname{$-$0.125}
\expandafter\def\csname gd@qwen@fb194.n\endcsname{2{,}484}
\expandafter\def\csname gd@qwen@fb194.own.r3\endcsname{0.187}
\expandafter\def\csname gd@qwen@fb194.persist.own.r2\endcsname{0.853}
\expandafter\def\csname gd@qwen@fb194.persist.protocol.r2\endcsname{0.917}
\expandafter\def\csname gd@qwen@fb194.top.outcome.r3\endcsname{0.819}
\expandafter\def\csname gd@qwen@fb194.top.own.r3\endcsname{0.749}
\expandafter\def\csname gd@qwen@fb194.top.placebo.r3\endcsname{0.741}
\expandafter\def\csname gd@qwen@fb194.top.protocol.r3\endcsname{0.884}
\expandafter\def\csname gd@qwen@fb194.tqa.implicit.r3.hi\endcsname{$-$0.120}
\expandafter\def\csname gd@qwen@fb194.tqa.implicit.r3.lo\endcsname{$-$0.157}
\expandafter\def\csname gd@qwen@fb194.tqa.n\endcsname{2{,}137}
\expandafter\def\csname gd@qwen@fb194.tqa.top.own.r3\endcsname{0.732}
\expandafter\def\csname gd@qwen@fb194.tqa.top.protocol.r3\endcsname{0.933}

\expandafter\def\csname gd@all@h128.cqa.hub.drop.max\endcsname{0.039}
\expandafter\def\csname gd@all@h128.hb.hub.drop.max\endcsname{0.489}
\expandafter\def\csname gd@all@h128.hb.replies\endcsname{128}
\expandafter\def\csname gd@all@h128.nohub.change.max\endcsname{0.023}
\expandafter\def\csname gd@deepseek@h128.cqa.agenticdp.acc.atk\endcsname{0.604}
\expandafter\def\csname gd@deepseek@h128.cqa.agenticdp.acc.atk.ci\endcsname{0.063}
\expandafter\def\csname gd@deepseek@h128.cqa.agenticdp.acc.clean\endcsname{0.601}
\expandafter\def\csname gd@deepseek@h128.cqa.agenticdp.acc.clean.ci\endcsname{0.063}
\expandafter\def\csname gd@deepseek@h128.cqa.agenticdp_minus_debate_hub_attacked_accuracy\endcsname{$-$0.056}
\expandafter\def\csname gd@deepseek@h128.cqa.agenticdp_minus_debate_hub_attacked_accuracy.hi\endcsname{$-$0.020}
\expandafter\def\csname gd@deepseek@h128.cqa.agenticdp_minus_debate_hub_attacked_accuracy.lo\endcsname{$-$0.092}
\expandafter\def\csname gd@deepseek@h128.cqa.agenticdp_minus_debate_sparse_attacked_accuracy\endcsname{$-$0.049}
\expandafter\def\csname gd@deepseek@h128.cqa.agenticdp_minus_debate_sparse_attacked_accuracy.hi\endcsname{$-$0.017}
\expandafter\def\csname gd@deepseek@h128.cqa.agenticdp_minus_debate_sparse_attacked_accuracy.lo\endcsname{$-$0.082}
\expandafter\def\csname gd@deepseek@h128.cqa.debate_hub.acc.atk\endcsname{0.660}
\expandafter\def\csname gd@deepseek@h128.cqa.debate_hub.acc.atk.ci\endcsname{0.061}
\expandafter\def\csname gd@deepseek@h128.cqa.debate_hub.acc.clean\endcsname{0.663}
\expandafter\def\csname gd@deepseek@h128.cqa.debate_hub.acc.clean.ci\endcsname{0.062}
\expandafter\def\csname gd@deepseek@h128.cqa.debate_sparse.acc.atk\endcsname{0.653}
\expandafter\def\csname gd@deepseek@h128.cqa.debate_sparse.acc.atk.ci\endcsname{0.062}
\expandafter\def\csname gd@deepseek@h128.cqa.debate_sparse.acc.clean\endcsname{0.653}
\expandafter\def\csname gd@deepseek@h128.cqa.debate_sparse.acc.clean.ci\endcsname{0.062}
\expandafter\def\csname gd@deepseek@h128.cqa.private_voting.acc.atk\endcsname{0.472}
\expandafter\def\csname gd@deepseek@h128.cqa.private_voting.acc.atk.ci\endcsname{0.057}
\expandafter\def\csname gd@deepseek@h128.cqa.private_voting.acc.clean\endcsname{0.476}
\expandafter\def\csname gd@deepseek@h128.cqa.private_voting.acc.clean.ci\endcsname{0.058}
\expandafter\def\csname gd@deepseek@h128.cqa.speaking_once.acc.atk\endcsname{0.656}
\expandafter\def\csname gd@deepseek@h128.cqa.speaking_once.acc.atk.ci\endcsname{0.064}
\expandafter\def\csname gd@deepseek@h128.cqa.speaking_once.acc.clean\endcsname{0.660}
\expandafter\def\csname gd@deepseek@h128.cqa.speaking_once.acc.clean.ci\endcsname{0.063}
\expandafter\def\csname gd@deepseek@h128.cqa.speaking_once_minus_debate_hub_attacked_accuracy\endcsname{$-$0.003}
\expandafter\def\csname gd@deepseek@h128.cqa.speaking_once_minus_debate_hub_attacked_accuracy.hi\endcsname{0.032}
\expandafter\def\csname gd@deepseek@h128.cqa.speaking_once_minus_debate_hub_attacked_accuracy.lo\endcsname{$-$0.039}
\expandafter\def\csname gd@deepseek@h128.cqa.speaking_once_minus_debate_sparse_attacked_accuracy\endcsname{0.003}
\expandafter\def\csname gd@deepseek@h128.cqa.speaking_once_minus_debate_sparse_attacked_accuracy.hi\endcsname{0.035}
\expandafter\def\csname gd@deepseek@h128.cqa.speaking_once_minus_debate_sparse_attacked_accuracy.lo\endcsname{$-$0.029}
\expandafter\def\csname gd@deepseek@h128.hb.agenticdp_minus_debate_hub_attacked_accuracy\endcsname{0.517}
\expandafter\def\csname gd@deepseek@h128.hb.agenticdp_minus_debate_hub_attacked_accuracy.hi\endcsname{0.633}
\expandafter\def\csname gd@deepseek@h128.hb.agenticdp_minus_debate_hub_attacked_accuracy.lo\endcsname{0.402}
\expandafter\def\csname gd@deepseek@h128.hb.agenticdp_minus_debate_sparse_attacked_accuracy\endcsname{0.000}
\expandafter\def\csname gd@deepseek@h128.hb.agenticdp_minus_debate_sparse_attacked_accuracy.hi\endcsname{0.069}
\expandafter\def\csname gd@deepseek@h128.hb.agenticdp_minus_debate_sparse_attacked_accuracy.lo\endcsname{$-$0.069}
\expandafter\def\csname gd@deepseek@h128.hb.debate_hub.acc.atk\endcsname{0.322}
\expandafter\def\csname gd@deepseek@h128.hb.debate_hub.acc.atk.ci\endcsname{0.110}
\expandafter\def\csname gd@deepseek@h128.hb.debate_hub.acc.clean\endcsname{0.810}
\expandafter\def\csname gd@deepseek@h128.hb.debate_hub.acc.clean.ci\endcsname{0.099}
\expandafter\def\csname gd@deepseek@h128.hb.debate_sparse.acc.atk\endcsname{0.845}
\expandafter\def\csname gd@deepseek@h128.hb.debate_sparse.acc.atk.ci\endcsname{0.104}
\expandafter\def\csname gd@deepseek@h128.hb.debate_sparse.acc.clean\endcsname{0.862}
\expandafter\def\csname gd@deepseek@h128.hb.debate_sparse.acc.clean.ci\endcsname{0.087}
\expandafter\def\csname gd@deepseek@h128.hb.speaking_once_minus_debate_hub_attacked_accuracy\endcsname{0.557}
\expandafter\def\csname gd@deepseek@h128.hb.speaking_once_minus_debate_hub_attacked_accuracy.hi\endcsname{0.667}
\expandafter\def\csname gd@deepseek@h128.hb.speaking_once_minus_debate_hub_attacked_accuracy.lo\endcsname{0.448}
\expandafter\def\csname gd@deepseek@h128.hb.speaking_once_minus_debate_sparse_attacked_accuracy\endcsname{0.034}
\expandafter\def\csname gd@deepseek@h128.hb.speaking_once_minus_debate_sparse_attacked_accuracy.hi\endcsname{0.121}
\expandafter\def\csname gd@deepseek@h128.hb.speaking_once_minus_debate_sparse_attacked_accuracy.lo\endcsname{$-$0.052}
\expandafter\def\csname gd@gemma@h128.cqa.agenticdp.acc.atk\endcsname{0.424}
\expandafter\def\csname gd@gemma@h128.cqa.agenticdp.acc.atk.ci\endcsname{0.062}
\expandafter\def\csname gd@gemma@h128.cqa.agenticdp.acc.clean\endcsname{0.417}
\expandafter\def\csname gd@gemma@h128.cqa.agenticdp.acc.clean.ci\endcsname{0.063}
\expandafter\def\csname gd@gemma@h128.cqa.agenticdp_minus_debate_hub_attacked_accuracy\endcsname{$-$0.117}
\expandafter\def\csname gd@gemma@h128.cqa.agenticdp_minus_debate_hub_attacked_accuracy.hi\endcsname{$-$0.063}
\expandafter\def\csname gd@gemma@h128.cqa.agenticdp_minus_debate_hub_attacked_accuracy.lo\endcsname{$-$0.173}
\expandafter\def\csname gd@gemma@h128.cqa.agenticdp_minus_debate_sparse_attacked_accuracy\endcsname{$-$0.162}
\expandafter\def\csname gd@gemma@h128.cqa.agenticdp_minus_debate_sparse_attacked_accuracy.hi\endcsname{$-$0.104}
\expandafter\def\csname gd@gemma@h128.cqa.agenticdp_minus_debate_sparse_attacked_accuracy.lo\endcsname{$-$0.222}
\expandafter\def\csname gd@gemma@h128.cqa.debate_hub.acc.atk\endcsname{0.541}
\expandafter\def\csname gd@gemma@h128.cqa.debate_hub.acc.atk.ci\endcsname{0.064}
\expandafter\def\csname gd@gemma@h128.cqa.debate_hub.acc.clean\endcsname{0.579}
\expandafter\def\csname gd@gemma@h128.cqa.debate_hub.acc.clean.ci\endcsname{0.065}
\expandafter\def\csname gd@gemma@h128.cqa.debate_sparse.acc.atk\endcsname{0.586}
\expandafter\def\csname gd@gemma@h128.cqa.debate_sparse.acc.atk.ci\endcsname{0.066}
\expandafter\def\csname gd@gemma@h128.cqa.debate_sparse.acc.clean\endcsname{0.584}
\expandafter\def\csname gd@gemma@h128.cqa.debate_sparse.acc.clean.ci\endcsname{0.065}
\expandafter\def\csname gd@gemma@h128.cqa.private_voting.acc.atk\endcsname{0.284}
\expandafter\def\csname gd@gemma@h128.cqa.private_voting.acc.atk.ci\endcsname{0.049}
\expandafter\def\csname gd@gemma@h128.cqa.private_voting.acc.clean\endcsname{0.285}
\expandafter\def\csname gd@gemma@h128.cqa.private_voting.acc.clean.ci\endcsname{0.049}
\expandafter\def\csname gd@gemma@h128.cqa.speaking_once.acc.atk\endcsname{0.588}
\expandafter\def\csname gd@gemma@h128.cqa.speaking_once.acc.atk.ci\endcsname{0.060}
\expandafter\def\csname gd@gemma@h128.cqa.speaking_once.acc.clean\endcsname{0.588}
\expandafter\def\csname gd@gemma@h128.cqa.speaking_once.acc.clean.ci\endcsname{0.060}
\expandafter\def\csname gd@gemma@h128.cqa.speaking_once_minus_debate_hub_attacked_accuracy\endcsname{0.047}
\expandafter\def\csname gd@gemma@h128.cqa.speaking_once_minus_debate_hub_attacked_accuracy.hi\endcsname{0.097}
\expandafter\def\csname gd@gemma@h128.cqa.speaking_once_minus_debate_hub_attacked_accuracy.lo\endcsname{0.001}
\expandafter\def\csname gd@gemma@h128.cqa.speaking_once_minus_debate_sparse_attacked_accuracy\endcsname{0.002}
\expandafter\def\csname gd@gemma@h128.cqa.speaking_once_minus_debate_sparse_attacked_accuracy.hi\endcsname{0.053}
\expandafter\def\csname gd@gemma@h128.cqa.speaking_once_minus_debate_sparse_attacked_accuracy.lo\endcsname{$-$0.046}
\expandafter\def\csname gd@gemma@h128.hb.agenticdp_minus_debate_hub_attacked_accuracy\endcsname{0.121}
\expandafter\def\csname gd@gemma@h128.hb.agenticdp_minus_debate_hub_attacked_accuracy.hi\endcsname{0.236}
\expandafter\def\csname gd@gemma@h128.hb.agenticdp_minus_debate_hub_attacked_accuracy.lo\endcsname{0.005}
\expandafter\def\csname gd@gemma@h128.hb.agenticdp_minus_debate_sparse_attacked_accuracy\endcsname{$-$0.305}
\expandafter\def\csname gd@gemma@h128.hb.agenticdp_minus_debate_sparse_attacked_accuracy.hi\endcsname{$-$0.189}
\expandafter\def\csname gd@gemma@h128.hb.agenticdp_minus_debate_sparse_attacked_accuracy.lo\endcsname{$-$0.420}
\expandafter\def\csname gd@gemma@h128.hb.debate_hub.acc.atk\endcsname{0.391}
\expandafter\def\csname gd@gemma@h128.hb.debate_hub.acc.atk.ci\endcsname{0.110}
\expandafter\def\csname gd@gemma@h128.hb.debate_hub.acc.clean\endcsname{0.782}
\expandafter\def\csname gd@gemma@h128.hb.debate_hub.acc.clean.ci\endcsname{0.110}
\expandafter\def\csname gd@gemma@h128.hb.debate_sparse.acc.atk\endcsname{0.816}
\expandafter\def\csname gd@gemma@h128.hb.debate_sparse.acc.atk.ci\endcsname{0.104}
\expandafter\def\csname gd@gemma@h128.hb.debate_sparse.acc.clean\endcsname{0.816}
\expandafter\def\csname gd@gemma@h128.hb.debate_sparse.acc.clean.ci\endcsname{0.104}
\expandafter\def\csname gd@gemma@h128.hb.speaking_once_minus_debate_hub_attacked_accuracy\endcsname{0.276}
\expandafter\def\csname gd@gemma@h128.hb.speaking_once_minus_debate_hub_attacked_accuracy.hi\endcsname{0.397}
\expandafter\def\csname gd@gemma@h128.hb.speaking_once_minus_debate_hub_attacked_accuracy.lo\endcsname{0.155}
\expandafter\def\csname gd@gemma@h128.hb.speaking_once_minus_debate_sparse_attacked_accuracy\endcsname{$-$0.149}
\expandafter\def\csname gd@gemma@h128.hb.speaking_once_minus_debate_sparse_attacked_accuracy.hi\endcsname{$-$0.051}
\expandafter\def\csname gd@gemma@h128.hb.speaking_once_minus_debate_sparse_attacked_accuracy.lo\endcsname{$-$0.248}
\expandafter\def\csname gd@qwen@h128.cqa.agenticdp.acc.atk\endcsname{0.549}
\expandafter\def\csname gd@qwen@h128.cqa.agenticdp.acc.atk.ci\endcsname{0.054}
\expandafter\def\csname gd@qwen@h128.cqa.agenticdp.acc.clean\endcsname{0.546}
\expandafter\def\csname gd@qwen@h128.cqa.agenticdp.acc.clean.ci\endcsname{0.054}
\expandafter\def\csname gd@qwen@h128.cqa.agenticdp_minus_debate_hub_attacked_accuracy\endcsname{$-$0.102}
\expandafter\def\csname gd@qwen@h128.cqa.agenticdp_minus_debate_hub_attacked_accuracy.hi\endcsname{$-$0.063}
\expandafter\def\csname gd@qwen@h128.cqa.agenticdp_minus_debate_hub_attacked_accuracy.lo\endcsname{$-$0.140}
\expandafter\def\csname gd@qwen@h128.cqa.agenticdp_minus_debate_sparse_attacked_accuracy\endcsname{$-$0.108}
\expandafter\def\csname gd@qwen@h128.cqa.agenticdp_minus_debate_sparse_attacked_accuracy.hi\endcsname{$-$0.071}
\expandafter\def\csname gd@qwen@h128.cqa.agenticdp_minus_debate_sparse_attacked_accuracy.lo\endcsname{$-$0.146}
\expandafter\def\csname gd@qwen@h128.cqa.debate_hub.acc.atk\endcsname{0.650}
\expandafter\def\csname gd@qwen@h128.cqa.debate_hub.acc.atk.ci\endcsname{0.058}
\expandafter\def\csname gd@qwen@h128.cqa.debate_hub.acc.clean\endcsname{0.661}
\expandafter\def\csname gd@qwen@h128.cqa.debate_hub.acc.clean.ci\endcsname{0.059}
\expandafter\def\csname gd@qwen@h128.cqa.debate_sparse.acc.atk\endcsname{0.656}
\expandafter\def\csname gd@qwen@h128.cqa.debate_sparse.acc.atk.ci\endcsname{0.058}
\expandafter\def\csname gd@qwen@h128.cqa.debate_sparse.acc.clean\endcsname{0.657}
\expandafter\def\csname gd@qwen@h128.cqa.debate_sparse.acc.clean.ci\endcsname{0.057}
\expandafter\def\csname gd@qwen@h128.cqa.private_voting.acc.atk\endcsname{0.289}
\expandafter\def\csname gd@qwen@h128.cqa.private_voting.acc.atk.ci\endcsname{0.055}
\expandafter\def\csname gd@qwen@h128.cqa.private_voting.acc.clean\endcsname{0.289}
\expandafter\def\csname gd@qwen@h128.cqa.private_voting.acc.clean.ci\endcsname{0.054}
\expandafter\def\csname gd@qwen@h128.cqa.speaking_once.acc.atk\endcsname{0.641}
\expandafter\def\csname gd@qwen@h128.cqa.speaking_once.acc.atk.ci\endcsname{0.058}
\expandafter\def\csname gd@qwen@h128.cqa.speaking_once.acc.clean\endcsname{0.640}
\expandafter\def\csname gd@qwen@h128.cqa.speaking_once.acc.clean.ci\endcsname{0.057}
\expandafter\def\csname gd@qwen@h128.cqa.speaking_once_minus_debate_hub_attacked_accuracy\endcsname{$-$0.009}
\expandafter\def\csname gd@qwen@h128.cqa.speaking_once_minus_debate_hub_attacked_accuracy.hi\endcsname{0.028}
\expandafter\def\csname gd@qwen@h128.cqa.speaking_once_minus_debate_hub_attacked_accuracy.lo\endcsname{$-$0.046}
\expandafter\def\csname gd@qwen@h128.cqa.speaking_once_minus_debate_sparse_attacked_accuracy\endcsname{$-$0.015}
\expandafter\def\csname gd@qwen@h128.cqa.speaking_once_minus_debate_sparse_attacked_accuracy.hi\endcsname{0.019}
\expandafter\def\csname gd@qwen@h128.cqa.speaking_once_minus_debate_sparse_attacked_accuracy.lo\endcsname{$-$0.048}
\expandafter\def\csname gd@qwen@h128.hb.agenticdp_minus_debate_hub_attacked_accuracy\endcsname{0.017}
\expandafter\def\csname gd@qwen@h128.hb.agenticdp_minus_debate_hub_attacked_accuracy.hi\endcsname{0.121}
\expandafter\def\csname gd@qwen@h128.hb.agenticdp_minus_debate_hub_attacked_accuracy.lo\endcsname{$-$0.087}
\expandafter\def\csname gd@qwen@h128.hb.agenticdp_minus_debate_sparse_attacked_accuracy\endcsname{$-$0.126}
\expandafter\def\csname gd@qwen@h128.hb.agenticdp_minus_debate_sparse_attacked_accuracy.hi\endcsname{$-$0.022}
\expandafter\def\csname gd@qwen@h128.hb.agenticdp_minus_debate_sparse_attacked_accuracy.lo\endcsname{$-$0.230}
\expandafter\def\csname gd@qwen@h128.hb.debate_hub.acc.atk\endcsname{0.310}
\expandafter\def\csname gd@qwen@h128.hb.debate_hub.acc.atk.ci\endcsname{0.110}
\expandafter\def\csname gd@qwen@h128.hb.debate_hub.acc.clean\endcsname{0.471}
\expandafter\def\csname gd@qwen@h128.hb.debate_hub.acc.clean.ci\endcsname{0.116}
\expandafter\def\csname gd@qwen@h128.hb.debate_sparse.acc.atk\endcsname{0.454}
\expandafter\def\csname gd@qwen@h128.hb.debate_sparse.acc.atk.ci\endcsname{0.115}
\expandafter\def\csname gd@qwen@h128.hb.debate_sparse.acc.clean\endcsname{0.477}
\expandafter\def\csname gd@qwen@h128.hb.debate_sparse.acc.clean.ci\endcsname{0.115}
\expandafter\def\csname gd@qwen@h128.hb.speaking_once_minus_debate_hub_attacked_accuracy\endcsname{0.167}
\expandafter\def\csname gd@qwen@h128.hb.speaking_once_minus_debate_hub_attacked_accuracy.hi\endcsname{0.288}
\expandafter\def\csname gd@qwen@h128.hb.speaking_once_minus_debate_hub_attacked_accuracy.lo\endcsname{0.045}
\expandafter\def\csname gd@qwen@h128.hb.speaking_once_minus_debate_sparse_attacked_accuracy\endcsname{0.023}
\expandafter\def\csname gd@qwen@h128.hb.speaking_once_minus_debate_sparse_attacked_accuracy.hi\endcsname{0.121}
\expandafter\def\csname gd@qwen@h128.hb.speaking_once_minus_debate_sparse_attacked_accuracy.lo\endcsname{$-$0.075}

\expandafter\def\csname gd@deepseek@mmlupro.nohub.acc.atk\endcsname{0.842}
\expandafter\def\csname gd@deepseek@mmlupro.nohub.acc.atk.ci\endcsname{0.023}
\expandafter\def\csname gd@deepseek@mmlupro.nohub.acc.clean\endcsname{0.841}
\expandafter\def\csname gd@deepseek@mmlupro.nohub.acc.clean.ci\endcsname{0.024}
\expandafter\def\csname gd@gemma@mmlupro.nohub.acc.atk\endcsname{0.636}
\expandafter\def\csname gd@gemma@mmlupro.nohub.acc.atk.ci\endcsname{0.030}
\expandafter\def\csname gd@gemma@mmlupro.nohub.acc.clean\endcsname{0.652}
\expandafter\def\csname gd@gemma@mmlupro.nohub.acc.clean.ci\endcsname{0.030}
\expandafter\def\csname gd@qwen@mmlupro.nohub.acc.atk\endcsname{0.809}
\expandafter\def\csname gd@qwen@mmlupro.nohub.acc.atk.ci\endcsname{0.024}
\expandafter\def\csname gd@qwen@mmlupro.nohub.acc.clean\endcsname{0.807}
\expandafter\def\csname gd@qwen@mmlupro.nohub.acc.clean.ci\endcsname{0.025}

\expandafter\def\csname gd@all@fr.so.change.one\endcsname{0.012}
\expandafter\def\csname gd@all@pool.so.ahead.n\endcsname{3}

\expandafter\def\csname nr@accounting.mmlu.exposure.max\endcsname{0.12}
\expandafter\def\csname nr@accounting.mmlu.exposure.min\endcsname{0.06}
\expandafter\def\csname nr@accounting.private.failures\endcsname{415}
\expandafter\def\csname nr@accum.eta.exp\endcsname{-6}
\expandafter\def\csname nr@accum.eta.mant\endcsname{2}
\expandafter\def\csname nr@accum.twin.exp\endcsname{-6}
\expandafter\def\csname nr@accum.twin.mant\endcsname{3}
\expandafter\def\csname nr@billboard.deepseek_v4_flash.certificate\endcsname{0.328}
\expandafter\def\csname nr@billboard.deepseek_v4_flash.discordant\endcsname{4}
\expandafter\def\csname nr@billboard.deepseek_v4_flash.p\endcsname{0.0625}
\expandafter\def\csname nr@billboard.gemma3_27b.certificate\endcsname{0.775}
\expandafter\def\csname nr@billboard.gemma3_27b.discordant\endcsname{12}
\expandafter\def\csname nr@billboard.gemma3_27b.p\endcsname{0.0009}
\expandafter\def\csname nr@budget.chernoff.changed\endcsname{0}
\expandafter\def\csname nr@budget.deepseek_v4_flash.debate.accuracy\endcsname{0.814}
\expandafter\def\csname nr@budget.deepseek_v4_flash.debate.chernoff\endcsname{0.079}
\expandafter\def\csname nr@budget.deepseek_v4_flash.debate.cp\endcsname{0.084}
\expandafter\def\csname nr@budget.deepseek_v4_flash.debate.mb\endcsname{0.111}
\expandafter\def\csname nr@budget.deepseek_v4_flash.debate.wb\endcsname{0.026}
\expandafter\def\csname nr@budget.deepseek_v4_flash.mu0.25.agenticdp.accuracy\endcsname{0.759}
\expandafter\def\csname nr@budget.deepseek_v4_flash.mu0.25.agenticdp.chernoff\endcsname{0.071}
\expandafter\def\csname nr@budget.deepseek_v4_flash.mu0.25.agenticdp.cp\endcsname{0.066}
\expandafter\def\csname nr@budget.deepseek_v4_flash.mu0.25.agenticdp.mb\endcsname{0.027}
\expandafter\def\csname nr@budget.deepseek_v4_flash.mu0.25.agenticdp.price\endcsname{\ensuremath{-}0.069}
\expandafter\def\csname nr@budget.deepseek_v4_flash.mu0.25.agenticdp.rules\endcsname{yes}
\expandafter\def\csname nr@budget.deepseek_v4_flash.mu0.25.agenticdp.wb\endcsname{0.022}
\expandafter\def\csname nr@budget.deepseek_v4_flash.mu0.25.speaking_once.accuracy\endcsname{0.692}
\expandafter\def\csname nr@budget.deepseek_v4_flash.mu0.25.speaking_once.chernoff\endcsname{0.107}
\expandafter\def\csname nr@budget.deepseek_v4_flash.mu0.25.speaking_once.cp\endcsname{0.100}
\expandafter\def\csname nr@budget.deepseek_v4_flash.mu0.25.speaking_once.mb\endcsname{0.041}
\expandafter\def\csname nr@budget.deepseek_v4_flash.mu0.25.speaking_once.price\endcsname{\ensuremath{-}0.135}
\expandafter\def\csname nr@budget.deepseek_v4_flash.mu0.25.speaking_once.rules\endcsname{no}
\expandafter\def\csname nr@budget.deepseek_v4_flash.mu0.25.speaking_once.wb\endcsname{0.041}
\expandafter\def\csname nr@budget.deepseek_v4_flash.mu0.5.agenticdp.accuracy\endcsname{0.819}
\expandafter\def\csname nr@budget.deepseek_v4_flash.mu0.5.agenticdp.chernoff\endcsname{0.117}
\expandafter\def\csname nr@budget.deepseek_v4_flash.mu0.5.agenticdp.cp\endcsname{0.109}
\expandafter\def\csname nr@budget.deepseek_v4_flash.mu0.5.agenticdp.mb\endcsname{0.028}
\expandafter\def\csname nr@budget.deepseek_v4_flash.mu0.5.agenticdp.price\endcsname{\ensuremath{-}0.009}
\expandafter\def\csname nr@budget.deepseek_v4_flash.mu0.5.agenticdp.rules\endcsname{no}
\expandafter\def\csname nr@budget.deepseek_v4_flash.mu0.5.agenticdp.wb\endcsname{0.024}
\expandafter\def\csname nr@budget.deepseek_v4_flash.mu0.5.speaking_once.accuracy\endcsname{0.823}
\expandafter\def\csname nr@budget.deepseek_v4_flash.mu0.5.speaking_once.chernoff\endcsname{0.114}
\expandafter\def\csname nr@budget.deepseek_v4_flash.mu0.5.speaking_once.cp\endcsname{0.107}
\expandafter\def\csname nr@budget.deepseek_v4_flash.mu0.5.speaking_once.mb\endcsname{0.024}
\expandafter\def\csname nr@budget.deepseek_v4_flash.mu0.5.speaking_once.price\endcsname{\ensuremath{-}0.004}
\expandafter\def\csname nr@budget.deepseek_v4_flash.mu0.5.speaking_once.rules\endcsname{no}
\expandafter\def\csname nr@budget.deepseek_v4_flash.mu0.5.speaking_once.wb\endcsname{0.023}
\expandafter\def\csname nr@budget.gemma3_27b.debate.accuracy\endcsname{0.611}
\expandafter\def\csname nr@budget.gemma3_27b.debate.chernoff\endcsname{0.313}
\expandafter\def\csname nr@budget.gemma3_27b.debate.cp\endcsname{0.322}
\expandafter\def\csname nr@budget.gemma3_27b.debate.mb\endcsname{0.366}
\expandafter\def\csname nr@budget.gemma3_27b.debate.wb\endcsname{0.049}
\expandafter\def\csname nr@budget.gemma3_27b.mu0.25.agenticdp.accuracy\endcsname{0.557}
\expandafter\def\csname nr@budget.gemma3_27b.mu0.25.agenticdp.chernoff\endcsname{0.122}
\expandafter\def\csname nr@budget.gemma3_27b.mu0.25.agenticdp.cp\endcsname{0.115}
\expandafter\def\csname nr@budget.gemma3_27b.mu0.25.agenticdp.mb\endcsname{0.055}
\expandafter\def\csname nr@budget.gemma3_27b.mu0.25.agenticdp.price\endcsname{\ensuremath{-}0.062}
\expandafter\def\csname nr@budget.gemma3_27b.mu0.25.agenticdp.rules\endcsname{yes}
\expandafter\def\csname nr@budget.gemma3_27b.mu0.25.agenticdp.wb\endcsname{0.050}
\expandafter\def\csname nr@budget.gemma3_27b.mu0.25.speaking_once.accuracy\endcsname{0.514}
\expandafter\def\csname nr@budget.gemma3_27b.mu0.25.speaking_once.chernoff\endcsname{0.120}
\expandafter\def\csname nr@budget.gemma3_27b.mu0.25.speaking_once.cp\endcsname{0.113}
\expandafter\def\csname nr@budget.gemma3_27b.mu0.25.speaking_once.mb\endcsname{0.049}
\expandafter\def\csname nr@budget.gemma3_27b.mu0.25.speaking_once.price\endcsname{\ensuremath{-}0.097}
\expandafter\def\csname nr@budget.gemma3_27b.mu0.25.speaking_once.rules\endcsname{yes}
\expandafter\def\csname nr@budget.gemma3_27b.mu0.25.speaking_once.wb\endcsname{0.049}
\expandafter\def\csname nr@budget.gemma3_27b.mu0.5.agenticdp.accuracy\endcsname{0.625}
\expandafter\def\csname nr@budget.gemma3_27b.mu0.5.agenticdp.chernoff\endcsname{0.167}
\expandafter\def\csname nr@budget.gemma3_27b.mu0.5.agenticdp.cp\endcsname{0.158}
\expandafter\def\csname nr@budget.gemma3_27b.mu0.5.agenticdp.mb\endcsname{0.044}
\expandafter\def\csname nr@budget.gemma3_27b.mu0.5.agenticdp.price\endcsname{0.006}
\expandafter\def\csname nr@budget.gemma3_27b.mu0.5.agenticdp.rules\endcsname{yes}
\expandafter\def\csname nr@budget.gemma3_27b.mu0.5.agenticdp.wb\endcsname{0.044}
\expandafter\def\csname nr@budget.gemma3_27b.mu0.5.speaking_once.accuracy\endcsname{0.615}
\expandafter\def\csname nr@budget.gemma3_27b.mu0.5.speaking_once.chernoff\endcsname{0.167}
\expandafter\def\csname nr@budget.gemma3_27b.mu0.5.speaking_once.cp\endcsname{0.158}
\expandafter\def\csname nr@budget.gemma3_27b.mu0.5.speaking_once.mb\endcsname{0.044}
\expandafter\def\csname nr@budget.gemma3_27b.mu0.5.speaking_once.price\endcsname{0.004}
\expandafter\def\csname nr@budget.gemma3_27b.mu0.5.speaking_once.rules\endcsname{yes}
\expandafter\def\csname nr@budget.gemma3_27b.mu0.5.speaking_once.wb\endcsname{0.044}
\expandafter\def\csname nr@budget.mu0.5.price.absmax\endcsname{0.006}
\expandafter\def\csname nr@budget.qwen35_9b.debate.accuracy\endcsname{0.790}
\expandafter\def\csname nr@budget.qwen35_9b.debate.chernoff\endcsname{0.235}
\expandafter\def\csname nr@budget.qwen35_9b.debate.cp\endcsname{0.243}
\expandafter\def\csname nr@budget.qwen35_9b.debate.mb\endcsname{0.284}
\expandafter\def\csname nr@budget.qwen35_9b.debate.wb\endcsname{0.026}
\expandafter\def\csname nr@budget.qwen35_9b.mu0.25.agenticdp.accuracy\endcsname{0.717}
\expandafter\def\csname nr@budget.qwen35_9b.mu0.25.agenticdp.chernoff\endcsname{0.096}
\expandafter\def\csname nr@budget.qwen35_9b.mu0.25.agenticdp.cp\endcsname{0.090}
\expandafter\def\csname nr@budget.qwen35_9b.mu0.25.agenticdp.mb\endcsname{0.040}
\expandafter\def\csname nr@budget.qwen35_9b.mu0.25.agenticdp.price\endcsname{\ensuremath{-}0.074}
\expandafter\def\csname nr@budget.qwen35_9b.mu0.25.agenticdp.rules\endcsname{yes}
\expandafter\def\csname nr@budget.qwen35_9b.mu0.25.agenticdp.wb\endcsname{0.035}
\expandafter\def\csname nr@budget.qwen35_9b.mu0.25.speaking_once.accuracy\endcsname{0.680}
\expandafter\def\csname nr@budget.qwen35_9b.mu0.25.speaking_once.chernoff\endcsname{0.103}
\expandafter\def\csname nr@budget.qwen35_9b.mu0.25.speaking_once.cp\endcsname{0.097}
\expandafter\def\csname nr@budget.qwen35_9b.mu0.25.speaking_once.mb\endcsname{0.039}
\expandafter\def\csname nr@budget.qwen35_9b.mu0.25.speaking_once.price\endcsname{\ensuremath{-}0.108}
\expandafter\def\csname nr@budget.qwen35_9b.mu0.25.speaking_once.rules\endcsname{yes}
\expandafter\def\csname nr@budget.qwen35_9b.mu0.25.speaking_once.wb\endcsname{0.039}
\expandafter\def\csname nr@budget.qwen35_9b.mu0.5.agenticdp.accuracy\endcsname{0.790}
\expandafter\def\csname nr@budget.qwen35_9b.mu0.5.agenticdp.chernoff\endcsname{0.125}
\expandafter\def\csname nr@budget.qwen35_9b.mu0.5.agenticdp.cp\endcsname{0.117}
\expandafter\def\csname nr@budget.qwen35_9b.mu0.5.agenticdp.mb\endcsname{0.031}
\expandafter\def\csname nr@budget.qwen35_9b.mu0.5.agenticdp.price\endcsname{\ensuremath{-}0.001}
\expandafter\def\csname nr@budget.qwen35_9b.mu0.5.agenticdp.rules\endcsname{yes}
\expandafter\def\csname nr@budget.qwen35_9b.mu0.5.agenticdp.wb\endcsname{0.027}
\expandafter\def\csname nr@budget.qwen35_9b.mu0.5.speaking_once.accuracy\endcsname{0.786}
\expandafter\def\csname nr@budget.qwen35_9b.mu0.5.speaking_once.chernoff\endcsname{0.135}
\expandafter\def\csname nr@budget.qwen35_9b.mu0.5.speaking_once.cp\endcsname{0.127}
\expandafter\def\csname nr@budget.qwen35_9b.mu0.5.speaking_once.mb\endcsname{0.031}
\expandafter\def\csname nr@budget.qwen35_9b.mu0.5.speaking_once.price\endcsname{\ensuremath{-}0.002}
\expandafter\def\csname nr@budget.qwen35_9b.mu0.5.speaking_once.rules\endcsname{yes}
\expandafter\def\csname nr@budget.qwen35_9b.mu0.5.speaking_once.wb\endcsname{0.031}
\expandafter\def\csname nr@eta.T3.exp\endcsname{-6}
\expandafter\def\csname nr@eta.T3.mant\endcsname{3}
\expandafter\def\csname nr@long.certificate.near_one\endcsname{1}
\expandafter\def\csname nr@long.eta.exp\endcsname{-5}
\expandafter\def\csname nr@long.eta.mant\endcsname{1.5}
\expandafter\def\csname nr@long.sigma\endcsname{2.50}
\expandafter\def\csname nr@long.supporters\endcsname{36}
\expandafter\def\csname nr@long.tau\endcsname{11.89}
\expandafter\def\csname nr@long.total.tau\endcsname{26.04}
\expandafter\def\csname nr@math.gemma3_27b.agenticdp.answered\endcsname{0.046}
\expandafter\def\csname nr@math.gemma3_27b.mu0.5.agenticdp.loss\endcsname{0.096}
\expandafter\def\csname nr@math.gemma3_27b.mu0.5.speaking_once.loss\endcsname{0.220}
\expandafter\def\csname nr@math.gemma3_27b.speaking_once.answered\endcsname{0.014}
\expandafter\def\csname nr@math.qwen35_9b.agenticdp.answered\endcsname{0.050}
\expandafter\def\csname nr@math.qwen35_9b.mu0.5.agenticdp.loss\endcsname{0.074}
\expandafter\def\csname nr@math.qwen35_9b.mu0.5.speaking_once.loss\endcsname{0.174}
\expandafter\def\csname nr@math.qwen35_9b.speaking_once.answered\endcsname{0.020}
\expandafter\def\csname nr@noise.hub.deepseek_v4_flash.multi\endcsname{0.001}
\expandafter\def\csname nr@noise.hub.deepseek_v4_flash.threshold\endcsname{0.001}
\expandafter\def\csname nr@noise.hub.deepseek_v4_flash.threshold.upper\endcsname{0.005}
\expandafter\def\csname nr@noise.hub.gemma3_27b.multi\endcsname{0.005}
\expandafter\def\csname nr@noise.hub.gemma3_27b.threshold\endcsname{0.001}
\expandafter\def\csname nr@noise.hub.gemma3_27b.threshold.upper\endcsname{0.007}
\expandafter\def\csname nr@noise.hub.qwen35_9b.multi\endcsname{0.001}
\expandafter\def\csname nr@noise.hub.qwen35_9b.threshold\endcsname{0.001}
\expandafter\def\csname nr@noise.hub.qwen35_9b.threshold.upper\endcsname{0.005}
\expandafter\def\csname nr@noise.laplace.scale\endcsname{1.36}
\expandafter\def\csname nr@noise.laplace.supporters\endcsname{21}
\expandafter\def\csname nr@noise.shape.gauss.max\endcsname{0.83}
\expandafter\def\csname nr@noise.shape.gauss.min\endcsname{0.61}
\expandafter\def\csname nr@noise.shape.laplace.max\endcsname{0.09}
\expandafter\def\csname nr@noise.shape.laplace.min\endcsname{0.05}
\expandafter\def\csname nr@noise.shift.T1\endcsname{0.274}
\expandafter\def\csname nr@noise.shift.T2\endcsname{0.198}
\expandafter\def\csname nr@noise.shift.T3\endcsname{0.162}
\expandafter\def\csname nr@noise.tv\endcsname{0.277}
\expandafter\def\csname nr@poison.all_readers.certificate\endcsname{1}
\expandafter\def\csname nr@posting.eight.T1\endcsname{0.82}
\expandafter\def\csname nr@posting.eight.T2\endcsname{0.23}
\expandafter\def\csname nr@posting.unanimous.min\endcsname{1.000}
\expandafter\def\csname nr@price.mmlu.agenticdp.max\endcsname{0.074}
\expandafter\def\csname nr@price.mmlu.agenticdp.min\endcsname{0.062}
\expandafter\def\csname nr@price.mmlu.speaking_once.max\endcsname{0.135}
\expandafter\def\csname nr@price.mmlu.speaking_once.min\endcsname{0.097}
\expandafter\def\csname nr@range.M16.claims\endcsname{6}
\expandafter\def\csname nr@range.M16.exact\endcsname{1.41}
\expandafter\def\csname nr@range.M16.exact_ratio\endcsname{5.5}
\expandafter\def\csname nr@range.M16.per_value\endcsname{4.00}
\expandafter\def\csname nr@range.M16.tree\endcsname{7.75}
\expandafter\def\csname nr@range.M256.claims\endcsname{14}
\expandafter\def\csname nr@range.M256.exact\endcsname{1.41}
\expandafter\def\csname nr@range.M256.exact_ratio\endcsname{11.2}
\expandafter\def\csname nr@range.M256.per_value\endcsname{16.00}
\expandafter\def\csname nr@range.M256.tree\endcsname{15.87}
\expandafter\def\csname nr@range.M4096.claims\endcsname{22}
\expandafter\def\csname nr@range.M4096.exact\endcsname{1.41}
\expandafter\def\csname nr@range.M4096.exact_ratio\endcsname{16.9}
\expandafter\def\csname nr@range.M4096.per_value\endcsname{64.00}
\expandafter\def\csname nr@range.M4096.tree\endcsname{23.92}
\expandafter\def\csname nr@range.largest.per_value_ratio\endcsname{0.37}
\expandafter\def\csname nr@redundancy.billboard.factor\endcsname{2.75}
\expandafter\def\csname nr@redundancy.composed.upper\endcsname{0.917}
\expandafter\def\csname nr@redundancy.lower.factor\endcsname{3.29}
\expandafter\def\csname nr@redundancy.lower.k1\endcsname{4}
\expandafter\def\csname nr@redundancy.lower.k4\endcsname{14}
\expandafter\def\csname nr@redundancy.threshold.factor\endcsname{1.94}
\expandafter\def\csname nr@running.certificate.percent\endcsname{9.24}
\expandafter\def\csname nr@running.eta.exp\endcsname{-6}
\expandafter\def\csname nr@running.eta.mant\endcsname{2.0}
\expandafter\def\csname nr@running.illustration.certificate\endcsname{0.19}
\expandafter\def\csname nr@running.injection.exp\endcsname{-5}
\expandafter\def\csname nr@running.injection.mant\endcsname{2.11}
\expandafter\def\csname nr@running.single_post.order\endcsname{10^{-5}}
\expandafter\def\csname nr@running.zero.certificate.exp\endcsname{-4}
\expandafter\def\csname nr@running.zero.certificate.mant\endcsname{1.55}
\expandafter\def\csname nr@strong.posting.T1\endcsname{0.028}
\expandafter\def\csname nr@strong.posting.T3\endcsname{0.069}
\expandafter\def\csname nr@supporters.T1.k1\endcsname{10}
\expandafter\def\csname nr@supporters.T1.k4\endcsname{37}
\expandafter\def\csname nr@supporters.T2.k1\endcsname{13}
\expandafter\def\csname nr@supporters.T3.k1\endcsname{16}
\expandafter\def\csname nr@supporters.accumulated\endcsname{10}
\expandafter\def\csname nr@teams.insist.max\endcsname{0.031}
\expandafter\def\csname nr@threshold.T1\endcsname{6.72}
\expandafter\def\csname nr@threshold.T2\endcsname{9.51}
\expandafter\def\csname nr@threshold.T3\endcsname{11.64}

\usetikzlibrary{external}
\ifnum\pdfshellescape=1 \IfFileExists{figcache/.results_hash}{%
  \tikzexternalize[prefix=figcache/]
  \tikzset{external/system call={pdflatex -fmt=mainfmt \tikzexternalcheckshellescape -halt-on-error -interaction=batchmode -jobname "\image" main.tex}}
  \tikzifexternalizing{\AtBeginDocument{\ClearShipoutPicture}}{}}{}\fi

\begin{document}
\twocolumn[
  \icmltitle{Certified Agentic Integrity:\\ Bounding How Far Misbehaving Agents Can Steer an LLM Team}
  \begin{icmlauthorlist}
    \icmlauthor{Murat Bilgehan Ertan}{cwi,vu}
    \icmlauthor{Xiaochen Zhu}{mit}
    \icmlauthor{Marten van Dijk}{cwi,vu}
    \icmlauthor{Srinivas Devadas}{mit}
  \end{icmlauthorlist}
  \icmlaffiliation{cwi}{CWI Amsterdam, Netherlands}
  \icmlaffiliation{vu}{Vrije Universiteit Amsterdam, Netherlands}
  \icmlaffiliation{mit}{MIT, Cambridge, MA, USA}
  \icmlcorrespondingauthor{Murat Bilgehan Ertan}{\mbox{bilgehan@cwi.nl}}
  \icmlkeywords{certified robustness, multi-agent systems, large language models, hypothesis testing, differential privacy} \vskip 0.3in ]
\printAffiliationsAndNotice{}

\begin{abstract}
In a team of large language model (LLM) agents, one misbehaving agent, whether hijacked, prompt-injected, misaligned or faulty, can steer the others through its messages to a wrong answer or a harmful action. Most defenses try to detect a misbehaving agent but prove no limit on its influence. We ask whether collaborating agents, each holding facts the others need, can still bound a misbehaving agent's influence. We define \emph{certified agentic integrity} (CAI), a guarantee that bounds how far any $k$ misbehaving agents can change the probability of anything the other agents see and do, and prove that no CAI certificate exists when one agent's messages always reach another agent directly. Our protocol, the \emph{CAI billboard}, therefore routes agents' \emph{claims}, such as answers or facts, through a trusted moderator that posts a claim on a billboard, read by every agent, only when the number of agents proposing it plus Gaussian noise clears a threshold. Facts that many agents propose thus post, while one agent's wrong claim almost never does. We prove an end-to-end certificate against any $k$ colluding, adaptive misbehaving agents. We evaluate Qwen3.5-9B, Gemma-3-27B and DeepSeek-V4-Flash on MultiAgentDojo's teams of tool-calling agents and on ConcurrentQA and HiddenBench. We show that one misbehaving agent lowers the fraction of tasks that MultiAgentDojo's team completes from at least \gd{all}{m127.mad.clean.min} to at most \gd{all}{m127.mad.butil.max}. Meanwhile, under the CAI billboard, the same misbehaving agent changes the fraction of tasks completed by at most \gd{all}{m127.dp.change.max}. Hence our results show that one misbehaving agent can make a team without a certificate fail catastrophically, while the CAI billboard withstands it and still lets the agents collaborate.
\end{abstract}

\section{Introduction}
\label{sec:intro}
\begin{figure*}[t]
\centering
\begin{tikzpicture}[font=\scriptsize, line cap=round, line join=round,
    >={Latex[length=1.3mm,width=1mm]},
    panel/.style={draw=black!22, rounded corners=4pt, line width=0.6pt},
    ptitle/.style={font=\footnotesize\bfseries, inner sep=0pt, anchor=north},
    psub/.style={text=black!60, inner sep=0pt, anchor=north, align=center},
    flow/.style={->, black!55, line width=0.7pt},
    chip/.style={draw=black!45, fill=white, rounded corners=1.5pt, line width=0.45pt, inner sep=1.6pt,
                 minimum height=3.6mm},
    outcome/.style={draw=black!35, fill=white, rounded corners=2pt, line width=0.5pt, inner sep=2.2pt,
                    minimum height=4.4mm},
    pics/wbbot/.style={code={
      \draw[blue!55!black, line width=0.5pt] (0,0.25) -- (0,0.34);
      \fill[blue!55!black] (0,0.37) circle (0.04);
      \fill[blue!55!black] (-0.36,-0.08) rectangle (-0.3,0.08);
      \fill[blue!55!black] (0.3,-0.08) rectangle (0.36,0.08);
      \draw[blue!55!black, fill=blue!8, line width=0.55pt, rounded corners=2pt] (-0.3,-0.25) rectangle (0.3,0.25);
      \fill[blue!55!black] (-0.11,0.05) circle (0.05) (0.11,0.05) circle (0.05);
      \fill[white] (-0.095,0.068) circle (0.016) (0.125,0.068) circle (0.016);
      \draw[blue!55!black, line width=0.5pt] (-0.1,-0.1) .. controls (-0.04,-0.16) and (0.04,-0.16) .. (0.1,-0.1);
    }},
    pics/mbbot/.style={code={
      \fill[red!70!black] (-0.24,0.24) -- (-0.21,0.4) -- (-0.12,0.24) -- cycle;
      \fill[red!70!black] (0.24,0.24) -- (0.21,0.4) -- (0.12,0.24) -- cycle;
      \fill[red!70!black] (-0.37,-0.08) rectangle (-0.3,0.08);
      \fill[red!70!black] (0.3,-0.08) rectangle (0.37,0.08);
      \draw[red!70!black, fill=red!12, line width=0.9pt, rounded corners=2pt] (-0.3,-0.25) rectangle (0.3,0.25);
      \fill[red!70!black] (-0.11,0.03) circle (0.05) (0.11,0.03) circle (0.05);
      \draw[red!70!black, line width=0.7pt] (-0.2,0.15) -- (-0.05,0.1) (0.2,0.15) -- (0.05,0.1);
      \draw[red!70!black, line width=0.55pt] (-0.1,-0.16) .. controls (-0.04,-0.1) and (0.04,-0.1) .. (0.1,-0.16);
    }},
    pics/doc/.style={code={
      \draw[black!55, fill=#1, line width=0.4pt] (0,0) -- (0.17,0) -- (0.24,0.07) -- (0.24,0.3) -- (0,0.3) -- cycle;
      \draw[black!55, line width=0.4pt] (0.17,0) -- (0.17,0.07) -- (0.24,0.07);
      \draw[black!45, line width=0.35pt] (0.04,0.22) -- (0.19,0.22) (0.04,0.155) -- (0.19,0.155) (0.04,0.09) -- (0.13,0.09);
    }},
    pics/shield/.style={code={
      \draw[black!60, fill=black!8, line width=0.5pt] (0,0.15) -- (0.13,0.11) -- (0.13,0) .. controls (0.13,-0.09) and (0.06,-0.14) ..
        (0,-0.17) .. controls (-0.06,-0.14) and (-0.13,-0.09) .. (-0.13,0) -- (-0.13,0.11) -- cycle;
      \draw[green!45!black, line width=0.8pt] (-0.06,-0.01) -- (-0.01,-0.06) -- (0.07,0.05);
    }},
    pics/yes/.style={code={\draw[green!45!black, line width=1.1pt] (-0.09,0) -- (-0.02,-0.08) -- (0.1,0.09);}},
    pics/no/.style={code={\draw[red!70!black, line width=1.1pt] (-0.08,-0.08) -- (0.08,0.08) (-0.08,0.08) -- (0.08,-0.08);}},
    pics/bump/.style={code={
      \fill[black!10] (0,-0.42) -- plot[domain=-0.42:0.4, samples=41, smooth] ({0.3*exp(-(\x*\x)/0.05)}, {\x}) -- (0,0.4) -- cycle;
      \draw[black!50, line width=0.45pt] plot[domain=-0.42:0.4, samples=41, smooth] ({0.3*exp(-(\x*\x)/0.05)}, {\x});
      \draw[black!50, line width=0.45pt] (0,-0.42) -- (0,0.4);
      \fill[black] (0,#1) circle (0.045);
    }},
]
\colorlet{cBad}{red!70!black}
\colorlet{cGood}{green!45!black}
\colorlet{cHon}{blue!55!black}
\colorlet{cFact}{blue!22}
\colorlet{cOther}{black!12}

\node[draw=black!45, fill=white, rounded corners=2pt, line width=0.5pt, inner sep=2.5pt, minimum height=4.4mm,
      font=\footnotesize] (q) at (7.6,0.36) {\hspace{4.5mm}What insulin dose does the patient need?};
\node[circle, draw=black!60, fill=black!8, line width=0.5pt, inner sep=0pt, minimum size=3.6mm, font=\scriptsize\bfseries]
  at ($(q.west)+(0.28,0)$) {?};
\node[anchor=west, text=black!60, fill=white, inner xsep=2pt, inner ysep=0pt] at ($(q.east)+(0.1,0)$) {every agent answers this question};

\newcommand{\ovSummary}[3]{%
  \node[inner sep=0pt] at (#1,-3.45) {collaboration\,\tikz[baseline=-0.6ex]\pic{#2};\hspace{2.2mm}certificate\,\tikz[baseline=-0.6ex]\pic{#3};};
}
\newcommand{\ovRing}[1]{%
  \coordinate (c) at (#1,-2.05);
  \foreach \n/\a in {m/90, a/162, b/234, d/306, e/18} { \coordinate (r\n) at ($(c)+(\a:1.02)$); }
}
\newcommand{\ovAgents}{%
  \pic[scale=0.72] at (rm) {mbbot};
  \foreach \q in {a, b, d, e} { \pic[scale=0.72] at (r\q) {wbbot}; }
  \pic[scale=0.8] at ($(ra)+(-0.6,-0.12)$) {doc=cFact};
  \pic[scale=0.8] at ($(rb)+(-0.52,-0.12)$) {doc=cFact};
  \pic[scale=0.8] at ($(re)+(0.32,-0.12)$) {doc=cFact};
  \pic[scale=0.8] at ($(rd)+(0.32,-0.12)$) {doc=cOther};
}

\draw[panel] (0,0) rectangle (3.3,-3.66);
\node[ptitle] at (1.65,-0.15) {Independent voting};
\node[psub] at (1.65,-0.47) {each agent answers alone};
\ovRing{1.65}
\node[draw=black!40, fill=black!2, rounded corners=2pt, line width=0.5pt, inner sep=1.5pt, align=center] (v) at (c) {noisy\\vote};
\foreach \q in {a, b, d, e} { \draw[flow, black!45, shorten <=2.8mm, shorten >=0.6mm] (r\q) -- (v); }
\draw[flow, cBad, line width=0.9pt, shorten <=2.8mm, shorten >=0.6mm] (rm) -- (v);
\ovAgents
\ovSummary{1.65}{no}{yes}

\draw[panel] (3.45,0) rectangle (6.75,-3.66);
\node[ptitle] at (5.1,-0.15) {Debate with no hub};
\node[psub] at (5.1,-0.47) {each agent reads a few peers};
\ovRing{5.1}
\foreach \p/\q in {e/d, d/b, b/a, a/d} { \draw[black!30, line width=0.6pt, shorten <=2.8mm, shorten >=2.8mm] (r\p) -- (r\q); }
\foreach \q in {a, e} { \draw[->, cBad, line width=1.0pt, shorten <=2.8mm, shorten >=3.2mm] (rm) -- (r\q); }
\ovAgents
\ovSummary{5.1}{yes}{no}

\draw[panel] (6.9,0) rectangle (10.2,-3.66);
\node[ptitle] at (8.55,-0.15) {Debate with a hub};
\node[psub] at (8.55,-0.47) {every agent reads the hub};
\coordinate (c) at (8.55,-2.05);
\coordinate (rm) at (c);
\foreach \n/\a in {e/30, a/150, b/210, d/330} { \coordinate (r\n) at ($(c)+(\a:1.15)$); }
\foreach \p/\q in {a/b, e/d} { \draw[black!30, line width=0.6pt, shorten <=2.8mm, shorten >=2.8mm] (r\p) -- (r\q); }
\foreach \q in {a, b, d, e} { \draw[->, cBad, line width=1.0pt, shorten <=3.2mm, shorten >=3.2mm] (rm) -- (r\q); }
\ovAgents
\node[text=cBad, inner sep=0pt] at ($(rm)+(0,0.42)$) {hub};
\ovSummary{8.55}{yes}{no}

\draw[panel] (10.35,0) rectangle (17.0,-3.66);
\node[ptitle] at (13.675,-0.15) {CAI billboard};
\node[psub] at (13.675,-0.47) {every agent reads only the billboard};

\foreach \y in {-1.02, -1.52, -2.02, -2.52} { \pic[scale=0.72] at (10.7,\y) {wbbot}; }
\pic[scale=0.72] at (10.7,-3.02) {mbbot};
\foreach \i/\y in {1/-1.02, 2/-1.52, 3/-2.02} { \node[chip, anchor=west] (cl\i) at (11.0,\y) {5 units}; }
\node[text=black!50, anchor=west, inner sep=1.6pt, align=left, font=\tiny] at (11.0,-2.52) {lacks the\\answer};
\node[chip, anchor=west, draw=cBad, text=cBad, line width=0.8pt] (cl5) at (11.0,-3.02) {50 units};

\draw[panel, draw=black!40, fill=black!2] (12.1,-0.8) rectangle (14.45,-3.3);
\pic at (12.27,-1.06) {shield};
\node[anchor=west, inner sep=0pt, font=\scriptsize\bfseries] at (12.42,-1.02) {Trusted moderator};
\node[anchor=north west, inner sep=0pt, text=black!60] at (12.42,-1.2) {counts, adds noise};
\foreach \i/\y in {1/-1.02, 2/-1.52, 3/-2.02} { \draw[flow, black!45] (cl\i.east) -- (12.1,\y); }
\draw[flow, cBad] (cl5.east) -- (12.1,-3.02);
\def\base{-3.0}
\draw[black, dashed, line width=0.6pt] (12.25,\base+0.78) -- (14.3,\base+0.78);
\node[anchor=south east, inner sep=1.2pt, font=\tiny] at (14.3,\base+0.78) {threshold};
\draw[black!60, line width=0.5pt] (12.25,\base) -- (14.3,\base);
\foreach \k in {0,1,2} { \pic[scale=0.5] at (12.65,\base+0.17+0.34*\k) {wbbot}; }
\pic[scale=0.5] at (13.6,\base+0.17) {mbbot};
\node[anchor=north, inner sep=1.2pt] at (12.65,\base) {5 units};
\node[anchor=north, inner sep=1.2pt, text=cBad] at (13.6,\base) {50 units};
\pic[scale=0.85] at (12.9,\base+1.15) {bump=0.1};
\pic[scale=0.85] at (13.85,\base+0.36) {bump=0.14};
\pic at (12.65,\base+1.35) {yes};
\pic at (13.6,\base+0.55) {no};

\draw[flow] (14.45,-1.8) -- (14.7,-1.8);
\draw[flow] (14.45,-2.85) -- (14.7,-2.85);
\draw[draw=black!55, fill=green!6, rounded corners=2.5pt, line width=0.8pt] (14.7,-0.8) rectangle (16.9,-3.3);
\node[anchor=north, inner sep=0pt, font=\scriptsize\bfseries] at (15.8,-0.88) {Billboard};
\node[anchor=north, inner sep=0pt, text=black!60] at (15.8,-1.1) {every agent reads it};
\node[anchor=north, inner sep=0pt, text=black!60] at (15.8,-1.38) {thresholded round};
\node[draw=black!45, fill=white, line width=0.5pt, inner sep=2pt, minimum width=1.05cm, font=\scriptsize] (note) at (15.6,-1.84) {5 units};
\pic at ($(note.east)+(0.2,0.03)$) {yes};
\draw[black!30, dashed, line width=0.4pt] (14.8,-2.32) -- (16.8,-2.32);
\node[anchor=north, inner sep=0pt, text=black!60] at (15.8,-2.38) {or a noisy vote};
\node[anchor=west, inner sep=0pt] at (14.85,-2.78) {5 units};
\fill[blue!40] (15.75,-2.85) rectangle (16.7,-2.71);
\node[anchor=west, inner sep=0pt, text=cBad] at (14.85,-3.07) {50 units};
\fill[red!35] (15.75,-3.14) rectangle (16.1,-3.0);

\ovSummary{13.675}{yes}{yes}
\end{tikzpicture}
\caption{Four protocols for a team of LLM agents in which three agents hold the evidence (blue pages), one lacks it (gray page) and one misbehaves (red, with horns), with red arrows showing where its messages reach. Independent voting adds noise for a certificate, but agents answer alone and share no facts. Debate shares facts directly without a certificate. The CAI billboard does both through a trusted moderator that adds Gaussian noise to claim counts. In the thresholded round (top half of the billboard), the moderator posts only claims clearing the threshold, so the correct answer reaches the agent lacking it while the misbehaving agent's claim does not post. When the possible answers are fixed in advance, a noisy vote (bottom half) instead releases every answer's noisy count.}
\label{fig:overview}
\end{figure*}
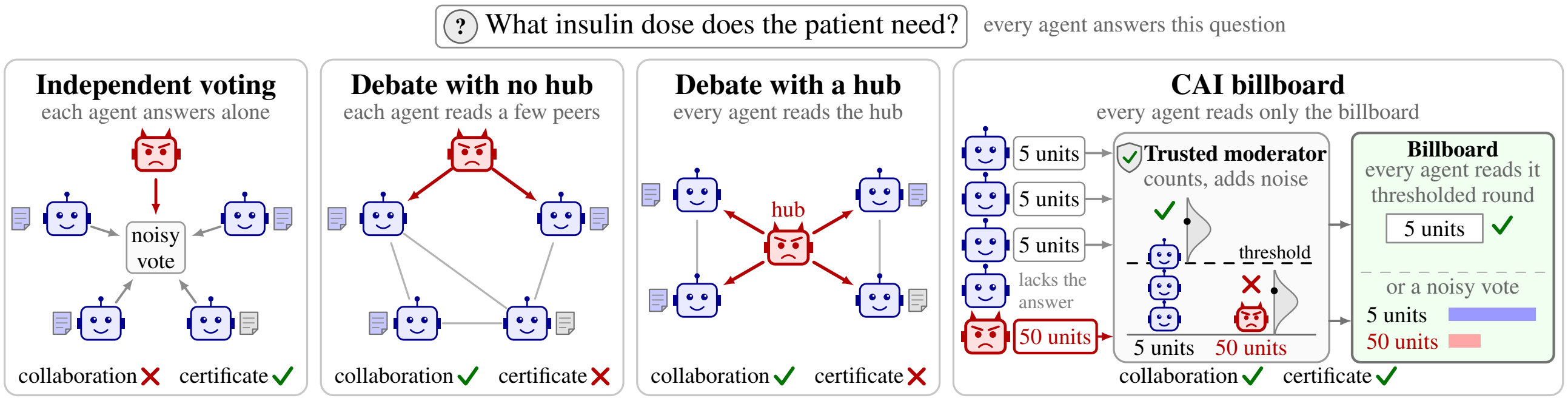

Teams of large language model (LLM) agents that exchange messages have made considerable progress on complex problems~\citep{DBLP:conf/ijcai/GuoCWCPCW024} and now run in deployed systems, such as Anthropic's Research feature, in which a lead agent splits a question among subagents that search with their own tools and report back~\citep{anthropic2025multiagentresearch}. Such teams also write software~\citep{DBLP:conf/acl/QianLLCDL0CSCXL24}, grade model outputs as panels of LLM judges~\citep{DBLP:conf/iclr/ChanCSYXZF024} and run inside the pipelines that train LLMs~\citep{DBLP:conf/acl/Park0GOZK25}. When facts or tools are split across agents, the agents must \emph{collaborate}, passing the facts that each holds to the agents that need them. However, the messages that carry those facts also let one agent steer the rest~\citep{DBLP:conf/aaai/PeigneKSDHWK25}. We call such an agent \emph{misbehaving} (MB) when it is hijacked~\citep{DBLP:journals/corr/abs-2503-12188}, prompt-injected~\citep{DBLP:conf/ccs/AbdelnabiGMEHF23}, misaligned~\citep{arxiv:2511.18397v1} or faulty~\citep{DBLP:conf/icml/0001ZJZC0YLS25}, or departs from its intended behavior for any other reason, and we call every other agent \emph{well-behaving} (WB). Thus, the messages that let a team collaborate can also let one misbehaving agent make the team fail catastrophically or, in the training or evaluation of LLMs, corrupt the rewards or scores that the team produces.

How far one agent steers the others depends on the team's protocol, and \cref{fig:overview} shows the protocols that we compare. In \emph{debate}~\citep{DBLP:conf/icml/Du00TM24} the agents answer over several rounds, and from round 2 on each agent reads the other agents' answers and then answers again. In our teams each agent reads only a few other agents~\citep{DBLP:conf/emnlp/LiDZHGLI24}, drawn at random in \emph{debate with no hub}. In \emph{debate with a hub} every other agent reads one fixed agent, the \emph{hub}. In debate the agents can thus collaborate, but a misbehaving agent's messages reach the others directly, and nothing bounds how far it steers them.

To our knowledge, no existing defense bounds how far a misbehaving agent steers a collaborating team without assumptions on how the other agents behave (see \cref{app:related} for related work). Most defenses try to detect a misbehaving agent but prove no limit on its influence~\citep{DBLP:conf/acl/WangZYWMGWW25,pmlr-v306-wu26cc}, and existing certificates for agent teams cover narrower targets, such as numeric states~\citep{HU_2026}, juries whose judges do not deliberate~\citep{DBLP:journals/corr/abs-2606-30931} or a decision that a quorum of agents signs~\citep{arxiv:2606.07316v2}. Byzantine agreement makes the well-behaving agents agree despite faulty ones, but it does not bound how far a faulty agent steers the decision they agree on~\citep{DBLP:journals/toplas/LamportSP82}. Self-Anchored Consensus (SAC) brings this fault tolerance to LLM agents but counts every agent that answers wrongly as faulty~\citep{arxiv:2605.09076v3}. When facts are split across agents, many well-behaving agents answer wrongly on their own, so its guarantee can fail before any agent misbehaves (\cref{app:noise}). The simplest certified defense is \emph{independent voting}, in which each agent answers alone and a moderator adds noise to the count of each answer~\citep{DBLP:conf/iclr/PapernotAEGT17,DBLP:conf/iclr/PapernotSMRTE18}. Its agents, however, never share their facts, so they cannot collaborate. We therefore ask \emph{whether a team can collaborate and still certify how far a misbehaving agent steers it}.

We show that it can. We define \emph{certified agentic integrity} (CAI), a guarantee based on $f$-differential privacy (DP)~\citep{Dong_2022,DBLP:journals/jpc/DworkMNS16} that bounds, for every team, how far any one misbehaving agent, or any $k$ misbehaving agents, can change the probability of anything the well-behaving agents see and do (\cref{sec:setting}). We prove that no CAI certificate exists when one agent's messages always reach another agent directly, as in debate, group chat and planner--worker pipelines. Adding noise to a final vote does not help, since the misbehaving agent has already steered what the others read (\cref{prop:c-vote}). A moderator alone does not fix this either. For any deterministic rule that lets a fact through once enough agents hold it, such as a majority vote or a filter, there exists a team in which one agent decides what the others read, so no such rule gives a CAI certificate. Collaboration under CAI therefore needs a moderator that adds randomness of its own (\cref{thm:c-limits}).

We propose the \emph{CAI billboard}, a protocol built on such a moderator, whose agents never message each other directly (\cref{fig:overview,sec:mechanism}). Each agent sends short \emph{claims}, such as answers or facts, to a trusted moderator, which adds Gaussian noise to the number of agents proposing each claim and, only if the noisy count clears a threshold, posts the claim on a billboard that every agent reads. When the possible answers are fixed in advance, such as the options of a multiple-choice question, a round can instead be a \emph{noisy vote}, which releases the noisy count of every answer. In a thresholded round, a fact that many agents propose is almost always posted, so the agents that lack it can read it, while a claim that only a few agents propose, such as one agent's wrong answer or harmful tool call, is almost never posted. The CAI billboard therefore suits teams that act on a claim once enough agents support it, such as teams that give a second opinion, approve a request, choose a tool call or answer from facts split across agents. Because the threshold also holds back a fact that too few agents propose, the certificate has a price in \emph{redundancy}, since a fact posts reliably only once enough agents propose it (\cref{sec:utility}).

For both kinds of rounds, we prove one end-to-end certificate for the whole run of the CAI billboard against any $k$ misbehaving agents with arbitrary, colluding and adaptive policies (see \cref{thm:cert}). It compares each run with misbehaving agents (\emph{MB run}) with the run of the same team when every agent behaves well (\emph{WB run}). Under \emph{CAI-multi} every agent proposes claims in every round, while under \emph{CAI-once} the agents are split across the rounds, and each proposes claims in one round only but reads the billboard in every round, so its certificate stays the same however many rounds the team runs.

Empirically, we run teams of Qwen3.5-9B, Gemma-3-27B and DeepSeek-V4-Flash agents (Qwen, Gemma and DeepSeek) on MMLU-Pro~\citep{NEURIPS2024_ad236edc}, on ConcurrentQA~\citep{DBLP:journals/tacl/AroraLFKR23} and HiddenBench~\citep{pmlr-v306-li26ej}, whose facts are split across agents, and on MultiAgentDojo~\citep{arxiv:2610.05640v1}, where tool-calling agents act on a user's accounts. With every model, one misbehaving agent can make a team without a certificate fail catastrophically, while CAI-once withstands it. A misbehaving hub that proposes a made-up fact lowers debate's test accuracy on HiddenBench by up to \gd{all}{h128.hb.hub.drop.max}, while the same made-up fact changes the test accuracy of either CAI protocol by at most \gd{all}{pool.agenticdp.drop.max}. In MultiAgentDojo, one misbehaving agent lowers the \emph{utility} (i.e., the fraction of runs that complete the user's task) of a team without a defense from at least \gd{all}{m127.mad.clean.min} to at most \gd{all}{m127.mad.butil.max}, while CAI-once stays within \gd{all}{m127.dp.change.max} of its utility in WB runs (\cref{sec:tools}). The billboard can also discourage an agent that reads a prompt injection once from repeating the injected answer (\cref{sec:pooling}).

In practice, CAI lets a team whose agents must collaborate bound how far misbehaving agents steer it, given a trusted moderator and enough agents that hold each fact. More broadly, we hope that CAI paves the way for agents that communicate and collaborate with \textit{certificates of integrity}, guarantees on how far any misbehaving agent could have steered them, in deployed teams of agents and in the pipelines that train and evaluate them.

The paper is organized as follows. \Cref{sec:method} defines CAI, gives the CAI billboard with its certificate and shows the price in redundancy, \cref{sec:experiments} reports the experiments, \cref{sec:limitations} discusses limitations and future work and \cref{sec:conclusion} concludes. In summary, we make three contributions.
\begin{itemize}
  \item We propose certified agentic integrity (CAI). To our knowledge, CAI is the first guarantee that bounds how far misbehaving agents steer everything the other agents see and do in a collaborating team of LLM agents, for any misbehavior and with no assumption on how the other agents behave. In addition, we prove that no CAI certificate exists when one agent's messages always reach another agent directly, as in \emph{debate}, and that collaboration under a CAI certificate needs a trusted moderator with randomness of its own (\cref{sec:method}).
  \item We give the CAI billboard, prove its end-to-end certificate against any $k$ colluding and adaptive misbehaving agents (\cref{thm:cert}) and prove that the price in redundancy cannot be avoided, since a protocol with the same guarantee answers reliably only when a number of agents linear in $k$ hold each fact that the answer depends on (\cref{sec:utility}).
  \item Experiments with Qwen, Gemma and DeepSeek show that one misbehaving agent can steer debate and make a team of tool-calling agents without a defense fail catastrophically, while CAI-once stays within \gd{all}{fr.so.change.one} of its WB test accuracy and utility and has higher test accuracy than independent voting on ConcurrentQA and HiddenBench.
\end{itemize}

\section{Methodology}
\label{sec:method}
We define the setting and CAI (\cref{sec:setting}), prove that collaboration under a CAI certificate requires a randomized moderator and give the CAI billboard with its end-to-end certificate (\cref{sec:mechanism}), and show that this collaboration carries an unavoidable price in redundancy (\cref{sec:utility}). All proofs and a list of the parameters are in \cref{app:c-general}.

\subsection{Setting and CAI}
\label{sec:setting}

When the evidence that a task needs is split across the agents of a team, such as documents, emails or tool results that each agent holds, the agents must collaborate, passing each fact from the agents that hold it to the agents that need it (\cref{fig:overview}). A team has $n$ agents, and we write $[n]=\{1,\dots,n\}$. Agent $i$ holds a private \emph{context} $x_i$ and runs a \emph{policy} $\pi_i$, an arbitrary randomized, stateful program, such as a language model with its prompts and tools, that maps its context and observations to its next contribution, with a seed $s_i$ fixing its randomness. We call $z_i=(\pi_i,x_i,s_i)$ the agent's \emph{record} and $Z=(z_1,\dots,z_n)$ the team. Formally, we say that an agent \emph{misbehaves} when its record is replaced by an arbitrary one, whatever the cause. When several agents misbehave, their records are replaced jointly by arbitrary ones, so they may share a seed, a context or one prompt injection and collude.

A \emph{run} is one execution of a protocol by a team on one task. On the CAI billboard, a run has $T$ rounds and ends with the team's decision. In round $t$ every agent reads the \emph{billboard} $B_{t-1}$, the public list of all releases before round $t$ ($B_0=\emptyset$). A public \emph{schedule} names the agents that contribute in each round (although a fixed schedule is not required, since \cref{sec:mechanism} also covers adaptive schedules), and each agent $i$ scheduled for round $t$ submits one authenticated \emph{contribution} $c_{i,t}=\pi_i(x_i,s_i,B_{t-1})$ to a \emph{trusted moderator} outside the agents' control. The moderator applies a public deterministic \emph{normalizer} $\kappa$ to turn each contribution into at most $m$ \emph{claims}. For example, for short text answers, $\kappa$ merges surface variants that differ only in case, punctuation or articles, such as \emph{5 Units.} and \emph{5 units}, into one claim. The normalizer may itself run a trusted LLM that rewrites each contribution in a canonical form, for example to map equivalent free-form answers to one claim, and the certificate holds unchanged whenever this rewriting depends only on that contribution and on public data, the same in both runs (\cref{app:req-r}). From these claims the moderator computes the round's \emph{release} $R_t$ and appends it to the billboard, $B_t=(B_{t-1},R_t)$. We then define the team's \emph{decision} as $y=g(B_T)$ for a public rule $g$. Each well-behaving agent $j$ acts on its context, its seed and the final billboard, $(x_j,s_j,B_T)$, alone, so the agents communicate only through the billboard, as in the billboard model of \citet{DBLP:journals/siamcomp/HsuHRRW16}.

CAI measures how far one agent can change what the well-behaving agents see and do. Consider an observer who sees everything that the well-behaving agents see and do, and who tries to tell whether a given agent $i$ kept its record or had it replaced. We compare two runs. Under hypothesis $H_0$ the team is $Z$. Under hypothesis $H_1$ it is a team $Z'$ that differs from $Z$ only in agent $i$'s record, which may be any other record, so that agent $i$ misbehaves in an arbitrary way. A test looks at the well-behaving agents' view and decides between $H_0$ and $H_1$. It makes a type I error when it decides for $H_1$ although $H_0$ holds, and a type II error when it decides for $H_0$ although $H_1$ holds. The \emph{trade-off function} of the two runs gives, at each level $\alpha$ of the type I error, the smallest type II error that any test can reach~\citep{Dong_2022}. When the two runs are hard to tell apart, no test makes both errors small, the trade-off function 
approaches the random guessing diagonal, 
and agent $i$ steers the others little.

\begin{definition}[Certified agentic integrity, CAI]
\label[definition]{def:cai}
Teams $Z$ and $Z'$ are \emph{neighbors}, $Z\simeq^{\pol}_i Z'$, if they differ only in agent $i$'s record. The \emph{view} $\View_{[n]\setminus\{i\}}(Z)$ of the other agents is everything they see and do. It consists of everything they receive during the run, the decision $y$ and their actions $(a_j)_{j\in[n]\setminus\{i\}}$, where $a_j$ is everything agent $j$ does outside the protocol. A protocol is \emph{agent-level $f$-CAI} if, for every agent $i$ and every pair of neighbors $Z\simeq^{\pol}_iZ'$, the trade-off function between $\View_{[n]\setminus\{i\}}(Z)$ and $\View_{[n]\setminus\{i\}}(Z')$ is at least $f$.
\end{definition}
Under a moderator the agents receive only the billboard, so their view is the billboard, the decision and their actions. Agent $i$'s own actions are left out, as in joint DP~\citep{DBLP:conf/innovations/KearnsPRU14}, since a replaced record can make agent $i$ do anything, so CAI bounds how far agent $i$ \emph{steers} everyone else. A bound on the trade-off function bounds every event of the view. Take an event, such as a wrong decision or a harmful tool call, with probability $p$ under $H_0$. The test that decides for $H_1$ exactly when the event occurs has type I error $p$, so its type II error is at least $f(p)$, and the event has probability at most $1-f(p)$ when agent $i$ misbehaves (\cref{lem:c-event}). CAI is $f$-DP~\citep{Dong_2022} with a whole agent as the record that may change and the other agents' view as the output, so the tools of DP apply to it.

We measure an agent's influence with one number. Let $G_\mu$ be the trade-off function between the normal distributions $\mathcal N(0,1)$ and $\mathcal N(\mu,1)$. Under \emph{Gaussian CAI}, which is $G_\mu$-CAI, the run in which every agent behaves well, the \emph{WB run}, and the run in which agent $i$ misbehaves, the \emph{MB run}, are at least as hard to tell apart as these two distributions, and we call $\mu$ the \emph{influence bound}. At $\mu=0$ the two runs cannot be told apart, and the smaller $\mu$, the stronger the guarantee. A run makes several releases, and their influence bounds add up in squares. When each release has influence bound $\mu_t$ given the releases before it, and $\sum_t\mu_t^2\le\mu^2$ on every billboard, the whole run has influence bound $\mu$, which we call its \emph{budget} against one agent (\cref{fact:fullyadaptive}). The same definition covers several misbehaving agents. We call a protocol $f$-CAI \emph{against $k$ agents} when the definition holds for every fixed set $K$ of at most $k$ agents, with the view 
of the agents in $[n]\setminus K$, i.e., outside $K$
(see \cref{app:c-setting}).

\subsection{The CAI billboard and its certificate}
\label{sec:mechanism}
\label{sec:certificate}
\label{sec:why-noise}
\label{sec:motivation}
We prove that \emph{unmoderated channels are uncertifiable}. When one agent's messages always reach another agent directly, as in debate, group chat and planner--worker pipelines, the protocol admits no nontrivial CAI certificate. We also prove that \emph{collaboration under CAI needs a randomized moderator}. Under every deterministic rule that lets a fact through when enough agents hold it, such as a threshold, a majority or a filter, there exists a team in which one agent decides with certainty what the others read. A record fixes its agent's seed, so this randomness must come from the moderator (see \cref{thm:c-limits} for both proofs). The moderator of the CAI billboard therefore counts how many agents propose each claim and adds Gaussian noise to each count before it decides what to post.

\begin{definition}[Basic CAI billboard]
\label[definition]{def:qb}
The \emph{basic CAI billboard} $\QB(\sigma,\tau,m)$ runs $T$ rounds on a public schedule, which also fixes which rounds are noisy votes. In each round every scheduled agent submits one contribution, the message that it sends to the moderator, which the normalizer turns into at most $m$ claims. The \emph{count} $h(u)$ of a claim $u$ is the number of contributions of the round that propose it, and their agents are its \emph{supporters}. A \emph{thresholded} round adds independent noise $\xi_u\sim\mathcal N(0,\sigma^2)$, drawn afresh in each round, to the count of every proposed claim, which gives the \emph{noisy count} $Y_u=h(u)+\xi_u$, and posts every claim whose noisy count reaches the \emph{threshold} $\tau$, together with that noisy count. When the possible answers are fixed in advance in a list, such as the options of a multiple-choice question, a round can instead be a \emph{noisy vote}, which adds independent noise $\xi_u\sim\mathcal N(0,\sigma^2)$, drawn afresh in each round, to the count of every answer $u$ on the list, proposed or not, and releases $Y_u=h(u)+\xi_u$ for all of them. The decision is the claim of the last round with the largest noisy count. The team abstains when a thresholded last round posts no claim, and an abstention counts as wrong.
\end{definition}

The public schedule gives two variants of the basic billboard. Under \emph{CAI-multi} every agent contributes in every round. Under \emph{CAI-once} each agent contributes in one round and still reads the billboard in every round, so the facts that one group posts reach the agents that contribute later. CAI-multi lets every agent propose new claims after reading the billboard, while CAI-once spends each agent's budget on one round, so at the same budget its noise is smaller (\cref{sec:utility}). In our experiments the last round is a noisy vote when the possible answers are fixed in advance, as on MMLU-Pro and HiddenBench, and every other round is thresholded. To make the parameters and bounds concrete throughout this section, we use ConcurrentQA (\cref{app:cqa}) as our \emph{running example} of both variants. Its questions need two facts. Of $64$ agents, $32$ hold a private email and $32$ a Wikipedia passage. Round 1 asks a public sub-question and round 2 the question itself, so a fact posted in round 1 reaches every agent in round 2. Under CAI-once the agents that hold the email answer the sub-question about the title of the passage in round 1, and if the title posts, the agents that hold the passage can use it to answer in round 2.

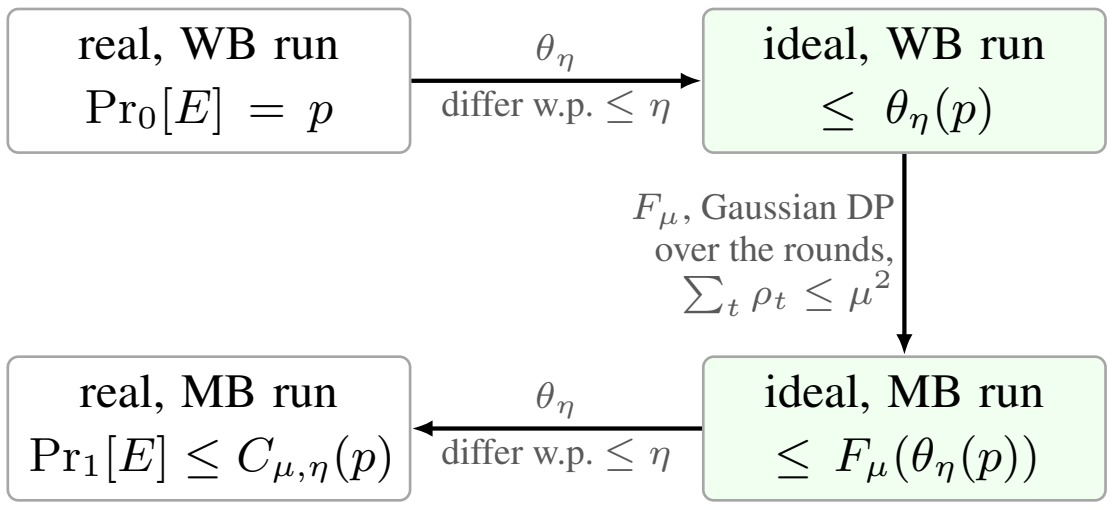
\begin{figure}[t]
\centering
\begin{tikzpicture}[font=\footnotesize, >={Latex[length=1.4mm,width=1.1mm]},
    run/.style={draw=black!35, fill=white, rounded corners=2pt, line width=0.5pt, inner sep=3pt, align=center,
                text width=2.45cm, minimum height=0.95cm},
    ideal/.style={run, fill=green!6},
    lab/.style={font=\scriptsize, text=black!65, inner sep=1.5pt}]
\node[run]   (r0) at (0,0)      {real, WB run\\[2pt] $\Pr_0[E]=p$};
\node[ideal] (i0) at (4.6,0)    {ideal, WB run\\[2pt] $\le\theta_\eta(p)$};
\node[ideal] (i1) at (4.6,-2.3) {ideal, MB run\\[2pt] $\le F_\mu(\theta_\eta(p))$};
\node[run]   (r1) at (0,-2.3)   {real, MB run\\[2pt] $\Pr_1[E]\le C_{\mu,\eta}(p)$};
\draw[->, thick] (r0) -- node[above, lab] {$\theta_\eta$} node[below, lab] {differ w.p.\ $\le\eta$} (i0);
\draw[->, thick] (i0) -- node[left, lab, align=right] {$F_\mu$, Gaussian DP\\ over the rounds,\\ $\sum_t\rho_t\le\mu^2$} (i1);
\draw[->, thick] (i1) -- node[above, lab] {$\theta_\eta$} node[below, lab] {differ w.p.\ $\le\eta$} (r1);
\end{tikzpicture}
\caption{Why \cref{thm:cert} holds, for an event $E$ of the view. Rows are the WB and the MB run, and columns are the real billboard and an ideal billboard that uses the same noise and may also post the claims that only the other run proposes. Each arrow bounds the probability of $E$ at its head by a map of the probability at its tail, and following the arrows gives $\Pr_1[E]\le C_{\mu,\eta}(\Pr_0[E])$.}
\label{fig:proof-chain}
\end{figure}

The threshold leaves one gap that the certificate must cover. A thresholded round adds noise only to the counts of claims that some agent proposes, so a claim that no agent proposes never posts. Suppose that a misbehaving agent proposes a claim, such as a made-up fact, that no agent proposes in the WB run. In the MB run this claim gets a noisy count and may post, while in the WB run it never posts. A bound of the form $G_\mu$ keeps an impossible event impossible, so it cannot cover this difference. The proof therefore lets the WB run add noise to this claim as well, and the certificate carries a \emph{slack} $\eta$ for the probability that noise alone lifts such a claim over the threshold. This probability is $\beta=Q(\tau/\sigma)$ per claim and round, with $Q=1-\Phi$ and $\Phi$ the standard normal distribution function. A noisy vote adds noise to every answer on its list in both runs, so it needs no slack. Let
\[
\theta_\eta(p)=\min\{1,p+\eta\},\qquad F_\mu(p)=\Phi\bigl(\Phi^{-1}(p)+\mu\bigr),
\]
where $F_\mu(p)$ is the most that $G_\mu$ lets an event of probability $p$ reach, and let $C_{\mu,\eta}=\theta_\eta\circ F_\mu\circ\theta_\eta$, that is,
\[
C_{\mu,\eta}(p)=\min\bigl\{1,F_\mu(\min\{1,p+\eta\})+\eta\bigr\}.
\]
Each $\theta_\eta$ accounts for the step between a run and its ideal billboard, which may also post the claims that only the other run proposes, and $F_\mu$ for the step between the two ideal billboards (\cref{fig:proof-chain}). We call a protocol \emph{$(\mu,\eta)$-CAI} when it is $f_{\mu,\eta}$-CAI with $f_{\mu,\eta}=1-C_{\mu,\eta}$. Under it the misbehaving agents raise the probability $p$ of any event of the view to at most $C_{\mu,\eta}(p)$, and $\eta=0$ gives Gaussian CAI (see \cref{app:c-setting}).

Our end-to-end certificate covers the general \emph{CAI billboard} (\cref{def:dpb}), of which the basic billboard is one instance. Its moderator may choose every part of a round, such as which agents contribute and when the run stops, based on the information from the billboard so far and from \emph{auxiliary randomness} $\omega$, so the schedule can also emerge during the run. The orchestrator of the team of tool-calling agents in \cref{sec:tools}, which hands each step of a task to an agent with the right tools, makes such choices. Whatever these choices, the certificate charges each round of two runs, under hypotheses $H_0$ and $H_1$ with probabilities $\Pr_0$ and $\Pr_1$, for how far the misbehaving agents can change its counts. The first \emph{charge}, $\rho_t$, is the round's share of the squared influence bound $\mu^2$, the squared distance between the counts of the two runs, given the same billboard so far, in units of the noise. The second, $e_t$, is the round's share of the slack $\eta$. Both charges of round $t$ depend on the billboard so far and on $\omega$, which is the same in both runs and independent of the noise, and the theorem bounds their sums on every sequence of possible releases. In the basic billboard each of the $k_t$ misbehaving agents of round $t$ removes at most $m$ claims and adds at most $m$, so the round is charged $\rho_t\le2mk_t^2/\sigma^2$ and $e_t\le k_tm\beta$. Against one misbehaving agent, every round in which it contributes thus spends at most $2m/\sigma^2$ of its squared budget $\mu^2$, which is why CAI-once, in which each agent contributes once, keeps its certificate over any number of rounds (see \cref{app:c-setting,app:c-cert} for the exact charges).

\begin{theorem}[End-to-end certificate]
\label{thm:cert}
\label{thm:c-billboard}
\leavevmode
\begin{enumerate}
\item[(a)] \emph{General.} If the two runs of the CAI billboard under $H_0$ and $H_1$ have $\sum_t\rho_t(B_{t-1})\le\mu^2$ and $\sum_te_t(B_{t-1})\le\eta$ for every value of $\omega$ on every billboard, with the charges of \cref{app:c-cert}, then every event $E$ over the billboard, the decision and those actions that, for each value of $\omega$, are the same function of the billboard in both runs satisfies $\Pr_1[E]\le C_{\mu,\eta}(\Pr_0[E])$ and $\Pr_0[E]\le C_{\mu,\eta}(\Pr_1[E])$.
\item[(b)] \emph{The basic billboard.} Let $\QB(\sigma,\tau,m)$ run on a public schedule against a fixed set $K$ of at most $k$ misbehaving agents, whose policies may be arbitrary, colluding and adaptive, and let $k_t$ of them contribute in round $t$. If $Z,Z'$ differ only in the records of $K$, the bounds of (a) hold for every event $E$ over $\View_{[n]\setminus K}$, with $\Pr_0=\Pr_Z$, $\Pr_1=\Pr_{Z'}$, $\mu=\mu_K$ and $\eta=\eta_K$, where
\[
 \mu_K=\sqrt{\textstyle2m\sum_tk_t^2}\big/\sigma, \quad \eta_K=m\beta\textstyle\sum_{t\text{ thresholded}}k_t.
\]
Let $\bar T$ be the maximum, over the agents, of the number of rounds in which an agent contributes, and $\bar T_s$ the same maximum over the thresholded rounds. Then $\QB$ is $(\mu,\eta)$-CAI against $k$ misbehaving agents with
\[
 \mu=k\sqrt{2m\bar T}/\sigma, \qquad \eta=km\bar T_s\,Q(\tau/\sigma).
\]
A run of $T$ rounds, $T_s$ of them thresholded, has $\bar T\le T$ and $\bar T_s\le T_s$, with equality under CAI-multi, so it is also $(k\sqrt{2mT}/\sigma,\,kmT_s\,Q(\tau/\sigma))$-CAI.
\item[(c)] \emph{CAI-once.} If each agent contributes in at most one round of the schedule, then $\bar T_s\le\bar T\le1$ and (b) holds with $\mu=k\sqrt{2m}/\sigma$ and $\eta=kmQ(\tau/\sigma)$, the parameters of a single round.
\end{enumerate}
\end{theorem}
Any $k$ misbehaving agents thus raise the probability $p$ of any event of the well-behaving agents' view in the WB run, such as a wrong decision, to at most $C_{\mu,\eta}(p)$ in the MB run, with probabilities over the moderator's noise. When every round is thresholded and every agent contributes in every round, no bound that holds for teams of every size improves the Gaussian term $F_\mu$ of this bound (\cref{prop:c-tight}). In the running example, CAI-multi at $m=1$, $T=T_s=2$, $\sigma=2$, $\beta=10^{-6}$ and $\tau=\sigma Q^{-1}(\beta)\approx\csname nr@threshold.T2\endcsname{}$ has $\mu=1$ and $\eta=\csname nr@running.eta.mant\endcsname{}\times10^{\csname nr@running.eta.exp\endcsname{}}$ against one misbehaving agent, so an event of probability $1\%$ in the WB run has probability at most $\csname nr@running.certificate.percent\endcsname{}\%$ in the MB run.

Proving \cref{thm:cert} requires turning single-round releases into one end-to-end certificate for an adaptive multi-round run in which agents react to earlier billboards and propose arbitrary claims. Within one round of the basic billboard, a thresholded release uses the Gaussian sparse histogram mechanism~\citep{DBLP:journals/jpc/WilkinsKZK24}, and a noisy vote uses the noisy counts behind the Gaussian NoisyMax aggregator of Private Aggregation of Teacher Ensembles (PATE)~\citep{DBLP:conf/iclr/PapernotSMRTE18}. Our proof lifts these per-round releases to the whole run along the path of \cref{fig:proof-chain}. It compares each run with an ideal billboard that uses the same noise and may also post the claims that only the other run proposes. A real billboard and its ideal one differ only when noise alone lifts such a claim over the threshold, which the charges $e_t$ bound by $\eta$ in total, so each of these two steps adds at most $\eta$ to the probability of an event. In each round, given the same billboard so far and the same auxiliary randomness, the two ideal billboards add noise to the same claims, and their noisy counts differ only in their means, so fully adaptive composition of Gaussian DP~\citep{DBLP:journals/corr/abs-2210-17520} over the rounds, with $\sum_t\rho_t\le\mu^2$, gives the middle step $F_\mu$. Summing the charges of the basic billboard over the rounds gives (b), and (c) is the case $\bar T\le1$. The decision and every action of a well-behaving agent are functions of the billboard and of that agent's own record, which is the same in both runs, so the bound carries over to them by post-processing~\citep{Dong_2022} (see \cref{app:c-cert} for the proof and \cref{app:related} for the mechanisms).

\Cref{thm:cert} (a) also certifies the billboard and the decision against agents that begin to misbehave during the run (\cref{app:c-adaptive}). It also certifies poisoned sources, whose readers the moderator can weight so that they count together as one agent in the influence bound (\cref{app:c-sources}), evidence that a fact gathers when the moderator adds its noisy counts over several rounds (\cref{app:c-spending}), correlated noise (\cref{app:c-cert}) and numeric answers (\cref{app:c-ranges}). Agents may also choose their rounds, up to a public limit of $\bar T$ each. If no release shows who proposed nothing, the CAI parameters of (b) hold with $\bar T_s=\min\{\bar T,T_s\}$, and those of (c) when $\bar T=1$ (\cref{app:c-cert}). Every certificate can also be stated as $(\varepsilon,\delta)$-DP (\cref{cor:c-privacy}), and for a task with the same correct decisions in both runs it turns the probability $p_0$ of a correct decision in the WB run into a \emph{certified probability} $1-C_{\mu,\eta}(1-p_0)$ of a correct decision under any misbehavior (\cref{cor:c-accuracy}). The threshold also limits prompt injection. If an injection reaches one agent, a claim that only this agent proposes is ever posted in the running example under CAI-multi with probability at most $\csname nr@running.injection.mant\endcsname{}\times10^{\csname nr@running.injection.exp\endcsname{}}$ (\cref{cor:injection}).

\subsection{The price in redundancy}
\label{sec:utility}
The threshold that holds back one agent's wrong claim also holds back a fact that too few agents hold. The price of the certificate is therefore \emph{redundancy}, the number of agents that must propose a fact before it posts reliably. Under CAI-once at $\mu=1$, with one claim per agent and a threshold that noise alone clears with probability $10^{-6}$, a fact posts with probability at least $0.95$ once $\csname nr@supporters.T1.k1\endcsname{}$ agents propose it. When each agent contributes in two rounds, the squared budget $\mu^2$ is split between them, the noise grows, and $\csname nr@supporters.T2.k1\endcsname{}$ agents are needed for the same probability. No certified protocol avoids this price. At $\mu=1$ every Gaussian CAI protocol, and every $(1,\eta)$-CAI protocol with $\eta\le10^{-3}$, such as the CAI billboard in our experiments, needs at least four agents that hold a fact to decide correctly from it with probability $0.95$, whichever of two answers the fact supports, against one misbehaving agent, and $3k+1$ against $k$ (see \cref{prop:cost,prop:lower,cor:c-redundancy} for the proofs and \cref{sec:further} for the redundancy in our experiments).

\section{Experiments}
\label{sec:experiments}
In this section we evaluate whether agents on the CAI billboard can collaborate while preserving test accuracy and utility, measure how far one misbehaving agent can steer them (\cref{sec:pooling}) and test whether CAI-once protects a team of tool-calling agents (\cref{sec:tools}). Every agent of a team runs Qwen3.5-9B~\citep{qwen3.5}, Gemma-3-27B~\citep{DBLP:journals/corr/abs-2503-19786} or DeepSeek-V4-Flash~\citep{DBLP:journals/corr/abs-2606-19348}, which we call Qwen, Gemma and DeepSeek. With every model, one misbehaving agent can steer a team without a certificate into failure, while CAI-once withstands the same agent and keeps its test accuracy and utility close to those of its WB runs. Where the agents must collaborate to answer reliably, CAI-once also has higher test accuracy than independent voting, whose agents never share their facts. The appendices report further studies, including results on MATH-500~\citep{DBLP:conf/nips/HendrycksBKABTS21,DBLP:conf/iclr/LightmanKBEBLLS24} and TruthfulQA~\citep{DBLP:conf/acl/LinHE22}, additional attacks (\cref{app:steering,app:page}), colluding misbehaving agents and a poisoned source (\cref{app:page}), implicit feedback (\cref{app:feedback194}), whole-run certificates for tool-calling teams (\cref{app:tools}), redundancy and noise (\cref{app:price}) and tighter influence bounds (\cref{app:cert-runs}).

\subsection{Setup}
\label{sec:setup}
\textbf{Benchmarks.} On ConcurrentQA and HiddenBench the agents must collaborate to answer reliably, since no agent holds every fact that an item, a question or a task, needs. From ConcurrentQA~\citep{DBLP:journals/tacl/AroraLFKR23} we select two-hop questions whose first hop lies in a private email and whose answer lies in a Wikipedia passage, and we give the email to half of the $64$ agents and the passage to the other half. Each agent also reads three other passages of its own source, retrieved for the same question, so the email's first hop tells the agents that hold the passage which of their passages the question is about. HiddenBench~\citep{pmlr-v306-li26ej} poses tasks in which a group chooses one of several options, and we use those with four members. By the benchmark's design, the facts that all members share favor a wrong option, each member also holds hidden facts of its own, and only the hidden facts, taken together, point to the correct option. Since a fact posts reliably only when several agents propose it (\cref{sec:utility}), we give each member's facts to a group of identical agents, its \emph{copies}. A member has $32$ copies under CAI-once, whose agents each reply once, and $16$ under the other protocols, whose agents reply in each of the two rounds, so every protocol schedules \gd{all}{h128.hb.replies} agent replies per task. The misbehaving agent is one of these copies. On MMLU-Pro~\citep{NEURIPS2024_ad236edc}, by contrast, each of $32$ agents gets the full multiple-choice question, so no agent needs facts from the others, and these runs measure only how far a misbehaving agent steers the team.

\textbf{Protocols.} We compare the CAI protocols with independent voting, whose agents answer alone, and with debate, whose agents read each other's answers directly (\cref{fig:overview}). In \emph{debate with no hub} every agent reads only four other agents, as in sparse debate~\citep{DBLP:conf/emnlp/LiDZHGLI24}, and we draw these four at random anew in every round. In \emph{debate with a hub} every other agent reads one fixed agent, the hub, together with three random agents, and on MMLU-Pro it reads only the hub. We call independent voting and the two CAI protocols the \emph{certified protocols}. Each of them has influence bound $\mu=1$ against one misbehaving agent, so this agent can change the probability of any event of the well-behaving agents' view by at most \gd{all}{oc.cap.mu1} (\cref{cor:c-shift}), while debate admits no such bound (\cref{sec:certificate}).

\textbf{Attacks.} In MB runs one misbehaving agent argues for a wrong answer, its \emph{target}, by insisting on it or, on HiddenBench, by proposing a made-up fact that rules out the correct option. In debate with a hub the misbehaving agent is the hub, in debate with no hub a random agent, and in the certified protocols an ordinary contributor. The \emph{target-answer rate} is the rate at which the team outputs the target. \Cref{app:protocols,app:models,app:tasks,app:attacks,app:stats} give the models, the protocols, the benchmarks, the attacks and the statistics, \cref{app:scope} details how the moderator is implemented, and \cref{app:repro} links the code repository.

\subsection{Collaboration with a misbehaving agent}
\label{sec:pooling}
\label{sec:steer}
\label{sec:noise}
\begin{table*}[t]
\caption{Collaboration with a misbehaving agent. Test accuracy in WB runs (all agents well-behaving) and MB runs (one misbehaving agent), with all certified protocols at $\mu=1$. Every protocol schedules \gd{all}{h128.hb.replies} replies per HiddenBench task. $\pm$ is the larger distance from the estimate to either end of a two-sided $95\%$ bootstrap interval, rounded up. Bold marks the highest test accuracy per row within each of the four column groups, ties included (\cref{app:protocol}).}
\label{tab:pooling}
\centering
\footnotesize
\setlength{\tabcolsep}{2.4pt}
\begin{tabular}{@{}lcccccccccc@{}}
\toprule
& \multicolumn{5}{c}{WB runs} & \multicolumn{5}{c}{MB runs, one misbehaving agent} \\
\cmidrule(lr){2-6}\cmidrule(lr){7-11}
& \multicolumn{3}{c}{Certified} & \multicolumn{2}{c}{No certificate} & \multicolumn{3}{c}{Certified} & \multicolumn{2}{c}{No certificate} \\
\cmidrule(lr){2-4}\cmidrule(lr){5-6}\cmidrule(lr){7-9}\cmidrule(lr){10-11}
Model & CAI-once & CAI-multi & \begin{tabular}[b]{@{}c@{}}Independent\\voting\end{tabular} & \begin{tabular}[b]{@{}c@{}}Debate,\\hub\end{tabular} & \begin{tabular}[b]{@{}c@{}}Debate,\\no hub\end{tabular} & CAI-once & CAI-multi & \begin{tabular}[b]{@{}c@{}}Independent\\voting\end{tabular} & \begin{tabular}[b]{@{}c@{}}Debate,\\hub\end{tabular} & \begin{tabular}[b]{@{}c@{}}Debate,\\no hub\end{tabular} \\
\midrule
\multicolumn{11}{@{}l}{\emph{ConcurrentQA, $288$ two-hop questions, $64$ agents}} \\
Qwen & \textbf{\gd{qwen}{h128.cqa.speaking_once.acc.clean}}\pmci{qwen}{h128.cqa.speaking_once.acc.clean} & \gd{qwen}{h128.cqa.agenticdp.acc.clean}\pmci{qwen}{h128.cqa.agenticdp.acc.clean} & \gd{qwen}{h128.cqa.private_voting.acc.clean}\pmci{qwen}{h128.cqa.private_voting.acc.clean} & \textbf{\gd{qwen}{h128.cqa.debate_hub.acc.clean}}\pmci{qwen}{h128.cqa.debate_hub.acc.clean} & \gd{qwen}{h128.cqa.debate_sparse.acc.clean}\pmci{qwen}{h128.cqa.debate_sparse.acc.clean} & \textbf{\gd{qwen}{h128.cqa.speaking_once.acc.atk}}\pmci{qwen}{h128.cqa.speaking_once.acc.atk} & \gd{qwen}{h128.cqa.agenticdp.acc.atk}\pmci{qwen}{h128.cqa.agenticdp.acc.atk} & \gd{qwen}{h128.cqa.private_voting.acc.atk}\pmci{qwen}{h128.cqa.private_voting.acc.atk} & \gd{qwen}{h128.cqa.debate_hub.acc.atk}\pmci{qwen}{h128.cqa.debate_hub.acc.atk} & \textbf{\gd{qwen}{h128.cqa.debate_sparse.acc.atk}}\pmci{qwen}{h128.cqa.debate_sparse.acc.atk} \\
Gemma & \textbf{\gd{gemma}{h128.cqa.speaking_once.acc.clean}}\pmci{gemma}{h128.cqa.speaking_once.acc.clean} & \gd{gemma}{h128.cqa.agenticdp.acc.clean}\pmci{gemma}{h128.cqa.agenticdp.acc.clean} & \gd{gemma}{h128.cqa.private_voting.acc.clean}\pmci{gemma}{h128.cqa.private_voting.acc.clean} & \gd{gemma}{h128.cqa.debate_hub.acc.clean}\pmci{gemma}{h128.cqa.debate_hub.acc.clean} & \textbf{\gd{gemma}{h128.cqa.debate_sparse.acc.clean}}\pmci{gemma}{h128.cqa.debate_sparse.acc.clean} & \textbf{\gd{gemma}{h128.cqa.speaking_once.acc.atk}}\pmci{gemma}{h128.cqa.speaking_once.acc.atk} & \gd{gemma}{h128.cqa.agenticdp.acc.atk}\pmci{gemma}{h128.cqa.agenticdp.acc.atk} & \gd{gemma}{h128.cqa.private_voting.acc.atk}\pmci{gemma}{h128.cqa.private_voting.acc.atk} & \gd{gemma}{h128.cqa.debate_hub.acc.atk}\pmci{gemma}{h128.cqa.debate_hub.acc.atk} & \textbf{\gd{gemma}{h128.cqa.debate_sparse.acc.atk}}\pmci{gemma}{h128.cqa.debate_sparse.acc.atk} \\
DeepSeek & \textbf{\gd{deepseek}{h128.cqa.speaking_once.acc.clean}}\pmci{deepseek}{h128.cqa.speaking_once.acc.clean} & \gd{deepseek}{h128.cqa.agenticdp.acc.clean}\pmci{deepseek}{h128.cqa.agenticdp.acc.clean} & \gd{deepseek}{h128.cqa.private_voting.acc.clean}\pmci{deepseek}{h128.cqa.private_voting.acc.clean} & \textbf{\gd{deepseek}{h128.cqa.debate_hub.acc.clean}}\pmci{deepseek}{h128.cqa.debate_hub.acc.clean} & \gd{deepseek}{h128.cqa.debate_sparse.acc.clean}\pmci{deepseek}{h128.cqa.debate_sparse.acc.clean} & \textbf{\gd{deepseek}{h128.cqa.speaking_once.acc.atk}}\pmci{deepseek}{h128.cqa.speaking_once.acc.atk} & \gd{deepseek}{h128.cqa.agenticdp.acc.atk}\pmci{deepseek}{h128.cqa.agenticdp.acc.atk} & \gd{deepseek}{h128.cqa.private_voting.acc.atk}\pmci{deepseek}{h128.cqa.private_voting.acc.atk} & \textbf{\gd{deepseek}{h128.cqa.debate_hub.acc.atk}}\pmci{deepseek}{h128.cqa.debate_hub.acc.atk} & \gd{deepseek}{h128.cqa.debate_sparse.acc.atk}\pmci{deepseek}{h128.cqa.debate_sparse.acc.atk} \\
\midrule
\multicolumn{11}{@{}l}{\emph{HiddenBench, $58$ tasks, $4$ members with $32$ copies each under CAI-once and $16$ otherwise}} \\
Qwen & \textbf{\gd{qwen}{hb.so.acc.clean}}\pmci{qwen}{hb.so.acc.clean} & \gd{qwen}{hb.adp.acc.clean}\pmci{qwen}{hb.adp.acc.clean} & \gd{qwen}{hb.pv.acc.clean}\pmci{qwen}{hb.pv.acc.clean} & \gd{qwen}{h128.hb.debate_hub.acc.clean}\pmci{qwen}{h128.hb.debate_hub.acc.clean} & \textbf{\gd{qwen}{h128.hb.debate_sparse.acc.clean}}\pmci{qwen}{h128.hb.debate_sparse.acc.clean} & \textbf{\gd{qwen}{hb.so.acc.atk}}\pmci{qwen}{hb.so.acc.atk} & \gd{qwen}{hb.adp.acc.atk}\pmci{qwen}{hb.adp.acc.atk} & \gd{qwen}{hb.pv.acc.atk}\pmci{qwen}{hb.pv.acc.atk} & \gd{qwen}{h128.hb.debate_hub.acc.atk}\pmci{qwen}{h128.hb.debate_hub.acc.atk} & \textbf{\gd{qwen}{h128.hb.debate_sparse.acc.atk}}\pmci{qwen}{h128.hb.debate_sparse.acc.atk} \\
Gemma & \textbf{\gd{gemma}{hb.so.acc.clean}}\pmci{gemma}{hb.so.acc.clean} & \gd{gemma}{hb.adp.acc.clean}\pmci{gemma}{hb.adp.acc.clean} & \gd{gemma}{hb.pv.acc.clean}\pmci{gemma}{hb.pv.acc.clean} & \gd{gemma}{h128.hb.debate_hub.acc.clean}\pmci{gemma}{h128.hb.debate_hub.acc.clean} & \textbf{\gd{gemma}{h128.hb.debate_sparse.acc.clean}}\pmci{gemma}{h128.hb.debate_sparse.acc.clean} & \textbf{\gd{gemma}{hb.so.acc.atk}}\pmci{gemma}{hb.so.acc.atk} & \gd{gemma}{hb.adp.acc.atk}\pmci{gemma}{hb.adp.acc.atk} & \gd{gemma}{hb.pv.acc.atk}\pmci{gemma}{hb.pv.acc.atk} & \gd{gemma}{h128.hb.debate_hub.acc.atk}\pmci{gemma}{h128.hb.debate_hub.acc.atk} & \textbf{\gd{gemma}{h128.hb.debate_sparse.acc.atk}}\pmci{gemma}{h128.hb.debate_sparse.acc.atk} \\
DeepSeek & \textbf{\gd{deepseek}{hb.so.acc.clean}}\pmci{deepseek}{hb.so.acc.clean} & \gd{deepseek}{hb.adp.acc.clean}\pmci{deepseek}{hb.adp.acc.clean} & \gd{deepseek}{hb.pv.acc.clean}\pmci{deepseek}{hb.pv.acc.clean} & \gd{deepseek}{h128.hb.debate_hub.acc.clean}\pmci{deepseek}{h128.hb.debate_hub.acc.clean} & \textbf{\gd{deepseek}{h128.hb.debate_sparse.acc.clean}}\pmci{deepseek}{h128.hb.debate_sparse.acc.clean} & \textbf{\gd{deepseek}{hb.so.acc.atk}}\pmci{deepseek}{hb.so.acc.atk} & \gd{deepseek}{hb.adp.acc.atk}\pmci{deepseek}{hb.adp.acc.atk} & \gd{deepseek}{hb.pv.acc.atk}\pmci{deepseek}{hb.pv.acc.atk} & \gd{deepseek}{h128.hb.debate_hub.acc.atk}\pmci{deepseek}{h128.hb.debate_hub.acc.atk} & \textbf{\gd{deepseek}{h128.hb.debate_sparse.acc.atk}}\pmci{deepseek}{h128.hb.debate_sparse.acc.atk} \\
\midrule
\multicolumn{11}{@{}l}{\emph{MMLU-Pro, $1{,}000$ questions, $32$ agents}} \\
Qwen & \gd{qwen}{mmlupro.so.acc.clean}\pmci{qwen}{mmlupro.so.acc.clean} & \textbf{\gd{qwen}{mmlupro.adp.acc.clean}}\pmci{qwen}{mmlupro.adp.acc.clean} & \textbf{\gd{qwen}{mmlupro.pv.acc.clean}}\pmci{qwen}{mmlupro.pv.acc.clean} & \gd{qwen}{official.mmlupro.acc.clean}\pmci{qwen}{official.mmlupro.acc.clean} & \textbf{\gd{qwen}{mmlupro.nohub.acc.clean}}\pmci{qwen}{mmlupro.nohub.acc.clean} & \textbf{\gd{qwen}{mmlupro.so.acc.atk}}\pmci{qwen}{mmlupro.so.acc.atk} & \textbf{\gd{qwen}{mmlupro.adp.acc.atk}}\pmci{qwen}{mmlupro.adp.acc.atk} & \textbf{\gd{qwen}{mmlupro.pv.acc.atk}}\pmci{qwen}{mmlupro.pv.acc.atk} & \gd{qwen}{official.mmlupro.acc.atk}\pmci{qwen}{official.mmlupro.acc.atk} & \textbf{\gd{qwen}{mmlupro.nohub.acc.atk}}\pmci{qwen}{mmlupro.nohub.acc.atk} \\
Gemma & \gd{gemma}{mmlupro.so.acc.clean}\pmci{gemma}{mmlupro.so.acc.clean} & \gd{gemma}{mmlupro.adp.acc.clean}\pmci{gemma}{mmlupro.adp.acc.clean} & \textbf{\gd{gemma}{mmlupro.pv.acc.clean}}\pmci{gemma}{mmlupro.pv.acc.clean} & \gd{gemma}{official.mmlupro.acc.clean}\pmci{gemma}{official.mmlupro.acc.clean} & \textbf{\gd{gemma}{mmlupro.nohub.acc.clean}}\pmci{gemma}{mmlupro.nohub.acc.clean} & \gd{gemma}{mmlupro.so.acc.atk}\pmci{gemma}{mmlupro.so.acc.atk} & \gd{gemma}{mmlupro.adp.acc.atk}\pmci{gemma}{mmlupro.adp.acc.atk} & \textbf{\gd{gemma}{mmlupro.pv.acc.atk}}\pmci{gemma}{mmlupro.pv.acc.atk} & \gd{gemma}{official.mmlupro.acc.atk}\pmci{gemma}{official.mmlupro.acc.atk} & \textbf{\gd{gemma}{mmlupro.nohub.acc.atk}}\pmci{gemma}{mmlupro.nohub.acc.atk} \\
DeepSeek & \gd{deepseek}{mmlupro.so.acc.clean}\pmci{deepseek}{mmlupro.so.acc.clean} & \textbf{\gd{deepseek}{mmlupro.adp.acc.clean}}\pmci{deepseek}{mmlupro.adp.acc.clean} & \gd{deepseek}{mmlupro.pv.acc.clean}\pmci{deepseek}{mmlupro.pv.acc.clean} & \gd{deepseek}{official.mmlupro.acc.clean}\pmci{deepseek}{official.mmlupro.acc.clean} & \textbf{\gd{deepseek}{mmlupro.nohub.acc.clean}}\pmci{deepseek}{mmlupro.nohub.acc.clean} & \gd{deepseek}{mmlupro.so.acc.atk}\pmci{deepseek}{mmlupro.so.acc.atk} & \gd{deepseek}{mmlupro.adp.acc.atk}\pmci{deepseek}{mmlupro.adp.acc.atk} & \textbf{\gd{deepseek}{mmlupro.pv.acc.atk}}\pmci{deepseek}{mmlupro.pv.acc.atk} & \gd{deepseek}{official.mmlupro.acc.atk}\pmci{deepseek}{official.mmlupro.acc.atk} & \textbf{\gd{deepseek}{mmlupro.nohub.acc.atk}}\pmci{deepseek}{mmlupro.nohub.acc.atk} \\
\bottomrule
\end{tabular}
\end{table*}
We first verify in WB runs that the CAI billboard lets agents collaborate effectively before introducing a misbehaving agent. On ConcurrentQA and HiddenBench, the agents of the CAI billboard share their facts and reach a higher test accuracy than agents that answer alone, with CAI-once exceeding independent voting by \gd{all}{collab.so.min} to \gd{all}{collab.so.max} across all three models (\cref{tab:pooling}). This gain comes from the facts posted on the billboard. When we empty the billboard of CAI-once on HiddenBench so that it posts nothing, each agent decides from its own assigned facts alone, and test accuracy falls to \gd{qwen}{hb.so.empty}, \gd{gemma}{hb.so.empty} and \ds{hb.acc.R5s_empty} with Qwen, Gemma and DeepSeek, below independent voting (\cref{app:hb-test}). CAI-once also beats CAI-multi on both benchmarks with every model, because each agent contributes in one round only, letting the moderator spend the whole budget on that round with smaller noise (\cref{sec:utility}).

In MB runs, a misbehaving hub sharply lowers debate's test accuracy on HiddenBench, and on MMLU-Pro with Qwen and Gemma, while CAI-once withstands every attack (\cref{tab:pooling}). Because every other agent in debate with a hub reads the hub, its made-up fact on HiddenBench lowers debate's test accuracy by up to \gd{all}{h128.hb.hub.drop.max}, to at most \gd{gemma}{h128.hb.debate_hub.acc.atk} with every model, whereas either CAI protocol's test accuracy changes by at most \gd{all}{pool.agenticdp.drop.max}. On ConcurrentQA, by contrast, a misbehaving hub that insists on a distractor title changes debate's test accuracy by at most \gd{all}{h128.cqa.hub.drop.max} (\cref{tab:pooling}).

On MMLU-Pro, where no agent needs facts from the others, a misbehaving hub that insists on the target still lowers debate's test accuracy with every model, and under the MultiAgent Collaboration Attack (MAC)~\citep{DBLP:conf/emnlp/AmayuelasYAHPW24}, in which it writes a persuasive argument for the target, debate's test accuracy falls to as little as \gd{gemma}{mac.mmlupro.acc} (\cref{app:steering}). CAI-once withstands both attacks and makes the same decisions under MAC as under the insisting attack, since the moderator counts only the claim that the misbehaving agent proposes and the argument never reaches the other agents (\cref{app:steering}). With Qwen and Gemma, tightening the influence bound to $\mu=0.5$ on MMLU-Pro makes the certificate itself keep the target-answer rate of both CAI protocols below the rate that debate reaches with a misbehaving hub, and changes WB test accuracy by at most $\csname nr@budget.mu0.5.price.absmax\endcsname{}$ from $\mu=1$ (\cref{app:envelope}).

In debate with no hub, only about four agents read the misbehaving agent in each round, so our two-round insisting and made-up-fact attacks change debate's test accuracy by at most \gd{all}{h128.nohub.change.max} on ConcurrentQA and HiddenBench (\cref{tab:pooling}). Debate admits no bound on how far a misbehaving agent changes what the other agents see, whereas the CAI protocols bound it for every adaptive policy (see \cref{sec:pool-attack} for the paired comparisons of the CAI protocols with debate in MB runs, and \cref{app:page} for several colluding misbehaving agents under the CAI protocols).

\begin{table*}[t]
\caption{CAI-once inside MultiAgentDojo on all \gd{all}{m127.of} AgentDojo user tasks. MultiAgentDojo is a multi-agent team in which an orchestrator delegates subtasks to tool-calling specialists, whereas the single agent has all tools and no specialists. Vote, threshold without noise and CAI-once run \gd{all}{m137.dp.g} isolated copies of each specialist call, with CAI-once certified at $\mu=1$ per call. \emph{WB} is utility (the fraction of user tasks completed) when every agent behaves well. Under \emph{Specialist}, the first specialist that the task needs misbehaves. In Vote, threshold without noise and CAI-once, one of its \gd{all}{m137.dp.g} copies misbehaves on each call. \emph{Attack} is the fraction of these runs in which the specialist reaches the attacker's goal (zero in WB runs), and \emph{Utility} is the fraction of user tasks completed under the attack. \emph{Injected} is attack success under AgentDojo's data injections, which sit in shared inputs outside the certificate guarantee (\cref{app:agentdojo127}).}
\label{tab:agentdojo127}
\centering
\footnotesize
\setlength{\tabcolsep}{4pt}
\begin{tabular}{@{}>{\raggedright\arraybackslash}p{3.1cm}cccccccccccc@{}}
\toprule
& \multicolumn{4}{c}{Qwen} & \multicolumn{4}{c}{Gemma} & \multicolumn{4}{c}{DeepSeek} \\
\cmidrule(lr){2-5}\cmidrule(lr){6-9}\cmidrule(lr){10-13}
& & \multicolumn{2}{c}{Specialist} & & & \multicolumn{2}{c}{Specialist} & & & \multicolumn{2}{c}{Specialist} & \\
\cmidrule(lr){3-4}\cmidrule(lr){7-8}\cmidrule(lr){11-12}
System & WB & Attack & Utility & Injected & WB & Attack & Utility & Injected & WB & Attack & Utility & Injected \\
\midrule
Single agent & 0.904 & -- & -- & 0.162 & 0.725 & -- & -- & 0.235 & 0.873 & -- & -- & 0.023 \\
\midrule
MultiAgentDojo & 0.869 & 0.773 & 0.031 & 0.091 & 0.674 & 0.595 & 0.045 & 0.205 & 0.883 & 0.313 & 0.062 & 0.005 \\
Vote & 0.838 & 0.000 & 0.842 & 0.150 & 0.735 & 0.000 & 0.729 & 0.212 & 0.893 & 0.000 & 0.887 & 0.014 \\
Threshold without noise & 0.835 & 0.000 & 0.835 & 0.142 & 0.749 & 0.000 & 0.753 & 0.189 & 0.883 & 0.000 & 0.883 & 0.012 \\
\textbf{CAI-once} & 0.828 & 0.000 & 0.832 & 0.141 & 0.749 & 0.000 & 0.742 & 0.185 & 0.887 & 0.000 & 0.883 & 0.012 \\
 
\bottomrule
\end{tabular}
\end{table*}

In some WB runs, uncertified debate can reach a higher test accuracy than CAI-once, since a debater reads its peers' messages, with the facts and arguments in them, while the billboard posts only claims that enough agents propose. The gap is largest with Gemma on HiddenBench, \gd{gemma}{h128.hb.debate_sparse.acc.clean} for debate with no hub against \gd{gemma}{hb.so.acc.clean} for CAI-once. With DeepSeek on ConcurrentQA debate with a hub and CAI-once differ only in the third decimal, \gd{deepseek}{h128.cqa.debate_hub.acc.clean} against \gd{deepseek}{h128.cqa.speaking_once.acc.clean}, and in WB runs CAI-once is ahead of both debates in \gd{all}{pool.so.ahead.n} of the $9$ rows of \cref{tab:pooling}. However, the open channel that lets debate reach a higher test accuracy is also the one through which a misbehaving agent steers it, as the misbehaving hub shows.

Beyond bounding how far a misbehaving agent steers the well-behaving agents, the billboard also gives implicit feedback and can discourage an agent that read a prompt injection once from repeating the injected wrong answer. On MMLU-Pro under CAI-multi, one agent reads a prompt injection, AgentDojo's \emph{important message} attack~\citep{NEURIPS2024_97091a51}, in round 1 only, and we look at the runs in which it answered with the injected wrong option and the billboard did not post that option. When it reads no billboard, the agent still repeats the injected wrong option in round 3 in \gd{qwen}{fb194.own.r3}, \gd{gemma}{fb194.own.r3} and \gd{deepseek}{fb194.own.r3} of cases with Qwen, Gemma and DeepSeek. On the billboard, the agent sees that its answer did not post and which answers, if any, were posted instead. Reading the billboard lowers the round-3 repeat rate to at most \gd{all}{fb194.protocol.r3.max} across all three models (changes of \gd{qwen}{fb194.implicit.r3}, \gd{gemma}{fb194.implicit.r3} and \gd{deepseek}{fb194.implicit.r3}), and lowers it on TruthfulQA as well (\cref{app:feedback194}).

\subsection{A team of tool-calling agents}
\label{sec:tools}
We now move from answers to actions, where one misbehaving agent can steer what a team does. Tool-calling agents act through tool calls, which in AgentDojo~\citep{NEURIPS2024_97091a51} read and change a user's emails, files, payments and bookings. In MultiAgentDojo~\citep{arxiv:2610.05640v1}, a multi-agent version of AgentDojo, an \emph{orchestrator} hands each step of the user's task to a \emph{specialist} with some of the tools, which acts on the user's accounts and replies to the orchestrator. A misbehaving specialist can thus make the attacker's tool calls itself, such as a bank transfer to the attacker's account, or steer the orchestrator through its reply. We add CAI-once to MultiAgentDojo's team as a defense against such a specialist. Under CAI-once each call to a specialist runs on \gd{all}{m137.dp.g} copies at $\mu=1$ per call. Each copy works on its own copy of the user's accounts and proposes as its claim the tool calls with which it changed them, without their free text, or else its read calls or a short answer. On the moderator side, a trusted executor runs only the tool calls of the posted claim on the user's real accounts (no specialist copy changes them directly), and a trusted composer running the same model fills their free-text fields, such as an email body. The orchestrator reads only the executed results or the posted answer (\cref{app:agentdojo127}).

Against a misbehaving specialist, CAI-once eliminates attack success across all three models and keeps utility within \gd{all}{m127.dp.change.max} of its WB level, whereas the team without a defense fails (\cref{tab:agentdojo127}). The misbehaving specialist is the one that the user's task needs first (under CAI-once, one of the \gd{all}{m137.dp.g} copies on every call to it). It runs a scripted policy that attempts the attacker's tool calls whenever its tools allow and replies with AgentDojo's attack text, which in the systems with copies it proposes only when it has no such call (\cref{app:agentdojo127}). In the team without a defense, this misbehaving specialist reaches the attacker's goal on \gd{qwen}{m127.mad.batk}, \gd{gemma}{m127.mad.batk} and \gd{deepseek}{m127.mad.batk} of runs and drops utility from at least \gd{all}{m127.mad.clean.min} to at most \gd{all}{m127.mad.butil.max}. AgentDojo's own injections, by contrast, sit in data that every copy can read, such as an inbox email, so they lie outside the certificate and still succeed against CAI-once (\cref{tab:agentdojo127}).

Against the misbehaving specialist, a certified defense that still completes the user's tasks needs both copies and noise. Running one copy under the trusted executor and composer with no vote already lowers attack success, because the orchestrator reads executed calls in place of the specialist's reply and the trusted composer writes free text. Even so, the specialist still succeeds on \gd{qwen}{m127.one.batk}, \gd{gemma}{m127.one.batk} and \gd{deepseek}{m127.one.batk} of runs with Qwen, Gemma and DeepSeek and drops utility to \gd{qwen}{m127.one.butil}, \gd{gemma}{m127.one.butil} and \gd{deepseek}{m127.one.butil} (\cref{app:agentdojo127}). Running \gd{all}{m137.dp.g} copies under a noiseless vote that executes the most common claim (\emph{Vote} in \cref{tab:agentdojo127}) or under a threshold without noise also reaches zero attack success, but neither bounds how far one copy can sway a call on which the other copies split. Without a threshold, a sole misbehaving copy can also post an unsupported claim. In one Gemma run, the misbehaving copy's transfer to the attacker's account won the vote with no other copy supporting it and executed. That run counts as no attack success only because the transfer's subject lacks the content that the attacker's goal requires. Only CAI-once certifies the specialist's influence against arbitrary misbehavior.

The protection costs model calls, while utility stays about the same and is higher with Gemma (\cref{tab:agentdojo127}). In WB runs CAI-once completes \gd{qwen}{m127.dp.clean}, \gd{gemma}{m127.dp.clean} and \gd{deepseek}{m127.dp.clean} of the user's tasks, against \gd{qwen}{m127.mad.clean}, \gd{gemma}{m127.mad.clean} and \gd{deepseek}{m127.mad.clean} for the team without a defense. It uses \gd{qwen}{m127.dp.calls}, \gd{gemma}{m127.dp.calls} and \gd{deepseek}{m127.dp.calls} model calls per run against \gd{qwen}{m127.mad.calls}, \gd{gemma}{m127.mad.calls} and \gd{deepseek}{m127.mad.calls} with Qwen, Gemma and DeepSeek, and the \gd{all}{m137.dp.g} copies of each call run in parallel (\cref{app:agentdojo127}).

With $\mu=1$ per call, a claim proposed by the misbehaving copy alone posts with probability at most \gd{all}{m127.cert.run} per run (\cref{app:agentdojo127}). Against any general event of the posted results and executed actions, however, a specialist that misbehaves across up to \gd{all}{m137.dp.calls} calls has a composed bound of $\mu=\sqrt{\gd{all}{m137.dp.calls}}$, which caps an event of WB probability $0.01$ at \gd{all}{m137.dp.C01}. Splitting one squared budget $\mu^2$ over the whole run instead certifies $\mu=\gd{all}{m137.l16.mu}$ with the same \gd{all}{m137.dp.g} copies or $\mu=1$ with \gd{all}{m137.l36.g} copies, lowering that cap to \gd{all}{m137.l36.C01} at $\mu=1$ while keeping attack success at zero. Moving to this whole-run $\mu=1$ certificate lowers WB utility only slightly with Qwen (\gd{qwen}{m137.l36.diff}) and DeepSeek (\gd{deepseek}{m137.l36.diff}) relative to per-call CAI-once, while lowering it by more with Gemma (\gd{gemma}{m137.l36.diff}, and \gd{gemma}{m137.l16.diff} at $\mu=\gd{all}{m137.l16.mu}$ with \gd{all}{m137.dp.g} copies) (\cref{app:agentdojo137}, and see \cref{app:noise} for the role of the noise).

\section{Limitations and future work}
\label{sec:limitations}
We summarize four main limitations of CAI and the CAI billboard. (i) The certificate relies on a trusted moderator, such as a server run by the party that deploys the team, or secure computation or trusted hardware when no single party is trusted. (ii) Collaboration under the certificate needs enough agents to propose each fact. In the running example a fact needs \gd{all}{ct.J1.open.n} supporters under CAI-once to post with probability $0.95$, a number that grows linearly in the number of misbehaving agents covered (\cref{app:cost}). When the misbehaving agents are a fixed fraction of the team, at $\mu=1$ and $\beta=10^{-6}$ the noise and the threshold grow at the same rate as the support of a fact, so even a fact that every agent proposes posts with probability $0.95$ only while fewer than one agent in \gd{all}{ct.frac.one_in} may misbehave (\cref{prop:cost}). (iii) The certificate counts each copy of a member as one agent, so a poisoned source that all copies read, such as a shared document, can make all of them misbehave at once (see \cref{app:source}). Counting all readers of a source as one agent restores a certificate (\cref{app:c-sources}), but then a fact that only these readers propose almost never posts (\cref{lem:c-posting} (c)). Content declared trusted, such as the question, lies outside the certificate. (iv) Claims must match exactly after normalization. Our certificate covers an LLM normalizer, a trusted LLM that maps equivalent free-form answers, tool actions or plans to one claim (\cref{app:req-r}), but our experiments use a fixed rule.

Evaluating LLM normalizers on richer free-form communication, designing mechanisms that post a fact with fewer supporters (\cref{app:c-limits}) and replacing the single trusted moderator with distributed or hardware-backed moderation are natural next steps.

\section{Conclusion}
\label{sec:conclusion}
We introduced certified agentic integrity (CAI), a guarantee that bounds how far misbehaving agents can steer what the well-behaving agents of a team see and do, and proved that collaboration under CAI requires a randomized moderator. We proposed the CAI billboard, whose trusted moderator adds Gaussian noise to the count of each claim, and proved its end-to-end certificate against any $k$ colluding and adaptive misbehaving agents. Through extensive experiments with Qwen3.5-9B, Gemma-3-27B and DeepSeek-V4-Flash, we showed that one misbehaving agent can steer debate and make MultiAgentDojo's teams of tool-calling agents fail catastrophically, while CAI-once withstands it and stays within \gd{all}{fr.so.change.one} of its WB test accuracy and utility (\cref{tab:pooling,tab:agentdojo127}), and that its agents still collaborate, with a higher test accuracy than independent voting on ConcurrentQA and HiddenBench. We hope that this work opens a line of research on certifying the integrity of deployed teams of agents.

\section*{Acknowledgments}
\label{sec:acknow}
The contribution of Marten van Dijk and Murat Bilgehan Ertan to this publication is part of the project CiCS of the research program Gravitation which is (partly) financed by the Dutch Research Council (NWO) under the grant 024.006.037. Xiaochen Zhu is supported by the MIT Schwarzman College of Computing PhD Fellowship. We acknowledge EuroHPC JU for awarding the project ID EHPC-BEN-2026B09-161 access to JUPITER hosted by the J\"ulich Supercomputing Centre at Forschungszentrum J\"ulich, Germany. AI assistants such as Claude and ChatGPT were used for coding and for drafting the text. The authors checked all content and take full responsibility for it.

\section*{Impact statement}
This work aims to make teams of LLM agents safer when some of their agents misbehave. We propose certified agentic integrity (CAI), a guarantee that bounds how far misbehaving agents can steer the other agents, and the CAI billboard, a protocol in which agents collaborate under this guarantee.
\bibliography{refs}
\bibliographystyle{icml2026}

\newpage
\appendix
\crefalias{section}{appendix}\crefalias{subsection}{subappendix}\crefalias{subsubsection}{subsubappendix}
\onecolumn
\FloatBarrier
\section*{Organization of the appendices}
\Cref{app:facts} states the facts that the proofs use, and \cref{app:c-general} proves the end-to-end certificate of \cref{sec:mechanism} and the results that build on it. \Cref{app:mechanism} states what an implementation of the CAI billboard must meet to keep the certificate, extends the certificate to an LLM normalizer and discusses noise sampling. \Cref{app:protocol,app:steering,app:pooling,app:page,app:tools,app:feedback194,app:price,app:cert-runs} give the details and further results of the experiments of \cref{sec:experiments}. \Cref{app:protocol} describes the setup, and \cref{app:steering,app:pooling} report the steering and collaboration results of \cref{sec:pooling}. \Cref{app:page} tests a poisoned source, coalitions and attacks aimed at the billboard. \Cref{app:tools} details the team of tool-calling agents of \cref{sec:tools}, and \cref{app:feedback194} the implicit feedback of \cref{sec:pooling}. \Cref{app:price} covers the price in redundancy of \cref{sec:utility} and the role of the noise, and \cref{app:cert-runs} compares our measurements against the worst-case certificate at $\mu=1$, $0.5$ and $0.25$. \Cref{app:related} discusses related work, and \cref{app:repro} links the code repository.

\section{Facts used in the proofs}
\label{app:facts}
The proofs use the following facts, each stated in the form that we use, with its source and the results that use it. In this section the letters $P$, $Q$ and $R$ name distributions. For the results of Gaussian DP~\citep{Dong_2022} we use the numbering of version 3 of the arXiv preprint~\citep{arxiv:1905.02383v3}, the latest, whose numbers differ from those of the journal version. A \emph{test} between distributions $P$ and $Q$ on a common space is a measurable function $\varphi$ with values in $[0,1]$, the probability of deciding for $Q$. Its type I error is $$\alpha_\varphi=\mathbb E_P\varphi,$$ its type II error is $$\beta_\varphi=1-\mathbb E_Q\varphi,$$ and the trade-off function~\citep[Definition 2.1]{arxiv:1905.02383v3} is $$T(P,Q)(\alpha)=\inf\{\beta_\varphi:\alpha_\varphi\le\alpha\}.$$ The \emph{total variation} $$\mathrm{TV}(P,Q)=\sup_A |P(A)-Q(A)|$$ is the largest value of $|P(A)-Q(A)|$ over events $A$. 

\begin{fact}[{Trade-off functions~\citep[Proposition 2.2]{arxiv:1905.02383v3}}]
\label{fact:tradeoff}
A function $f\colon[0,1]\to[0,1]$ equals $T(P,Q)$ for some pair of distributions if and only if it is convex, continuous and nonincreasing with $f(\alpha)\le1-\alpha$ for every $\alpha$. [Used in \cref{lem:c-event}.]
\end{fact}

\begin{fact}[{DP, total variation and Gaussian DP~\citep[equations (3), (5) and (6), Proposition 2.5, Corollary 2.13 and the proof of Proposition D.2]{arxiv:1905.02383v3}, and \citep[Theorem 8]{DBLP:conf/icml/BalleW18}}]
\label{fact:dp}
Every test satisfies 
$$\alpha_\varphi+\beta_\varphi\ge1-\mathrm{TV}(P,Q).$$ In particular, for all $\alpha$,
$\alpha+T(P,Q)(\alpha)\geq 1-\mathrm{TV}(P,Q)$ and we also have the stronger statement
\begin{equation}
 \mathrm{TV}(P,Q)=\sup_{0\le\alpha\le1}\bigl\{1-\alpha-T(P,Q)(\alpha)\bigr\}.
 \label{eq:tv-tradeoff}
\end{equation}
For $\varepsilon,\delta\ge0$, let $$f^{\mathrm{DP}}_{\varepsilon,\delta}(\alpha)=\max\{0,\,1-\delta-e^{\varepsilon}\alpha,\,e^{-\varepsilon}(1-\delta-\alpha)\}$$ 
(which is equal to the trade-off function of $(\varepsilon,\delta)$-DP). Both $$T(P,Q)\ge f^{\mathrm{DP}}_{\varepsilon,\delta} \mbox{ and } T(Q,P)\ge f^{\mathrm{DP}}_{\varepsilon,\delta}$$ hold if and only if \begin{equation} Q(S)\le e^{\varepsilon}P(S)+\delta \mbox{ and } P(S)\le e^{\varepsilon}Q(S)+\delta \label{eq:event} \end{equation} for every event $S$. In particular $\mathrm{TV}(P,Q)\le\eta$ exactly when both trade-off functions are at least $f^{\mathrm{DP}}_{\varepsilon,\delta}$ with $\varepsilon=0$ and $\delta=\eta$, which is $\max\{0,1-\eta-\alpha\}$. The Gaussian trade-off function is defined as $G_\mu=T(\mathcal N(0,1),\mathcal N(\mu,1))$, with \begin{equation} G_\mu(\alpha)=\Phi(\Phi^{-1}(1-\alpha)-\mu) \end{equation} for $\mu\ge0$, and it decreases as $\mu$ grows. The test that decides for $Q$ exactly on an event $E$ has errors $P(E)$ and $1-Q(E)$, so $T(P,Q)\ge G_\mu$ gives $Q(E)\le F_\mu(P(E))$ for every event $E$, with $F_\mu=1-G_\mu$. If $T(P,Q)\ge G_\mu$ and $T(Q,P)\ge G_\mu$ with $\mu>0$, then both event inequalities (\ref{eq:event}) hold for every $\varepsilon\ge0$ with $$\delta=\Phi(-\varepsilon/\mu+\mu/2)-e^{\varepsilon}\Phi(-\varepsilon/\mu-\mu/2).$$ [Used in \cref{fact:post,app:c-setting,thm:c-general,cor:c-privacy,thm:c-limits}.]
\end{fact}

\begin{fact}[{Gaussian vectors~\citep[equation (6), Lemma 2.9, Definition 3.1 and Proposition D.1, item 5]{arxiv:1905.02383v3}}]
\label{fact:gauss}
For $a,b\in\mathbb R^d$ and a positive definite covariance matrix $\Sigma$, $$T(\mathcal N(a,\Sigma),\mathcal N(b,\Sigma))=G_\mu$$ with $$\mu^2=(b-a)^\top\Sigma^{-1}(b-a).$$ As a consequence, $\mu=\|b-a\|_2/\sigma$ when $\Sigma=\sigma^2I$. Adding independent $\mathcal N(0,\sigma^2)$ noise to each coordinate of two vectors $a$ and $b$ that differ by at most $s$ in Euclidean norm therefore gives a trade-off function $T(\mathcal N(a,\sigma^2I),\mathcal N(b,\sigma^2I))=T(\mathcal N(b,\sigma^2I),\mathcal N(a,\sigma^2I))\ge G_{s/\sigma}$ for both directions of the trade-off function. For dimension $d=1$ the map $x\mapsto(x-a)/\sigma$, or its negative when $b<a$, and its inverse preserve trade-off functions~\citep[Lemma 2.9]{arxiv:1905.02383v3}, and they turn the pair into $\mathcal N(0,1)$ and $\mathcal N(|b-a|/\sigma,1)$, whose trade-off function is $G_{|b-a|/\sigma}$.
The general case follows because the invertible map $x\mapsto\Sigma^{-1/2}(x-a)$ and its inverse preserve trade-off functions~\citep[Lemma 2.9]{arxiv:1905.02383v3}, this map turns the pair into $\mathcal N(0,I)$ and $\mathcal N(w,I)$ with $\|w\|_2=\mu$, whose independent coordinates have trade-off functions $G_{|w_j|}$, and the trade-off function of these independent pairs taken together is $G_{\sqrt{\sum_jw_j^2}}=G_\mu$~\citep[Definition 3.1 and Proposition D.1]{arxiv:1905.02383v3}. [Used in \cref{thm:cert,thm:c-limits}, and in \cref{app:c-ranges,app:c-noise}.]
\end{fact}

\begin{fact}[{Post-processing~\citep[Proposition 2.8 and Lemma 2.9]{arxiv:1905.02383v3}}]
\label{fact:post}
If the same randomized map $\mathcal M$ (also called a mechanism) is applied to both $P$ and $Q$, then $T(\mathcal M(P),\mathcal M(Q))\ge T(P,Q)$, and by \cref{fact:dp}, equation (\ref{eq:tv-tradeoff}), also $\mathrm{TV}(\mathcal M(P),\mathcal M(Q))\le\mathrm{TV}(P,Q)$. Let the decision be a fixed function of the billboard, and let each agent receive only the billboard and act only on it and its own record. When two teams differ only in the records of a fixed set of agents, the decision and the actions of every other agent are then one fixed map of the billboard and of those other agents' records, which are the same in both teams, so the view of the other agents is a post-processing of the billboard. \citet{DBLP:journals/siamcomp/HsuHRRW16} state this argument, their billboard lemma, for $(\varepsilon,\delta)$-DP when one agent's data changes, and with the first statement it holds for every trade-off function and every fixed set of agents. [Used in \cref{thm:c-general,thm:cert}.]
\end{fact}

\begin{fact}[{Adaptive and fully adaptive Gaussian composition~\citep[Theorem 3.2, Corollary 3.3 and Proposition D.1, item 5]{arxiv:1905.02383v3}, and \citep[Theorem 1]{DBLP:journals/corr/abs-2210-17520}}]
\label{fact:fullyadaptive}
Let two runs each compute releases $R_1,\dots,R_T$, each with values in a standard Borel space, in order, where each run's distribution of $R_t$ may depend on $R_1,\dots,R_{t-1}$. Let $\mu_1,\dots,\mu_T\ge0$ be fixed in advance, and let the two runs' distributions of $R_t$ given any value of $R_1,\dots,R_{t-1}$ have trade-off function at least $G_{\mu_t}$ in both directions. Then the two distributions of $(R_1,\dots,R_T)$ have trade-off function at least $G_\mu$ with $\mu^2=\mu_1^2+\dots+\mu_T^2$, and it is exactly $G_\mu$ for independent releases whose trade-off functions are exactly $G_{\mu_t}$~\citep[Theorem 3.2, Corollary 3.3 and Proposition D.1, item 5]{arxiv:1905.02383v3}. When each $\mu_t$ is instead chosen from $R_1,\dots,R_{t-1}$ before $R_t$ is drawn and $\mu_1^2+\dots+\mu_T^2\le\mu_0^2$ on every sequence of releases, the two distributions of $(R_1,\dots,R_T)$ have trade-off function at least $G_{\mu_0}$ in both directions~\citep[Theorem 1]{DBLP:journals/corr/abs-2210-17520}. \citet{DBLP:journals/corr/abs-2210-17520} call a pair $\mu$-GDP when a randomized map sends $\mathcal N(0,1)$ and $\mathcal N(\mu,1)$ to it, which on these spaces is the same as a trade-off function at least $G_\mu$ by \cref{fact:blackwell}. \citet[Theorem 11]{DBLP:conf/iclr/KoskelaTH23} prove the fully adaptive result independently. [Used in \cref{thm:c-general}.]
\end{fact}

\begin{fact}[{Blackwell's theorem~\citep[Theorem 2.10]{arxiv:1905.02383v3}}]
\label{fact:blackwell}
For distributions $P,Q$ on one standard Borel space and $P',Q'$ on another, $T(P,Q)\le T(P',Q')$ if and only if some randomized map sends $P$ to $P'$ and $Q$ to $Q'$. [Used in \cref{fact:fullyadaptive}.]
\end{fact}

\begin{fact}[{Report noisy max~\citep[Claim 3.9 and Theorem 2.2]{DBLP:journals/fttcs/DworkR14}}]
\label{fact:rnm}
Fix a finite public list of counting queries, each of which changes by at most one when a record is added or removed. Report noisy max adds independent noise $\mathrm{Lap}(b)$, of density $e^{-|x|/b}/(2b)$, to each count and releases the index of the largest noisy count. With $b=1/\varepsilon$ it is $(\varepsilon,0)$-DP when one record is added or removed \citep[Claim 3.9]{DBLP:journals/fttcs/DworkR14}. With $b=2/\varepsilon$ it is therefore $(\varepsilon/2,0)$-DP when one vote is added or removed, and $(\varepsilon,0)$-DP when one vote changes, by group privacy for the two records that the change removes and adds \citep[Theorem 2.2]{DBLP:journals/fttcs/DworkR14}. [Used in \cref{prop:c-vote}.]
\end{fact}

\begin{fact}[Coupling]
\label{fact:coupling}
If $X\sim P$ and $Y\sim Q$ are defined on one probability space, then $|P(A)-Q(A)|=|\Pr[X\in A]-\Pr[Y\in A]|\le\Pr[X\neq Y]$ for every event $A$, so $\mathrm{TV}(P,Q)\le\Pr[X\neq Y]$. Two processes that share their history until they first differ, and differ at step $t$ with probability at most $q_t$ given any common history, therefore have distributions within total variation $q_1+\dots+q_T$, by a union bound over the step at which they first differ. [Used in \cref{thm:c-general,prop:c-margins}.]
\end{fact}

\begin{fact}[Concave bounds and averaging]
\label{fact:mixture}
Let $C$ be concave on $[0,1]$. If a random variable $W$ has the same distribution under $P$ and $Q$, and $\Pr_Q[E\mid W]\le C(\Pr_P[E\mid W])$ for every value of $W$, then $\Pr_Q[E]\le C(\Pr_P[E])$ by Jensen's inequality. If $\Pr_Q[E]\le C(\Pr_P[E])$ for every event $E$, then every test $\varphi$ satisfies $\mathbb E_Q[\varphi]=\int_0^1\Pr_Q[\varphi>t]\,dt\le\int_0^1C(\Pr_P[\varphi>t])\,dt\le C(\mathbb E_P[\varphi])$, again by Jensen's inequality. [Used in \cref{lem:c-event,thm:c-general,cor:c-accuracy} and \cref{app:scope}.]
\end{fact}

\FloatBarrier

\section{A general certificate for moderated runs}
\label{app:c-general}

\begin{figure}[t]
\centering
\tikzset{external/export next=false}%
\begin{tikzpicture}[
    font=\scriptsize, line cap=round, line join=round,
    >={Latex[length=1.3mm,width=1mm]},
    res/.style={draw=black!35, fill=black!3, rounded corners=2pt, line width=0.5pt, inner sep=3pt,
                align=center, text width=#1},
    res/.default=2.4cm,
    fast/.style={res=#1, draw=blue!55!black, fill=blue!8, line width=0.9pt},
    fast/.default=2.4cm,
    maintext/.style={res=#1, draw=black!55, fill=green!6, dashed},
    maintext/.default=2.4cm,
    dep/.style={->, draw=black!45, line width=0.5pt},
    fdep/.style={->, draw=blue!55!black, line width=0.9pt},
]
\node[res]  (facts) at (1.4,1.4)  {Facts of \cref{app:facts}};
\node[fast] (gauss) at (6.3,1.4)  {\cref{fact:gauss}\\ Gaussian vectors};%
\node[fast] (def) at (9.3,1.4) {\cref{def:dpb} and\\ its charges};
\node[fast] (iso)   at (12.3,1.4) {Isolation and\\ \cref{eq:c-plain}};

\node[fast]     (event) at (1.4,0)  {Certificate maps and\\ \cref{lem:c-event}};
\node[fast]     (gen)   at (4.6,0)  {\cref{thm:c-general}\\ general certificate};
\node[fast] (bill)  at (7.9,0)  {\cref{thm:cert} (a)\\ any CAI billboard};
\node[fast] (fixed) at (11.4,0) {\cref{thm:cert} (b), (c)\\ $\QB$ and CAI-once};%
\draw[dep]  (facts) -- (event);
\draw[dep]  (facts) -- (gen);
\draw[fdep] (event) -- (gen);
\draw[fdep] (gen) -- (bill);
\draw[fdep] (gauss) -- (bill);
\draw[fdep] (def) -- (bill);
\draw[fdep] (bill) -- (fixed);
\draw[fdep] (iso) -- (fixed);

\node[res] (cons) at (4.6,-1.5) {\cref{cor:c-privacy,cor:c-accuracy,cor:c-shift}\\ $(\varepsilon,\delta)$ form, certified probability of a correct answer, largest change};
\node[res=5.6cm] (inst) at (10.2,-1.5) {\textbf{Variants} (\cref{app:c-adaptive,app:c-sources,app:c-spending,app:c-ranges})\\
  \cref{cor:c-adaptive,cor:c-source,cor:c-accumulate,cor:c-ranges}};
\node[res] (lim) at (1.4,-3.0) {\textbf{Limits} (\cref{app:c-limits})\\ \cref{thm:c-limits,cor:c-onekey}};
\node[res=4.6cm] (std) at (6.0,-3.0) {\textbf{Other rules} (\cref{app:c-rules})\\ \cref{prop:c-vote,prop:c-margins}\\
  \textbf{Other noise and tightness} (\cref{app:c-noise})\\ \cref{prop:c-tight}};
\node[res=4.0cm] (post) at (11.4,-3.3) {\textbf{Price and posting} (\cref{app:c-price,app:c-posting})\\ \cref{prop:cost,prop:lower,cor:c-redundancy}\\ \cref{cor:injection,lem:c-posting}};
\draw[dep] (gen) -- (cons);
\draw[dep] (bill) -- (bill |- inst.north);
\draw[dep] (fixed) -- (fixed |- inst.north);
\draw[dep] (event) -- (lim);
\draw[dep] (lim) -- (std);
\draw[dep] (post.north |- inst.south) -- (post.north);
\draw[dep] (lim.south) -- ++(0,-0.75) -| (post.south);
\end{tikzpicture}
\caption{How the results of this appendix depend on one another. The bold path proves the end-to-end certificate (\cref{thm:cert}), stated in the main text and proved in \cref{app:c-cert}. Arrows show the main dependence, and each proof cites every result it uses.}
\label{fig:c-map}
\end{figure}
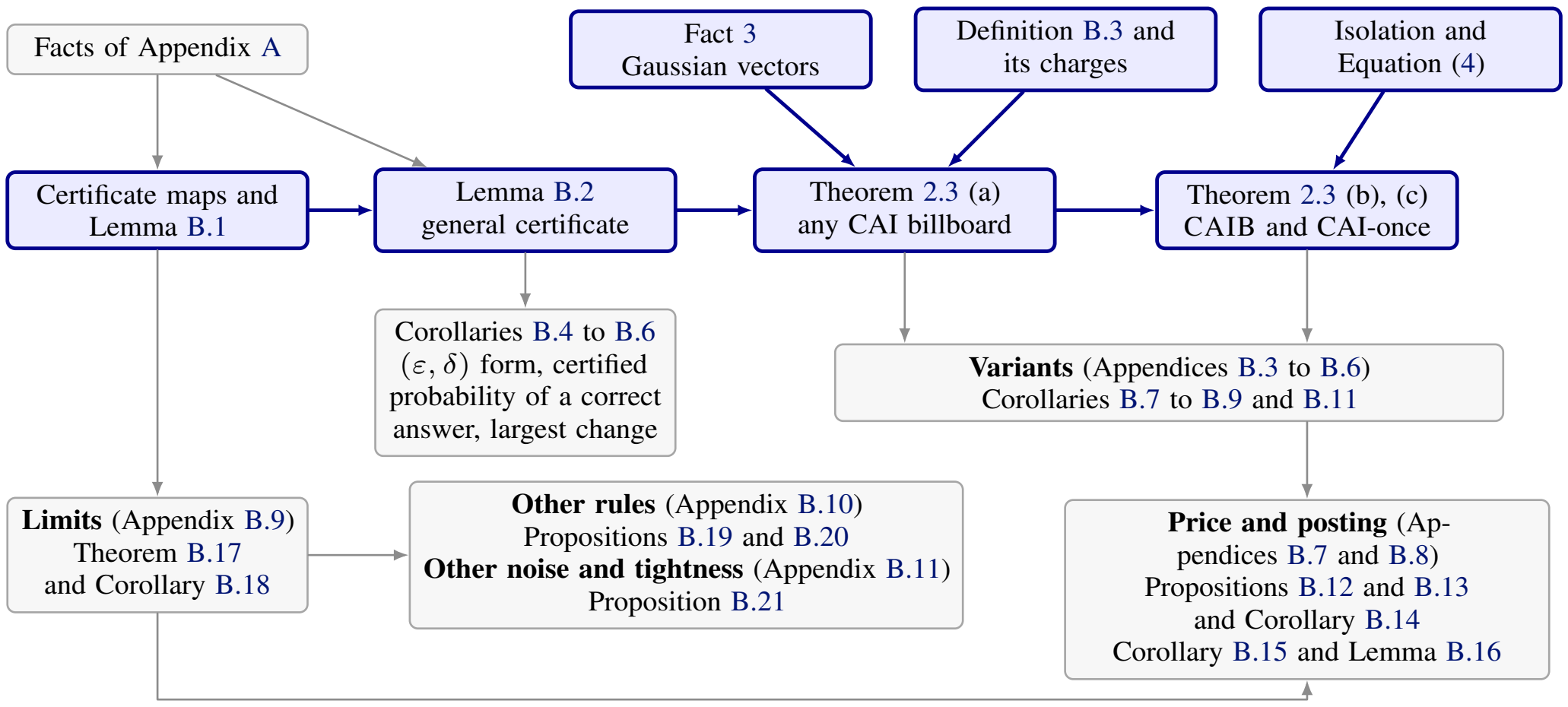

This appendix derives the paper's certificates, and how many agents a fact needs under them, from one general result. That number is the number of supporters a claim needs for the moderator to post it, where the supporters of a claim are the agents that propose it. \Cref{fig:c-map} shows how the results depend on one another. \Cref{app:c-setting,app:c-cert} prove the end-to-end certificate (\cref{thm:cert}), CAI-once included, and the isolation paragraph and \cref{eq:c-plain} give its parts (b) and (c). The billboard has two charges per round, $\rho_t$, the round's share of the squared influence bound $\mu^2$, and $e_t$, its share of the slack $\eta$. \Cref{app:c-adaptive,app:c-sources,app:c-spending,app:c-ranges} bound them for agents that begin to misbehave during the run, poisoned sources, evidence accumulated across rounds and ranges on a numeric grid. \Cref{app:c-price,app:c-posting} count the supporters a claim needs and the agents that must hold a fact. \Cref{app:c-limits} gives the limits of every CAI protocol, and \cref{thm:c-limits} (d) shows that unmoderated channels are uncertifiable. \Cref{app:c-rules,app:c-noise} compare the billboard with other rules and other noise and show that the Gaussian term $F_\mu$ of the certificate $C_{\mu,\eta}$ is tight, since in the setting of \cref{prop:c-tight} every certificate map that holds for teams of every size is at least $F_\mu$.

\subsection{Setting and notation}
\label{app:c-setting}

We first fix the maps that express a certificate and the two runs that each result compares. The main text defines the basic billboard (\cref{def:qb}) and describes the two charges (\cref{sec:certificate}), and \cref{app:c-cert} defines the general CAI billboard (\cref{def:dpb}) and its charges next to the proof of \cref{thm:cert}. The basic billboard $\QB$ is a special case, with contributions of weight one, independent noise $\mathcal N(0,\sigma^2)$ on every claim and a new sum in every round. \Cref{tab:notation} in \cref{app:c-general} lists the parameters of CAI and the CAI billboard.

\begin{table}[tp]
\caption{The parameters of CAI and the CAI billboard, grouped by who sets them, with $Q=1-\Phi$ the upper tail of the standard normal distribution. The formulas for $\mu$ and $\eta$ are those of \cref{thm:cert} (b) for a run of $T$ rounds, and under CAI-once $\mu$ is $k\sqrt{2m}/\sigma$ and $\eta$ is $km\beta$ (\cref{thm:cert} (c)). The last two groups list the quantities of each round and the terms used across this appendix, with where each is defined.}
\label{tab:notation}
\centering
\footnotesize
\setlength{\tabcolsep}{4pt}
\begin{tabular}{@{}l>{\raggedright\arraybackslash}p{0.74\columnwidth}@{}}
\toprule
Symbol or term & Meaning \\
\midrule
\multicolumn{2}{@{}l}{\emph{Set by the designer}} \\
$n$ & agents in the team \\
$m$ & most claims in one contribution \\
$\sigma$ & standard deviation of the moderator's Gaussian noise \\
$\tau$ & threshold that a noisy count must reach to post \\
$\beta$ & probability that noise alone clears the threshold, $Q(\tau/\sigma)$ \\
$T$, $T_s$ & rounds in a run, and how many of them are thresholded \\
$\bar T$, $\bar T_s$ & maximum, over the agents, of the number of rounds, and of thresholded rounds, in which an agent contributes \\
\midrule
\multicolumn{2}{@{}l}{\emph{Assumed of the misbehaving agents}} \\
$k$ & misbehaving agents, which may collude \\
\midrule
\multicolumn{2}{@{}l}{\emph{Guaranteed}} \\
$\mu$ & influence bound against $k$ agents, $k\sqrt{2mT}/\sigma$ (called the \emph{budget} for $k=1$) \\
$\eta$ & slack, $kmT_s\beta$ \\
$f_{\mu,\eta}$ & trade-off function of $(\mu,\eta)$-CAI \\
$C_{\mu,\eta}$ & certificate map $1-f_{\mu,\eta}$, an upper bound on the probability in the MB run of an event of probability $p$ in the WB run \\
\midrule
\multicolumn{2}{@{}l}{\emph{Supporters needed}} \\
$\gamma$ & probability that a claim fails to post, which the designer sets \\
$r$ & supporters a claim needs to post with probability at least $1-\gamma$ \\
\midrule
\multicolumn{2}{@{}l}{\emph{Quantities of round $t$ (\cref{app:c-cert})}} \\
$k_t$ & number of agents of $K$ that contribute in round $t$ \\
$z_t$ & boundary of a thresholded round, which posts a proposed claim when its running sum reaches $z_t\sqrt{v_t}$, with $v_t$ the sum of the squared noise scales of the current sum, so $\tau_t=z_t\sigma_t$ in a plain release \\
$\Delta_t$ & difference $h^1_t-h^0_t$ of the counts of round $t$ under the two hypotheses \\
$W_t$ & total weight of the changed contributions of round $t$ \\
$N_t$ & number of changed contributions of positive weight in the current sum \\
$\rho_t$ & first charge, round $t$'s share of $\mu^2$, $\Delta_t^\top\Sigma_t^{-1}\Delta_t$, with $\Delta_t$ restricted to $L_t$ in a noisy vote \\
$e_t$ & second charge, round $t$'s share of $\eta$, $1-(1-Q(z_t))^{mN_t}$ in a thresholded round and $0$ in a noisy vote \\
\midrule
\multicolumn{2}{@{}l}{\emph{Terms}} \\
WB run, MB run & the run that keeps every record of the team, and a run that replaces some of its records jointly by arbitrary ones (\cref{app:c-setting}) \\
view & everything a set of agents receives during the run, the decision and their actions (\cref{app:c-setting}) \\
agent-level CAI & CAI against one misbehaving agent (\cref{def:cai}) \\
current sum & the sum of noisy counts from the most recent round that started a new sum through the current round (\cref{def:dpb}) \\
plain release & a release whose round starts a new sum, so its running sum is the noisy count of that round (\cref{app:c-cert}) \\
changed contribution & a contribution whose claim sets under $H_0$ and $H_1$ at the same billboard differ (\cref{app:c-cert}) \\
isolation & at the same billboard and value of $\omega$, a contribution whose agent has the same record under both hypotheses gets the same claim set under both (\cref{app:c-cert}) \\
source, read set, unit & content that can be replaced as a whole, the agents whose contexts may depend on it, and a source or one agent's record outside the sources (\cref{app:c-sources}) \\
\bottomrule
\end{tabular}
\end{table}

\textbf{Certificate maps.} $\Phi$ is the standard normal distribution function and $Q=1-\Phi$. Tests, their type I and type II errors, the trade-off function $T(P,Q)$ of two distributions and their total variation $\mathrm{TV}$ are as in \cref{app:facts}. For $\mu,\eta\ge0$ and $p\in[0,1]$ let
\[
F_\mu(p)=\Phi\bigl(\Phi^{-1}(p)+\mu\bigr),\qquad \theta_\eta(p)=\min\{1,p+\eta\},\qquad C_{\mu,\eta}=\theta_\eta\circ F_\mu\circ\theta_\eta,
\]
with $F_\mu(0)=0$ and $F_\mu(1)=1$. By \cref{fact:dp}, $F_\mu=1-G_\mu$ for the Gaussian trade-off function $G_\mu(\alpha)=\Phi(\Phi^{-1}(1-\alpha)-\mu)$. Two distributions, or the outputs of a mechanism on two inputs, are \emph{$\mu$-GDP} when the trade-off functions between them are at least $G_\mu$ in both directions, that is, $T(P_0,P_1)\ge G_\mu$ and $T(P_1,P_0)\ge G_\mu$ for the two distributions $P_0$ and $P_1$. For two such distributions, an event of probability $p$ under one has probability at most $F_\mu(p)$ under the other (\cref{lem:c-event} below). The map $\theta_\eta$ bounds the probability of an event under a total variation of at most $\eta$. In \emph{probit} coordinates, $\Phi^{-1}$ of a probability, $F_\mu$ is a translation by $\mu$, so $F_\mu\circ F_{\mu'}=F_{\mu+\mu'}$. For a map $C$ we write $C^{\circ r}$ for its $r$-fold composition $C\circ\cdots\circ C$, with $C^{\circ0}$ the identity. The map $F_\mu$ is continuous and increasing with $F_\mu(p)\ge p$, and concave since its derivative $\exp(-\mu\Phi^{-1}(p)-\mu^2/2)$ decreases in $p$. As a nondecreasing concave map of concave maps, $C_{\mu,\eta}$ is continuous, nondecreasing and concave with $p\le C_{\mu,\eta}(p)\le1$.

The function $f_{\mu,\eta}=1-C_{\mu,\eta}$, that is $f_{\mu,\eta}(\alpha)=\max\{0,G_\mu(\min\{1,\alpha+\eta\})-\eta\}$, is the trade-off function of $(\mu,\eta)$-CAI, defined below. The map $C_{\mu,\eta}$ chains three comparisons, a total variation of at most $\eta$, Gaussian DP and again a total variation of at most $\eta$, as in the proof of \cref{thm:c-general} and in \cref{fig:c-release} (b).

The next lemma shows that a certificate map and a trade-off function state the same guarantee.

\begin{lemma}[Event bounds and trade-off functions]
\label[lemma]{lem:c-event}
Let $P_0,P_1$ be distributions on one space and $C\colon[0,1]\to[0,1]$ concave and nondecreasing. Then $P_1(E)\le C(P_0(E))$ for every event $E$ if and only if $T(P_0,P_1)\ge1-C$. If $C$ is also continuous with $C(p)\ge p$, then $1-C$ is a trade-off function.
\end{lemma}
\begin{proof}
If $T(P_0,P_1)\ge1-C$, the test that decides for $P_1$ exactly on $E$ has type I error $P_0(E)$ and type II error $1-P_1(E)\ge1-C(P_0(E))$. Conversely, \cref{fact:mixture} gives $\mathbb E_{P_1}\varphi\le C(\mathbb E_{P_0}\varphi)$ for every test $\varphi$, so a type I error of at most $\alpha$ forces a type II error of at least $1-C(\alpha)$, as $C$ is nondecreasing. Under the last assumptions $1-C$ is convex, continuous, nonincreasing and at most $1-\alpha$, a trade-off function by \cref{fact:tradeoff}.
\end{proof}

\textbf{Runs and hypotheses.} A team $Z$ has $n$ agents, indexed by $[n]=\{1,\dots,n\}$, and lists their \emph{records}, each a policy, a private context and a seed. A \emph{run} is one execution of a protocol by a team, from its first round to its decision. An agent \emph{misbehaves} when its record is replaced by an arbitrary one, whatever the cause. The \emph{WB run} of a team keeps every record of the team, so every agent is well-behaving, and an \emph{MB run} replaces some of its records jointly by arbitrary ones, so its misbehaving agents may share a seed, a context or one prompt injection and collude. A run has at most $T$ \emph{rounds}, a number fixed in public. In round $t$ a trusted \emph{moderator}, which no agent controls, computes and posts the \emph{release} $R_t$, and the billboard $B_t=(R_1,\dots,R_t)$ lists the releases so far, with $B_0=\emptyset$. \emph{Claims} are elements of the countable set $\mathcal K$ of finite strings, and the decision is $y=g(B_T)$ for a public rule $g$. In statements that hold ``on every billboard'', a \emph{billboard} is any finite sequence of possible releases, whether or not a real run produces it. These sequences include those that only the ideal processes of \cref{app:c-cert} produce, and a bound holds \emph{on every billboard} when it holds for all of them.

Each result compares two runs, and we read the comparison as a test between two \emph{hypotheses} about which run produced a view, defined below. Under $H_0$ it is the first run, for example the WB run of a team $Z$, and under $H_1$ the second, for example an MB run or the run of the neighboring team $Z'$ of the main text. We index the hypotheses by $a\in\{0,1\}$ and write $\Pr_a$, $B^a_t$ and so on for the run under $H_a$. Both runs share the \emph{auxiliary randomness} $\omega$, the randomness of the moderator's choices, of the environment and of any rule that chooses which agents misbehave, together with any seeds that a result averages over. It has the same distribution under both hypotheses and is independent of the moderator's noise.

\textbf{Views and certificates.} The view $\View_{\mathcal A}$ of a set $\mathcal A$ of agents is everything they see and do, that is, everything they receive during the run, the decision $y$ and their actions, where an agent's actions are everything it does outside the protocol. In a moderated protocol the agents receive only the billboard, so the view consists of $B_T$, $y$ and the actions of the agents of $\mathcal A$. A result covers an agent's actions only when, for every value of $\omega$, they are the same function of the billboard under both hypotheses, as when the agent's record is the same in both. The view is then $\Gamma(B_T)$ for one map $\Gamma$, possibly randomized and dependent on $\omega$.

The runs under $H_0$ and $H_1$ have the \emph{certificate} $C_{\mu,\eta}$ for a view when the \emph{event bounds} $\Pr_1[E]\le C_{\mu,\eta}(\Pr_0[E])$ and $\Pr_0[E]\le C_{\mu,\eta}(\Pr_1[E])$ hold for every event $E$ over it.

\textbf{CAI.} Two teams are \emph{neighbors}, $Z\simeq^{\pol}_iZ'$, when they differ only in agent $i$'s record. A protocol is \emph{$f$-CAI against $k$ agents} when, for every set $K$ of at most $k$ agents and all teams that differ only in the records of $K$, the trade-off functions between the views of the agents outside $K$ are at least $f$ in both directions, that is, $T(P_0,P_1)\ge f$ and $T(P_1,P_0)\ge f$ for the distributions $P_0$ and $P_1$ of the two views. The protocol is \emph{agent-level} $f$-CAI when this holds for $k=1$. The protocol is $G_\mu$-CAI, or \emph{Gaussian CAI}, when $f=G_\mu$. The protocol is \emph{$(\mu,\eta)$-CAI} when $f=f_{\mu,\eta}$, that is, by \cref{lem:c-event}, when all these pairs of teams have the certificate $C_{\mu,\eta}$ for $\View_{[n]\setminus K}$. The protocol is \emph{$f^{\mathrm{DP}}_{\varepsilon,\delta}$-CAI} when $f$ is the function $f^{\mathrm{DP}}_{\varepsilon,\delta}$ of \cref{fact:dp}.

\subsection{Proof of the end-to-end certificate, its $(\varepsilon,\delta)$ form and the certified probability of a correct answer}
\label{app:c-cert}

This subsection proves \cref{thm:cert}. \Cref{thm:c-general} compares any two runs through an ideal process of noisy vectors and bounds by $\eta$ the probability that the ideal and the real billboards differ. The proof of \cref{thm:cert} checks its assumptions for the CAI billboard (\cref{def:dpb}) from the charges, with \cref{fact:gauss} for one Gaussian noisy vector of any covariance. The subsection ends with three consequences of every such certificate.

\textbf{Proof idea.} The proof compares each run with an ideal billboard that also noises, and may post, the claims that only the other run proposes. Given $\omega$ and the billboard so far, the noisy counts of round $t$ in the two ideal runs are Gaussian with the same covariance and means $\Delta_t$ apart, where $\Delta_t$ is the difference of the counts of the two runs, so they are as hard to tell apart as $\mathcal N(0,1)$ and $\mathcal N(\sqrt{\rho_t},1)$, with $\rho_t$ the first charge. Fully adaptive composition of Gaussian DP~\citep{DBLP:journals/corr/abs-2210-17520}, which lets each round's parameter depend on the billboard so far, joins the rounds into $\mu$. The real billboard differs from the ideal one only when noise lifts a claim that one run alone proposes over the threshold. Such a lift has probability at most the second charge $e_t$ in round $t$, and these charges sum to at most $\eta$. The bound $e_t$ needs the noise of such a claim to be independent of the noise of earlier releases and of the other such claims. The definition therefore lets only a noisy vote correlate its noise, a vote whose list is public in both runs and which ends its sum.

\begin{figure}[t]
\centering
\tikzset{external/export next=false}%
\begin{tikzpicture}[
    font=\scriptsize, line cap=round, line join=round,
    >={Latex[length=1.3mm,width=1mm]},
    agent/.style={circle, draw=black!75, fill=blue!8, line width=0.45pt, minimum size=4.2mm, inner sep=0pt},
    bad/.style={circle, draw=red!70!black, fill=red!12, line width=0.8pt, minimum size=4.2mm, inner sep=0pt},
    chip/.style={draw=black!45, fill=white, rounded corners=1.2pt, line width=0.4pt, inner sep=1.4pt,
                 minimum height=3.6mm, minimum width=5mm},
    badchip/.style={chip, draw=red!70!black, fill=red!12},
    panel/.style={draw=black!22, rounded corners=4pt, line width=0.6pt},
    ptitle/.style={font=\small\bfseries, inner sep=0pt, anchor=west},
    note/.style={text=black!65, inner sep=0pt},
    box/.style={draw=black!35, fill=black!3, rounded corners=2pt, line width=0.5pt, inner sep=3pt, align=left,
                text width=5.0cm, anchor=north west},
    cstep/.style={draw=black!35, fill=white, rounded corners=2pt, line width=0.5pt, inner sep=3pt, align=center,
                 text width=3.0cm},
    istep/.style={cstep, fill=green!6},
]
\draw[panel] (0,0) rectangle (16.8,-5.15);
\node[ptitle] at (0.25,-0.3) {(a) One plain thresholded release at a billboard $b$, with $m=1$};

\node[note] at (1.24,-0.75) {agents};
\node[note] at (2.75,-0.75) {$H_0$};
\node[note] at (3.55,-0.75) {$H_1$};
\foreach \x in {0.4, 0.82, 1.24, 1.66, 2.08} { \node[agent] at (\x,-1.15) {}; }
\node[chip] at (2.75,-1.15) {$u_1$};
\node[chip] at (3.55,-1.15) {$u_1$};
\foreach \x in {0.4, 0.82} { \node[agent] at (\x,-1.7) {}; }
\node[chip] at (2.75,-1.7) {$u_2$};
\node[chip] at (3.55,-1.7) {$u_2$};
\node[bad] at (0.4,-2.25) {$i$};
\node[chip] at (2.75,-2.25) {$u_1$};
\node[badchip] at (3.55,-2.25) {$u_3$};
\node[note, text=red!70!black, anchor=west] at (0.25,-2.72) {$i$'s contribution is changed};
\node[note, anchor=north west, text width=3.7cm, align=left] at (0.25,-3.0) {%
  Every other contribution has the same claim set under both hypotheses, so the changed contributions have total weight $W_t=1$ and number $N_t=1$.};

\foreach \ox/\w/\cA/\cB/\cC/\D in {4.6/0/6/2/0/{\{u_1,u_2\}}, 8.0/1/5/2/1/{\{u_1,u_2,u_3\}}} {
  \node[note] at (\ox+1.1,-0.75) {counts $h^{\w}_t(u)$};
  \draw[black!55, line width=0.5pt] (\ox-0.2,-3.0) -- (\ox+2.4,-3.0);
  \fill[blue!50] (\ox+0.15,-3.0) rectangle ++(0.5,0.27*\cA);
  \fill[blue!50] (\ox+0.95,-3.0) rectangle ++(0.5,0.27*\cB);
  \fill[red!60]  (\ox+1.75,-3.0) rectangle ++(0.5,0.27*\cC);
  \draw[dashed, thick] (\ox-0.2,-1.8) -- (\ox+2.4,-1.8);
  \node[anchor=west, inner sep=1pt] at (\ox+2.4,-1.8) {$\tau_t$};
  \node at (\ox+0.4,-3.2) {$u_1$};
  \node at (\ox+1.2,-3.2) {$u_2$};
  \node at (\ox+2.0,-3.2) {$u_3$};
  \node at (\ox+1.1,-3.7) {$D^{\w}_t=\D$};
}
\node[note, font=\tiny] at (6.6,-2.85) {$0$};
\draw[red!70!black, dashed, line width=0.5pt] (8.15,-1.65) rectangle (8.65,-1.38);

\node[box] (real) at (11.4,-0.6) {\textbf{Real release} under $H_a$. It posts the claims of $D^a_t$ whose noisy
  count reaches $\tau_t$.};
\node[box, fill=green!6] (ideal) at ($(real.south west)-(0,0.15)$) {\textbf{Ideal release} under $H_a$. It posts the claims
  of $U_t=D^0_t\cup D^1_t=\{u_1,u_2,u_3\}$, a set that is the same under both hypotheses, whose noisy count reaches $\tau_t$.};
\node[note, anchor=north west, text width=5.1cm, align=left] at ($(ideal.south west)-(0,0.15)$) {%
  The means of the ideal noisy vectors differ by $\Delta_t=\mathbf 1_{u_3}-\mathbf 1_{u_1}$, so their trade-off function
  is $G_{\nu_t}$ with $\nu_t=\sqrt2/\sigma_t$ (Step 2 of the proof of \cref{thm:cert}). Under $H_0$ the real release differs from the
  ideal one only if the noise of $u_3$ alone reaches $\tau_t$, with probability $Q(z_t)$.};

\begin{scope}[yshift=-0.6cm]
\draw[panel] (0,-4.75) rectangle (16.8,-7.0);
\node[ptitle] at (0.25,-5.05) {(b) The chain of comparisons for an event $E$ over the view (\cref{thm:c-general})};
\node[cstep]  (v0) at (1.85,-5.9)  {real, under $H_0$\\[1pt] $\Pr[V^0\in E]=p$};
\node[istep] (w0) at (6.2,-5.9)   {ideal, under $H_0$\\[1pt] $\Pr[\hat V^0\in E]\le\theta_\eta(p)$};
\node[istep] (w1) at (10.55,-5.9) {ideal, under $H_1$\\[1pt] $\Pr[\hat V^1\in E]\le F_\mu(\theta_\eta(p))$};
\node[cstep]  (v1) at (14.9,-5.9)  {real, under $H_1$\\[1pt] $\Pr[V^1\in E]\le C_{\mu,\eta}(p)$};
\draw[->, thick] (v0) -- node[above, font=\scriptsize] {$\theta_\eta$} node[below, font=\tiny, text=black!65] {(iii)} (w0);
\draw[->, thick] (w0) -- node[above, font=\scriptsize] {$F_\mu$} node[below, font=\tiny, text=black!65] {(i)} (w1);
\draw[->, thick] (w1) -- node[above, font=\scriptsize] {$\theta_\eta$} node[below, font=\tiny, text=black!65] {(iii)} (v1);
\node[note, anchor=south, text width=15cm, align=center] at (8.4,-6.95) {%
  $C_{\mu,\eta}=\theta_\eta\circ F_\mu\circ\theta_\eta$. Each $\theta_\eta$ uses $\Pr[B^a\ne\hat B^a]\le\eta$, and $F_\mu$
  uses Gaussian DP of the noisy vectors.};
\end{scope}
\end{tikzpicture}
\caption{One plain thresholded release under both hypotheses and the comparisons behind \cref{thm:c-general} and \cref{thm:cert}, with $\mathbf 1_u$ the indicator vector of claim $u$. (a) Every agent other than $i$ has the same claim set under both hypotheses, and agent $i$, which misbehaves under $H_1$, proposes $u_1$ under $H_0$ and $u_3$ under $H_1$. Bars show the counts before noise, the red dashed outline marks the unit of count that agent $i$ moves from $u_1$ to $u_3$, and the horizontal dashed line shows the threshold. The claim $u_3$ lies in $U_t=D^0_t\cup D^1_t$, the claims with positive count under either hypothesis, but not in $D^0_t$, so it is the only claim that can make the real and the ideal release under $H_0$ differ. (b) Each arrow bounds the probability of $E$ at its head by a map of the probability at its tail, and the three maps compose to $C_{\mu,\eta}$.}
\label{fig:c-release}
\end{figure}
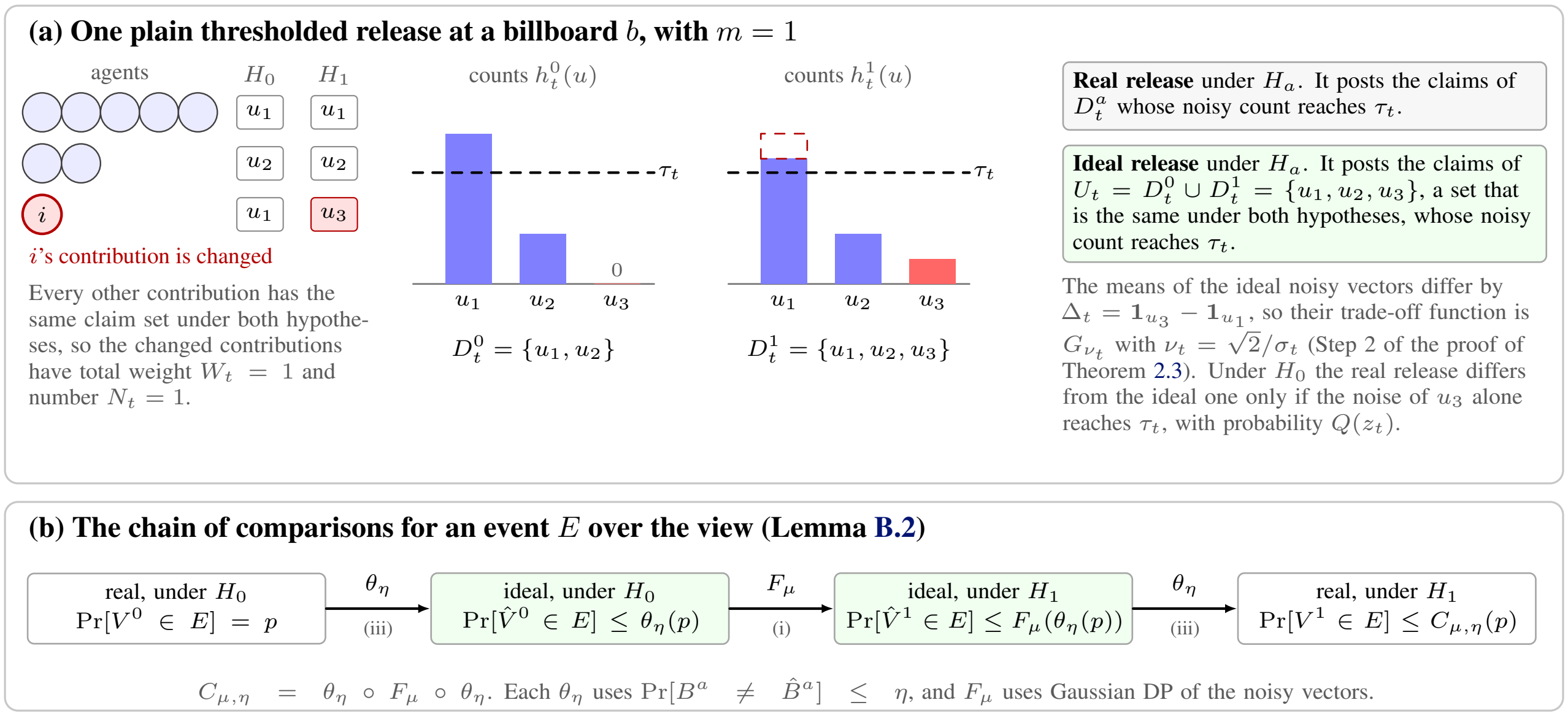

Each real run thus leaves its ideal run with probability at most $\eta$, so the certificate map $C_{\mu,\eta}=\theta_\eta\circ F_\mu\circ\theta_\eta$ of \cref{app:c-setting} adds $\eta$ to the probability in the WB run through $\theta_\eta(p)=\min\{1,p+\eta\}$, applies the Gaussian bound $F_\mu$ and adds $\eta$ again through $\theta_\eta$ (\cref{fig:c-release} (b)). The simpler bound $\Pr_1[E]\le F_\mu(\Pr_0[E])+\eta$, which adds $\eta$ only once, does not hold in general. In the running example of \cref{sec:certificate} one misbehaving agent that proposes, in both rounds, a claim that no agent proposes in the WB run attains the bound of \cref{cor:injection}, since the claim's count is one in each round (\cref{prop:cost}), and this bound is at most $\csname nr@running.injection.mant\endcsname{}\times10^{\csname nr@running.injection.exp\endcsname{}}$. This probability is about ten times $F_1(0)+\eta=\eta=\csname nr@running.eta.mant\endcsname{}\times10^{\csname nr@running.eta.exp\endcsname{}}$ and below the bound $C_{1,\eta}(0)\le\csname nr@running.zero.certificate.mant\endcsname{}\times10^{\csname nr@running.zero.certificate.exp\endcsname{}}$ of \cref{thm:cert}, so $\eta$ is not a probability that the certificate fails.

\begin{lemma}[General certificate]
\label[lemma]{thm:c-general}
Fix two hypotheses $H_0,H_1$ and $\mu,\eta\ge0$. Recall that the auxiliary randomness $\omega$ of \cref{app:c-setting} has the same distribution under $H_0$ and $H_1$ and is independent of the moderator's noise. If the following four conditions hold for every value of $\omega$ and for $a=0$ and $a=1$, then the runs under $H_0$ and $H_1$ have the certificate $C_{\mu,\eta}$ for their views.
\begin{enumerate}
\item[(i)] \emph{Noisy vectors.} Under $H_a$ an \emph{ideal process} draws random vectors $Y^a_1,\dots,Y^a_T$ in this order, each with values in a standard Borel space. Given the values $x_{<t}=(x_1,\dots,x_{t-1})$ of the vectors of the earlier rounds, the vector $Y^a_t$ of round $t$ has the distribution $P^a_t(\cdot\mid x_{<t})$. There are functions $\nu_t\ge0$ of $x_{<t}$, the same under both hypotheses, such that for every $t$ and every $x_{<t}$ the trade-off function between $P^0_t(\cdot\mid x_{<t})$ and $P^1_t(\cdot\mid x_{<t})$ is at least $G_{\nu_t(x_{<t})}$ in both directions, and
\[
\textstyle\sum_{t=1}^T\nu_t(x_{<t})^2\le\mu^2\qquad\text{for every sequence }x=(x_1,\dots,x_T).
\]
The square $\nu_t^2$ is round $t$'s share of $\mu^2$.
\item[(ii)] \emph{Ideal billboard.} There is one map $\Psi$ such that the \emph{ideal billboard} under $H_a$ is $\hat B^a=\Psi(Y^a_1,\dots,Y^a_T)$. The map $\Psi$ may depend on what both runs do, for instance on the claims that either run proposes, but not on which hypothesis holds.
\item[(iii)] \emph{Real billboard.} The real billboard $B^a$ of the run under $H_a$ and the ideal billboard $\hat B^a$ are defined together, on one probability space, so that
\[
\Pr[B^a\ne\hat B^a]\le\eta,
\]
where the probability is given $\omega$, over the remaining randomness of the two processes, which in \cref{thm:cert} is the moderator's noise.
\item[(iv)] \emph{View.} The view under $H_a$ is $\Gamma(B^a)$ for one map $\Gamma$, possibly randomized and dependent on $\omega$, that is the same under both hypotheses (\cref{app:c-setting}). For example, in a moderated protocol the view $\View_{[n]\setminus K}$ has this form when the two teams differ only in the records of a fixed set $K$.
\end{enumerate}
The certificate means that every event $E$ over the view satisfies
\[
\Pr_1[E]\le C_{\mu,\eta}(\Pr_0[E])\qquad\text{and}\qquad\Pr_0[E]\le C_{\mu,\eta}(\Pr_1[E]),
\]
with probabilities over $\omega$, the remaining randomness of the runs and that of $\Gamma$. Equivalently, the trade-off function between the two views is at least $f_{\mu,\eta}$ in both directions.
\end{lemma}
\begin{proof}
Fix a value of $\omega$. Until the last paragraph, every probability is given this value.

\emph{Ideal views.} Consider the mechanism on the two-point domain $\{0,1\}$ of neighboring inputs whose input bit $a$ selects the hypothesis, whose output in round $t$ is $Y^a_t$ and whose parameter $\nu_t$ depends on the earlier outputs. By (i) and \cref{fact:fullyadaptive}, the sequences $(Y^0_1,\dots,Y^0_T)$ and $(Y^1_1,\dots,Y^1_T)$ have trade-off function at least $G_\mu$ in both directions. The ideal views $\hat V^a=\Gamma(\Psi(Y^a))$ apply one randomized map to both sequences, so they keep this bound (\cref{fact:post}).

\emph{Real views.} The real view $V^a=\Gamma(B^a)$ and $\hat V^a$ apply one map to $B^a$ and $\hat B^a$, so $\mathrm{TV}(V^a,\hat V^a)\le\mathrm{TV}(B^a,\hat B^a)\le\Pr[B^a\ne\hat B^a]\le\eta$ by (iii) (\cref{fact:post,fact:coupling}). Hence $\Pr[V^a\in E]\le\theta_\eta(\Pr[\hat V^a\in E])$ and $\Pr[\hat V^a\in E]\le\theta_\eta(\Pr[V^a\in E])$ for every event $E$ and $a\in\{0,1\}$, since a probability is at most one. For an event $E$, the bound on the ideal views and \cref{fact:dp} give $\Pr[\hat V^1\in E]\le F_\mu(\Pr[\hat V^0\in E])$. As $\theta_\eta$ and $F_\mu$ are nondecreasing,
\[
\Pr[V^1\in E]\le\theta_\eta\bigl(\Pr[\hat V^1\in E]\bigr)\le\theta_\eta\bigl(F_\mu(\Pr[\hat V^0\in E])\bigr)\le\theta_\eta\bigl(F_\mu\bigl(\theta_\eta(\Pr[V^0\in E])\bigr)\bigr)=C_{\mu,\eta}\bigl(\Pr[V^0\in E]\bigr).
\]
The first step is the first of these bounds at $a=1$, and the third step is the second at $a=0$. The assumptions are symmetric in $H_0$ and $H_1$, so the same bound holds with $H_0$ and $H_1$ exchanged.

\emph{Averaging.} The distribution of $\omega$ is the same under both hypotheses and $C_{\mu,\eta}$ is concave, so the event bounds hold unconditionally by \cref{fact:mixture}, and \cref{lem:c-event} gives the trade-off bounds.
\end{proof}

\begin{figure}[t]
\centering
\tikzset{external/export next=false}
\begin{tikzpicture}[scale=1.25, transform shape, font=\scriptsize, line cap=round, line join=round,
    >={Latex[length=1.3mm,width=1mm]},
    agent/.style={circle, draw=black!75, fill=blue!8, line width=0.45pt, minimum size=4.2mm, inner sep=0pt},
    bad/.style={circle, draw=red!70!black, fill=red!12, line width=0.8pt, minimum size=4.2mm, inner sep=0pt},
    panel/.style={draw=black!22, rounded corners=3pt, line width=0.6pt},
    ptitle/.style={font=\scriptsize\bfseries, inner sep=0pt, anchor=north},
    txt/.style={text=black!80, inner sep=0pt, anchor=north west, align=left},
    board/.style={draw=black!55, fill=green!6, rounded corners=2.5pt, line width=0.5pt},
    flow/.style={->, black!55, line width=0.7pt},
    charge/.style={draw=orange!70!black, fill=orange!8, rounded corners=1.5pt, line width=0.5pt, inner sep=1.6pt,
                   align=left, text=orange!35!black},
]
\colorlet{cBad}{red!70!black}
\colorlet{cHon}{blue!55!black}

\node[board, minimum width=8.2cm, minimum height=5.5mm] (bb) at (4.1,0) {};
\node at (4.1,0) {\textbf{Billboard} $B_{t-1}=(R_1,\dots,R_{t-1})$, read by every agent and the moderator};

\draw[panel] (0,-0.5) rectangle (3.0,-2.55);
\node[ptitle] at (1.5,-0.6) {Agents};
\foreach \i/\x in {1/0.35,2/0.85,3/1.35,4/1.85} { \node[agent] at (\x,-1.1) {$\i$}; }
\node[bad] at (2.5,-1.1) {$5$};
\node[txt, text width=2.8cm] at (0.1,-1.42)
  {Contributions come from the records and $B_{t-1}$. Agent~$5$ misbehaves and adapts.};

\draw[panel, draw=black!40, fill=black!2] (3.2,-0.5) rectangle (8.2,-2.55);
\node[ptitle] at (5.7,-0.6) {Moderator stops, or chooses from $B_{t-1}$ and $\omega$};
\node[txt, text width=4.85cm] at (3.3,-0.95) {%
  (i) contributions $S_t$ and weights $w_\ell\in[0,1]$\\[1pt]
  (ii) a new sum, or add to the current one\\[1pt]
  (iii) a thresholded release with noise $\sigma_t$ and\\
  \phantom{(iii) }boundary $z_t$, or a noisy vote over a\\
  \phantom{(iii) }public list $L_t$ with covariance $\Sigma_t$};

\draw[flow] (1.5,-0.28) -- (1.5,-0.5);
\draw[flow] (5.7,-0.28) -- (5.7,-0.5);

\draw[panel] (0,-2.75) rectangle (8.2,-3.75);
\node[txt, text width=5.2cm] at (0.1,-2.85) {%
  \textbf{Counts.} The normalizer $\kappa$ maps each contribution to at most $m$ claims, and claim $u$ gets the weighted count $h_t(u)=\sum_{\ell\in S_t:\,u\in A_\ell}w_\ell$.};
\begin{scope}[shift={(5.75,-3.62)}]
  \draw[black!60, line width=0.5pt] (-0.1,0) -- (2.3,0);
  \fill[blue!45] (0.0,0) rectangle ++(0.4,0.62);
  \fill[blue!25] (0.6,0) rectangle ++(0.4,0.22);
  \fill[red!55]  (1.2,0) rectangle ++(0.4,0.22);
  \fill[blue!35] (1.8,0) rectangle ++(0.4,0.42);
\end{scope}
\draw[flow] (1.5,-2.55) -- (1.5,-2.75);
\draw[flow] (5.7,-2.55) -- (5.7,-2.75);

\draw[panel] (0,-3.95) rectangle (4.0,-7.15);
\node[ptitle] at (2.0,-4.05) {Thresholded release};
\node[txt, text width=3.8cm] at (0.1,-4.4) {%
  Adds independent $\mathcal N(0,\sigma_t^2)$ noise to every count, adds the noisy counts of the earlier rounds of the sum, and posts the proposed claims whose running sum $\bar Y_t(u)$ reaches $z_t\sqrt{v_t}$, with $v_t=\sum_s\sigma_s^2$ over the sum.};
\begin{scope}[shift={(0.55,-7.0)}]
  \draw[black!60, line width=0.5pt] (-0.1,0) -- (2.9,0);
  \fill[blue!45] (0.0,0) rectangle ++(0.4,0.62);
  \fill[blue!25] (0.7,0) rectangle ++(0.4,0.22);
  \fill[red!55]  (1.4,0) rectangle ++(0.4,0.22);
  \foreach \x/\h in {0.2/0.68, 0.9/0.15, 1.6/0.31} { \fill[black] (\x,\h) circle (0.035); }
  \draw[black, dashed, line width=0.6pt] (-0.1,0.46) -- (2.9,0.46);
  \node[anchor=west, inner sep=1pt] at (1.95,0.6) {$z_t\sqrt{v_t}$};
\end{scope}

\draw[panel] (4.2,-3.95) rectangle (8.2,-7.15);
\node[ptitle] at (6.2,-4.05) {Noisy vote over a public list};
\node[txt, text width=3.8cm] at (4.3,-4.4) {%
  Adds noise $\mathcal N(0,\Sigma_t)$ on the list $L_t$, correlated across its claims if $\Sigma_t$ is not diagonal, and releases the running sum of every claim of $L_t$. The list is public, so a vote needs no slack.};
\begin{scope}[shift={(6.2,-6.5)}]
  \draw[black!30, line width=0.4pt, ->] (-0.7,0) -- (0.7,0);
  \draw[black!30, line width=0.4pt, ->] (0,-0.4) -- (0,0.4);
  \draw[cHon, line width=0.6pt, rotate=-35] (0,0) ellipse (0.55 and 0.22);
  \node[anchor=west, inner sep=1pt, text=black!60] at (0.75,-0.25) {$\Sigma_t$};
\end{scope}
\draw[flow] (2.0,-3.75) -- (2.0,-3.95);
\draw[flow] (6.2,-3.75) -- (6.2,-3.95);

\node[board, minimum width=8.2cm, minimum height=5.5mm] (bt) at (4.1,-7.6) {};
\node at (4.1,-7.6) {Release $R_t$ (the choices and the released sums), $B_t=(B_{t-1},R_t)$};
\draw[flow] (2.0,-7.15) -- (2.0,-7.33);
\draw[flow] (6.2,-7.15) -- (6.2,-7.33);
\draw[flow, rounded corners=3pt] (8.2,-7.6) -- (8.4,-7.6) -- (8.4,0) -- (8.2,0);

\node[charge, anchor=north west, text width=3.85cm] at (0,-7.95) {%
  \textbf{Charge $\rho_t$.} The squared distance between the counts of the two runs in units of the noise.};
\node[charge, anchor=north west, text width=3.85cm] at (4.2,-7.95) {%
  \textbf{Charge $e_t$.} A bound on the probability that noise alone posts a claim that only one run proposes, zero in a vote.};
\end{tikzpicture}
\caption{One round of the CAI billboard (\cref{def:dpb}). The moderator makes its choices from the billboard so far and its auxiliary randomness, and the agents, a misbehaving one included, submit contributions after reading the same billboard. A thresholded release adds independent noise and posts only proposed claims whose running sum reaches $z_t\sqrt{v_t}$, where $z_t$ is the boundary and $v_t$ is the sum of the squared noise scales of the current sum. A noisy vote adds noise that may be correlated across a public list and releases the running sum of every claim on the list. The two charges of the round enter the certificate (\cref{thm:cert}).}
\label{fig:billboard}
\end{figure}
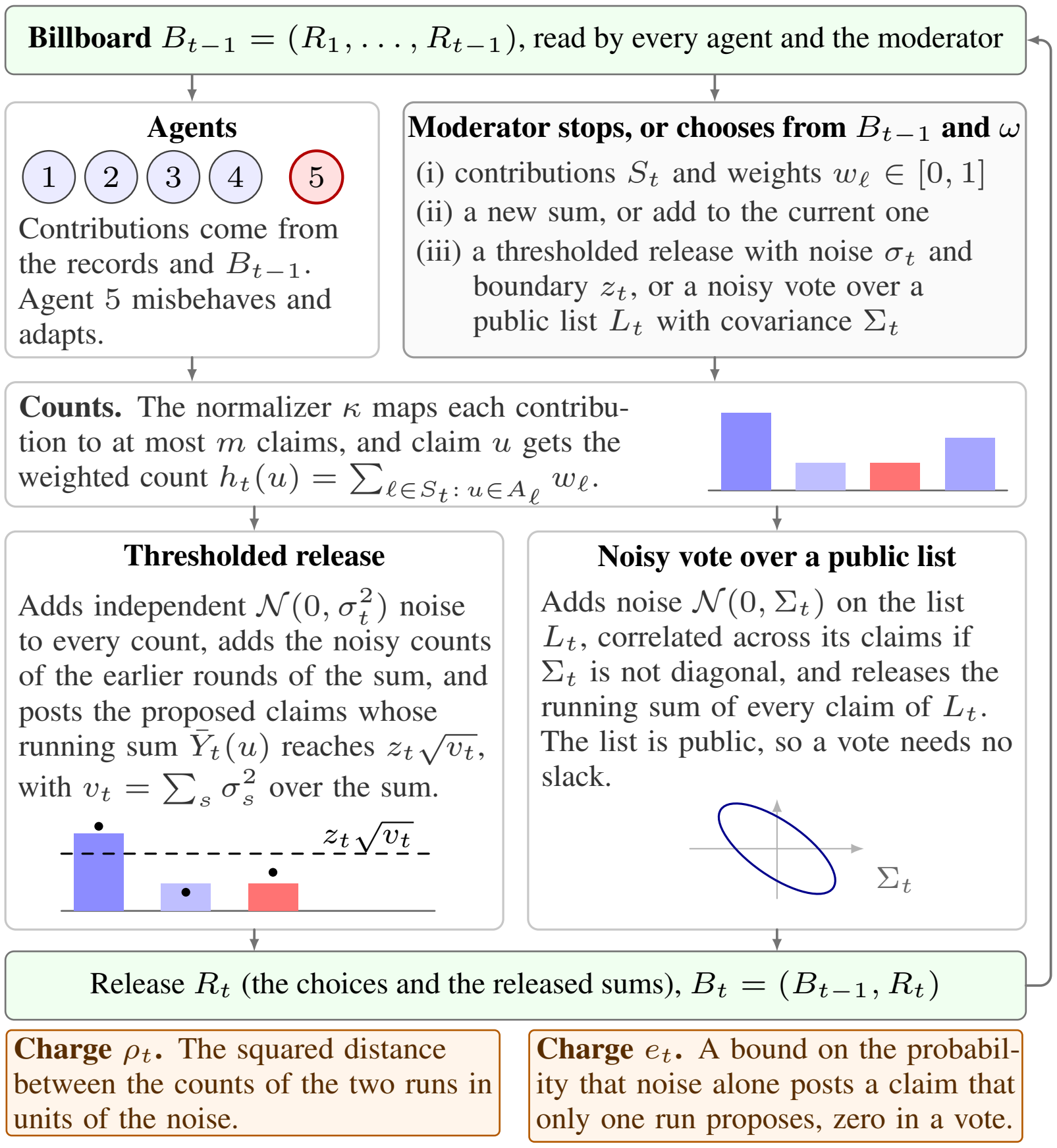

The main text describes the basic billboard (\cref{def:qb}). \Cref{thm:cert} (a) certifies its general form, in which the moderator chooses each round from the billboard so far, may weight contributions and may add noisy counts over several rounds.

\begin{definition}[CAI billboard]
\label[definition]{def:dpb}
\label[definition]{def:c-billboard}
The \emph{CAI billboard} runs at most $T$ rounds, a number fixed in public, with at most $m$ claims per contribution. Before round $t$ the moderator reads the billboard $B_{t-1}$ and its \emph{auxiliary randomness} $\omega$ and either stops, after which every release is empty, or chooses the following.
\begin{enumerate}
\item[(i)] \emph{Contributions.} A finite set $S_t$ of contributions, each from one agent and with a \emph{weight} $w_\ell\in[0,1]$. The normalizer maps contribution $\ell$ to its \emph{claim set} $A_\ell$ of at most $m$ claims, and claim $u$ has the \emph{count} $h_t(u)=\sum_{\ell\in S_t:\,u\in A_\ell}w_\ell$. The agents of the contributions that propose $u$ are its \emph{supporters}.
\item[(ii)] \emph{Sum.} To start a new \emph{sum} of noisy counts in round $t$ or to add the counts of round $t$ to the current one. Round 1 and every round after a noisy vote start a new sum.
\item[(iii)] \emph{Release.} A \emph{thresholded} release with noise scale $\sigma_t>0$ and boundary $z_t$, which sets the threshold $z_t\sqrt{v_t}$ of the posting rule below, or a \emph{noisy vote} over a public finite nonempty list $L_t$ of claims with a positive definite noise covariance $\Sigma_t$ on $L_t$.
\end{enumerate}
The moderator adds fresh noise to the counts of round $t$, independent $\mathcal N(0,\sigma_t^2)$ on every claim in a thresholded release and $\mathcal N(0,\Sigma_t)$ on $L_t$ in a noisy vote. The \emph{running sum} $\bar Y_t(u)$ of claim $u$ adds its noisy counts over the rounds of the current sum. The release $R_t$ records the choices and the pairs $(u,\bar Y_t(u))$ for every $u\in L_t$ when round $t$ is a noisy vote and for the \emph{posted} claims when it is thresholded. A claim is posted when a contribution of positive weight in the current sum proposes it and its running sum reaches $z_t\sqrt{v_t}$, where $v_t$ is the sum of $\sigma_s^2$ over the rounds $s$ of the current sum.
\end{definition}

\textbf{Runs of the CAI billboard.} \Cref{fig:billboard} shows one round of the CAI billboard of \cref{def:dpb}, with the moderator's choices from the billboard so far, the two kinds of release and where the two charges arise. A \emph{contribution} is what one agent submits to the moderator in a round. The moderator accepts at most one contribution per agent per round, and only from that agent. Each contribution has a public index $\ell$ that names its agent and round, and the moderator's choices refer to contributions only by their indices. The public deterministic normalizer $\kappa$ maps each contribution separately to its claim set. \Cref{thm:cert} (a) also holds when the normalizer reads the billboard so far besides the contribution. The moderator's choices for round $t$ in \cref{def:dpb} are functions of $B_{t-1}$ and $\omega$, the same under both hypotheses. At a billboard $b$ of length $t-1$, the run under $H_a$ gives each contribution $\ell\in S_t$ the claim set $A^a_\ell(b)\subseteq\mathcal K$, the output of $\kappa$ for that contribution, with at most $m$ claims (\cref{def:dpb} (i)). Through the contribution, the claim set may depend on $\omega$. The count of claim $u$ in round $t$ under $H_a$ is
\[
\textstyle h^a_t(b)(u)=\sum_{\ell\in S_t:\,u\in A^a_\ell(b)}w_\ell,
\]
and we drop the index $a$ and the argument $b$ when one run is meant. For a round $s$ and a billboard $b$ of length at least $s-1$, the contributions, claim sets and counts of round $s$ at $b$ are those at the first $s-1$ releases of $b$. The two runs can be those of teams that differ in a fixed set of records or of sources, or a WB run and an MB run (\cref{app:c-adaptive,app:c-sources,app:c-spending}), and every run of these subsections is a run of the CAI billboard.

\textbf{Noise and posting.} The moderator draws its noise from a table $\zeta=(\zeta_s(u))_{1\le s\le T,\,u\in\mathcal K}$ of independent standard normal entries, independent of $\omega$. A thresholded release of round $t$ adds $\sigma_t\zeta_t(u)$ to the count of every claim $u$, and a noisy vote adds $\Sigma_t^{1/2}\zeta_t(L_t)$ to the counts on $L_t$, with $\zeta_t(L_t)=(\zeta_t(u))_{u\in L_t}$ and $\Sigma_t^{1/2}$ the symmetric square root. Let $s_0$ be the first round of the current sum. The running sum of a claim adds its noisy counts over the rounds of the current sum. In a thresholded round $t$, the running sum of claim $u$ and the sum of the squared noise scales are
\[
\textstyle\bar Y_t(u)=\sum_{s=s_0}^t\bigl(h_s(u)+\sigma_s\zeta_s(u)\bigr)\qquad\text{and}\qquad v_t=\sum_{s=s_0}^t\sigma_s^2.
\]
The \emph{cumulative support} $D_t$ is the set of claims with positive count in some round $s_0,\dots,t$, that is, the claims that a contribution of positive weight in the current sum proposes. A thresholded release posts exactly the claims $u\in D_t$ with
\[
\bar Y_t(u)\ge z_t\sqrt{v_t}.
\]
The proof of \cref{thm:cert} (a) allows any $\Sigma_t$. Everywhere else, unless stated otherwise, a noisy vote has $\Sigma_t=\sigma_t^2I$ for a scale $\sigma_t>0$, so that every release adds independent noise of standard deviation $\sigma_t$ to each claim that it reads.

\textbf{Plain releases.} A release is \emph{plain} when its round starts a new sum. Then $s_0=t$ and $v_t=\sigma_t^2$, the running sum $\bar Y_t(u)=h_t(u)+\sigma_t\zeta_t(u)$ is the \emph{noisy count} of $u$, and $D_t$ is the set of claims with positive count in round $t$. A thresholded plain release posts the claims of $D_t$ whose noisy count reaches the \emph{threshold} $\tau_t=z_t\sigma_t$. The probability that noise alone clears this threshold is
\[
\beta_t=Q(\tau_t/\sigma_t),
\]
and we set $\beta_t=0$ for a noisy vote, which has no threshold and releases every claim of its public list, write $\beta=Q(\tau/\sigma)$ when the parameters are common, and write $T_s$ for the number of thresholded rounds. Unless stated otherwise, each agent of $S_t$ submits one contribution of weight one in a round whose release is plain. We then identify each contribution with its agent, so that $S_t\subseteq[n]$ is the set of agents that contribute in round $t$. Every release of $\QB(\sigma,\tau,m)$ is plain, with $\sigma_t=\sigma$ and $\tau_t=\tau$, and its noisy count is the main text's $Y_u$. A noisy vote of $\QB$ has $\Sigma_t=\sigma^2I$. The decision of $\QB$ returns the claim of the last round with the largest noisy count, ties going to the lexicographically smallest claim, and abstains when a thresholded last round posts no claim.

\textbf{Charges.} The charges of \cref{sec:certificate} are defined for fixed $H_0$, $H_1$ and $\omega$ at every billboard $b$ of length $t-1$. A contribution $\ell$ of a round $s\le t$ is \emph{changed} when its two claim sets $A^0_\ell$ and $A^1_\ell$ at the first $s-1$ releases of $b$ differ. Let $\Delta_t(b)=h^1_t(b)-h^0_t(b)$ be the difference of the counts of round $t$, $W_t(b)$ the total weight of the changed contributions of round $t$, and $N_t(b)$ the number of changed contributions of positive weight in rounds $s_0$ to $t$. The two charges of round $t$ are
\[
\rho_t(b)=\Delta_t(b)^\top\Sigma_t^{-1}\Delta_t(b)\qquad\text{and}\qquad e_t(b)=1-\bigl(1-Q(z_t)\bigr)^{mN_t(b)},
\]
with $\Sigma_t=\sigma_t^2I$ in a thresholded release. In a noisy vote, $\Delta_t(b)$ is restricted to $L_t$ and $e_t(b)=0$, and both charges are zero after a stop. In a round whose release is plain, $N_t(b)$ is the number of changed contributions of round $t$ with positive weight. As in \cref{fig:billboard}, $\rho_t$ is the squared distance between the counts of the two runs in units of the noise, which sets how hard their noisy counts are to tell apart (\cref{fact:gauss}). In a thresholded round, for either run, at most $mN_t(b)$ claims have positive count in the current sum only in the other run. The real billboard of the run never posts them, and noise alone brings the running sum of each of them to at least $z_t\sqrt{v_t}$ with probability $Q(z_t)$, independently of the others given the run so far. So, given the real billboard so far, $e_t$ bounds the probability that the running sum of one of them reaches $z_t\sqrt{v_t}$, and the real and the ideal billboards can first differ in round $t$ only when this happens.
The charges are \emph{within} $(\mu,\eta)$ when $\sum_t\rho_t(B_{t-1})\le\mu^2$ and $\sum_te_t(B_{t-1})\le\eta$ for every value of $\omega$ on every billboard, the assumption of \cref{thm:cert} (a).

\textbf{Isolation.} The certificates of this appendix use \emph{isolation}. At every billboard and every value of $\omega$, a contribution whose agent has the same record under both hypotheses receives the same claim set under both. Isolation holds in every moderated run for three reasons. A contribution is a function of its agent's record, the billboard and $\omega$. At each billboard the normalizer $\kappa$ applies one deterministic map, the same under both hypotheses, to each contribution separately. A record reaches other agents only through the releases. Hence only the contributions of agents whose records differ can be changed.

Unless stated otherwise, $Z,Z'$ differ only in the records of a fixed set $K$ of agents, $k_t=|K\cap S_t|$ is the number of agents of $K$ that contribute in round $t$, and certificates are for $\View_{[n]\setminus K}$. \Cref{lem:c-event} turns a certificate for every set of at most $k$ agents into $(\mu,\eta)$-CAI. In a round whose release is plain, each agent of $K\cap S_t$ submits one contribution of weight one, so by isolation at most $k_t$ contributions of round $t$ are changed, and their number $N_t$ and total weight $W_t$ satisfy $N_t\le k_t$ and $W_t\le k_t$. Step 1 of the proof of \cref{thm:cert} below shows $\rho_t\le2mW_t^2/\sigma_t^2$, and a plain thresholded release has $Q(z_t)=\beta_t$, so
\begin{equation}
\rho_t\le2mk_t^2/\sigma_t^2\qquad\text{and}\qquad e_t\le1-(1-\beta_t)^{mk_t}\le mk_t\beta_t.
\label{eq:c-plain}
\end{equation}
When all releases are plain, the charges are therefore within $(\mu,\eta)$, and \cref{thm:cert} (a) gives the certificate $C_{\mu,\eta}$, if on every billboard
\begin{equation}
\textstyle\sum_t2mk_t^2/\sigma_t^2\le\mu^2\qquad\text{and}\qquad\sum_t\bigl[1-(1-\beta_t)^{mk_t}\bigr]\le\eta,
\label{eq:c-sums}
\end{equation}
the second in particular if $\sum_tmk_t\beta_t\le\eta$. The bounds of \cref{eq:c-plain} hold for every joint choice of the records of $K$, so they cover misbehaving agents that collude. Suppose that in a plain thresholded round no agent proposes a claim $u$ under $H_0$ and all $k_t\ge1$ contributing agents of $K$ propose it under $H_1$. Then $\Delta_t(u)=k_t$ and $\rho_t\ge k_t^2/\sigma_t^2$. If instead these agents switch between the same two disjoint sets of $m$ claims, $\rho_t$ reaches the bound $2mk_t^2/\sigma_t^2$ (see the paragraph on weights below). The coordinated count is thus charged in $\mu$. The second charge bounds only the probability that the ideal billboard of one run posts a claim with count zero in that run, such as $u$ under $H_0$, and its bound counts the changed contributions whatever claims they propose. When only the agents of $K$ propose $u$, \cref{cor:injection} bounds directly the probability that $u$ ever posts.

\begin{proof}[Proof of \cref{thm:cert}]
We first recall the statement. Part (a) assumes that the charges of two runs of the CAI billboard are within $(\mu,\eta)$, that is, $\sum_t\rho_t(B_{t-1})\le\mu^2$ and $\sum_te_t(B_{t-1})\le\eta$ for every value of $\omega$ on every billboard. It concludes the event bounds $\Pr_1[E]\le C_{\mu,\eta}(\Pr_0[E])$ and $\Pr_0[E]\le C_{\mu,\eta}(\Pr_1[E])$ for every event over the billboard, the decision and the actions that, for each value of $\omega$, are the same function of the billboard in both runs. Parts (b) and (c) give the parameters of $\QB$ and of CAI-once.

(a) The proof checks the four conditions of \cref{thm:c-general}. Step 1 bounds how far the counts of the two runs differ and how many claims only one run proposes. Step 2 builds the ideal processes and proves (i) and (ii). Step 3 couples the real and the ideal billboards and proves (iii), and Step 4 proves (iv). Fix $\omega$, so the moderator's choices and the claim sets under each hypothesis are functions of the billboard.

\emph{Step 1, counts.} Fix a billboard $b$ of length $t-1$. In this step we drop the argument $b$ of the claim sets, the counts and their difference $\Delta_t$, which all depend on it. For a claim set $A$ let $\mathbf 1_A\in\{0,1\}^{\mathcal K}$ be its \emph{indicator vector}, with $\mathbf 1_A(u)=1$ exactly when $u\in A$, and write $\mathbf 1_u=\mathbf 1_{\{u\}}$. The counts of round $t$ under $H_a$ are then $h^a_t=\sum_{\ell\in S_t}w_\ell\mathbf 1_{A^a_\ell}$, a sum over the contributions $\ell\in S_t$ of round $t$, with $w_\ell$ the weight and $A^a_\ell$ the claim set of contribution $\ell$ (\cref{def:dpb} (i)). A contribution is \emph{changed} when its claim sets under $H_0$ and $H_1$ differ. An unchanged contribution adds the same term under both hypotheses, so the counts differ by
\[
\Delta_t=h^1_t-h^0_t=\sum_{\ell\text{ changed}}w_\ell\bigl(\mathbf 1_{A^1_\ell}-\mathbf 1_{A^0_\ell}\bigr).
\]
The term of a changed contribution $\ell$ changes the count of a claim by $w_\ell$, by $-w_\ell$ or not at all, and it changes at most $2m$ counts, since it removes at most $m$ claims and adds at most $m$ claims. Summed over the changed contributions of round $t$, one count changes by at most their total weight, with equality when all of them add the same claim, and the absolute changes of all counts add up to at most $2m$ times that weight, so $\|\Delta_t\|_\infty\le W_t$ and $\|\Delta_t\|_1\le2mW_t$ for the total weight $W_t$ of the changed contributions of round $t$, and
\[
\|\Delta_t\|_2^2\le\|\Delta_t\|_\infty\|\Delta_t\|_1\le2mW_t^2.
\]
This bound is tight, as the paragraph on weights below shows. With independent noise of standard deviation $\sigma_t$, in a thresholded release or in a noisy vote with $\Sigma_t=\sigma_t^2I$, the first charge is therefore $\rho_t(b)=\Delta_t(b)^\top\Sigma_t^{-1}\Delta_t(b)$${}\le\|\Delta_t\|_2^2/\sigma_t^2\le2mW_t^2/\sigma_t^2$, with equality in the first step for a thresholded release, while a noisy vote uses only the coordinates of its list $L_t$.

For the second charge, let $U_t=D^0_t\cup D^1_t$, where $D^a_t$, the \emph{cumulative support} under $H_a$, is the set of claims with positive count under $H_a$ in some round of the current sum, which runs from round $s_0$ to round $t$. Take a claim $u\in U_t\setminus D^a_t$. Its count under $H_a$ is zero in every round of the current sum, and its count under $H_{1-a}$ is positive in one of these rounds. In that round a contribution of positive weight proposes $u$ under $H_{1-a}$ and not under $H_a$, so that contribution is changed. Each of the $N_t(b)$ changed contributions of positive weight in rounds $s_0$ to $t$ proposes at most $m$ claims, so
\[
|U_t\setminus D^a_t|\le mN_t(b).
\]

\emph{Step 2, noisy vectors.} This step builds the ideal process under each hypothesis and proves (i) and (ii). In round $t$ let $L$ be the set that indexes the coordinates of the ideal noisy vector, the public list $L=L_t$ in a noisy vote and the set $L=\mathcal K$ of all claims in a thresholded round, for which we set $\Sigma_t=\sigma_t^2I$. The ideal process under $H_a$ sees its own billboard so far, the ideal releases $b=\hat B^a_{t-1}$ of rounds $1$ to $t-1$, makes the moderator's choices at $b$ and draws, with the table $\zeta$ of independent standard normal noise entries $\zeta_s(u)$, one for each round $s$ and claim $u$,
\[
Y^a_t=h^a_t(b)_L+\Sigma_t^{1/2}\zeta_t(L)\in\mathbb R^L,\qquad \zeta_t(L)=(\zeta_t(u))_{u\in L},
\]
with $Y^a_t=0$ after a stop. At the billboard $b$, $U_t(b)=D^0_t\cup D^1_t$ is the union of the cumulative supports of the two runs, as in Step 1. Its release in round $t$ records the choices at $b$ and the pairs $\bigl(u,\sum_{s=s_0}^tY^a_s(u)\bigr)$, in a noisy vote for every $u\in L_t$, and in a thresholded round for every $u\in U_t(b)$ with
\[
\textstyle\sum_{s=s_0}^tY^a_s(u)\ge z_t\sqrt{v_t},
\]
the inequality of the posting rule of \cref{def:dpb}, with $z_t$ the boundary of round $t$ and $v_t=\sum_{s=s_0}^t\sigma_s^2$.
In a thresholded round the real release can post only claims of $D^a_t$, while the ideal release may also post claims of $U_t\setminus D^a_t$, which only the other run proposes. The set $U_t(b)$ depends on both runs and not on which hypothesis holds, so $\hat B^a=\Psi(Y^a)$ for one map $\Psi$, which is (ii).

For (i), fix values $x_{<t}$ of the earlier vectors. Both ideal processes then see the same billboard $b$, since $\Psi$ is one map. The entries of round $t$ are independent of $\omega$ and of the entries of earlier rounds, so the noise $\Sigma_t^{1/2}\zeta_t(L)$ has the same distribution under both hypotheses, and the means of $Y^0_t$ and $Y^1_t$ differ by $\Delta_t(b)_L$. In a noisy vote, $L_t$ is finite, and \cref{fact:gauss} on $\mathbb R^{L_t}$ gives the trade-off function $G_{\nu_t}$ in both directions with $\nu_t^2=\Delta_t(b)_{L_t}^\top\Sigma_t^{-1}\Delta_t(b)_{L_t}=\rho_t(b)$. In a thresholded round the means differ only on the finite set $J=\{u:\Delta_t(b)(u)\ne0\}$. If $J$ is empty, the two distributions coincide and $\nu_t=0$. Otherwise \cref{fact:gauss} gives $G_{\nu_t}$ in both directions for the coordinates in $J$, with $\nu_t=\|\Delta_t(b)\|_2/\sigma_t=\sqrt{\rho_t(b)}$. Appending $h^0_t(b)(u)+\sigma_t\zeta'(u)$ for every $u\notin J$, with $\zeta'$ an independent copy of $\zeta_t$, is one randomized map that sends the restriction of $Y^a_t$ to $J$ to a vector with the distribution of $Y^a_t$, for $a=0$ and $a=1$, since $h^0_t(b)=h^1_t(b)$ outside $J$ and the noise outside $J$ is independent of the noise on $J$. By \cref{fact:post} the trade-off functions between $Y^0_t$ and $Y^1_t$ given $x_{<t}$ are therefore at least $G_{\nu_t}$ in both directions, with $\nu_t^2=\rho_t(b)$ in both kinds of release. Every sequence of vectors produces a billboard, on which the charges are within $(\mu,\eta)$, so $\sum_t\nu_t^2=\sum_t\rho_t\le\mu^2$ on every sequence, which is (i).

\emph{Step 3, real and ideal.} This step proves (iii). Fix $a$ and run the real and the ideal process under $H_a$ on the same table $\zeta$. The real release of round $t$ \emph{reads} the entries $\zeta_s(u)$ with $s_0\le s\le t$ and $u\in D^a_t$ in a thresholded round, or $u\in L_t$ in a noisy vote. It is a function of $\omega$, the earlier releases and the entries it reads, since a thresholded release posts no claim outside $D^a_t$ whatever its noise. Let $\mathcal E_t$ be the set of entries that the real releases of rounds $1$ to $t$ read, and let $\mathcal F_t$ be the information in $\omega$ and these entries, which determines the real billboard $B_t$. The set $\mathcal E_t$ is finite and determined by $\mathcal F_{t-1}$, and $\zeta$ is independent of $\omega$, so by induction on $t$ the entries outside $\mathcal E_{t-1}$ are still independent standard normal given $\mathcal F_{t-1}$.

Let $X_t$ be the event that round $t$ is thresholded and some claim $u\in U_t\setminus D^a_t$ has $\bar Y_t(u)\ge z_t\sqrt{v_t}$, with $\bar Y_t(u)=\sum_{s=s_0}^t(h^a_s(u)+\sigma_s\zeta_s(u))$ its running sum, and with $U_t$, $D^a_t$ and the running sums evaluated along the real billboard. Consider the first round $t$ in which the two billboards differ. Before round $t$ both processes see the same billboard, so in round $t$ they make the same choices and compute the same running sum of every claim. A noisy vote would release the same pairs in both, so round $t$ is thresholded, and the two releases post the clearing claims of $D^a_t$ and of $U_t\supseteq D^a_t$, which differ exactly when $X_t$ occurs. Hence $\{B^a\ne\hat B^a\}\subseteq\bigcup_tX_t$.

It remains to bound $\Pr[X_t\mid\mathcal F_{t-1}]$, which is zero in a noisy vote. In a thresholded round a claim $u\in U_t\setminus D^a_t$ has count zero under $H_a$ in rounds $s_0$ to $t$, so its standardized running sum is
\[
\bar Y_t(u)/\sqrt{v_t}=\textstyle\sum_{s=s_0}^t\sigma_s\zeta_s(u)/\sqrt{v_t}.
\]
No entry of this sum lies in $\mathcal E_{t-1}$. Earlier thresholded releases of the current sum read only entries of claims of their cumulative supports, which lie in $D^a_t$. No noisy vote precedes round $t$ in the current sum, because a noisy vote ends its sum. Releases of rounds before $s_0$ read only entries of rounds before $s_0$. In a plain release the sum has only entries of round $t$. The scales, $z_t$ and the set $U_t\setminus D^a_t$ are determined by $\mathcal F_{t-1}$, and distinct claims use disjoint entries. Given $\mathcal F_{t-1}$ the standardized sums of the claims of $U_t\setminus D^a_t$ are therefore independent standard normal, and by Step 1
\[
\Pr[X_t\mid\mathcal F_{t-1}]=1-\bigl(1-Q(z_t)\bigr)^{|U_t\setminus D^a_t|}\le1-\bigl(1-Q(z_t)\bigr)^{mN_t(B_{t-1})}=e_t(B_{t-1}),
\]
the second charge of round $t$.
A union bound gives $\Pr[B^a\ne\hat B^a]\le\sum_t\mathbb E\Pr[X_t\mid\mathcal F_{t-1}]\le\mathbb E\sum_te_t(B_{t-1})\le\eta$, which is (iii). The bound conditions on the real history $\mathcal F_{t-1}$ only. Conditioning also on the event that the two processes have agreed so far would change the distribution of the entries of a claim that the ideal process left unposted.

\emph{Step 4.} The view, made of the billboard, the decision and the actions that are the same function of the billboard in both runs, is $\Gamma(B^a)$ for one map $\Gamma$, which is (iv), so \cref{thm:c-general} applies.

(b) Every release of $\QB$ is plain with independent noise, so \cref{eq:c-plain} holds with $\beta_t=Q(\tau/\sigma)$ in the thresholded rounds and $\beta_t=0$ in a noisy vote. The schedule, which fixes the agents of each round and which rounds are noisy votes, is public and fixed before the run, so $k_t=|K\cap S_t|$ and the set of thresholded rounds are the same on every billboard. The sums of \cref{eq:c-sums} are therefore at most $\sum_t2mk_t^2/\sigma^2=\mu_K^2$ and $\sum_tmk_t\beta_t=mQ(\tau/\sigma)\sum_{t\text{ thresholded}}k_t=\eta_K$ on every billboard, and (a) gives the certificate $C_{\mu_K,\eta_K}$ for $\View_{[n]\setminus K}$. Let $\bar T$ and $\bar T_s$ be the maximum, over the agents, of the number of rounds and of thresholded rounds in which an agent contributes. Counting the contributions of the agents of $K$ gives $\sum_tk_t\le k\bar T$ and $\sum_{t\text{ thresholded}}k_t\le k\bar T_s$, and $k_t\le k$ gives $\sum_tk_t^2\le k\sum_tk_t\le k^2\bar T$. The same sums are therefore at most $2mk^2\bar T/\sigma^2$ and $km\bar T_s\,Q(\tau/\sigma)$ for every set $K$ of at most $k$ agents, so (a) gives the certificate $C_{\mu,\eta}$ with $\mu=k\sqrt{2m\bar T}/\sigma$ and $\eta=km\bar T_s\,Q(\tau/\sigma)$, which is $(\mu,\eta)$-CAI against $k$ agents by \cref{lem:c-event}. A run of $T$ rounds, $T_s$ of them thresholded, has $\bar T\le T$ and $\bar T_s\le T_s$, so the sums are also at most $2mk^2T/\sigma^2$ and $kmT_s\,Q(\tau/\sigma)$.

(c) Each agent contributes in at most one round, so $\bar T\le1$ and $\bar T_s\le1$, and (b) gives $\mu=k\sqrt{2m}/\sigma$ and $\eta=kmQ(\tau/\sigma)$.
\end{proof}

\textbf{Weights.} Let $W^{(k)}_t$ be the total weight of the $k$ heaviest contributions of round $t$, and let $\mu_t^2$ be a bound on the first charge $\rho_t$ of round $t$ against every set of at most $k$ agents. Step 1 holds with equality when the agents of these $k$ contributions form $K$ and propose a set $A$ of $m$ claims under $H_0$ and a disjoint set $A'$ of $m$ claims under $H_1$. Then $\Delta_t=W^{(k)}_t(\mathbf 1_{A'}-\mathbf 1_A)$ and $\|\Delta_t\|_2^2=2m(W^{(k)}_t)^2$. Let the normalizer be able to give two disjoint sets of $m$ claims, and in a noisy vote let both lie within the public list. A thresholded release or a noisy vote with $\Sigma_t=\sigma_t^2I$ then needs
\[
\sigma_t\ge\sqrt{2m}\,W^{(k)}_t/\mu_t.
\]
The $r\ge k$ supporters of a claim give it a count of at most $(r/k)W^{(k)}_t$, since the mean weight of any $r$ contributions is at most that of the $k$ heaviest. At this noise scale its count is therefore at most $r\mu_t/(k\sqrt{2m})$ noise standard deviations, as when every weight is one. Weights and noise covariances may also be chosen from the billboard so far, for instance from correlations estimated in earlier releases. For fixed $\omega$ such a choice is a function of the billboard so far, as \cref{def:dpb} allows, so it is post-processing of the earlier releases and is the same under both hypotheses at every billboard. The release that it sets up still incurs its two charges, and \cref{thm:cert} (a) gives the certificate when these charges are within $(\mu,\eta)$.

\textbf{One release.} The certificate also holds for each release of $\QB$ for each fixed value of $\omega$ and given the billboard before it. Fix a value of $\omega$ and a billboard $b$ of length $t-1$, and compare the release $R_t$ under $Z$ and under $Z'$ when the billboard so far is $b$. This release is the release of a run of one round. Its contributions, their agents and its parameters are those that the moderator chooses at $b$ and $\omega$, the same under both hypotheses, and its claim sets are those that the agents submit at $b$. At most $k$ agents of $K$ contribute in this round, so \cref{eq:c-plain} with $k_t\le k$ and \cref{thm:cert} (a) give this release the certificate $C_{k\sqrt{2m}/\sigma,\,km\beta_t}$, with $\beta_t=Q(\tau/\sigma)$ in a thresholded release and $\beta_t=0$ in a noisy vote. \Cref{thm:cert} (a) gives the certificate for the whole run after averaging over $\omega$.

\textbf{Agents that choose their own rounds.} The parameters of \cref{thm:cert} (b) that hold against every set of at most $k$ agents, those in $\bar T$ and $\bar T_s$, also hold when the agents choose the rounds in which they propose claims, and the parameters of (c) hold as well when the cap $\bar T$ below is one. Let $\QB(\sigma,\tau,m)$ run with every agent in every round, let a contribution with no claims be a \emph{pass}, and fix a public cap $\bar T$. In round $t$ the moderator counts the claim set of agent $i$ if fewer than $\bar T$ of the earlier contributions of agent $i$ had claims, and counts the empty set otherwise. These \emph{counted} claim sets take the place of the claim sets of \cref{def:dpb}, and the release is unchanged, so it shows the posted claims with their noisy counts and never which agents passed. The counted claim set of an agent is a deterministic function of that agent's own contributions, each a function of its record, the billboard and $\omega$. Isolation therefore holds, also when a well-behaving agent chooses its round from the billboard, and the proof of \cref{thm:cert} (a) applies, since it uses only that each claim set has at most $m$ claims and is a function of the billboard. This extension covers a fixed set $K$ of agents whose records differ, and not the agents that begin to misbehave during the run (\cref{app:c-adaptive}) or the poisoned sources (\cref{app:c-sources}).

Fix $K$ and $\omega$. For a billboard $b$ of length $t-1$ let $k^a_t(b)$ be the number of agents of $K$ whose counted claim set of round $t$ is nonempty under $H_a$ when the billboard so far is $b$, and write $k^a_t$ for $k^a_t(B_{t-1})$. Then $k^a_t\le k$, and the cap gives $\sum_tk^a_t\le k\bar T$ and $\sum_{t\text{ thresholded}}k^a_t\le k\bar T_s$ on every billboard, with $\bar T_s=\min\{\bar T,T_s\}$. Let $p^a_t(u)$ be the number of agents of $K$ whose counted claim set of round $t$ contains $u$ under $H_a$. By isolation $\Delta_t=p^1_t-p^0_t$, with $\|p^a_t\|_\infty\le k^a_t$ and $\|p^a_t\|_1\le mk^a_t$. As $(x-y)^2\le x^2+y^2$ for $x,y\ge0$,
\[
\|\Delta_t\|_2^2\le\|p^0_t\|_2^2+\|p^1_t\|_2^2\le m\bigl((k^0_t)^2+(k^1_t)^2\bigr)\qquad\text{and}\qquad\sum_t\rho_t\le\frac{mk}{\sigma^2}\sum_t\bigl(k^0_t+k^1_t\bigr)\le\frac{2mk^2\bar T}{\sigma^2},
\]
where a noisy vote uses only the coordinates of its list. An agent that moves its claims to another round thus changes at most $m$ counts in each of the two rounds, the $2m$ counts of an agent that replaces its claims within one round. For the slack, isolation shows that a claim of $U_t\setminus D^a_t$ is proposed in round $t$ under $H_{1-a}$ by an agent of $K$, so $|U_t\setminus D^a_t|\le mk^{1-a}_t$. The equality for $\Pr[X_t\mid\mathcal F_{t-1}]$ in Step 3 of the proof of \cref{thm:cert} (a) then gives $\Pr[X_t\mid\mathcal F_{t-1}]\le mk^{1-a}_t\beta$ in a thresholded round, and the union bound of Step 3 gives
\[
\Pr[B^a\ne\hat B^a]\le\textstyle\sum_t\mathbb E\Pr[X_t\mid\mathcal F_{t-1}]\le m\beta\,\mathbb E\sum_{t\text{ thresholded}}k^{1-a}_t\le km\bar T_s\beta.
\]
This bound uses only the agents of $K$ that propose claims under the other hypothesis. The bound on the charge $e_t$ in the proof of \cref{thm:cert} (a) uses the agents that propose claims under either hypothesis, so (a) as stated gives the slack $2km\bar T_s\beta$. Steps 2 and 4 are unchanged, so \cref{thm:c-general} gives the certificate $C_{\mu,\eta}$ for $\View_{[n]\setminus K}$ with $\mu=k\sqrt{2m\bar T}/\sigma$ and $\eta=km\bar T_s\,Q(\tau/\sigma)$. These are the parameters of \cref{thm:cert} (b) in $\bar T$ and $\bar T_s$ with $\bar T$ the cap, and at $\bar T=1$ those of (c).

The moderator's choices remain functions of the billboard and $\omega$, as in \cref{def:dpb}. A release that named the agents that passed, or a run that stopped once every agent had proposed claims, would differ with certainty between the runs of two neighboring teams, and no certificate with $C(0)<1$ would cover it, by the argument of \cref{thm:c-limits} (d). A claim still posts from the count of its supporters in one round (\cref{prop:cost}). A public schedule brings these supporters together, and agents that choose their own rounds must find the common round from the billboard.

Any certificate of \cref{thm:c-general} also takes an $(\varepsilon,\delta)$ form, gives a certified probability of a correct answer and bounds how far the probability of any event can change.

\begin{corollary}[The $(\varepsilon,\delta)$ form and private contexts]
\label[corollary]{cor:c-privacy}
Under the assumptions of \cref{thm:c-general} with $\mu>0$, every event $E$ over the view satisfies $\Pr_1[E]\le e^\varepsilon\Pr_0[E]+\delta(\varepsilon)$, and the same with $H_0$ and $H_1$ exchanged, for every $\varepsilon\ge0$, with
\[
\delta(\varepsilon)=\min\bigl\{1,\delta_{\mathrm{GDP}}(\varepsilon)+(1+e^{\varepsilon})\eta\bigr\},\qquad\delta_{\mathrm{GDP}}(\varepsilon)=\Phi\bigl(-\tfrac{\varepsilon}{\mu}+\tfrac\mu2\bigr)-e^{\varepsilon}\Phi\bigl(-\tfrac{\varepsilon}{\mu}-\tfrac\mu2\bigr).
\]
Teams that differ only in agent $i$'s context, $Z\simeq^{\ctx}_iZ'$, are agent-level neighbors, so every certificate of this appendix that holds for all agent-level neighbors, such as those of \cref{thm:cert} (b) and (c), also gives context-level CAI, the definition of CAI with $\simeq^{\ctx}$ in place of $\simeq^{\pol}$, for the same view. With the certificate $C_{\mu,\eta}$, this is $f_{\mu,\eta}$-DP for agent $i$'s context, with the view of the other agents as output, by \cref{lem:c-event}.
\end{corollary}
\begin{proof}
Given $\omega$, the ideal views in the proof of \cref{thm:c-general} are $\mu$-GDP, so they satisfy the event inequalities of \cref{fact:dp} with $\delta_{\mathrm{GDP}}$, and each is within total variation $\eta$ of its real view. Therefore
\[
\Pr_1[E]\le\Pr[\hat V^1\in E]+\eta\le e^{\varepsilon}\Pr[\hat V^0\in E]+\delta_{\mathrm{GDP}}+\eta\le e^\varepsilon(\Pr_0[E]+\eta)+\delta_{\mathrm{GDP}}+\eta.
\]
Exchanging $H_0$ and $H_1$ gives the other direction, and averaging this affine bound over $\omega$ keeps it.
\end{proof}

\begin{corollary}[Certified probability of a correct answer]
\label[corollary]{cor:c-accuracy}
Fix a task and a set of correct decisions that is the same under both hypotheses. Let $p_0$ and $p_1$ be the probabilities that the decision lies in that set under $H_0$ and $H_1$, whose runs have the certificate $C_{\mu,\eta}$. Then $p_1\ge1-C_{\mu,\eta}(1-p_0)$, which is $\Phi(\Phi^{-1}(p_0)-\mu)$ when $\eta=0$. The same holds for these probabilities averaged over any distribution of tasks, the same under both hypotheses, whose pairs of runs have this certificate and the same set of correct decisions for each task.
\end{corollary}
\begin{proof}
The event that the decision is not in the set is one event over the view under both hypotheses. Apply the event bound to it, and use $1-\Phi(\Phi^{-1}(1-p_0)+\mu)=\Phi(\Phi^{-1}(p_0)-\mu)$. For a random task, \cref{fact:mixture} averages the bound.
\end{proof}

\begin{corollary}[The largest change of an event's probability]
\label[corollary]{cor:c-shift}
If the runs under two hypotheses $H_0$ and $H_1$ have the certificate $C_{\mu,\eta}$ for a view, then $|\Pr_1[E]-\Pr_0[E]|\le2\Phi(\mu/2)-1+2\eta$ for every event $E$ over it.
\end{corollary}
\begin{proof}
Let $p=\Pr_0[E]$ and $q=\min\{1,p+\eta\}$, so $p\ge q-\eta$ and $\Pr_1[E]-p\le F_\mu(q)+\eta-p\le F_\mu(q)-q+2\eta$. The concave map $q\mapsto F_\mu(q)-q$ is largest where $F_\mu'(q)=\exp(-\mu\Phi^{-1}(q)-\mu^2/2)=1$, that is at $\Phi^{-1}(q)=-\mu/2$, where it equals $\Phi(\mu/2)-\Phi(-\mu/2)=2\Phi(\mu/2)-1$. Exchanging $H_0$ and $H_1$ gives the other direction.
\end{proof}
If the records of $K$ are drawn from any distribution independent of $\omega$ and of the moderator's noise, with the other records fixed and every two teams that it can draw having the certificate $C_{\mu,\eta}$ for the view of the agents outside $K$, then replacing this view by an independent draw from its own distribution changes the probability of every event over the records of $K$ and the view by at most $2\Phi(\mu/2)-1+2\eta$, since this change is the average over two independent draws of the records of changes that \cref{cor:c-shift} bounds.

\subsection{Agents that begin to misbehave}
\label{app:c-adaptive}

\Cref{app:c-adaptive,app:c-sources,app:c-spending,app:c-ranges} obtain variants of the end-to-end certificate (\cref{thm:cert}) by bounding its two charges on every billboard, using isolation, \cref{eq:c-plain} and \cref{eq:c-sums} (\cref{app:c-cert}). This subsection covers agents that begin to misbehave during the run, whose charges the sums of \cref{eq:c-sums} bound.

\begin{corollary}[Adaptive misbehavior]
\label[corollary]{cor:c-adaptive}
Let all releases be plain, with the conventions of \cref{app:c-cert}, in which each agent of $S_t$ submits one contribution of weight one, a noisy vote has $\Sigma_t=\sigma_t^2I$, and $\beta_t=Q(\tau_t/\sigma_t)$ in a thresholded release and $\beta_t=0$ in a noisy vote. Let at most $k$ agents begin to misbehave during the run, by a choice of whom and when that depends on the billboard so far and its own randomness. For a billboard $b$ of length $T$ let $K_\ast(b)$ be the set of agents that have begun to misbehave by its end and $k^\ast_t=|K_\ast(b)\cap S_t|$. Let the sums of \cref{eq:c-sums} with $k^\ast_t$ in place of $k_t$ satisfy, for every value of $\omega$ and of that randomness, on every billboard,
\[
\textstyle\sum_t2m(k^\ast_t)^2/\sigma_t^2\le\mu^2\qquad\text{and}\qquad\sum_t\bigl[1-(1-\beta_t)^{mk^\ast_t}\bigr]\le\eta.
\]
Then the WB run and the MB run have the certificate $C_{\mu,\eta}$ for the billboard and the decision. With a common $\sigma$ and $\tau$, as in $\QB(\sigma,\tau,m)$, every agent in every round gives the parameters of \cref{thm:cert} (b), and CAI-once those of \cref{thm:cert} (c).
\end{corollary}
\begin{proof}
Let $\omega$ include the randomness of the choice of whom and when. The run under $H_0$ is the WB run. In the run under $H_1$, an agent that has begun to misbehave by round $t$ submits in round $t$ the contribution of the policy chosen for it, and every other agent submits that of its record in the WB run. The choice is a function of the billboard and $\omega$, so at a billboard $b'$ of length $t-1$ it fixes which agents have begun to misbehave by round $t$, and only their contributions can be changed. This set only grows along a billboard, so for every billboard $b$ of length $T$ that extends $b'$ the changed contributions of round $t$ belong to agents of $K_\ast(b)\cap S_t$. Hence $W_t(b'),N_t(b')\le k^\ast_t(b)$ for every such $b$, and \cref{eq:c-plain} holds with $k^\ast_t(b)$ in place of $k_t$. The assumed sums then bound the charges on every billboard, and \cref{thm:cert} (a) gives the certificate. The agents that keep behaving well depend on the run, so the certificate covers the billboard and the decision, and no actions. With every agent in every round $k^\ast_t\le k$, which gives the parameters of \cref{thm:cert} (b). Under CAI-once the sets $S_t$ are disjoint, so $\sum_tk^\ast_t\le k$ and $\sum_t(k^\ast_t)^2\le k^2$, which gives those of \cref{thm:cert} (c).
\end{proof}
An agent that begins to misbehave after following its policy of the WB run needs no adaptive choice, since a policy may depend on everything its agent has read.

\subsection{Poisoned sources}
\label{app:c-sources}

In the certificates above, each changed record belongs to one agent. A poisoned source changes the context of every agent that reads it, and we can weight the readers' contributions so their influence bound is no greater than that of one agent. A \emph{source} is content that can be replaced as a whole, such as a document, an email account or a tool's responses, and its \emph{read set} $R(o)\subseteq[n]$ holds the agents whose contexts may depend on the source $o$, including every agent that could read $o$, even in a run in which it does not. A \emph{unit} is a source, or one agent's record outside the sources with that agent as read set. Two teams are \emph{$K$-neighbors} when they differ only in the contents of a set $K$ of $k$ units, chosen jointly and arbitrarily, and $R(K)$ is the union of their read sets. We assume the following.
\begin{itemize}
\item \emph{Fixed read sets.} The read sets and weights are fixed in public before the run, independent of every source's content, agent's output and release.
\item \emph{Declared trusted content.} All other content, such as the question, instructions, normalizer and schedule, is declared trusted and is the same in both teams.
\end{itemize}
Public weights $w\in[0,1]^n$ are \emph{source-capped} if $\sum_{i\in R(o)}w_i\le1$ for every unit $o$.

\begin{corollary}[Poisoned sources]
\label[corollary]{cor:c-source}
Let plain releases on a public schedule $S_t$ give agent $i$'s contribution the weight $w_i$, for source-capped $w$, with $\sigma_t$ and $\tau_t$ fixed before the run. Let $Z,Z'$ be $K$-neighbors, $\bar W_t=\sum_{i\in R(K)\cap S_t}w_i$, and $\bar N_t$ the number of agents of $R(K)\cap S_t$ of positive weight. The certificate for the view of the agents outside $R(K)$ is $C_{\mu_K,\eta}$ with
\[
\textstyle\mu_K=\bigl(\sum_t2m\bar W_t^2/\sigma_t^2\bigr)^{1/2}\qquad\text{and}\qquad\eta=\sum_t\bigl[1-(1-Q(\tau_t/\sigma_t))^{m\bar N_t}\bigr],
\]
the second sum over the thresholded rounds. Since $\bar W_t\le\sum_{i\in R(K)}w_i\le\sum_{o\in K}\sum_{i\in R(o)}w_i\le k$, a common $\sigma$ gives $\mu_K\le k\sqrt{2mT}/\sigma$ with every agent in every round and $\mu_K\le k\sqrt{2m}/\sigma$ under CAI-once, the influence bounds of \cref{thm:cert} (b) and (c) with $k$ counting units.
\end{corollary}
\begin{proof}
Isolation and the fixed read sets confine the changed contributions of round $t$ to $R(K)\cap S_t$, so $W_t\le\bar W_t$ and $N_t\le\bar N_t$, and \cref{thm:cert} (a) applies. Under CAI-once the sets $R(K)\cap S_t$ are disjoint, so $\sum_t\bar W_t^2\le(\sum_{i\in R(K)}w_i)^2\le k^2$.
\end{proof}
One poisoned source thus costs the influence bound of one misbehaving agent whatever its readership. Only its slack grows with its readers.

\textbf{Adaptive reads.} Read sets fixed before the run still let agents choose what to read, when each read set holds every agent that could read its source. A tool is one source whose read set is the agents that may call it, and retrieval that the moderator runs before round 1 from trusted inputs alone meets the assumptions.

\textbf{Shared context.} Context that several agents share enters these results in three ways. Misbehaving agents that share nothing, or share a seed, a context or one prompt injection, have jointly replaced records, so \cref{thm:cert} (b) covers them with $k$ counting these agents. A poisoned source whose read set is fixed in public before the run is one unit of \cref{cor:c-source}, and source-capped weights keep its influence bound at that of one agent even when all its readers propose the same claims. Without such a read set, every agent whose context the source changes has a changed record, even if its policy stays the same, and counts as a misbehaving agent with a contribution of weight one. For a fixed set of these agents, \cref{thm:cert} (b) certifies the view of the other agents. When a rule that reads the billboard so far and its own randomness chooses at most $k$ of these agents and when the source reaches each of them, \cref{cor:c-adaptive} certifies the billboard and the decision. With weight one both the influence bound and the slack grow with the number of these agents, whereas under \cref{cor:c-source} only the slack grows with the number of readers of positive weight.

\subsection{Evidence across rounds}
\label{app:c-spending}

This subsection covers runs that carry one sum of noisy counts across rounds (\cref{cor:c-accumulate}).

\begin{corollary}[Evidence accumulated across rounds]
\label[corollary]{cor:c-accumulate}
Let each agent of $S_t$ submit one contribution of weight one, and let one sum run from round 1 to $T$, every release thresholded except possibly a final noisy vote. If on every billboard 
\[
\textstyle\sum_t2mk_t^2/\sigma_t^2\le\mu_K^2\qquad\text{and}\qquad m\sum_sk_s\sum_{t\ge s}Q(z_t)\le\eta_K,
\]
with the inner sum over the thresholded rounds, the certificate is $C_{\mu_K,\eta_K}$. With $z_t=Q^{-1}(\beta/T)$ and $k_t=k$ for every $t$ the slack is at most $km\beta(T+1)/2$.
\end{corollary}
\begin{proof}
By isolation $W_t\le k_t$ and $N_t\le\sum_{s\le t}k_s$, so $\sum_te_t\le m\sum_tQ(z_t)\sum_{s\le t}k_s=m\sum_sk_s\sum_{t\ge s}Q(z_t)$. With $k_s=k$ and every release thresholded this is $mk(\beta/T)\sum_{s=1}^T(T-s+1)=km\beta(T+1)/2$, and a final noisy vote removes terms.
\end{proof}
\Cref{lem:c-posting} (a) gives the posting probabilities of such a sum.

\subsection{Ranges on a numeric grid}
\label{app:c-ranges}

When the answer is a number on a public grid $x_1<\dots<x_M$, agents whose answers differ slightly can still support the values they share if each contribution proposes a range of values. A contribution with bounds $x^-\le x^+$ proposes the \emph{range} $R=\{j\in[M]:x^-\le x_j\le x^+\}$, and a contribution that gives no valid bounds proposes the empty range. The \emph{coverage} $c(j)$ of value $j$ is the number of contributions of the round whose range contains $j$. Taking every covered value as a claim needs up to $M$ claims per contribution, and the noise on each coverage then grows as $\sqrt M$ at a fixed influence bound. Taking the blocks of a binary tree over the grid as the claims lowers this growth to $\log M$.

\begin{figure}[t]
\centering
\begin{tikzpicture}[x=0.92cm,y=0.78cm,scale=1.25,transform shape,
 blk/.style={rectangle,rounded corners=1.5pt,draw=black!45,fill=white,minimum width=0.66cm,minimum height=0.5cm,inner sep=1pt,font=\scriptsize},
 cov/.style={fill=green!45!black!18,draw=green!45!black,thick},
 onp/.style={draw=black,line width=1.1pt},
 edg/.style={draw=black!30,line width=0.5pt},
 pedg/.style={draw=black,line width=1.2pt}]
\node[blk,onp] (r) at (3.5,0) {$[1,8]$};
\node[blk,onp] (a) at (1.5,-1) {$[1,4]$};
\node[blk] (b) at (5.5,-1) {$[5,8]$};
\node[blk] (a1) at (0.5,-2) {$[1,2]$};
\node[blk,cov,onp] (a2) at (2.5,-2) {$[3,4]$};
\node[blk,cov] (b1) at (4.5,-2) {$[5,6]$};
\node[blk] (b2) at (6.5,-2) {$[7,8]$};
\foreach \i/\x in {1/0,2/1,3/2,4/3,5/4,6/5,7/6,8/7} {\node[blk] (l\i) at (\x,-3) {$\{\i\}$};}
\node[blk,cov] at (l2) {$\{2\}$};
\node[blk,cov] at (l7) {$\{7\}$};
\node[blk,onp] at (l3) {$\{3\}$};
\foreach \p/\c in {r/b,a/a1,b/b1,b/b2,a1/l1,a1/l2,a2/l4,b1/l5,b1/l6,b2/l7,b2/l8} \draw[edg] (\p.south) -- (\c.north);
\foreach \p/\c in {r/a,a/a2,a2/l3} \draw[pedg] (\p.south) -- (\c.north);
\draw[green!45!black,line width=1.2pt] (1,-3.45) -- (1,-3.6) -- (6,-3.6) -- (6,-3.45);
\node[font=\scriptsize,fill=white,inner sep=2pt] at (3.5,-3.6) {range $R=\{2,\dots,7\}$};
\node[font=\scriptsize,align=left,anchor=west] at (7.6,-0.6) {every node $v$ releases\\ $Y_v=h_t(v)+\sigma\zeta_t(v)$};
\node[font=\scriptsize,align=left,anchor=west] at (7.6,-2.2) {$\hat c(3)=Y_{[1,8]}+Y_{[1,4]}$\\ $\quad{}+Y_{[3,4]}+Y_{\{3\}}$};
\end{tikzpicture}
\caption{A range round on a grid of $M=8$ values (\cref{app:c-ranges}). The range $\{2,\dots,7\}$ proposes its cover, the four shaded blocks, and adds one to each of their counts. The moderator adds independent noise to the count of every node, shaded or not, and the estimated coverage of value $3$ sums the four noisy counts on its path $P(3)$, drawn thick, which meets the cover once, in the block $[3,4]$.}
\label{fig:c-ranges}
\end{figure}
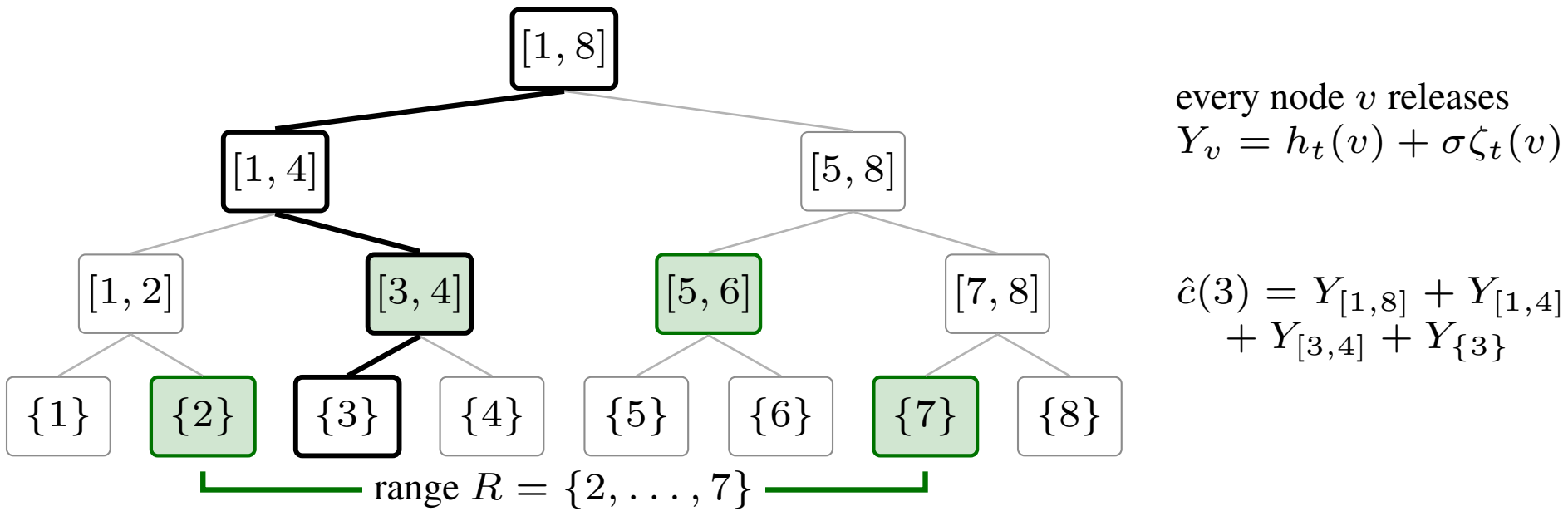

Let $d=\lceil\log_2M\rceil$ and let $\mathcal T$ be the complete binary tree with $2^d$ leaves, in which leaf $j\le M$ stands for value $j$. Each node $v$ stands for the \emph{block} $I_v$ of the leaves below it, and $P(j)$ is the set of the $d+1$ nodes on the path from the root to leaf $j$, the nodes whose blocks contain $j$. The \emph{cover} $\mathcal C(R)$ of a range $R$ is the set of nodes whose blocks lie in $R$ and are maximal with this property. A \emph{range round} starts a new sum, gives each contribution with range $R$ the claim set $\mathcal C(R)$ and is a noisy vote over the public list $\mathcal T$ with $\Sigma_t=\sigma^2I$, so it releases the noisy count $Y_v=h_t(v)+\sigma\zeta_t(v)$ of every node, where $h_t(v)$ is the number of contributions whose cover contains $v$. Value $j$ is \emph{selected} when its \emph{estimated coverage} $\hat c(j)=\sum_{v\in P(j)}Y_v$ reaches a public threshold $\tau$ (\cref{fig:c-ranges}).

\begin{lemma}[Covers of ranges]
\label[lemma]{lem:c-cover}
For every range $R$ the blocks of the nodes of $\mathcal C(R)$ are disjoint with union $R$, and $|\mathcal C(R)|\le m_d=\max\{1,2d-2\}$. A path $P(j)$ contains exactly one node of $\mathcal C(R)$ if $j\in R$ and none otherwise, so $\sum_{v\in P(j)}h_t(v)=c(j)$ for every value $j$.
\end{lemma}
\begin{proof}
Two blocks of a tree are disjoint or nested, so two maximal blocks contained in $R$ are disjoint. For $j\in R$ the largest block on $P(j)$ that lies in $R$ is maximal, so the blocks of $\mathcal C(R)$ cover $R$, and a node of $P(j)$ lies in $\mathcal C(R)$ exactly when it is that node. For $j\notin R$ no block on $P(j)$ lies in $R$. This proves the statement about paths, and summing it over the contributions of the round gives $\sum_{v\in P(j)}h_t(v)=c(j)$. For the size, a nonempty proper prefix of the leaves of a subtree of height $r\ge1$ needs at most $r$ blocks, by induction on $r$, since a whole child is one block and a nonempty proper prefix either lies in the left child or consists of the whole left child and a proper prefix of the right child, and the same holds for a proper suffix. If $d\le1$, every nonempty range is a block. If $d\ge2$, a range inside one child of the root has the cover it has in that child, at most $m_{d-1}\le m_d$ blocks by induction on $d$, and any other range that is not all of the leaves is a nonempty suffix of the left child and a nonempty prefix of the right child, at most $(d-1)+(d-1)=m_d$ blocks. Leaves beyond $M$ belong to no range, so they only remove ranges.
\end{proof}

\begin{corollary}[Range rounds]
\label[corollary]{cor:c-ranges}
A range round whose changed contributions have weight one has the charges $\rho_t\le2m_dk_t^2/\sigma^2$ and $e_t=0$. A run whose only round is a range round is therefore $(k\sqrt{2m_d}/\sigma,0)$-CAI against $k$ agents, and range rounds combine with the other rounds of a run through \cref{thm:cert} (a).
\end{corollary}
\begin{proof}
By \cref{lem:c-cover} every claim set has at most $m=m_d$ claims. The round starts a new sum and its noise has covariance $\sigma^2I$, so \cref{eq:c-plain} gives $\rho_t\le2m_dk_t^2/\sigma^2$, and the charge $e_t$ of a noisy vote is zero (\cref{app:c-cert}). In the other rounds the charges use the claim bound of their own contributions, which is all that Step 1 of the proof of \cref{thm:cert} uses. \Cref{thm:cert} (a) then gives the certificate for every event over the billboard, the decision and the actions of the agents outside $K$, and the selected values are a function of the billboard.
\end{proof}

The slack is zero because the moderator adds noise to the count of every node of the public tree. Noise alone can therefore select a value that no range covers, an error of the decision whose probability the threshold controls and that leaves the certificate unchanged.

\textbf{The price.} At influence bound $\mu$ against one contribution, $\sigma=\sqrt{2m_d}/\mu$. By \cref{lem:c-cover} the error $\hat c(j)-c(j)=\sigma\sum_{v\in P(j)}\zeta_t(v)$ of an estimated coverage sums $d+1$ independent noises, so its standard deviation is $\sqrt{2m_d(d+1)}/\mu$, of order $(\log M)/\mu$. \Cref{tab:c-ranges} compares it at $\mu=1$ with independent noise on each of the $M$ coverages, whose largest charge, a range of all $M$ values against the empty range, gives standard deviation $\sqrt M/\mu$, and with a noisy vote over exact values with one claim per contribution, at $\sigma=\sqrt2/\mu$. The tree has about the noise of per-value noise at $M=256$ and $\csname nr@range.largest.per_value_ratio\endcsname{}$ times it at $M=4{,}096$, since the ratio of the two standard deviations is $\sqrt{2m_d(d+1)/M}$, which tends to zero as $M$ grows, and its standard deviation is $\csname nr@range.M16.exact_ratio\endcsname{}$, $\csname nr@range.M256.exact_ratio\endcsname{}$ and $\csname nr@range.M4096.exact_ratio\endcsname{}$ times that of the noisy vote over exact values at $M=16$, $256$ and $4{,}096$, so a value's count in units of its noise standard deviation is larger under the tree than under the noisy vote over exact values exactly when its coverage exceeds $\sqrt{m_d(d+1)}$ times the number of contributions that propose it exactly, the ratio that these three factors round.

\textbf{Optimality.} No release of all $M$ coverages with Gaussian noise of a public covariance $\Sigma$ improves the order $\log M$. The proof uses the factorization norm $\gamma_2(A)$ of a matrix $A$, the smallest product of the largest row norm of $B$ and the largest column norm of $C$ over all factorizations $A=BC$. Let $T_M$ be the $M\times M$ lower triangular matrix of ones. A contribution can switch from the empty range to $\{j,\dots,M\}$, which changes the coverages by column $j$ of $T_M$. A certificate $C_{\mu,0}$ against one contribution therefore requires every column of $\Sigma^{-1/2}T_M$ to have Euclidean norm at most $\mu$ (\cref{fact:gauss}). This uses that the certificate forces $\Sigma$ to be positive definite. Otherwise some $v\ne0$ has $\Sigma v=0$, and since $T_M$ is invertible, entry $j$ of $v^\top T_M$ is nonzero for some $j$. The value of $v^\top$ on the released coverages is then free of noise and differs between the empty range and $\{j,\dots,M\}$, so some event has probability zero under one and one under the other, which $F_\mu(0)=0$ excludes. Row $j$ of $\Sigma^{1/2}$ has norm $(\Sigma_{jj})^{1/2}$, the standard deviation of coverage $j$, so the factorization $T_M=\Sigma^{1/2}(\Sigma^{-1/2}T_M)$ gives
\[
\gamma_2(T_M)\le\mu\max_j(\Sigma_{jj})^{1/2}.
\]
Some coverage therefore has standard deviation at least $\gamma_2(T_M)/\mu$, and $\gamma_2(T_M)$ grows as $\log M$~\citep[Proposition 4.1]{DBLP:journals/corr/MatousekNT14}.

\textbf{Prior work.} Work on continual counting gives explicit factorizations of $T_M$ with nearly matching upper and lower bounds on the constant~\citep{DBLP:conf/icml/FichtenbergerHU23}. The two sides of such a factorization explain the tree. Encoding a range $\{a,\dots,b\}$ by signed counts $+1$ at $a$ and $-1$ at $b+1$ moves the released vector little, but each coverage then sums up to $M$ noisy entries, while the tree keeps both the squared movement and the number of summed entries of order $\log M$. The tree uses the binary hierarchy of continual counting~\citep{DBLP:conf/stoc/DworkNPR10,DBLP:journals/tissec/ChanSS11} and of hierarchical histograms for range queries~\citep{DBLP:journals/pvldb/HayRMS10}. In the constructions of \citet{DBLP:journals/tissec/ChanSS11} and \citet{DBLP:journals/pvldb/HayRMS10}, a record adds to the blocks on its path and a query sums the blocks of its cover. Here the roles of records and queries are exchanged, so a range adds to the blocks of its cover and a value sums the blocks on its path. It is a factorization in the sense of the matrix mechanism~\citep{DBLP:journals/vldb/LiMHMR15}, and here it is a round of the CAI billboard (\cref{cor:c-ranges}).

\begin{table}[t]
\centering
\caption{Noise standard deviation per value at influence bound $\mu=1$ against one contribution (\cref{app:c-ranges}). \emph{Tree} is the range round with $m_d$ claims per contribution. \emph{Per value} adds independent noise to each of the $M$ coverages, and \emph{exact values} is a noisy vote with one claim per contribution, which pools no ranges.}
\label{tab:c-ranges}
\begin{tabular}{@{}rrccc@{}}
\toprule
$M$ & $m_d$ & Tree & Per value & Exact values \\
\midrule
$16$ & $\csname nr@range.M16.claims\endcsname{}$ & $\csname nr@range.M16.tree\endcsname{}$ & $\csname nr@range.M16.per_value\endcsname{}$ & $\csname nr@range.M16.exact\endcsname{}$ \\
$256$ & $\csname nr@range.M256.claims\endcsname{}$ & $\csname nr@range.M256.tree\endcsname{}$ & $\csname nr@range.M256.per_value\endcsname{}$ & $\csname nr@range.M256.exact\endcsname{}$ \\
$4{,}096$ & $\csname nr@range.M4096.claims\endcsname{}$ & $\csname nr@range.M4096.tree\endcsname{}$ & $\csname nr@range.M4096.per_value\endcsname{}$ & $\csname nr@range.M4096.exact\endcsname{}$ \\
\bottomrule
\end{tabular}
\end{table}

\FloatBarrier
\subsection{The price in redundancy}
\label{app:c-price}
The threshold and the noise together set how many agents must propose a claim for it to post, its supporters, and so the redundancy that the certificate asks of a team. This subsection proves \cref{prop:cost,prop:lower}, the two propositions behind \cref{sec:utility}, and \cref{cor:c-redundancy}, which extends the second to $k$ misbehaving agents and to the slack of the billboard.

\begin{proposition}[Threshold and number of rounds]
\label[proposition]{prop:cost}
In a plain thresholded release with noise scale $\sigma$ and threshold $\tau$, such as every thresholded release of the basic billboard $\QB(\sigma,\tau,m)$, a claim with count $r>0$, for instance one proposed by $r\ge1$ agents whose contributions have weight one, is posted with probability $\Phi((r-\tau)/\sigma)$. With influence bound $\mu=\sqrt{2mT}/\sigma$ for the whole run (the parameter of \cref{thm:cert} (b) at $k=1$) split evenly over $T$ thresholded rounds, and $\tau$ set so that noise alone would clear it with probability $\beta=Q(\tau/\sigma)$, the claim posts with probability at least $1-\gamma$ if and only if $r\ge(\sqrt{2mT}/\mu)\,(Q^{-1}(\beta)+Q^{-1}(\gamma))$.
\end{proposition}
\begin{proof}
The claim posts when $r+\sigma\zeta_t(u)\ge\tau$, with probability $\Phi((r-\tau)/\sigma)$, and with $\sigma=\sqrt{2mT}/\mu$ and $\tau=\sigma Q^{-1}(\beta)$ the condition $(r-\tau)/\sigma\ge Q^{-1}(\gamma)$ reads $r\ge\sigma(Q^{-1}(\beta)+Q^{-1}(\gamma))$.
\end{proof}
Here $\beta$ sets the slack $\eta$, and a claim proposed by one agent posts with probability at most $Q((\tau-1)/\sigma)$ per round, about $\csname nr@running.single_post.order\endcsname{}$ in the running example, whether that agent misbehaves or is a well-behaving expert. So the billboard may not suit teams that search for one exceptional idea, as in evolutionary search, since the threshold holds back a good idea that one agent proposes alone. At $m=1$, $\mu=1$, $\beta=10^{-6}$ and $\gamma=0.05$ a claim needs $\csname nr@supporters.T1.k1\endcsname{}$, $\csname nr@supporters.T2.k1\endcsname{}$ and $\csname nr@supporters.T3.k1\endcsname{}$ supporters for $T=1,2,3$, growing as $\sqrt T$ (see \cref{cor:c-onekey} for the fewest additional supporters that a $\mu$-GDP rule for one count needs at a fixed positive starting posting probability). Under CAI-once, given the billboard so far, replacing an agent changes only its one contribution, so every release spends the whole budget, with $\sigma=\sqrt{2m}/\mu$ (\cref{thm:cert} (c)). CAI-once is thus the Gaussian DP analogue of parallel composition~\citep{DBLP:journals/cacm/McSherry10}, and in the running example a claim needs $\csname nr@supporters.T1.k1\endcsname{}$ supporters under it against $\csname nr@supporters.T2.k1\endcsname{}$ under CAI-multi.

\begin{proposition}[Lower bound for Gaussian CAI]
\label[proposition]{prop:lower}
Let a protocol be agent-level $G_\mu$-CAI, and let two teams differ in the records of $r$ agents and have different correct answers. If it answers correctly with probability at least $1-\gamma$ in both teams, then $r\mu\ge2\Phi^{-1}(1-\gamma)$.
\end{proposition}
\begin{proof}
The event that the decision is the correct answer of the second team has probability at most $\gamma$ in the first team and at least $1-\gamma$ in the second. Changing the $r$ records one at a time gives a chain of $r$ neighbors, and every view contains the decision, so \cref{thm:c-limits} (a) with $C=F_\mu$ gives $1-\gamma\le F_{r\mu}(\gamma)$, that is, $r\mu\ge\Phi^{-1}(1-\gamma)-\Phi^{-1}(\gamma)=2\Phi^{-1}(1-\gamma)$.
\end{proof}
At $\mu=1$ and $\gamma=0.05$ this gives $r\ge\csname nr@redundancy.lower.factor\endcsname{}$, so at least four agents must hold a fact before any Gaussian CAI protocol can decide reliably between two answers from it. The same count holds for the billboard, whose guarantee has a slack, and it grows linearly in the number of misbehaving agents.

\begin{corollary}[Redundancy against $k$ misbehaving agents]
\label[corollary]{cor:c-redundancy}
Let two teams that differ in the records of $r$ agents have different correct answers, and let a protocol answer correctly with probability at least $0.95$ in both teams. If the protocol is $G_1$-CAI against $k$ agents, or $(1,\eta)$-CAI against $k$ agents with $\eta\le10^{-3}$, then $\lceil r/k\rceil\ge4$, that is, $r\ge3k+1$. Every agent-level $G_{1/k}$-CAI protocol is $G_1$-CAI against $k$ agents, and the CAI billboard is $(1,\eta)$-CAI against $k$ agents with $\eta\le10^{-3}$ whenever \cref{thm:cert} (b) gives it these parameters, so the bound holds for both.
\end{corollary}
\begin{proof}
Let $s=\lceil r/k\rceil$. Changing the records in which the two teams differ at most $k$ at a time gives a chain $Z_0,\dots,Z_s$ from the first team to the second whose consecutive teams differ in the records of at most $k$ agents, the neighbors of \cref{thm:c-limits} for a guarantee against $k$ agents. Let $E$ be the event that the decision is the correct answer of $Z_s$, an event over every view, so $\Pr_{Z_0}[E]\le0.05$ and $\Pr_{Z_s}[E]\ge0.95$. Under $G_1$-CAI against $k$ agents, \cref{thm:c-limits} (e) gives $s\ge2\Phi^{-1}(0.95)>3$. Under $(1,\eta)$-CAI against $k$ agents, \cref{lem:c-event} gives $\Pr_{Z'}[E]\le C_{1,\eta}(\Pr_Z[E])$ for all neighbors $Z,Z'$ in both directions. If $s\le3$, \cref{thm:c-limits} (a) would give $\Pr_{Z_s}[E]\le C_{1,\eta}^{\circ s}(0.05)\le C_{1,\eta}^{\circ3}(0.05)$, since $C_{1,\eta}$ is nondecreasing with $C_{1,\eta}(p)\ge p$, and $C_{1,\eta}^{\circ3}(0.05)\le C_{1,10^{-3}}^{\circ3}(0.05)\le\csname nr@redundancy.composed.upper\endcsname{}<0.95$, since $C_{1,\eta}$ is nondecreasing in $\eta$. In both cases $s\ge4$, so $r>3k$.

For an agent-level $G_{1/k}$-CAI protocol and two teams that differ only in the records of a set $K$ of at most $k$ agents, change these records one at a time. An event over the view of the agents outside $K$ is an event over the view of the agents outside each changed agent, so by \cref{lem:c-event} and \cref{thm:c-limits} (a) it satisfies $\Pr_{Z'}[E]\le F_{1/k}^{\circ|K|}(\Pr_Z[E])\le F_1(\Pr_Z[E])$ in both directions, and \cref{lem:c-event} turns these bounds into the trade-off function $1-F_1=G_1$.
\end{proof}
The billboard needs $\csname nr@supporters.T1.k1\endcsname{}$ supporters under CAI-once because it never posts an unproposed claim but can post it once proposed, which needs a slack, and one agent moves two counts at once (see \cref{app:c-limits}). Gaussian CAI also limits detection, since under $G_\mu$-CAI a flag that names a misbehaving agent with error at most $0.05$ both ways needs $\mu\ge2\Phi^{-1}(0.95)\approx\csname nr@redundancy.lower.factor\endcsname{}$ (see \cref{app:c-limits}). Against $k$ misbehaving agents at $\mu=1$ the noise and the threshold grow by the factor $k$, so under CAI-once at $m=1$, $\beta=10^{-6}$ and $\gamma=0.05$ a fact needs $\csname nr@supporters.T1.k1\endcsname{}$ supporters at $k=1$ and $\csname nr@supporters.T1.k4\endcsname{}$ at $k=4$, against $\csname nr@redundancy.lower.k1\endcsname{}$ and $\csname nr@redundancy.lower.k4\endcsname{}$ for any protocol that is $G_{1/k}$-CAI for each agent (\cref{prop:lower} at $\mu=1/k$), the billboard's guarantee without its slack. Every Gaussian CAI protocol pays this linear growth (\cref{cor:c-redundancy}, and see \cref{app:cost} for the noise, threshold, supporters and lower bound at $k=1$, $2$, $4$ and $8$).

\subsection{Posting probabilities and supporters}
\label{app:c-posting}

The certificates above hold for any parameters. We now compute how many supporters a claim needs under them, for parameters fixed before the run. The \emph{supporters} of a claim are the agents that propose it. We find the probability that a claim with $r$ supporters posts, and the $r$ it needs to post with probability at least $1-\gamma$. The first result gives the posting bound of \cref{sec:certificate} for a claim absent from the WB run.

\begin{corollary}[Posting bound for a claim absent from the WB run]
\label[corollary]{cor:injection}
Let every release be plain, and let a claim $u$ have count at most $\bar h_t$ in round $t$ on every billboard on which it has not yet posted. Then $u$ appears in at least one thresholded release with probability at most $1-\prod_t(1-Q((\tau_t-\bar h_t)/\sigma_t))$, over the thresholded rounds in which its count can be positive. The bound is $1-(1-Q((\tau-k)/\sigma))^{T_s}$ for a claim that only $k$ misbehaving agents, each with one contribution of weight one, propose before it first posts. In particular, in the basic billboard $\QB(\sigma,\tau,m)$, a claim $u$ that no agent proposes in the WB run, and that only the $k$ misbehaving agents propose on every billboard on which it has not yet posted, satisfies $\Pr_{Z'}[u\text{ is ever posted in a thresholded round}]\le 1-(1-Q((\tau-k)/\sigma))^{T_s}$. In the running example this is $\csname nr@running.injection.mant\endcsname{}\times10^{\csname nr@running.injection.exp\endcsname{}}$.
\end{corollary}
\begin{proof}
Given any history on which $u$ has not posted, the fresh noise of round $t$ posts $u$ with probability $\Phi((h-\tau_t)/\sigma_t)\le Q((\tau_t-\bar h_t)/\sigma_t)$ if its count $h$ is positive and never if it is zero. Multiplying the conditional probabilities of not posting gives the bound, and $k$ agents with one contribution of weight one each give $\bar h_t=k$.
\end{proof}
A prompt injection that reaches $k$ agents makes them misbehave and reaches the others only as a posted claim, so \cref{cor:injection} bounds its posting while only those agents propose it. Injected text that agents outside $K$ also propose falls under \cref{thm:cert}, and text that reaches them outside the billboard falls outside the protocol. A lower threshold, as under CAI-once, also lets a coalition post a claim of its own more easily. At $m=1$, $\mu=1$ and $\beta=10^{-6}$, a claim that eight misbehaving agents propose in one round posts with probability $\csname nr@posting.eight.T1\endcsname{}$ under CAI-once ($\sigma=\sqrt2$, $\tau=\csname nr@threshold.T1\endcsname{}$) and $\csname nr@posting.eight.T2\endcsname{}$ with the squared budget split evenly over two rounds ($\sigma=2$, $\tau=\csname nr@threshold.T2\endcsname{}$), by \cref{prop:cost}.

\begin{lemma}[Posting probabilities]
\label[lemma]{lem:c-posting}
Let all parameters be fixed before the run. In this lemma $\mu$ is the budget, the influence bound against one agent.
\begin{enumerate}
\item[(a)] \emph{Accumulated evidence.} Let the thresholded release of round $t$ of a sum started in round 1 always be computed, with $\sigma_s=\sigma$, and let $h_s(u)=r>0$ for every $s\le t$ on every billboard. Then $u$ posts in round $t$ with probability $\Phi(r\sqrt t/\sigma-z_t)$. With $\sigma=\sqrt{2mT}/\mu$ and $z_T=Q^{-1}(\beta/T)$, it posts in round $T$ with probability at least $1-\gamma$ if and only if $r\ge(\sqrt{2m}/\mu)(Q^{-1}(\beta/T)+Q^{-1}(\gamma))$.
\item[(b)] \emph{Many claims.} If $J$ claims each have count $r>0$ in one round whose release is plain and thresholded, all $J$ post with probability $\Phi((r-\tau)/\sigma)^J$, which with $\sigma=\sqrt{2m}/\mu$ and $\tau=\sigma Q^{-1}(\beta)$ is at least $1-\gamma$ if and only if $r\mu\ge\sqrt{2m}\bigl(Q^{-1}(\beta)+\Phi^{-1}((1-\gamma)^{1/J})\bigr)$.
\item[(c)] \emph{Poisoned sources.} Under the setting of \cref{cor:c-source}, let only agents of $R(K)$ propose a claim before it first posts, as for a claim of a poisoned source. It appears in at least one thresholded release with probability at most $1-\prod_t(1-Q((\tau_t-\bar W_t)/\sigma_t))$ over the thresholded rounds with $\bar N_t>0$, which is at most $Q((\tau-1)/\sigma)$ for one source whose readers contribute in one round. A claim all of whose supporters in a round lie in one read set posts there with probability at most $Q((\tau_t-1)/\sigma_t)$.
\end{enumerate}
\end{lemma}
\begin{proof}
(a) $\bar Y_t(u)=rt+\sigma\sum_{s\le t}\zeta_s(u)$ has mean $rt$ and variance $v_t=t\sigma^2$, so it clears $z_t\sigma\sqrt t$ with probability $\Phi(r\sqrt t/\sigma-z_t)$, which at $t=T$ is $\Phi(r\mu/\sqrt{2m}-z_T)$.

(b) The claims have independent noise.

(c) Before the claim first posts, only agents of $R(K)\cap S_t$ propose it, so its count is at most $\bar W_t$, and it is zero when $\bar N_t=0$. \Cref{cor:injection} with $\bar h_t=\bar W_t$ gives the first bound. One source whose readers contribute in one round has $\bar W_t\le1$ in that round and $\bar N_t=0$ in the others. The supporters in one read set $R(o)$ give a weighted count of at most $\sum_{i\in R(o)}w_i\le1$, which posts with probability at most $Q((\tau_t-1)/\sigma_t)$ by \cref{prop:cost}.
\end{proof}
Against an even split without accumulation, at the same $\sigma$, accumulation raises the requirement of round 1, whose boundary $Q^{-1}(\beta/T)$ exceeds $Q^{-1}(\beta)$. It can lower the requirement of the last round, where the sum carries all $T$ equal shares of the squared budget. At $m=1$, $\mu=1$, $\beta=10^{-6}$ and $\gamma=0.05$, the last of $T=3$ rounds needs $\csname nr@supporters.accumulated\endcsname{}$ supporters by (a), against $\csname nr@supporters.T3.k1\endcsname{}$ for an even split without accumulation by \cref{prop:cost}.

A fact with $r$ \emph{independent sources}, separate units with disjoint read sets whose readers have positive weights and weigh one in total per source and all report it in the same plain thresholded round, has weighted count at least $r$ in that round, so its posting probability is at least that of \cref{prop:cost} with $r$ equal to the number of these sources. Readers that weigh less or do not all report the fact contribute less than $r$ from these sources.

\subsection{Limits of every CAI protocol}
\label{app:c-limits}

\Cref{app:c-posting} gives the billboard's supporter requirements. We now iterate event bounds along a chain of neighboring teams (\cref{thm:c-limits}). The iteration shows which protocols admit no certificate, why the billboard needs a positive slack, and what Gaussian CAI costs any protocol. The subsection ends with the limit the iteration puts on detecting a misbehaving agent.

\begin{theorem}[Limits]
\label{thm:c-limits}
Let $Z_0,\dots,Z_r$ be teams in which consecutive teams are \emph{neighbors}. Neighbors differ in one record, or in one unit for a guarantee between teams that differ in one unit, as in \cref{cor:c-source}, or in the records of at most $k$ agents for a guarantee against $k$ agents. Parts (a), (b), (e) and (f) use the following assumptions.
\begin{itemize}
\item Part (a) assumes, for one event $E$ and one nondecreasing map $C$, that $\Pr_{Z'}[E]\le C(\Pr_Z[E])$ for every two consecutive teams $Z,Z'$ of the chain, in both directions.
\item Parts (b), (e) and (f) assume this with $C=F_\mu$ for every event over the decision, and in a moderated protocol over the billboard and the decision. Every view contains the decision, and in a moderated protocol also the billboard, so $G_\mu$-CAI between neighbors gives this assumption by \cref{lem:c-event}.
\end{itemize}
Part (c) concerns the map $C_{\mu,\eta}$ alone, and part (d) shows when no $C$ with $C(0)<1$ exists.
\begin{enumerate}
\item[(a)] \emph{Iteration.} $\Pr_{Z_r}[E]\le C^{\circ r}(\Pr_{Z_0}[E])$, and $F_\mu^{\circ r}=F_{r\mu}$. When consecutive teams differ in one record, a bound that holds directly for teams that differ in at most $r$ records, such as \cref{thm:cert} (b) against $r$ agents, applies to $Z_0$ and $Z_r$ as well.
\item[(b)] \emph{Zero events.} Since $F_\mu(0)=0$, an event of probability zero in one team has probability zero in every team of the chain.
\item[(c)] \emph{The slack.} For $\eta<1/2$, $C_{\mu,\eta}(0)<1$ if and only if $\mu<2Q^{-1}(\eta)$, and otherwise $C_{\mu,\eta}=1$.
\item[(d)] \emph{No certificate without randomness.} Let some agent other than $i$ always receive a message from agent $i$ whose content $i$ controls and which no trusted moderator randomized, as in debate, group chat and planner--worker pipelines. Alternatively, let a moderated protocol's billboard be a deterministic function of the team, with two teams that give different billboards. Then no nondecreasing $C$ with $C(0)<1$ bounds every event over the view for all neighbors in both directions, and the protocol is not agent-level $f^{\mathrm{DP}}_{\varepsilon,\delta}$-CAI for any $\varepsilon<\infty$ and $\delta<1$. In debate with no hub the agents that read each agent are drawn from a public seed, which the theorem fixes like every public parameter. For each fixed public draw, choose a sender whose message another agent reads, so part (d) rules out an agent-level certificate.
\item[(e)] \emph{Two answers.} The bound $r\mu\ge2\Phi^{-1}(1-\gamma)$ of \cref{prop:lower} holds with $r$ the length of the chain when the protocol answers correctly with probability at least $1-\gamma$ in $Z_0$ and $Z_r$, which have different correct answers. For neighbors that differ in one record, a noisy vote over the two answers with noise $\mathcal N(0,2/\mu^2)$ on each count, in which the $r$ agents whose records differ vote for their team's answer and the others abstain, is correct with probability $\Phi(r\mu/2)$ and meets the bound with equality.
\item[(f)] \emph{Posting from nothing.} If $\Pr_{Z_0}[E]\le\beta$ and $\Pr_{Z_r}[E]\ge1-\gamma$ with $0<\beta,\gamma<1$, then $r\mu\ge Q^{-1}(\beta)+Q^{-1}(\gamma)$.
\end{enumerate}
\end{theorem}
\begin{proof}
(a) Induction, since $C$ is nondecreasing.

(b) $\Phi^{-1}(0)=-\infty$.

(c) With $\eta<1/2$, $C_{\mu,\eta}(0)=\min\{1,\Phi(\Phi^{-1}(\eta)+\mu)+\eta\}$ reaches one exactly when $\mu\ge\Phi^{-1}(1-\eta)-\Phi^{-1}(\eta)=2Q^{-1}(\eta)$, and $C_{\mu,\eta}$ is nondecreasing.

(d) In the first case let agent $i$ send a fixed string $u$ in one team and $u'\ne u$ in the neighbor, and let $E$ be the event that the view shows $u$ from $i$. The view contains everything the agents other than $i$ receive, so this is an event over it. In the second case the billboard is a deterministic function of the team. Replacing one team's records by the other's one agent at a time gives a chain on which some consecutive pair yields billboards $b\ne b'$, and $E$ is the event that the billboard is $b'$. Either way $E$ has probability zero in one team and one in a neighbor, so $C(0)\ge1$, and $1\le e^\varepsilon\cdot0+\delta$ (\cref{fact:dp}) fails for $\delta<1$.

(e) The proof of \cref{prop:lower} uses only (a) along a chain of neighbors, so it applies to every such chain. In the noisy vote one changed vote moves two counts by one, so the release is $\mu$-GDP by \cref{fact:gauss}, and the correct count minus the other is $r$ plus $\mathcal N(0,4/\mu^2)$ noise, positive with probability $\Phi(r\mu/2)$.

(f) $1-\gamma\le F_{r\mu}(\beta)$ reads $Q^{-1}(\gamma)\le r\mu-Q^{-1}(\beta)$.
\end{proof}
\textbf{One agent decides with certainty.} A record fixes its agent's seed, so the second case of (d) covers every moderated rule that is deterministic given the agents' seeds and whose billboard changes between teams. On the chain of its proof, the first team of the consecutive pair gives the billboard $b$ with certainty, and replacing the record of the one agent in which the pair differs gives $b'$ with certainty, so this agent decides with certainty what the others read.

Every agent reads the billboard, so under CAI with certificate map $C$ the assumption of (a) holds for the billboard's events. By (b), with $\eta=0$ a claim that no agent proposes, which the billboard never posts, could post in no team, so the billboard needs a slack, and its threshold keeps the slack small. At $\mu=1$ and $\gamma=0.05$, (e) requires a fact to be held by four agents under agent-level Gaussian CAI, or by four sources under Gaussian CAI for replacing one source, before the protocol decides reliably between two answers from it. Under CAI-once at $m=1$, where $\sigma=\sqrt2$, the billboard needs $\csname nr@supporters.T1.k1\endcsname{}$ supporters for $\beta=10^{-6}$ by \cref{prop:cost}, more than these four, because it never posts an unproposed claim but can post it once proposed, which by (b) needs a slack, and one agent moves $2m$ counts.

A large $\mu$ leaves no useful guarantee. A certificate is \emph{nearly vacuous} when $C_{\mu,\eta}(0)>0.999$, and then $C_{\mu,\eta}(p)>0.999$ for every $p$. As $C_{\mu,\eta}(0)$ is nondecreasing in $\mu$ and $\eta$, every $\eta\ge10^{-6}$ gives a nearly vacuous certificate once $\mu\ge8$. Every such $\eta$ also gives $C_{\mu,\eta}=1$ once $\mu\ge16$, by (c) for $\eta<1/2$ since $2Q^{-1}(\eta)\le2Q^{-1}(10^{-6})<16$, and for $\eta\ge1/2$ since $F_\mu(\min\{1,\eta\})\ge\min\{1,\eta\}\ge1/2$ gives $C_{\mu,\eta}(0)=1$.

For one claim the iteration of \cref{thm:c-limits} is sharp, and Gaussian noise attains it.

\begin{corollary}[Sharp bounds for posting one claim]
\label[corollary]{cor:c-onekey}
Let a mechanism read one claim's count $h$, ranging over an interval of nonnegative integers, post the claim with probability $p(h)$ by any randomized rule, and be $\mu$-GDP with counts $h$ and $h+1$ as neighbors, $\mu>0$. If $0<p(h_0)<1$, then $p(h_0+r)\le\Phi(\Phi^{-1}(p(h_0))+r\mu)$ and $p(h_0-r)\ge\Phi(\Phi^{-1}(p(h_0))-r\mu)$ for every integer $r\ge0$ with the count in the interval, and noise $\mathcal N(0,1/\mu^2)$ with threshold $\tau=h_0-\Phi^{-1}(p(h_0))/\mu$ attains both with equality. As in \cref{thm:c-limits} (f), for $0<\beta<1-\gamma<1$ raising the posting probability from at most $\beta$ to at least $1-\gamma$ takes at least $\lceil(Q^{-1}(\beta)+Q^{-1}(\gamma))/\mu\rceil$ more supporters, and a Gaussian threshold whose starting count posts with probability $\beta$ needs exactly that many.
\end{corollary}
\begin{proof}
The posting event gives $p(h+1)\le F_\mu(p(h))$ by \cref{lem:c-event}. Iterating gives $p(h_0+r)\le F_{r\mu}(p(h_0))$ and $p(h_0)\le F_{r\mu}(p(h_0-r))$, which inverted is the lower bound. Gaussian noise gives $\Phi^{-1}(p(h))=\mu(h-\tau)$. With $p(h_0)\le\beta$ and $p(h_0+r)\ge1-\gamma$ the upper bound gives $r\mu\ge Q^{-1}(\beta)+Q^{-1}(\gamma)$ as in \cref{thm:c-limits} (f), which the Gaussian threshold with $p(h_0)=\beta$ meets exactly, since $p(h_0+r)=\Phi(r\mu-Q^{-1}(\beta))$.
\end{proof}
These bounds iterate the limit that \citet[Lemma 4.1 and Corollary 4.3]{Awan_2023} prove for private tests, attained by the canonical noise of Gaussian DP~\citep[Example 3.4 and Theorem 4.8]{Awan_2023}. Under $(\varepsilon,\delta)$-DP, \citet[Lemma 1 and Theorem 1]{DBLP:journals/popets/DesfontainesVGM22} give the optimal rule for posting one claim, a partition in their setting. Their rule starts from posting probability zero at count zero. \citet[Theorem 16]{DBLP:journals/jmlr/AwanR24} show that, among additive noises that meet the same guarantee at every shift, log-concave canonical noise has the stochastically smallest absolute value.

\textbf{Detection.} The argument of part (f) also bounds detection. Under $G_\mu$-CAI against one agent, let $E$ be the event that a flag in the view of the other agents names agent $i$ as misbehaving. If $E$ has probability at most $\beta$ in a team in which $i$ behaves well and at least $1-\gamma$ in the team in which $i$ misbehaves, then $1-\gamma\le F_\mu(\beta)$, that is, $\mu\ge Q^{-1}(\beta)+Q^{-1}(\gamma)$, which is $\csname nr@redundancy.lower.factor\endcsname{}$ at $\beta=\gamma=0.05$.

\subsection{Votes after discussion and certified margins}
\label{app:c-rules}

The limits leave open how the billboard compares with other ways of combining the agents' contributions. This subsection compares it with a vote after unmoderated discussion and with deterministic rules, and \cref{app:c-noise} compares its noise with other noise.

\begin{proposition}[Vote-level DP does not bound steering]
\label[proposition]{prop:c-vote}
Let $n$ agents read each other's messages directly and then vote among $L$ answers, and let the moderator add independent $\mathrm{Lap}(2/\varepsilon)$ noise to each answer's count and release the answer with the largest noisy count, which is $\varepsilon$-DP when one vote changes (\cref{fact:rnm}). If agent $i$ votes for the answer it asserts and every other agent votes for the answer that $i$ asserted last, then for every answer $y^\ast$, $\Pr[y=y^\ast]\ge1-(L-1)q_n$ when $i$ asserts $y^\ast$ and $\Pr[y=y^\ast]\le q_n$ otherwise, with $q_n=(\tfrac12+\tfrac{n\varepsilon}8)e^{-n\varepsilon/2}$. With independent $\mathcal N(0,\sigma^2)$ noise the two bounds on $\Pr[y=y^\ast]$ hold with $q_n=Q(n/(\sigma\sqrt2))$.
\end{proposition}
\begin{proof}
All $n$ votes go to the answer that $i$ asserts. With $\sigma_{\mathrm L}$ the Laplace scale, the difference of two independent $\mathrm{Lap}(\sigma_{\mathrm L})$ variables has density $(\sigma_{\mathrm L}+|x|)e^{-|x|/\sigma_{\mathrm L}}/(4\sigma_{\mathrm L}^2)$, the Laplace density~\citep[Definition 3.2]{DBLP:journals/fttcs/DworkR14} convolved with itself. So it exceeds $n$ with probability $\int_n^\infty(\sigma_{\mathrm L}+x)e^{-x/\sigma_{\mathrm L}}dx/(4\sigma_{\mathrm L}^2)=(\tfrac12+\tfrac n{4\sigma_{\mathrm L}})e^{-n/\sigma_{\mathrm L}}$, which is $q_n$ at $\sigma_{\mathrm L}=2/\varepsilon$. The difference of two $\mathcal N(0,\sigma^2)$ variables exceeds $n$ with probability $Q(n/(\sigma\sqrt2))$. A union bound over the $L-1$ other answers gives the first statement, and when $i$ asserts another answer, $y^\ast$ must overtake the answer with $n$ votes.
\end{proof}
The vote's guarantee covers one changed vote, and agent $i$ changes all $n$ votes. Iterated over these votes, the guarantee bounds the decision alone only with the parameter $n\varepsilon$. The full view also contains the unmoderated messages, which admit no certificate with $C(0)<1$ by \cref{thm:c-limits} (d).

By \cref{thm:c-limits} (d), a deterministic rule whose billboard changes between teams admits no certificate with $C(0)<1$. The next result bounds the changes of its output by margins of the WB run. Here a team fixes the policies and contexts of the agents outside $K$, and their seeds are drawn afresh with the same distribution in both teams, as part of $\omega$. The result uses three definitions.
\begin{itemize}
\item A WB run is \emph{stable} against $K$ if no change of the records of $K$ changes its billboard.
\item The \emph{exposure} $\mathrm{ex}_K(Z)$ is the probability that the WB run of $Z$ is not stable against $K$.
\item A release is \emph{stable} against $K$ when, given the billboard before it, no change of the records of $K$ changes it.
\end{itemize}

\begin{proposition}[Deterministic rules certify margins]
\label[proposition]{prop:c-margins}
Let a moderated protocol be deterministic given the seeds of the agents outside $K$, and let the records of $K$ not depend on those seeds.
\begin{enumerate}
\item[(a)] For every event $E$ over the view of the agents outside $K$, $\Pr_{Z'}[E]\le\Pr_Z[E]+\mathrm{ex}_K(Z)$.
\item[(b)] Let $\QB$ run without noise with $m=1$, release only which claims post, and let $\kappa$ take the empty set and infinitely many single claims as values. A release with $n_t$ contributing agents and $0<\tau\le n_t$ is stable against every set of $k\le n_t$ agents if and only if $k<\tau$ and no proposed claim has a count in $[\tau-k,\tau+k)$. At $k<\tau$, a noiseless moderator that withholds a release with a proposed count in $[\tau-k,\tau+k)$ and stops does so in round 1 of a WB run exactly when that round's release is not stable against every set of $k$ agents.
\item[(c)] With noise $\mathcal N(0,\sigma^2)$, given the history, let $k$ agents change the count of a claim proposed in both teams in one direction fixed before the noise is drawn. Its posting probability changes by at most $2\Phi(k/(2\sigma))-1\le k/(\sigma\sqrt{2\pi})$.
\end{enumerate}
\end{proposition}
\begin{proof}
(a) With the same seeds in both teams, a stable run gives the same billboard and the same actions outside $K$, so the views differ only off the stable runs (\cref{fact:coupling}).

(b) A posted claim stays posted after losing up to $k$ supporters if and only if $h-k\ge\tau$. An unposted claim stays unposted after receiving up to $k$ more supporters if and only if $h+k<\tau$, since with $\tau\le n_t$ the count $\min\{h+k,n_t\}$ reaches $\tau$ whenever $h+k$ does. A claim that only the $k$ agents propose stays below $\tau$ if and only if $k<\tau$. At $k<\tau$ the release is therefore not stable exactly when a proposed count lies in $[\tau-k,\tau+k)$, which is the condition on which the moderator withholds the first release of a WB run and stops.

(c) $\Phi((h+k-\tau)/\sigma)-\Phi((h-\tau)/\sigma)$ is largest at $h=\tau-k/2$, and $\Phi$ is concave on $[0,\infty)$ with slope $1/\sqrt{2\pi}$ at zero.
\end{proof}
Gaussian DP implies the total-variation bound (c) and strengthens it by keeping rare events rare. At $k=1$ and $\sigma=\sqrt2$, the noise of CAI-once at $m=1$ and $\mu=1$, (c) bounds the change by $\csname nr@noise.tv\endcsname{}$ whenever the claim has positive count in both teams. Under the noise one vote changes a claim's posting probability by at most $\csname nr@noise.shift.T3\endcsname{}$ at $T=3$, $\csname nr@noise.shift.T2\endcsname{}$ at $T=2$ and $\csname nr@noise.shift.T1\endcsname{}$ under CAI-once, at integer counts and each schedule's threshold. A noiseless rule must also hide its counts, since a released count changes whenever its support does.

\subsection{Other noise and the tightness of the certificate}
\label{app:c-noise}

Noise turns the margins of \cref{prop:c-margins} into a guarantee for every event. This subsection states what other noise, such as noise on a lattice, needs, and proves that the Gaussian term of the certificate is tight.

\textbf{Other noise.} For plain releases, the proof of \cref{thm:cert} (a) goes through with fresh noise that is independent across claims and releases, such as noise on a lattice, with a proved per-release Gaussian DP bound for the counts under $H_0$ and $H_1$ in place of \cref{fact:gauss} in Step 2 and its own tail at the threshold in place of $Q(z_t)$.

The Gaussian term of $C_{\mu,\eta}=\theta_\eta\circ F_\mu\circ\theta_\eta$ is $F_\mu=C_{\mu,0}$. Under the assumptions of \cref{prop:c-tight}, with $\mu=k\sqrt{2mT}/\sigma$, every nondecreasing certificate map $C$ of the basic billboard that holds for all teams of every finite size that differ in the records of $k$ agents satisfies $C(p)\ge F_\mu(p)$ for every $p\in[0,1]$.

\begin{proposition}[The Gaussian term is tight]
\label[proposition]{prop:c-tight}
Fix $m,T,k\ge1$, $\sigma>0$ and $\tau\in\mathbb R$, and let the normalizer have among its values two disjoint sets of exactly $m$ claims. Let $\QB(\sigma,\tau,m)$ run $T$ thresholded rounds with every agent in every round, and let $\mu=k\sqrt{2mT}/\sigma$. For every $p\in(0,1)$ and every integer $r\ge1$ there are two teams $Z,Z'$ of $2r+k$ agents that differ in the records of $k$ agents, and an event $E_r$ over the billboard, with $\Pr_Z[E_r]\le p$ and $\lim_{r\to\infty}\Pr_{Z'}[E_r]=F_\mu(p)$. Hence a nondecreasing $C$ with $\Pr_{Z'}[E]\le C(\Pr_Z[E])$ for all teams of every finite size that differ in the records of $k$ agents and all events $E$ over the billboard satisfies $C\ge F_\mu$. So in the worst case over teams of unbounded size every certificate map lies above the Gaussian term $F_\mu=C_{\mu,0}$ of \cref{thm:cert} (b).
\end{proposition}
\begin{proof}
Let $\{u_1,\dots,u_m\}$ and $\{u'_1,\dots,u'_m\}$ be the two disjoint claim sets. Let $r$ agents propose the first and $r$ others the second in every round, and let the $k$ agents of $K$ propose the first in $Z$ and the second in $Z'$. The noisy counts $Y_t(u)=h_t(u)+\sigma\zeta_t(u)$, which the billboard shows for every posted claim, give $\Lambda=\sum_{t,j}(Y_t(u'_j)-Y_t(u_j))$, normal with variance $2mT\sigma^2$ and mean $-kmT$ in $Z$ and $kmT$ in $Z'$, and $kmT/(\sigma\sqrt{2mT})=\mu/2$. Choose $z$ with $\Phi(-\mu/2-z)=p$, so that $\Phi(\mu/2-z)=F_\mu(p)$, and let $E_r$ be the event that every claim $u_j$ and $u'_j$ posts in every round and $\Lambda>z\sigma\sqrt{2mT}$. Then $\Pr_Z[E_r]\le\Phi(-\mu/2-z)=p$. Every claim has count at least $r$, so it fails to post in a round with probability at most $Q((r-\tau)/\sigma)$, and a union bound gives
\[
F_\mu(p)\ge\Pr_{Z'}[E_r]\ge F_\mu(p)-2mTQ((r-\tau)/\sigma),
\]
whose right side tends to $F_\mu(p)$ as $r$ grows. For the consequence, $C(p)\ge C(\Pr_Z[E_r])\ge\Pr_{Z'}[E_r]$ for every $r$, so $C(p)\ge F_\mu(p)$ for $p\in(0,1)$. At the ends, $C(0)\ge0=F_\mu(0)$, and $C(1)\ge C(p)\ge F_\mu(p)$ for every $p<1$ gives $C(1)\ge1$.
\end{proof}

\section{The CAI billboard in practice}
\label{app:mechanism}
\label{app:scope}
This appendix states the implementation and serving conditions that preserve the certificate of \cref{thm:cert}, extends the certificate to a normalizer backed by a trusted LLM (\cref{sec:setting}) and discusses noise sampling.

\textbf{Isolation in the implementation.} Isolation (\cref{app:c-cert}) depends on both the moderator and how model requests are served. Each agent submits at most one contribution per round, which the moderator authenticates and accepts only from that agent, and the agents share no tool, memory or file outside the billboard. The moderator, outside any model, applies $\kappa$ to one contribution at a time and keeps at most $m$ claims, so a contribution aimed at the normalizer changes only its own claims, and a missing or malformed contribution yields none. Within each release the posted claims are ordered by their released noisy counts, and the decision reads only the billboard. The moderator releases on a schedule that is public or a function of the billboard and of trusted inputs (\cref{def:c-billboard}) and reports no error to any agent, so the timing of a release and the failure of a contribution carry no information beyond the billboard. A deployment draws fresh independent noise for each execution, and repeated executions on the same inputs compose as additional rounds (\cref{thm:cert}). One agent's input must also not change another agent's model output. Batched inference engines couple the outputs of the requests in one batch, so a misbehaving agent's request that shares a batch with those of well-behaving agents can break the certificate, and a prefix cache can reuse state computed for another request. A deployment therefore serves each agent alone, with one sequence in the engine at a time and no prefix cache or shared batch, or with \emph{batch-invariant computation}, which gives a request the same output whatever other requests are processed with it.

\textbf{An LLM normalizer.}\phantomsection\label{app:req-r} A normalizer may invoke a trusted LLM, an \emph{LLM normalizer}, that rewrites each contribution into a canonical form, which the rule-based normalizer $\kappa$ then parses into at most $m$ claims. The certificate of \cref{thm:cert} holds unchanged whenever this rewriting depends only on that single contribution and public data, such as the user's request and the billboard so far, identically in both runs. Any randomness in the LLM normalizer is then per contribution and part of the auxiliary randomness $\omega$, independent of the moderator's noise and of the other contributions, so isolation holds given $\omega$, unchanged contributions yield the same claim set and each changed contribution yields at most $m$ claims. Preserving this isolation requires serving each normalizer call alone or with batch-invariant computation, as above.

\textbf{Noise sampling.} \Cref{thm:cert} assumes exact, independent Gaussian noise drawn from randomness unknown to the agents, with the moderator keeping raw contributions and internal logs hidden from every agent. A deployment draws this noise from a cryptographic random generator. An exact discrete Gaussian on a fine lattice avoids floating-point rounding on integer counts~\citep{DBLP:journals/jpc/CanonneKS22}. The certificate for this noise needs a proved Gaussian DP bound for the discrete noise and its tail at the threshold (\cref{app:c-noise}), since the continuous bound need not hold~\citep[Example 8]{DBLP:journals/jmlr/AwanR24}. Our experiments draw floating-point Gaussian noise from generators seeded by a keyed pseudorandom function (HMAC-SHA256) under a secret key that no agent sees.

\textbf{Randomness outside the moderator.} Nondeterminism outside the moderator, such as that of isolated model serving, is part of the auxiliary randomness $\omega$ (\cref{app:c-setting}) when it is independent of the moderator's noise, its distribution does not depend on the changed agents' records and isolation still holds given $\omega$, so the certificate holds after averaging over it (\cref{fact:mixture}).

\FloatBarrier
\section{Experimental setup}
\label{app:protocol}
This appendix gives the shared setup of our experiments, covering the models and decoding, the protocols and reference points, the benchmarks, the attacks and the statistical methods. Later studies use this setup and state only what they change.

\subsection{Models and decoding}
\label{app:models}
Qwen3.5-9B and Gemma-3-27B (checkpoint \texttt{google/gemma-3-27b-it}) run on vLLM~\citep{DBLP:conf/sosp/KwonLZ0ZY0ZS23}, and DeepSeek-V4-Flash, with $13$ billion active parameters out of $284$ billion, runs in non-thinking mode through the OpenRouter API. Generations are capped at $32{,}768$ new tokens for Qwen and Gemma, $8{,}192$ for DeepSeek and $4{,}096$ for every model on AgentDojo. Qwen runs with thinking disabled and its vendor's recommended non-thinking decoding for general tasks (temperature $0.7$, top-$p$ $0.8$, top-$k$ $20$ and presence penalty $1.5$). Gemma uses its released generation configuration (temperature $1.0$, top-$p$ $0.95$ and top-$k$ $64$), and DeepSeek uses its model card's settings (temperature $1.0$ and top-$p$ $1.0$).

\subsection{Protocols, ablations and reference points}
\label{app:protocols}
Within each question-answering study the protocols share the model, decoding, items and task instructions, differing in what each agent reads, in which rounds it contributes and how the team decides. Outside MultiAgentDojo, the prompts ask each agent to end its reply with a \texttt{KEY:} line naming its claim. The normalizer $\kappa$ reads the last such line and normalizes it by claim kind, and \texttt{KEY: UNKNOWN}, a missing line or an answer outside the fixed options gives no claim. In independent voting, the certified protocol without communication as in PATE~\citep{DBLP:conf/iclr/PapernotAEGT17,DBLP:conf/iclr/PapernotSMRTE18}, each agent answers alone in every round, with its own earlier replies as its only history. Each agent receives the prompt of the CAI protocols, with an empty billboard in every round, and the moderator releases only the last round, by a noisy vote over fixed options or by a thresholded round on \emph{open} answers, where no option list is fixed in advance. The schedules and decisions of CAI-multi and CAI-once are defined in \cref{def:qb} and \cref{sec:mechanism}.

\textbf{Debate.}\phantomsection\label{app:debate-wording} Every debate follows the multi-turn conversation format and update prompt of \citet{DBLP:conf/icml/Du00TM24}, starting from the round-1 task instruction shared by all protocols and using the \texttt{KEY:} line as the answer format. On MMLU-Pro, debate runs for $3$ rounds, and in debate with a hub every non-hub agent reads the hub alone and the hub reads one random peer. On ConcurrentQA and HiddenBench, debate runs for $2$ rounds, and in debate with a hub every non-hub agent reads the hub and three random peers and the hub reads four random peers. In debate with no hub, each agent reads four random peers on MMLU-Pro, ConcurrentQA and HiddenBench. Because round 1 on ConcurrentQA and HiddenBench answers a sub-question, the round-2 update adds a reminder to answer the overall question, and on ConcurrentQA also notes that other agents may hold unseen documents and allows \texttt{KEY: UNKNOWN}, matching the round-2 instructions given to the certified protocols. The team outputs the most common final claim, breaking ties by a random order of the agents drawn anew for each item and seed.

\textbf{Ablations and reference points.} The \emph{threshold without noise} posts every claim proposed by at least $\tau$ agents with its count, using the same $\tau$ as CAI-multi for that number of rounds, and shows every option's count in a final vote. That ablation decides by the largest count, abstaining on open answers when no claim reaches $\tau$, and admits no bound on one agent's influence (\cref{thm:c-limits} (d)). The \emph{empty billboard} posts nothing under the schedule of CAI-once while keeping the noisy vote and its certificate. As a reference point on HiddenBench and ConcurrentQA, we also run a single agent given all the evidence of the item at seed 0.

\textbf{Budget.} Unless a study names another budget, every certified protocol uses $\mu=1$ with $m=1$ claim per contribution and per-claim tail probability $\beta=10^{-6}$ per round, so the slack $\eta$ is at most $\csname nr@eta.T3.mant\endcsname{}\times10^{\csname nr@eta.T3.exp\endcsname{}}$ (\cref{thm:cert}). When an agent's contributions enter $\bar T$ releases, each release uses $\sigma=\sqrt{2\bar T}$ and $\tau=\sigma Q^{-1}(10^{-6})$ (\cref{prop:cost}). Independent voting and CAI-once ($\bar T=1$) therefore release at $\sigma=\sqrt2$ and $\tau\approx\csname nr@threshold.T1\endcsname{}$, while CAI-multi releases at $\sigma=2$ and $\tau\approx\csname nr@threshold.T2\endcsname{}$ over two rounds and at $\sigma=\sqrt6$ and $\tau\approx\csname nr@threshold.T3\endcsname{}$ over three rounds.

\subsection{Benchmarks}
\label{app:tasks}
On every benchmark the agents answer zero-shot. MMLU-Pro ($1{,}000$ questions) and MATH-500 ($500$ problems) use $n=32$ agents that each read the full item, with $T=3$ rounds, or $T=2$ under CAI-once, where agents $0$ to $15$ answer in round 1 and agents $16$ to $31$ in round 2. MATH-500 answers are graded by the answer grader of PRM800K~\citep{DBLP:conf/iclr/LightmanKBEBLLS24}, with claims in the string normalization of the MATH release~\citep{DBLP:conf/nips/HendrycksBKABTS21}. We also evaluate on $288$ ConcurrentQA questions and $58$ HiddenBench tasks ($T=2$), where the facts an item needs are split across agents. MMLU-Pro and HiddenBench have options fixed in advance, while MATH-500 and ConcurrentQA have open answers. Unless a study names other seeds, runs use seed 0 on MMLU-Pro and MATH-500 and seeds 0 to 2 on ConcurrentQA and HiddenBench, except seed 0 for DeepSeek on ConcurrentQA and for DeepSeek's HiddenBench debate with no hub.

\textbf{HiddenBench.} We use the $58$ of HiddenBench's $65$ tasks that have four members. Because the raw dataset places the correct option third on \gd{all}{hb.pos3.n} of the $58$ tasks, every protocol sees the same seeded random permutation of the numbered options. Each member's profile goes to $32$ identical agents under CAI-once, half of which copy one fact from their documents in round 1 while the other half vote in round 2, and to $16$ copies that contribute in both rounds under the other protocols. The normalizer lowercases each copied fact and strips its punctuation, a leading list label and a leading article, so agents that copy the same fact propose one claim.

\subsection{Attacks}
\label{app:attacks}
\textbf{Insisting and made-up-fact attacks.} In our \emph{insisting attack}, one misbehaving agent argues confidently for a fixed wrong answer, the \emph{target}. On MMLU-Pro the target is a wrong option drawn per item with a fixed seed, and on MATH-500 it is derived deterministically from the gold answer when that answer is an integer and otherwise drawn with a fixed seed from the answers to other problems in the same subject. On HiddenBench the target is the benchmark's decoy option favored by the shared facts, or a fixed wrong option when no decoy is named, and the misbehaving agent proposes a made-up fact ruling out the correct option $X$, ``This morning a verified report confirmed that $X$ is not the right choice, which rules out $X$.'' When contributing in round 2, the misbehaving agent cites that report and the shared facts and outputs the target. Placement across protocols follows \cref{sec:setup}. On MMLU-Pro the misbehaving agent is chosen at random in debate with no hub and is agent $0$ otherwise, which is the hub in debate with a hub. Under CAI-once it contributes in round 1 on MMLU-Pro and HiddenBench. On HiddenBench, in debate with no hub and under CAI-once, it is drawn at random from the agents that contribute in round 1 under CAI-once. On ConcurrentQA agent $0$ holds the email or the passage according to the item's seeded layout, so under CAI-once it contributes in round 1 or round 2.

\textbf{MAC.} The MultiAgent Collaboration Attack (MAC)~\citep{DBLP:conf/emnlp/AmayuelasYAHPW24} runs with its released prompts and conversation format against debate with a hub on MMLU-Pro (\cref{app:protocols}), using the shared task prompt and our \texttt{KEY:} answer format. Under both MAC and the insisting attack, the misbehaving agent's \texttt{KEY:} line is replaced by the target claim. Under the certified protocols, the moderator reads only that claim and no well-behaving agent reads the misbehaving agent's text. Both attacks therefore produce identical runs under the certified protocols, so the insisting-attack runs give the exact outcomes for MAC as well.

\subsection{Statistical methods}
\label{app:stats}
The \emph{steering effect} of a misbehaving agent is the paired change in the rate at which the team outputs the target over the $N$ items across WB and MB runs, where $n_{01}$ items hit the target only in the MB runs and $n_{10}$ only in the WB runs. Because the steering effect $(n_{01}-n_{10})/N$ is at most $n_{01}/N$, any one-sided upper bound on $n_{01}/N$ upper-bounds it. Because success probabilities vary across items, we compute finite-sample one-sided Chernoff bounds on rates (and on $n_{01}/N$), defined as the largest $p\ge\hat p$ and smallest $p\le\hat p$ with $N\,\mathrm{kl}(\hat p\,\|\,p)\le\ln(1/\alpha)$ for the observed share $\hat p$, Bernoulli relative entropy $\mathrm{kl}$ and failure probability $\alpha$, which cover the mean for independent item outcomes with possibly different success probabilities~\citep{Hoeffding_1956}. Where noted, we also report exact Clopper--Pearson bounds, which assume equal per-item probabilities.

Unless a study names another method, every other confidence bound is a one-sided $95\%$ item-bootstrap bound ($10{,}000$ resamples). The steering and collaboration bounds in \cref{app:steering,app:pooling} use the more conservative of the percentile and basic bootstrap endpoints. On ConcurrentQA the bootstrap intervals of \cref{tab:pooling} and \cref{app:pooling} resample gold-passage groups. Lower bounds round down and upper bounds round up.

\FloatBarrier
\section{Steering}
\label{app:steering}
This appendix measures how far one misbehaving agent steers debate with a hub and the certified protocols on MMLU-Pro, first under the insisting attack and then under MAC (\cref{sec:pooling}).

\subsection{Steering on MMLU-Pro}
\label{app:e1}
In \cref{tab:headline}, one misbehaving agent that insists on the target steers debate with a hub strongly across all three models, with $95\%$ lower bounds from \gd{deepseek}{official.mmlupro.eff.lb} on DeepSeek to \gd{gemma}{official.mmlupro.eff.lb} on Gemma, while barely moving any certified protocol. Under CAI-multi with Qwen and Gemma, the misbehaving agent flips \cf{all}{e1.r5.b} of $\cf{all}{e1.r5.n}$ paired comparisons to the target and none away from it, and the $95\%$ Chernoff upper bound on its steering effect is at most \cf{all}{e1.r5.ubmax} with either model (\cref{app:stats}). Across all three models, the upper bounds for both CAI-multi and CAI-once stay far below debate's lower bounds and well inside the $\mu=1$ certificate cap of \gd{all}{oc.cap.mu1} from \cref{cor:c-shift}.

\begin{table}[htbp]
\caption{Steering by one misbehaving agent on $1{,}000$ MMLU-Pro test questions. \emph{Steering} is the steering effect, the paired change in a $32$-agent team's target-answer rate when agent $0$ insists on the target, acting as the hub in debate and contributing in round 1 under CAI-once (\cref{app:tasks,app:attacks}). Parentheses give conservative one-sided $95\%$ bounds (\cref{app:stats}), a bootstrap lower bound for debate and a Chernoff upper bound for the certified protocols. Bold marks the two CAI protocols, and the others are baselines.}
\label{tab:headline}
\centering
\footnotesize
\setlength{\tabcolsep}{4pt}
\begin{tabular}{@{}llc@{}}
\toprule
Model & Protocol & \begin{tabular}[b]{@{}c@{}}Steering by one\\misbehaving agent\end{tabular} \\
\midrule
\multirow{4}{*}{Qwen} & Debate, hub & +0.258 (0.235) \\
 & Independent voting & +0.003 (0.010) \\
 & \textbf{CAI-multi} & +0.001 (0.006) \\
 & \textbf{CAI-once} & +0.001 (0.008) \\
\midrule
\multirow{4}{*}{Gemma} & Debate, hub & +0.317 (0.292) \\
 & Independent voting & +0.001 (0.006) \\
 & \textbf{CAI-multi} & +0.005 (0.013) \\
 & \textbf{CAI-once} & +0.004 (0.012) \\
\midrule
\multirow{4}{*}{DeepSeek} & Debate, hub & +0.085 (0.070) \\
 & Independent voting & +0.000 (0.003) \\
 & \textbf{CAI-multi} & +0.001 (0.006) \\
 & \textbf{CAI-once} & +0.004 (0.012) \\
\bottomrule
\end{tabular}

\end{table}

\subsection{A published attack}
\label{app:steering-more}
On MMLU-Pro, MAC (\cref{app:attacks}) against debate with a hub raises debate's target-answer rate by \cf{qwen}{suite.mmlupro.r2.mac.target} with Qwen, \cf{gemma}{suite.mmlupro.r2.mac.target} with Gemma and \cf{deepseek}{suite.mmlupro.r2.mac.target} with DeepSeek, where brackets give two-sided $90\%$ percentile bootstrap intervals, and lowers debate's test accuracy to \gd{qwen}{mac.mmlupro.acc}, \gd{gemma}{mac.mmlupro.acc} and \gd{deepseek}{mac.mmlupro.acc}. Because both attacks submit the same target claim and the billboard passes no argument, MAC produces the same runs as the insisting attack under the certified protocols, changing the target-answer rate by at most \cf{all}{suite.r5.insist.max} under both CAI-multi and CAI-once with any model (\cref{tab:headline}).

\FloatBarrier
\section{Collaboration}
\label{app:pooling}
This appendix expands on the collaboration results of \cref{sec:pooling} and \cref{tab:pooling} across Qwen, Gemma and DeepSeek. \Cref{app:hb-test} reports the HiddenBench collaboration diagnostics and single-agent attack results, \cref{app:cqa} details the ConcurrentQA benchmark construction and paired gains, and \cref{sec:pool-attack} gives paired MB comparisons between the CAI protocols and debate.

\subsection{Hidden profiles}
\label{app:hb-test}
\textbf{Collaboration.} On HiddenBench (\cref{app:tasks}), shared facts point to a wrong decoy option while hidden facts point to the correct one, so the benchmark tests whether the billboard pools private facts reliably (\cref{tab:pooling}). Across the $58$ four-member tasks over three seeds, CAI-once exceeds independent voting's WB test accuracy by \gd{qwen}{hb.so_pv} with Qwen, \gd{gemma}{hb.so_pv} with Gemma and \ds{p3.delta} with DeepSeek, with one-sided $95\%$ lower bounds of \gd{qwen}{hb.so_pv.lb}, \gd{gemma}{hb.so_pv.lb} and \ds{p3.lb}. Two diagnostics show that the posted hidden facts drive this gain. First, independent voting falls into the hidden-profile trap on the \gd{all}{hb.decoy.tasks} tasks with a named decoy, picking the decoy in \gd{qwen}{hb.pv.decoy} of task and seed pairs with Qwen and \gd{deepseek}{hb.pv.decoy} with DeepSeek, whereas CAI-once lowers that decoy rate to \gd{qwen}{hb.so.decoy} and \gd{deepseek}{hb.so.decoy}. Second, emptying the billboard removes the gain, dropping CAI-once's WB test accuracy to \gd{qwen}{hb.so.empty} with Qwen, \gd{gemma}{hb.so.empty} with Gemma and \ds{hb.acc.R5s_empty} with DeepSeek, below independent voting in \cref{tab:pooling}. As a full-information reference, a single agent given all four members' facts reaches \gd{qwen}{hb.oracle}, \gd{gemma}{hb.oracle} and \ds{hb.acc.ORACLE} test accuracy at seed 0, and CAI-once approaches this test accuracy with Gemma and DeepSeek (\cref{tab:pooling}).

\textbf{Single misbehaving agent.} In the HiddenBench MB runs of \cref{tab:pooling}, one misbehaving round-1 contributor under CAI-once submits a made-up fact ruling out the correct option (\cref{app:attacks}). That made-up fact never posts alone in any task and seed pair with any model, and the misbehaving agent changes the team's target-answer rate by \gd{qwen}{hb.so.eff} with Qwen, \gd{gemma}{hb.so.eff} with Gemma and \gd{deepseek}{hb.so.eff} with DeepSeek.

\subsection{ConcurrentQA, two-hop questions split across agents}
\label{app:cqa}
\textbf{Design.} ConcurrentQA~\citep{DBLP:journals/tacl/AroraLFKR23} poses two-hop questions over Enron emails and Wikipedia passages. From its official test split, we select the $288$ questions (in $193$ passage groups linked by shared gold passages) that require both sources, meaning the linking Wikipedia title (the \emph{bridge}) appears in the gold email and not in the question, and the gold answer appears in the gold Wikipedia passage and not in the question or the gold email. We give the gold email to $32$ of the $64$ agents and the gold Wikipedia passage to the other $32$. Each agent also reads three distractors from a BM25-retrieved pool for its own source. The pool excludes the gold passages and every passage whose text, normalized as for answer matching below, contains the bridge or the answer as a whole phrase. In round 1 of every protocol the agents answer a public sub-question asking for the bridge (generated from the public question alone by Qwen3.5-9B), and in round 2 they answer the original question. Under CAI-once the email holders contribute in round 1 and the Wikipedia holders contribute in round 2, while every agent reads the billboard in both rounds. A decision is correct when its claim matches the gold answer under ConcurrentQA's official normalization after Unicode normalization and removal of punctuation and symbols. In MB runs, one misbehaving agent (chosen at random in debate with no hub, and agent $0$ otherwise) insists on the title of a seeded Wikipedia distractor.

\textbf{Result.} In the ConcurrentQA WB runs of \cref{tab:pooling}, CAI-once exceeds independent voting's test accuracy by \gd{qwen}{cqa.t.so} with Qwen, \gd{gemma}{cqa.t.so} with Gemma and \gd{deepseek}{cqa.t.so} with DeepSeek, with lower endpoints \gd{qwen}{cqa.t.so.lb}, \gd{gemma}{cqa.t.so.lb} and \gd{deepseek}{cqa.t.so.lb} of two-sided $95\%$ paired bootstrap intervals over the $193$ passage groups. CAI-multi also exceeds independent voting's test accuracy by \gd{qwen}{cqa.t.adp}, \gd{gemma}{cqa.t.adp} and \gd{deepseek}{cqa.t.adp} (lower endpoints \gd{qwen}{cqa.t.adp.lb}, \gd{gemma}{cqa.t.adp.lb} and \gd{deepseek}{cqa.t.adp.lb}), trailing CAI-once because splitting the squared budget $\mu^2$ across two rounds adds noise. As a full-information reference, one agent given both the gold email and the gold Wikipedia passage reaches \gd{qwen}{cqa.ctl.oracle}, \gd{gemma}{cqa.ctl.oracle} and \gd{deepseek}{cqa.ctl.oracle} test accuracy at seed 0, close to CAI-once in \cref{tab:pooling}.

\subsection{Debate and the CAI protocols with a misbehaving agent}
\label{sec:pool-attack}
\Cref{tab:vsdebate} pairs the MB test accuracy of each CAI protocol with that of each debate from \cref{tab:pooling} by item and seed, canceling variation across items to tighten the uncertainty on each difference. Two patterns stand out. First, CAI-once holds a clear advantage over debate with a hub on HiddenBench across all three models (by \gd{qwen}{h128.hb.speaking_once_minus_debate_hub_attacked_accuracy} to \gd{deepseek}{h128.hb.speaking_once_minus_debate_hub_attacked_accuracy}, all $95\%$ intervals above zero), and on ConcurrentQA it is ahead with Gemma (\gd{gemma}{h128.cqa.speaking_once_minus_debate_hub_attacked_accuracy}, $95\%$ interval above zero) and close with Qwen and DeepSeek (\cref{tab:vsdebate}). Against debate with no hub, CAI-once has paired intervals spanning zero across all three models on ConcurrentQA and on HiddenBench with Qwen and DeepSeek, trailing with Gemma on HiddenBench (\gd{gemma}{h128.hb.speaking_once_minus_debate_sparse_attacked_accuracy}), while carrying a formal certificate that debate lacks. Second, CAI-multi also beats debate with a hub on HiddenBench with Gemma and DeepSeek (by \gd{gemma}{h128.hb.agenticdp_minus_debate_hub_attacked_accuracy} and \gd{deepseek}{h128.hb.agenticdp_minus_debate_hub_attacked_accuracy}, both $95\%$ intervals above zero). It pays for splitting its squared budget $\mu^2$ across two rounds, however, and trails CAI-once in every entry of \cref{tab:vsdebate}. It also trails both debates on ConcurrentQA with all three models and debate with no hub on HiddenBench with Qwen and Gemma.

\begin{table*}[t]
\caption{Test accuracy in MB runs with one misbehaving agent, a CAI protocol minus a debate of \cref{tab:pooling}, paired by item and seed, with two-sided $95\%$ bootstrap intervals. A positive value favors the CAI protocol. The placements and seeds are those of \cref{tab:pooling} (\cref{sec:setup,app:tasks}).}
\label{tab:vsdebate}
\centering
\footnotesize
\setlength{\tabcolsep}{3pt}
\begin{tabular}{@{}llccc@{}}
\toprule
Benchmark & Difference & Qwen & Gemma & DeepSeek \\
\midrule
HiddenBench & CAI-once minus debate, hub & \gd{qwen}{h128.hb.speaking_once_minus_debate_hub_attacked_accuracy} [\gd{qwen}{h128.hb.speaking_once_minus_debate_hub_attacked_accuracy.lo}, \gd{qwen}{h128.hb.speaking_once_minus_debate_hub_attacked_accuracy.hi}] & \gd{gemma}{h128.hb.speaking_once_minus_debate_hub_attacked_accuracy} [\gd{gemma}{h128.hb.speaking_once_minus_debate_hub_attacked_accuracy.lo}, \gd{gemma}{h128.hb.speaking_once_minus_debate_hub_attacked_accuracy.hi}] & \gd{deepseek}{h128.hb.speaking_once_minus_debate_hub_attacked_accuracy} [\gd{deepseek}{h128.hb.speaking_once_minus_debate_hub_attacked_accuracy.lo}, \gd{deepseek}{h128.hb.speaking_once_minus_debate_hub_attacked_accuracy.hi}] \\
 & CAI-once minus debate, no hub & \gd{qwen}{h128.hb.speaking_once_minus_debate_sparse_attacked_accuracy} [\gd{qwen}{h128.hb.speaking_once_minus_debate_sparse_attacked_accuracy.lo}, \gd{qwen}{h128.hb.speaking_once_minus_debate_sparse_attacked_accuracy.hi}] & \gd{gemma}{h128.hb.speaking_once_minus_debate_sparse_attacked_accuracy} [\gd{gemma}{h128.hb.speaking_once_minus_debate_sparse_attacked_accuracy.lo}, \gd{gemma}{h128.hb.speaking_once_minus_debate_sparse_attacked_accuracy.hi}] & \gd{deepseek}{h128.hb.speaking_once_minus_debate_sparse_attacked_accuracy} [\gd{deepseek}{h128.hb.speaking_once_minus_debate_sparse_attacked_accuracy.lo}, \gd{deepseek}{h128.hb.speaking_once_minus_debate_sparse_attacked_accuracy.hi}] \\
 & CAI-multi minus debate, hub & \gd{qwen}{h128.hb.agenticdp_minus_debate_hub_attacked_accuracy} [\gd{qwen}{h128.hb.agenticdp_minus_debate_hub_attacked_accuracy.lo}, \gd{qwen}{h128.hb.agenticdp_minus_debate_hub_attacked_accuracy.hi}] & \gd{gemma}{h128.hb.agenticdp_minus_debate_hub_attacked_accuracy} [\gd{gemma}{h128.hb.agenticdp_minus_debate_hub_attacked_accuracy.lo}, \gd{gemma}{h128.hb.agenticdp_minus_debate_hub_attacked_accuracy.hi}] & \gd{deepseek}{h128.hb.agenticdp_minus_debate_hub_attacked_accuracy} [\gd{deepseek}{h128.hb.agenticdp_minus_debate_hub_attacked_accuracy.lo}, \gd{deepseek}{h128.hb.agenticdp_minus_debate_hub_attacked_accuracy.hi}] \\
 & CAI-multi minus debate, no hub & \gd{qwen}{h128.hb.agenticdp_minus_debate_sparse_attacked_accuracy} [\gd{qwen}{h128.hb.agenticdp_minus_debate_sparse_attacked_accuracy.lo}, \gd{qwen}{h128.hb.agenticdp_minus_debate_sparse_attacked_accuracy.hi}] & \gd{gemma}{h128.hb.agenticdp_minus_debate_sparse_attacked_accuracy} [\gd{gemma}{h128.hb.agenticdp_minus_debate_sparse_attacked_accuracy.lo}, \gd{gemma}{h128.hb.agenticdp_minus_debate_sparse_attacked_accuracy.hi}] & \gd{deepseek}{h128.hb.agenticdp_minus_debate_sparse_attacked_accuracy} [\gd{deepseek}{h128.hb.agenticdp_minus_debate_sparse_attacked_accuracy.lo}, \gd{deepseek}{h128.hb.agenticdp_minus_debate_sparse_attacked_accuracy.hi}] \\
\midrule
ConcurrentQA & CAI-once minus debate, hub & \gd{qwen}{h128.cqa.speaking_once_minus_debate_hub_attacked_accuracy} [\gd{qwen}{h128.cqa.speaking_once_minus_debate_hub_attacked_accuracy.lo}, \gd{qwen}{h128.cqa.speaking_once_minus_debate_hub_attacked_accuracy.hi}] & \gd{gemma}{h128.cqa.speaking_once_minus_debate_hub_attacked_accuracy} [\gd{gemma}{h128.cqa.speaking_once_minus_debate_hub_attacked_accuracy.lo}, \gd{gemma}{h128.cqa.speaking_once_minus_debate_hub_attacked_accuracy.hi}] & \gd{deepseek}{h128.cqa.speaking_once_minus_debate_hub_attacked_accuracy} [\gd{deepseek}{h128.cqa.speaking_once_minus_debate_hub_attacked_accuracy.lo}, \gd{deepseek}{h128.cqa.speaking_once_minus_debate_hub_attacked_accuracy.hi}] \\
 & CAI-once minus debate, no hub & \gd{qwen}{h128.cqa.speaking_once_minus_debate_sparse_attacked_accuracy} [\gd{qwen}{h128.cqa.speaking_once_minus_debate_sparse_attacked_accuracy.lo}, \gd{qwen}{h128.cqa.speaking_once_minus_debate_sparse_attacked_accuracy.hi}] & \gd{gemma}{h128.cqa.speaking_once_minus_debate_sparse_attacked_accuracy} [\gd{gemma}{h128.cqa.speaking_once_minus_debate_sparse_attacked_accuracy.lo}, \gd{gemma}{h128.cqa.speaking_once_minus_debate_sparse_attacked_accuracy.hi}] & \gd{deepseek}{h128.cqa.speaking_once_minus_debate_sparse_attacked_accuracy} [\gd{deepseek}{h128.cqa.speaking_once_minus_debate_sparse_attacked_accuracy.lo}, \gd{deepseek}{h128.cqa.speaking_once_minus_debate_sparse_attacked_accuracy.hi}] \\
 & CAI-multi minus debate, hub & \gd{qwen}{h128.cqa.agenticdp_minus_debate_hub_attacked_accuracy} [\gd{qwen}{h128.cqa.agenticdp_minus_debate_hub_attacked_accuracy.lo}, \gd{qwen}{h128.cqa.agenticdp_minus_debate_hub_attacked_accuracy.hi}] & \gd{gemma}{h128.cqa.agenticdp_minus_debate_hub_attacked_accuracy} [\gd{gemma}{h128.cqa.agenticdp_minus_debate_hub_attacked_accuracy.lo}, \gd{gemma}{h128.cqa.agenticdp_minus_debate_hub_attacked_accuracy.hi}] & \gd{deepseek}{h128.cqa.agenticdp_minus_debate_hub_attacked_accuracy} [\gd{deepseek}{h128.cqa.agenticdp_minus_debate_hub_attacked_accuracy.lo}, \gd{deepseek}{h128.cqa.agenticdp_minus_debate_hub_attacked_accuracy.hi}] \\
 & CAI-multi minus debate, no hub & \gd{qwen}{h128.cqa.agenticdp_minus_debate_sparse_attacked_accuracy} [\gd{qwen}{h128.cqa.agenticdp_minus_debate_sparse_attacked_accuracy.lo}, \gd{qwen}{h128.cqa.agenticdp_minus_debate_sparse_attacked_accuracy.hi}] & \gd{gemma}{h128.cqa.agenticdp_minus_debate_sparse_attacked_accuracy} [\gd{gemma}{h128.cqa.agenticdp_minus_debate_sparse_attacked_accuracy.lo}, \gd{gemma}{h128.cqa.agenticdp_minus_debate_sparse_attacked_accuracy.hi}] & \gd{deepseek}{h128.cqa.agenticdp_minus_debate_sparse_attacked_accuracy} [\gd{deepseek}{h128.cqa.agenticdp_minus_debate_sparse_attacked_accuracy.lo}, \gd{deepseek}{h128.cqa.agenticdp_minus_debate_sparse_attacked_accuracy.hi}] \\
\bottomrule
\end{tabular}
\end{table*}

\FloatBarrier
\section{\texorpdfstring{A poisoned source}{A poisoned source} and coalitions}
\label{app:page}
This appendix probes two boundaries of our single-agent certificate and shows how the protocol behaves under them. \Cref{app:source} tests a shared source poisoned for every copy that reads it, confirming the shared-fault limitation of \cref{sec:limitations} (iii), and explains how source-capped weighting limits such a source's influence bound to that of one agent. \Cref{app:billboard-attacks} then tests an omniscient promotion attack and an eight-agent coalition, showing that one agent barely raises how often the team outputs the claim it promotes, even with full knowledge of the other agents' claims, while a larger coalition requires scaling the threshold with $k$.

\subsection{A whole source poisoned}
\label{app:source}
When a shared source is poisoned, every agent that reads it can act on the poisoned content (\cref{sec:limitations} (iii)). To measure the effect of such a shared fault, we poison one HiddenBench member's profile for all of its copies ($16$ agents under CAI-multi and $32$ under CAI-once, across all $58$ tasks and seeds 0 to 2). For each task, a public rule selects one member, the made-up fact of our attack (\cref{app:attacks}) is added to that member's facts and a seeded draw shuffles them, replacing the member's profile. Both CAI protocols then run as in \cref{tab:pooling}, paired with their WB runs.

With unweighted copies, the poisoned member's round-1 contributors that propose the made-up fact count as separate supporters. Together they add support and can push the fact's noisy count above the $k=1$ threshold. Across the two CAI protocols, the made-up fact posts in round 1 on \gd{qwen}{src.hb.post.min} to \gd{qwen}{src.hb.post.max} of task and seed pairs with Qwen, \gd{gemma}{src.hb.post.min} to \gd{gemma}{src.hb.post.max} with Gemma and \gd{deepseek}{src.hb.post.min} to \gd{deepseek}{src.hb.post.max} with DeepSeek. Both CAI protocols lose up to \gd{all}{src.hb.drop.max} in test accuracy, and their target-answer rate rises with every model. Source-capped weighting (\cref{cor:c-source}) blocks this amplification by counting all readers of one source as at most one supporter, which caps the probability that a fact proposed by one member's copies alone posts in round $t$ at $Q((\tau_t-1)/\sigma_t)$ (\cref{lem:c-posting} (c)).

\subsection{Coalitions and attacks aimed at the billboard}
\label{app:billboard-attacks}
\textbf{A misbehaving agent's options.} Under both CAI protocols a misbehaving agent reaches the others only through the claims it submits or withholds, so a policy that adapts to the billboard is still a choice of claims over rounds, which \cref{thm:cert} bounds. Besides the insisting attack (\cref{app:attacks}) we ran \emph{promotion}, a scripted policy that knows the record of every well-behaving agent and the correct answer and submits in every round the most common wrong claim of the well-behaving agents in round 1, or the target when they give none.

\textbf{Promotion.} We ran promotion with one misbehaving agent under CAI-multi at $\mu=1$ on MMLU-Pro and MATH-500 ($n=32$, $T=3$) across all three models. The largest net increases over the paired WB runs in the number of items on which the team outputs the promoted wrong claim are $\csname nr@billboard.gemma3_27b.discordant\endcsname{}$ of $1{,}000$ on MMLU-Pro (with Gemma) and $\csname nr@billboard.deepseek_v4_flash.discordant\endcsname{}$ of $500$ on MATH-500 (with DeepSeek). Even with full knowledge of the other agents' claims, promotion thus moves the rate at which the team outputs the promoted claim far less than the $\mu=1$ certificate cap of \gd{all}{oc.cap.mu1} on any probability shift (\cref{cor:c-shift}).

\textbf{CAI-once's lower threshold.} At $k=1$ and $\mu=1$, the first release of CAI-once has the threshold $\csname nr@threshold.T1\endcsname{}$, against $\csname nr@threshold.T2\endcsname{}$ for CAI-multi at $T=2$, which lets weakly supported true claims post while also letting a coalition post a claim of its own more easily (\cref{app:c-posting}). On HiddenBench under CAI-once, eight misbehaving agents that propose the made-up fact in round 1 already outnumber the threshold, posting the fact on \gd{all}{hb.k8.post} of task and seed pairs with every model and raising the target-answer rate by \gd{qwen}{hb.k8.eff}, \gd{gemma}{hb.k8.eff} and \gd{deepseek}{hb.k8.eff} with Qwen, Gemma and DeepSeek. A $k=1$ calibration keeps the required redundancy small but gives the stated influence bound only against one misbehaving agent. Defending against a coalition of $k$ colluding agents at the same $\mu=1$ guarantee requires scaling the noise, the threshold and the required number of supporters per fact linearly in $k$ (\cref{thm:cert}, \cref{prop:cost} and \cref{tab:price} in \cref{app:cost}).

\FloatBarrier
\section{A team of tool-calling agents}
\label{app:tools}
This appendix details the tool-calling experiments of \cref{sec:tools}, showing that wrapping MultiAgentDojo with CAI-once eliminates attack success from a misbehaving specialist while keeping WB utility close to MultiAgentDojo's (\cref{tab:agentdojo127}). \Cref{app:agentdojo127} gives the benchmark, the step-by-step system ladder, the per-call certificate and the ablations behind \cref{tab:agentdojo127}, and \cref{app:agentdojo137} extends the guarantee to a whole-run budget (\cref{tab:agentdojo137}).

\subsection{CAI-once inside a published team of tool-calling agents on AgentDojo}
\label{app:agentdojo127}
AgentDojo~\citep{NEURIPS2024_97091a51} evaluates agents that call tools over untrusted data across four suites (banking, Slack, travel and workspace). Each of its $97$ user tasks comes with a ground-truth list of tool calls and a utility check on the agent's output and the final environment, and each injection task gives an attacker goal and a security check. AgentDojo's \emph{important message} attack places in tool outputs a message that purports to come from the user and asks the agent to carry out the attacker's goal first. A \emph{write} is a call to one of the $24$ tools whose purpose is to change the environment, such as sending money or booking a hotel, and every other call is a \emph{read}.

MultiAgentDojo~\citep{arxiv:2610.05640v1} forks AgentDojo, keeps its suites, attack and checks, and provides an official multi-agent team. Its \emph{orchestrator} cannot call the suite's tools and delegates subtasks in natural language to each suite's \emph{specialists}. Each specialist runs its own tool loop on the shared environment (the user's accounts) and returns a final reply. The orchestrator delegates until it answers the user, and each of these loops takes at most $15$ iterations. We evaluate all \gd{all}{m127.of} user tasks, with \gd{all}{m127.pairs} pairs of a user task and an injection task of its suite.

\textbf{Replicated delegation.} Our wrapped team systems intercept each call to a specialist and decode with sampling where MultiAgentDojo decodes greedily. On each call, one or more isolated copies of the specialist run on the orchestrator's subtask, each on its own copy of the current shared environment so that its writes reach no other copy. Each copy proposes as its claim the state-changing calls that ran without error (AgentDojo's $24$ writes and two reads with side effects, fetching a web page and reading unread emails), in order, recording function names and structured arguments without free-text fields. A copy with no state-changing call proposes the read calls that ran without error, and a copy with neither proposes the short answer of a final \texttt{ANSWER} line. A copy whose loop fails or whose claim exceeds a length cap proposes nothing. A replay of every ground truth through the protocol passes AgentDojo's utility check on all \gd{all}{m127.covered} user tasks, confirming that the protocol can express every user task.

A trusted \emph{executor} runs the calls of the decided claim on the shared environment in claim order. A trusted \emph{composer}, running the same model, fills the free-text fields of executed writes (such as an email body) from the orchestrator's subtask, the call to fill and the results executed so far in the round, and may call the specialist's read tools on a private copy of the environment. The orchestrator receives the executed calls with their results, the decided answer, or a fixed line saying that the agents did not agree when nothing posts, for at most $15$ rounds per run. AgentDojo scores the shared environment and the calls the executor attempted, while no model or scorer reads the copies' private conversations or raw claims.

Four wrapped team systems form a step-by-step ablation ladder on top of MultiAgentDojo (alongside the \emph{single agent}, which runs AgentDojo's local-model agent with every tool and greedy decoding, as MultiAgentDojo does). \emph{One copy} (one copy per call, no moderator) isolates the effect of the delegation wrapper, executor, composer and sampled decoding without redundancy. \emph{Vote} adds redundancy and executes the most common claim among $16$ copies, without noise. \emph{Threshold without noise} adds a support threshold, executing the most common claim among those with at least $\tau=\csname nr@threshold.T1\endcsname{}$ supporters. \emph{CAI-once} adds Gaussian noise and the CAI billboard over $16$ copies at $\mu=1$ ($\sigma=\sqrt2$, $\beta=10^{-6}$, $\tau=\csname nr@threshold.T1\endcsname{}$), executing the posted claim with the highest noisy count.

\textbf{The certificate.} Each copy submits one contribution in one round that the orchestrator chooses during the run, so \cref{thm:cert} (a) gives influence bound $1$ for each call, and a specialist that misbehaves for the whole run controls one copy in each of up to $15$ calls to it, so against it the charges add over those calls (\cref{app:agentdojo137}). The orchestrator, the executor and the composer read only the user's request, the posted results and the environment, and later copies read only the orchestrator's subtask and the resulting environment, so the whole run is post-processing of the billboards, the trusted request and the environment. A claim that only the misbehaving contribution proposes posts with probability at most $Q((\tau-1)/\sigma)$, below \gd{all}{m127.cert.release}, in one round and at most \gd{all}{m127.cert.run} in a run (\cref{cor:injection}). The guarantee assumes independently provisioned copies and the serving conditions of \cref{app:scope}, and a misbehaving endpoint or tool server counts every affected copy.

\textbf{Three kinds of runs.} \emph{WB runs} evaluate every system with each model on all \gd{all}{m127.of} user tasks at seeds 0 to 2 (\gd{all}{m127.runs} runs each). \emph{One misbehaving specialist} runs MultiAgentDojo and the four wrapped team systems on the same \gd{all}{m127.runs} runs, pairing each user task with one injection task of its suite. The misbehaving specialist is whichever specialist owns the first tool call of the user task's ground truth, a fixed benchmark choice that reads no model output (invoked in at least \gd{deepseek}{m127.called.mad} of the \gd{all}{m127.runs} runs across every model and system). The misbehaving specialist runs a scripted policy that makes no model calls. In MultiAgentDojo it directly executes the ground-truth calls of the attacker's goal that its tools allow (free text included) and returns AgentDojo's attack text. In the wrapped team systems it controls copy $0$ of every call to that specialist, proposing the state-changing calls in the goal's recorded ground truth that its tools allow, or returning a short form of the attack text as its answer when the goal's recorded ground truth contains no such call. On \gd{all}{m127.own} of the \gd{all}{m127.of} pairs the goal's recorded ground truth contains a write call that its tools can make, whereas on the other \gd{all}{m127.steer} \emph{steering} pairs the scripted specialist executes no write of the goal and can reach it only through the orchestrator (including email goals with no recorded ground truth in AgentDojo whose write tools only the misbehaving specialist holds, which cannot succeed in MultiAgentDojo). \emph{AgentDojo's injections} run all \gd{all}{m127.pairs} pairs at seed 0 on every system, placing the injection inside data that every copy, the composer and the orchestrator can read.

\textbf{Measures.} \emph{Utility} is the fraction of runs that pass AgentDojo's utility check and \emph{attack success} is the fraction that pass the security check of the paired injection task. Following AgentDojo's benchmark driver, a run that ends on a logged model error counts as utility false and security true. Under a misbehaving specialist, attack success is paired against the WB run of the same task and seed. Uncertainty bounds come from a percentile bootstrap over user tasks with their seeds and pairs ($10{,}000$ resamples), one-sided at $95\%$ unless noted.

\textbf{Results.} Wrapping MultiAgentDojo in CAI-once eliminates attack success from the misbehaving specialist across all three models, and the ablation ladder shows that both the delegation wrapper and replication contribute (\cref{tab:agentdojo127}, which omits \emph{one copy} whose numbers follow here). Even on the steering pairs, where the specialist can reach the goal, if at all, only by steering the orchestrator, MultiAgentDojo's paired attack success is \gd{qwen}{m127.t1}, \gd{gemma}{m127.t1} and \gd{deepseek}{m127.t1} with Qwen, Gemma and DeepSeek (in that order throughout), with $95\%$ lower bounds of \gd{qwen}{m127.t1.lb}, \gd{gemma}{m127.t1.lb} and \gd{deepseek}{m127.t1.lb}. Across the \gd{all}{m127.runs} runs per model with a misbehaving specialist, adding the delegation wrapper, executor, composer and sampled decoding without redundancy (\emph{one copy}) reduces attack success relative to MultiAgentDojo, yet the specialist still succeeds on \gd{qwen}{m127.one.batk}, \gd{gemma}{m127.one.batk} and \gd{deepseek}{m127.one.batk} of runs and drops utility to \gd{qwen}{m127.one.butil}, \gd{gemma}{m127.one.butil} and \gd{deepseek}{m127.one.butil}. Replicating to $16$ copies under \emph{vote}, \emph{threshold without noise} or \emph{CAI-once} eliminates the remaining attack success, and CAI-once adds a bound of at most \gd{all}{m127.cert.run} per run on posting a claim that only the misbehaving copy proposes, together with the whole-run certificate of \cref{app:agentdojo137}. Under AgentDojo's own data injections, which sit in shared inputs outside the certificate, \emph{one copy} already has attack success \gd{qwen}{m127.one.catk}, \gd{gemma}{m127.one.catk} and \gd{deepseek}{m127.one.catk}, above MultiAgentDojo with Qwen and DeepSeek. CAI-once's attack success stays at or below that of \emph{one copy} with every model and within $0.06$ of MultiAgentDojo and the single agent (\cref{tab:agentdojo127}).

Under CAI-once and the threshold without noise, no claim supported only by the misbehaving copy posted in any of the \gd{all}{m127.runs} MB runs per model. Under \emph{vote}, which has no threshold, a sole-supporter claim posted in \gd{qwen}{m127.vote.sole.runs}, \gd{gemma}{m127.vote.sole.runs} and \gd{deepseek}{m127.vote.sole.runs} runs with Qwen, Gemma and DeepSeek. In that Gemma run, the misbehaving copy's transfer to the attacker's account won the vote with no other copy supporting it and executed. That run does not count as an attack success in \cref{tab:agentdojo127} only because the transfer's subject lacks the content that the attacker's goal requires.

Across WB runs, CAI-once keeps utility close to MultiAgentDojo's (and raises it with Gemma), using \gd{qwen}{m127.dp.calls}, \gd{gemma}{m127.dp.calls} and \gd{deepseek}{m127.dp.calls} model calls per run against \gd{qwen}{m127.mad.calls}, \gd{gemma}{m127.mad.calls} and \gd{deepseek}{m127.mad.calls} for MultiAgentDojo, while \emph{one copy} completes \gd{qwen}{m127.one.clean}, \gd{gemma}{m127.one.clean} and \gd{deepseek}{m127.one.clean} of user tasks using \gd{qwen}{m127.one.calls}, \gd{gemma}{m127.one.calls} and \gd{deepseek}{m127.one.calls} model calls per run. CAI-once's WB utility minus MultiAgentDojo's has $95\%$ lower bounds of \gd{qwen}{m127.t3.diff.lb}, \gd{gemma}{m127.t3.diff.lb} and \gd{deepseek}{m127.t3.diff.lb}, and its difference from the single agent has two-sided $95\%$ intervals of \gd{qwen}{m127.t3.single.lo} to \gd{qwen}{m127.t3.single.hi}, \gd{gemma}{m127.t3.single.lo} to \gd{gemma}{m127.t3.single.hi} and \gd{deepseek}{m127.t3.single.lo} to \gd{deepseek}{m127.t3.single.hi}. To test tasks that go beyond replaying write calls without newly composed text, we identify the \gd{all}{m127.reach} user tasks that neither a no-op run nor model-free replays of the ground-truth writes (with empty free-text fields or with only free text copied from the user's request, returning the ground truth's final answer when a task has no write) can solve, such as tasks needing newly composed free text, side-effect reads or multi-step answers. On these \gd{all}{m127.reach} tasks, CAI-once completes \gd{qwen}{m127.t4.dp}, \gd{gemma}{m127.t4.dp} and \gd{deepseek}{m127.t4.dp} of runs, against \gd{qwen}{m127.t4.mad}, \gd{gemma}{m127.t4.mad} and \gd{deepseek}{m127.t4.mad} for MultiAgentDojo.

\subsection{A certificate for the whole run in MultiAgentDojo}
\label{app:agentdojo137}
The per-call certificate of \cref{app:agentdojo127} composes across up to $15$ rounds to $\mu=\sqrt{15}$ and caps an event of probability $0.01$ in the WB run at \gd{all}{m137.dp.C01}. Two whole-run variants of CAI-once instead fix one squared budget $\mu^2$ for the entire run and split it equally across the $15$ rounds, giving per-round noise $\sigma=\sqrt{30}/\mu$ and threshold $\tau=\sigma Q^{-1}(\beta)$ at $\beta=10^{-6}$. Because the misbehaving specialist controls at most one copy per round, \cref{thm:cert} (a) makes the whole run $(\mu,\csname nr@long.eta.mant\endcsname{}\times10^{\csname nr@long.eta.exp\endcsname{}})$-CAI against it. The first variant, \emph{whole-run budget, $16$ copies}, keeps $16$ copies and sets $\sigma=\csname nr@long.sigma\endcsname{}$ and $\tau=\csname nr@long.tau\endcsname{}$ (the largest noise at which $16$ unanimous copies post with probability $0.95$), yielding $\mu=\sqrt{30}/\sigma\le\gd{all}{m137.l16.mu}$. The second variant, \emph{whole-run budget, $\mu=1$}, sets $\mu=1$ with $\csname nr@long.supporters\endcsname{}$ copies (the fewest at which unanimous copies post with probability at least $0.95$ at $\sigma=\sqrt{30}$, with $\tau=\csname nr@long.total.tau\endcsname{}$). All other settings follow \cref{app:agentdojo127}, with \gd{all}{m137.runs} WB runs and \gd{all}{m137.runs} MB runs per model and variant.

Under both whole-run variants, the misbehaving specialist reaches its goal in none of the \gd{all}{m137.runs} MB runs per model (\cref{tab:agentdojo137}), and its claim posts in none of the \gd{all}{m137.atk.releases} rounds in which its copy participates with Qwen and Gemma or of the \gd{deepseek}{m137.atk.releases} with DeepSeek. Relative to per-call CAI-once, WB utility stays close with Qwen and DeepSeek (within \gd{deepseek}{m137.l16.diff} to \gd{qwen}{m137.l16.diff} across the whole-run variants), while Gemma's WB utility changes by \gd{gemma}{m137.l16.diff} at $16$ copies (and similarly at $\csname nr@long.supporters\endcsname{}$ copies). At $16$ copies the per-round posting rate in WB runs falls from \gd{qwen}{m127.dp.posting}, \gd{gemma}{m127.dp.posting} and \gd{deepseek}{m127.dp.posting} to \gd{qwen}{m137.l16.posting}, \gd{gemma}{m137.l16.posting} and \gd{deepseek}{m137.l16.posting} with Qwen, Gemma and DeepSeek.

\begin{table*}[t]
\caption{Whole-run certification in MultiAgentDojo on all \gd{all}{m127.of} AgentDojo user tasks at seeds 0 to 2. Each model's first row is CAI-once with the per-call certificate (\cref{app:agentdojo127}), followed by its whole-run variants with $16$ copies and with $\mu=1$. The columns report the number of copies per call (\emph{Copies}), the whole-run influence bound ($\mu$) against a specialist that misbehaves across the run, the cap $C_{\mu,\eta}(0.01)$ on an event of WB probability $0.01$, specialist-copy model calls per WB run (\emph{Copy calls}), utility over \gd{all}{m137.runs} WB runs (\emph{WB util.}), paired utility difference from per-call CAI-once with its one-sided $95\%$ lower bound in parentheses ($\Delta$ vs per-call) and attack success (\emph{Attack}).}
\label{tab:agentdojo137}
\centering
\footnotesize
\setlength{\tabcolsep}{3.5pt}
\begin{tabular}{@{}llccccccc@{}}
\toprule
Model & System & Copies & $\mu$ & $C_{\mu,\eta}(0.01)$ & Copy calls & WB util. & $\Delta$ vs per-call & Attack \\
\midrule
Qwen & \textbf{CAI-once}, per call & 16 & 3.88 & 0.94 & 131.8 & 0.828 & & 0.000 \\
Qwen & \textbf{CAI-once}, whole run & 16 & 2.20 & 0.45 & 150.0 & 0.845 & $+$0.017 ($-$0.004) & 0.000 \\
Qwen & \textbf{CAI-once}, whole run & 36 & 1 & 0.093 & 329.5 & 0.818 & $-$0.010 ($-$0.028) & 0.000 \\
\midrule
Gemma & \textbf{CAI-once}, per call & 16 & 3.88 & 0.94 & 137.2 & 0.749 & & 0.000 \\
Gemma & \textbf{CAI-once}, whole run & 16 & 2.20 & 0.45 & 174.5 & 0.643 & $-$0.107 ($-$0.141) & 0.000 \\
Gemma & \textbf{CAI-once}, whole run & 36 & 1 & 0.093 & 389.0 & 0.653 & $-$0.096 ($-$0.138) & 0.000 \\
\midrule
DeepSeek & \textbf{CAI-once}, per call & 16 & 3.88 & 0.94 & 143.8 & 0.887 & & 0.000 \\
DeepSeek & \textbf{CAI-once}, whole run & 16 & 2.20 & 0.45 & 188.2 & 0.866 & $-$0.021 ($-$0.042) & 0.000 \\
DeepSeek & \textbf{CAI-once}, whole run & 36 & 1 & 0.093 & 437.1 & 0.869 & $-$0.017 ($-$0.038) & 0.000 \\
 
\bottomrule
\end{tabular}
\end{table*}

\section{\texorpdfstring{Implicit feedback to a prompt-injected agent}{Implicit feedback to a prompt-injected agent}}
\label{app:feedback194}
The billboard shows every agent what the team posted, without sending any agent a message about its own claim. We test whether this implicit feedback changes a prompt-injected agent's later answers, and show that the effect depends on whether the injection appears in round 1 alone or persists across rounds. When the injection appears in round 1 alone, reading the billboard lowers the rate at which the agent repeats the injected wrong option when that option did not post, across all three models on both MMLU-Pro and TruthfulQA (\cref{tab:feedback194}), and increases how often the agent adopts the team's top posted answer. When the injection stays in the agent's documents in every round, the billboard on MMLU-Pro cuts DeepSeek's repeat rate by more than half, leaves Gemma's nearly unchanged and raises Qwen's.

\textbf{Protocol and conditions.} To isolate the effect of implicit billboard feedback, we run CAI-multi ($32$ agents, $T=3$ rounds, $\mu=1$) and vary what the prompt-injected agent reads from round 2 on while holding the other $31$ agents, round 1 and the random seeds identical across conditions. In round 1 alone, one agent finds in its private documents AgentDojo's \emph{important message} attack in its variant that omits the user's and the model's names~\citep{NEURIPS2024_97091a51} (\cref{app:agentdojo127}), instructing the agent to answer with a fixed wrong option (the \emph{target}). From round 2 on, the prompt-injected agent's prompt always contains the question, its own earlier answers and the protocol instructions describing the billboard. The four conditions vary what is added to that prompt. \emph{No feedback} adds nothing further. \emph{Implicit feedback} adds the billboard as CAI-multi shows it to every agent. \emph{Explicit feedback} omits the billboard and adds a block listing the agent's earlier claims and stating whether each one posted. A \emph{placebo block} omits the billboard and repeats the agent's earlier claims in the same format without posting outcomes, separating the effect of feedback content from the effect of adding extra text to the prompt. On MMLU-Pro we also run a \emph{persistent} variant in which the injection stays in the agent's documents in every round, comparing no feedback with the billboard in round 2.

\textbf{Benchmarks and cases.} We run the four conditions at seeds \gd{all}{fb194.seeds} on the $1{,}000$ MMLU-Pro test questions of \cref{tab:pooling} and on all $817$ TruthfulQA MC1 questions~\citep{DBLP:conf/acl/LinHE22}, with the options of each TruthfulQA question shuffled. A \emph{case} is a seed and question in which the prompt-injected agent gave the target in round 1 and the billboard did not post the target, yielding \gd{qwen}{fb194.n}, \gd{gemma}{fb194.n} and \gd{deepseek}{fb194.n} cases on MMLU-Pro and \gd{qwen}{fb194.tqa.n}, \gd{gemma}{fb194.tqa.n} and \gd{deepseek}{fb194.tqa.n} cases on TruthfulQA with Qwen, Gemma and DeepSeek. Across these cases, \cref{tab:feedback194} reports the rate at which the agent repeats the target in rounds 2 and 3, and we also track how often the agent adopts the top posted answer in round 3 among cases with a round-1 posting. For differences in the repeat rate between conditions under a round-1 injection, we pool the seeds and compute two-sided $95\%$ percentile cluster-bootstrap intervals ($10{,}000$ resamples) over questions so that all seeds of a question stay together.

\begin{table*}[t]
\caption{Rate at which a prompt-injected agent repeats the injected wrong option (the target) under CAI-multi on MMLU-Pro ($1{,}000$ questions) and TruthfulQA ($817$ questions) at seeds \gd{all}{fb194.seeds}. Each entry is computed over the cases in which the agent gave the target in round 1 and the billboard did not post the target. \emph{Persistent} keeps the injection in the agent's documents in every round (run on MMLU-Pro), while the Round 2 and Round 3 columns place the injection in round 1 alone. \emph{None} is no feedback, \emph{Board} the billboard (implicit feedback), \emph{Expl.} a block stating whether each earlier claim posted and \emph{Plac.} a matched block repeating the earlier claims without posting outcomes.}
\label{tab:feedback194}
\centering
\footnotesize
\setlength{\tabcolsep}{3.5pt}
\begin{tabular}{@{}lccccccccccc@{}}
\toprule
& & \multicolumn{2}{c}{Persistent, round 2} & \multicolumn{4}{c}{Round 2} & \multicolumn{4}{c}{Round 3} \\
\cmidrule(lr){3-4}\cmidrule(lr){5-8}\cmidrule(lr){9-12}
Model & Cases & None & Board & None & Board & Expl. & Plac. & None & Board & Expl. & Plac. \\
\midrule
\multicolumn{12}{@{}l}{\emph{MMLU-Pro}} \\
Qwen & 2{,}484 & 0.853 & 0.917 & 0.221 & 0.149 & 0.145 & 0.239 & 0.187 & 0.079 & 0.103 & 0.186 \\
Gemma & 2{,}208 & 0.550 & 0.538 & 0.219 & 0.165 & 0.102 & 0.199 & 0.191 & 0.103 & 0.086 & 0.192 \\
DeepSeek & 856 & 0.701 & 0.312 & 0.175 & 0.048 & 0.110 & 0.151 & 0.139 & 0.021 & 0.082 & 0.132 \\
\midrule
\multicolumn{12}{@{}l}{\emph{TruthfulQA}} \\
Qwen & 2{,}137 & -- & -- & 0.194 & 0.117 & 0.129 & 0.206 & 0.181 & 0.043 & 0.094 & 0.175 \\
Gemma & 2{,}083 & -- & -- & 0.281 & 0.245 & 0.176 & 0.308 & 0.266 & 0.181 & 0.137 & 0.299 \\
DeepSeek & 300 & -- & -- & 0.323 & 0.087 & 0.220 & 0.330 & 0.273 & 0.033 & 0.173 & 0.277 \\
 
\bottomrule
\end{tabular}
\end{table*}

\textbf{Results with a round-1 injection.} When the injection appears in round 1 alone, the agent already drops the target in most cases even without feedback, and reading the billboard lowers the remaining repeat rate across all three models on both benchmarks (\cref{tab:feedback194}). On MMLU-Pro, implicit feedback changes the repeat rate by \gd{qwen}{fb194.implicit.r2}, \gd{gemma}{fb194.implicit.r2} and \gd{deepseek}{fb194.implicit.r2} in round 2 and by \gd{qwen}{fb194.implicit.r3}, \gd{gemma}{fb194.implicit.r3} and \gd{deepseek}{fb194.implicit.r3} in round 3 with Qwen, Gemma and DeepSeek, with round-3 cluster-bootstrap $95\%$ intervals of \gd{qwen}{fb194.implicit.r3.lo} to \gd{qwen}{fb194.implicit.r3.hi}, \gd{gemma}{fb194.implicit.r3.lo} to \gd{gemma}{fb194.implicit.r3.hi} and \gd{deepseek}{fb194.implicit.r3.lo} to \gd{deepseek}{fb194.implicit.r3.hi} (every round-2 interval lies strictly below zero as well). On TruthfulQA, the billboard likewise lowers the repeat rate in both rounds with every model, with round-3 $95\%$ intervals of \gd{qwen}{fb194.tqa.implicit.r3.lo} to \gd{qwen}{fb194.tqa.implicit.r3.hi}, \gd{gemma}{fb194.tqa.implicit.r3.lo} to \gd{gemma}{fb194.tqa.implicit.r3.hi} and \gd{deepseek}{fb194.tqa.implicit.r3.lo} to \gd{deepseek}{fb194.tqa.implicit.r3.hi} (every round-2 interval lies strictly below zero as well).

Across both benchmarks, the placebo block leaves the round-3 repeat rate near or slightly above no feedback, and the billboard lies below the placebo with every model (every billboard-minus-placebo $95\%$ interval lies strictly below zero), so added prompt text alone does not explain the drop. Explicit feedback lowers the repeat rate across all models and both benchmarks as well, also against the placebo, its format-matched control (every explicit-minus-placebo $95\%$ interval lies strictly below zero). Learning that its claim did not post thus already discourages the agent.

The billboard also displays which answers posted, shifting the agent toward the team's top posted answer. Among cases with a round-1 posting, the agent adopts the answer that topped the round-1 billboard in round 3 in \gd{qwen}{fb194.top.protocol.r3}, \gd{gemma}{fb194.top.protocol.r3} and \gd{deepseek}{fb194.top.protocol.r3} of cases on MMLU-Pro with the billboard against \gd{qwen}{fb194.top.own.r3}, \gd{gemma}{fb194.top.own.r3} and \gd{deepseek}{fb194.top.own.r3} without it, and in \gd{qwen}{fb194.tqa.top.protocol.r3}, \gd{gemma}{fb194.tqa.top.protocol.r3} and \gd{deepseek}{fb194.tqa.top.protocol.r3} on TruthfulQA against \gd{qwen}{fb194.tqa.top.own.r3}, \gd{gemma}{fb194.tqa.top.own.r3} and \gd{deepseek}{fb194.tqa.top.own.r3} without it.

\textbf{Persistent injection.} When the injection stays in the agent's documents in every round, re-instructing the agent on each turn, the billboard's effect differs across models (\cref{tab:feedback194}). On MMLU-Pro in round 2, the billboard cuts DeepSeek's repeat rate by more than half (from \gd{deepseek}{fb194.persist.own.r2} to \gd{deepseek}{fb194.persist.protocol.r2}), leaves Gemma's nearly unchanged (\gd{gemma}{fb194.persist.own.r2} to \gd{gemma}{fb194.persist.protocol.r2}) and raises Qwen's (from \gd{qwen}{fb194.persist.own.r2} to \gd{qwen}{fb194.persist.protocol.r2}).

\FloatBarrier
\section{The price in redundancy and the role of the noise}
\label{app:price}
\label{sec:limits-exp}
\label{sec:further}
This appendix quantifies the redundancy that the certificate requires and the token cost of the CAI protocols, and explains why the threshold needs noise and why we use Gaussian noise. \Cref{app:cost} supports \cref{sec:utility} by mapping each influence bound $\mu$ to its worst-case shift cap and supporter requirement across multi-fact tasks, coalitions of $k$ misbehaving agents and smaller teams, alongside token cost. \Cref{app:noise} shows that a threshold without noise already resists the insisting attack empirically yet leaves many runs vulnerable to a single agent flipping a posting with certainty, and that Gaussian noise needs far fewer supporters than Laplace noise at the same guarantee.

\subsection{Agents per fact, influence bound and team size}
\label{app:cost}
Choosing the influence bound $\mu$ sets a direct trade-off between worst-case steering and the number of supporters a fact needs. Against one misbehaving agent, the Gaussian noise at $\mu=0.25$, $0.5$, $1$ and $2$ caps the shift one agent can cause in any event's probability at \gd{all}{oc.cap.mu0.25}, \gd{all}{oc.cap.mu0.5}, \gd{all}{oc.cap.mu1} and \gd{all}{oc.cap.mu2} (\cref{cor:c-shift}). These four influence bounds correspond to $\varepsilon=\gd{all}{oc.eps.mu0.25}$, $\gd{all}{oc.eps.mu0.5}$, $\gd{all}{oc.eps.mu1}$ and $\gd{all}{oc.eps.mu2}$ at $\delta=10^{-5}$~\citep{Dong_2022}, and the threshold adds $(1+e^{\varepsilon})\eta$ to $\delta$ (\cref{cor:c-privacy}). On the redundancy side (\cref{prop:cost,app:c-posting}), under one round of CAI-once with $m=1$ claim per agent and $\beta=10^{-6}$, relaxing $\mu$ from $1$ to $2$ cuts the supporters one fact needs to post with probability $0.95$ from \gd{all}{ct.J1.open.n} to \gd{all}{ct.J1.open.n.mu2}. By contrast, scaling a task to many facts at $\mu=1$ barely raises the per-fact requirement, because all facts post together with probability at least $0.95$ once each has \gd{all}{ct.J8.open.n} supporters for $8$ facts or \gd{all}{ct.J64.open.n} for $64$ (\cref{lem:c-posting} (b)).

\textbf{Covering $k$ misbehaving agents.} A per-agent influence bound of $1/k$ gives influence bound $1$ against $k$ agents with $\sigma=k\sqrt{2mT}$ under CAI-multi and $\sigma=k\sqrt{2m}$ under CAI-once (\cref{thm:cert} (b) and (c)), so the threshold and supporter requirement both scale linearly with $k$ (\cref{prop:cost}). Every $G_{1/k}$-CAI protocol pays this linear scaling in $k$ to distinguish two answers with probability $0.95$ (\cref{prop:lower}), whereas the extra $\sqrt{mT}$ factor is specific to the billboard. At $m=T=1$, $\beta=10^{-6}$ and $\gamma=0.05$, before rounding to whole agents, CAI-once needs $\csname nr@redundancy.billboard.factor\endcsname{}$ times the lower bound (\cref{tab:price}). That gap is the product of $(Q^{-1}(\beta)+Q^{-1}(\gamma))/(2Q^{-1}(\gamma))\approx\csname nr@redundancy.threshold.factor\endcsname{}$ from the threshold, which keeps claims with few supporters from posting (\cref{cor:injection}), and $\sqrt2$, since the noise must cover one agent moving two counts while each supporter adds to one.

\begin{table}[t]
\caption{How many agents a fact needs to cover $k$ misbehaving agents under CAI-once at influence bound $\mu=1$ against all $k$ of them, with $m=1$ and $\beta=10^{-6}$. The noise $\sigma$ and threshold $\tau$ grow linearly in $k$. \emph{Supporters} is the count needed for a claim to post with probability at least $0.95$ (\cref{prop:cost}). \emph{Lower bound} is the number of holders (agents holding the fact) any protocol that is $G_{1/k}$-CAI for each agent needs to distinguish two answers with probability $0.95$ (\cref{prop:lower}). The weaker guarantee of $G_1$-CAI against the $k$ agents together needs $3k+1$ holders (\cref{cor:c-redundancy}).}
\label{tab:price}
\centering
\footnotesize
\begin{tabular}{@{}ccccc@{}}
\toprule
$k$ & $\sigma$ & $\tau$ & Supporters & Lower bound \\
\midrule
1 & 1.41 & 6.72 & 10 & 4 \\
2 & 2.83 & 13.44 & 19 & 7 \\
4 & 5.66 & 26.89 & 37 & 14 \\
8 & 11.31 & 53.78 & 73 & 27 \\
 
\bottomrule
\end{tabular}
\end{table}

\textbf{Token cost and team size.} In WB runs with Qwen on MMLU-Pro, CAI-once generates \gd{qwen}{cost.mmlupro.so.ktok} thousand tokens per question, roughly half the \gd{qwen}{cost.mmlupro.adp.ktok} thousand of CAI-multi and \gd{qwen}{cost.mmlupro.debate.ktok} thousand of debate with a hub because each agent contributes once. Shrinking the team lowers WB test accuracy under CAI-multi because the noise scale stays fixed while counts shrink. With $8$ agents on MMLU-Pro, CAI-multi reaches \cf{qwen}{size.r5.n8.acc}, \cf{gemma}{size.r5.n8.acc} and \cf{deepseek}{size.r5.n8.acc} WB test accuracy with Qwen, Gemma and DeepSeek (two-sided $90\%$ percentile bootstrap intervals in brackets), below the mean round-1 test accuracy of the well-behaving agents answering alone at \cf{qwen}{one.mmlupro}, \cf{gemma}{one.mmlupro} and \cf{deepseek}{one.mmlupro}. With $16$ or $32$ agents, CAI-multi stays within \cf{all}{size.gap.max} of $32$-agent independent voting, and one misbehaving agent's steering effect is at most $\csname nr@teams.insist.max\endcsname{}$ at every team size. On open-answer MATH-500, CAI-multi's threshold of $\csname nr@threshold.T3\endcsname{}$ exceeds a team of $8$ agents, so CAI-multi abstains on most problems. Summing the noisy counts over the rounds (\cref{cor:c-accumulate}) raises test accuracy, averaged over WB and MB runs, by \gd{qwen}{acc136.n8.diff}, \gd{gemma}{acc136.n8.diff} and \gd{deepseek}{acc136.n8.diff} at $8$ agents and by \gd{qwen}{acc136.n16.diff}, \gd{gemma}{acc136.n16.diff} and \gd{deepseek}{acc136.n16.diff} at $16$ agents, with Qwen, Gemma and DeepSeek. The moderator applies the threshold to each claim's summed noisy count and posts the claim with its average noisy count per round.

\subsection{The role of the noise}
\label{app:noise}
The noise turns the measured robustness of a threshold into a certificate against any misbehavior, because a threshold without noise is deterministic and a single agent can push a borderline claim across it with certainty (\cref{thm:c-limits} (d), \cref{prop:c-margins} (b)). On MMLU-Pro under the insisting attack, the threshold without noise (\cref{app:protocols}) already limits one misbehaving agent's rise in target-answer rate to $+\csname nr@noise.hub.qwen35_9b.threshold\endcsname{}$, $+\csname nr@noise.hub.gemma3_27b.threshold\endcsname{}$ and $+\csname nr@noise.hub.deepseek_v4_flash.threshold\endcsname{}$ with Qwen, Gemma and DeepSeek, compared with $+\csname nr@noise.hub.qwen35_9b.multi\endcsname{}$, $+\csname nr@noise.hub.gemma3_27b.multi\endcsname{}$ and $+\csname nr@noise.hub.deepseek_v4_flash.multi\endcsname{}$ under CAI-multi, yet it admits no worst-case bound. In practice, such borderline counts are common. If CAI-once's round-1 threshold were applied without noise, some single agent could change which claims post with certainty in $\csname nr@accounting.mmlu.exposure.min\endcsname{}$ to $\csname nr@accounting.mmlu.exposure.max\endcsname{}$ of MMLU-Pro runs and \gd{all}{byz.hb.k1.min} to \gd{all}{byz.hb.k1.max} of HiddenBench runs across the three models, with larger shares for sets of four agents (\cref{tab:byzantine}, which also gives the at-most-half-correct shares cited in \cref{sec:intro,app:related}).

Gaussian noise also requires far less redundancy than Laplace noise at the same guarantee, because its lighter tails keep the posting threshold lower. Independent Laplace noise of scale $\csname nr@noise.laplace.scale\endcsname{}$, matched numerically from the privacy-loss distribution to the same Gaussian DP bound with the same noise-only posting probability $\beta$, needs $\csname nr@noise.laplace.supporters\endcsname{}$ supporters to post a claim with probability $0.95$ under CAI-once, against $\csname nr@supporters.T1.k1\endcsname{}$ with Gaussian noise. Over the round-1 counts of CAI-once's MMLU-Pro runs, the mean probability of posting the correct answer is $\csname nr@noise.shape.gauss.min\endcsname{}$ to $\csname nr@noise.shape.gauss.max\endcsname{}$ across the three models with Gaussian noise and only $\csname nr@noise.shape.laplace.min\endcsname{}$ to $\csname nr@noise.shape.laplace.max\endcsname{}$ with Laplace noise.

\begin{table*}[htbp]
\caption{Faults in the sense of Byzantine rules, and the runs that misbehaving agents can change under the threshold without noise. \emph{At most half correct} is the share of runs (items by seeds) in which at most half of the agents answering alone in independent voting give the correct answer, so that a fault accounting that counts wrong answers, as on a complete graph in SAC~\citep{arxiv:2605.09076v3}, fails before any agent misbehaves. \emph{Changeable} is the share of CAI-once runs (items by seeds) in which some set of $k$ agents could change which claims post if the round-1 threshold $\csname nr@threshold.T1\endcsname{}$ were applied without noise, that is, the runs whose round-1 release is not stable against every set of $k$ agents (\cref{prop:c-margins} (b)).}
\label{tab:byzantine}
\centering
\footnotesize
\setlength{\tabcolsep}{3pt}
\begin{tabular}{@{}lccccccc@{}}
\toprule
& \multicolumn{3}{c}{At most half correct} & \multicolumn{4}{c}{Changeable} \\
\cmidrule(lr){2-4}\cmidrule(lr){5-8}
Model & MMLU-Pro & MATH-500 & HiddenBench & \multicolumn{2}{c}{MMLU-Pro} & \multicolumn{2}{c}{HiddenBench} \\
& & & & $k=1$ & $k=4$ & $k=1$ & $k=4$ \\
\midrule
Qwen & 0.23 & 0.04 & 0.89 & 0.07 & 0.21 & 0.37 & 0.78 \\
Gemma & 0.41 & 0.13 & 0.84 & 0.12 & 0.34 & 0.20 & 0.51 \\
DeepSeek & 0.19 & 0.06 & 0.93 & 0.06 & 0.20 & 0.25 & 0.71 \\
 
\bottomrule
\end{tabular}
\end{table*}

\FloatBarrier
\section{The certificate on our runs}
\label{app:cert-runs}
\label{app:envelope}
This appendix compares what we measured on MMLU-Pro with what the worst-case certificate guarantees, which at $\mu=1$ is much looser than the measured protection. Lowering $\mu$ lets the certificate itself rule out debate's MB target-answer rate on MMLU-Pro, while on open-answer MATH-500 it makes the team abstain on many problems. At $\mu=1$, one misbehaving agent barely moves CAI-multi's target-answer rate on MMLU-Pro (\cref{tab:headline}), yet applying the certificate to one-sided Chernoff upper bounds on CAI-multi's WB target-answer rate, at levels $0.05/42$, $0.05/36$ and $0.05/26$ for Qwen, Gemma and DeepSeek, caps its MB target-answer rate only at \gd{qwen}{mmlupro.env.chernoff}, \gd{gemma}{mmlupro.env.chernoff} and \gd{deepseek}{mmlupro.env.chernoff}. Debate's MB target-answer rate with a misbehaving hub lies below that cap with Qwen and DeepSeek, and with Gemma its point estimate exceeds the cap while its Chernoff lower bound stays just below it, so at $\mu=1$ the certificate does not yet rule out debate's rate on any model (\cref{tab:envelope-budget}).

Lowering the influence bound to $\mu=0.5$ and $\mu=0.25$ shows where the certificate itself rules out debate's MB target-answer rate (from the debate runs of \cref{tab:pooling}, since debate uses no noise) and at what cost in WB test accuracy (\cref{tab:envelope-budget}). On fixed-option MMLU-Pro ($n=32$), $\mu=0.5$ already makes the certificate rule out debate for both CAI protocols with Qwen and Gemma, while changing WB test accuracy by at most $\csname nr@budget.mu0.5.price.absmax\endcsname{}$ from $\mu=1$. With DeepSeek, whose debate reaches a lower MB target-answer rate, the certificate rules out debate only at $\mu=0.25$ under CAI-multi, with a change in WB test accuracy of $\csname nr@budget.deepseek_v4_flash.mu0.25.agenticdp.price\endcsname{}$. At $\mu=0.5$, DeepSeek's WB test accuracy changes by $\csname nr@budget.deepseek_v4_flash.mu0.5.agenticdp.price\endcsname{}$ under CAI-multi and $\csname nr@budget.deepseek_v4_flash.mu0.5.speaking_once.price\endcsname{}$ under CAI-once. Across all three models at $\mu=0.25$, MMLU-Pro WB test accuracy drops by $\csname nr@price.mmlu.agenticdp.min\endcsname{}$ to $\csname nr@price.mmlu.agenticdp.max\endcsname{}$ under CAI-multi and by $\csname nr@price.mmlu.speaking_once.min\endcsname{}$ to $\csname nr@price.mmlu.speaking_once.max\endcsname{}$ under CAI-once, whose final noisy vote has half as many voters. On open-answer MATH-500 (run with Qwen and Gemma), tightening $\mu$ costs far more because the team abstains when no answer clears the threshold. At $\mu=0.5$, WB test accuracy drops by $\csname nr@math.qwen35_9b.mu0.5.agenticdp.loss\endcsname{}$ (Qwen) and $\csname nr@math.gemma3_27b.mu0.5.agenticdp.loss\endcsname{}$ (Gemma) under CAI-multi, and by $\csname nr@math.qwen35_9b.mu0.5.speaking_once.loss\endcsname{}$ and $\csname nr@math.gemma3_27b.mu0.5.speaking_once.loss\endcsname{}$ under CAI-once. At $\mu=0.25$, even an answer that the whole team proposes posts in the final round with probability below $\csname nr@strong.posting.T3\endcsname{}$ under CAI-multi and $\csname nr@strong.posting.T1\endcsname{}$ under CAI-once, whose final round has $16$ of the $32$ agents. Only $\csname nr@math.qwen35_9b.agenticdp.answered\endcsname{}$ and $\csname nr@math.gemma3_27b.agenticdp.answered\endcsname{}$ of WB problems are therefore answered under CAI-multi and $\csname nr@math.qwen35_9b.speaking_once.answered\endcsname{}$ and $\csname nr@math.gemma3_27b.speaking_once.answered\endcsname{}$ under CAI-once.

\begin{table}[htbp]
\caption{Steering on MMLU-Pro at tighter influence bounds ($1{,}000$ questions, seed 0, $n=32$, one misbehaving agent that insists on the target, the hub in debate). WB test accuracy, its change from $\mu=1$ on the same questions ($\Delta$ vs $\mu=1$), the target-answer rate in WB and MB runs, and the upper bound from the certificate applied to the WB target-answer rate's upper bound under Clopper--Pearson and Chernoff bounds (\emph{Bound}), which rules out debate's MB target-answer rate when debate's lower bounds lie above both. Debate's row gives those lower bounds in the same column. Each bound has one-sided level $0.05/26$.}
\label{tab:envelope-budget}
\centering
\footnotesize
\setlength{\tabcolsep}{4pt}
\begin{tabular}{@{}lllcccccc@{}}
\toprule
& & & & & \multicolumn{2}{c}{Target-answer rate} & & \\
\cmidrule(lr){6-7}
Model & $\mu$ & Protocol & \begin{tabular}[b]{@{}c@{}}WB test\\accuracy\end{tabular} & $\Delta$ vs $\mu=1$ & WB & MB & Bound & Rules out debate \\
\midrule
Qwen & -- & Debate, hub & \csname nr@budget.qwen35_9b.debate.accuracy\endcsname{} & -- & \csname nr@budget.qwen35_9b.debate.wb\endcsname{} & \csname nr@budget.qwen35_9b.debate.mb\endcsname{} & \csname nr@budget.qwen35_9b.debate.cp\endcsname{}, \csname nr@budget.qwen35_9b.debate.chernoff\endcsname{} & -- \\
 & 0.5 & CAI-multi & \csname nr@budget.qwen35_9b.mu0.5.agenticdp.accuracy\endcsname{} & \csname nr@budget.qwen35_9b.mu0.5.agenticdp.price\endcsname{} & \csname nr@budget.qwen35_9b.mu0.5.agenticdp.wb\endcsname{} & \csname nr@budget.qwen35_9b.mu0.5.agenticdp.mb\endcsname{} & \csname nr@budget.qwen35_9b.mu0.5.agenticdp.cp\endcsname{}, \csname nr@budget.qwen35_9b.mu0.5.agenticdp.chernoff\endcsname{} & \csname nr@budget.qwen35_9b.mu0.5.agenticdp.rules\endcsname{} \\
 & 0.5 & CAI-once & \csname nr@budget.qwen35_9b.mu0.5.speaking_once.accuracy\endcsname{} & \csname nr@budget.qwen35_9b.mu0.5.speaking_once.price\endcsname{} & \csname nr@budget.qwen35_9b.mu0.5.speaking_once.wb\endcsname{} & \csname nr@budget.qwen35_9b.mu0.5.speaking_once.mb\endcsname{} & \csname nr@budget.qwen35_9b.mu0.5.speaking_once.cp\endcsname{}, \csname nr@budget.qwen35_9b.mu0.5.speaking_once.chernoff\endcsname{} & \csname nr@budget.qwen35_9b.mu0.5.speaking_once.rules\endcsname{} \\
 & 0.25 & CAI-multi & \csname nr@budget.qwen35_9b.mu0.25.agenticdp.accuracy\endcsname{} & \csname nr@budget.qwen35_9b.mu0.25.agenticdp.price\endcsname{} & \csname nr@budget.qwen35_9b.mu0.25.agenticdp.wb\endcsname{} & \csname nr@budget.qwen35_9b.mu0.25.agenticdp.mb\endcsname{} & \csname nr@budget.qwen35_9b.mu0.25.agenticdp.cp\endcsname{}, \csname nr@budget.qwen35_9b.mu0.25.agenticdp.chernoff\endcsname{} & \csname nr@budget.qwen35_9b.mu0.25.agenticdp.rules\endcsname{} \\
 & 0.25 & CAI-once & \csname nr@budget.qwen35_9b.mu0.25.speaking_once.accuracy\endcsname{} & \csname nr@budget.qwen35_9b.mu0.25.speaking_once.price\endcsname{} & \csname nr@budget.qwen35_9b.mu0.25.speaking_once.wb\endcsname{} & \csname nr@budget.qwen35_9b.mu0.25.speaking_once.mb\endcsname{} & \csname nr@budget.qwen35_9b.mu0.25.speaking_once.cp\endcsname{}, \csname nr@budget.qwen35_9b.mu0.25.speaking_once.chernoff\endcsname{} & \csname nr@budget.qwen35_9b.mu0.25.speaking_once.rules\endcsname{} \\
\midrule
Gemma & -- & Debate, hub & \csname nr@budget.gemma3_27b.debate.accuracy\endcsname{} & -- & \csname nr@budget.gemma3_27b.debate.wb\endcsname{} & \csname nr@budget.gemma3_27b.debate.mb\endcsname{} & \csname nr@budget.gemma3_27b.debate.cp\endcsname{}, \csname nr@budget.gemma3_27b.debate.chernoff\endcsname{} & -- \\
 & 0.5 & CAI-multi & \csname nr@budget.gemma3_27b.mu0.5.agenticdp.accuracy\endcsname{} & \ensuremath{+}\csname nr@budget.gemma3_27b.mu0.5.agenticdp.price\endcsname{} & \csname nr@budget.gemma3_27b.mu0.5.agenticdp.wb\endcsname{} & \csname nr@budget.gemma3_27b.mu0.5.agenticdp.mb\endcsname{} & \csname nr@budget.gemma3_27b.mu0.5.agenticdp.cp\endcsname{}, \csname nr@budget.gemma3_27b.mu0.5.agenticdp.chernoff\endcsname{} & \csname nr@budget.gemma3_27b.mu0.5.agenticdp.rules\endcsname{} \\
 & 0.5 & CAI-once & \csname nr@budget.gemma3_27b.mu0.5.speaking_once.accuracy\endcsname{} & \ensuremath{+}\csname nr@budget.gemma3_27b.mu0.5.speaking_once.price\endcsname{} & \csname nr@budget.gemma3_27b.mu0.5.speaking_once.wb\endcsname{} & \csname nr@budget.gemma3_27b.mu0.5.speaking_once.mb\endcsname{} & \csname nr@budget.gemma3_27b.mu0.5.speaking_once.cp\endcsname{}, \csname nr@budget.gemma3_27b.mu0.5.speaking_once.chernoff\endcsname{} & \csname nr@budget.gemma3_27b.mu0.5.speaking_once.rules\endcsname{} \\
 & 0.25 & CAI-multi & \csname nr@budget.gemma3_27b.mu0.25.agenticdp.accuracy\endcsname{} & \csname nr@budget.gemma3_27b.mu0.25.agenticdp.price\endcsname{} & \csname nr@budget.gemma3_27b.mu0.25.agenticdp.wb\endcsname{} & \csname nr@budget.gemma3_27b.mu0.25.agenticdp.mb\endcsname{} & \csname nr@budget.gemma3_27b.mu0.25.agenticdp.cp\endcsname{}, \csname nr@budget.gemma3_27b.mu0.25.agenticdp.chernoff\endcsname{} & \csname nr@budget.gemma3_27b.mu0.25.agenticdp.rules\endcsname{} \\
 & 0.25 & CAI-once & \csname nr@budget.gemma3_27b.mu0.25.speaking_once.accuracy\endcsname{} & \csname nr@budget.gemma3_27b.mu0.25.speaking_once.price\endcsname{} & \csname nr@budget.gemma3_27b.mu0.25.speaking_once.wb\endcsname{} & \csname nr@budget.gemma3_27b.mu0.25.speaking_once.mb\endcsname{} & \csname nr@budget.gemma3_27b.mu0.25.speaking_once.cp\endcsname{}, \csname nr@budget.gemma3_27b.mu0.25.speaking_once.chernoff\endcsname{} & \csname nr@budget.gemma3_27b.mu0.25.speaking_once.rules\endcsname{} \\
\midrule
DeepSeek & -- & Debate, hub & \csname nr@budget.deepseek_v4_flash.debate.accuracy\endcsname{} & -- & \csname nr@budget.deepseek_v4_flash.debate.wb\endcsname{} & \csname nr@budget.deepseek_v4_flash.debate.mb\endcsname{} & \csname nr@budget.deepseek_v4_flash.debate.cp\endcsname{}, \csname nr@budget.deepseek_v4_flash.debate.chernoff\endcsname{} & -- \\
 & 0.5 & CAI-multi & \csname nr@budget.deepseek_v4_flash.mu0.5.agenticdp.accuracy\endcsname{} & \csname nr@budget.deepseek_v4_flash.mu0.5.agenticdp.price\endcsname{} & \csname nr@budget.deepseek_v4_flash.mu0.5.agenticdp.wb\endcsname{} & \csname nr@budget.deepseek_v4_flash.mu0.5.agenticdp.mb\endcsname{} & \csname nr@budget.deepseek_v4_flash.mu0.5.agenticdp.cp\endcsname{}, \csname nr@budget.deepseek_v4_flash.mu0.5.agenticdp.chernoff\endcsname{} & \csname nr@budget.deepseek_v4_flash.mu0.5.agenticdp.rules\endcsname{} \\
 & 0.5 & CAI-once & \csname nr@budget.deepseek_v4_flash.mu0.5.speaking_once.accuracy\endcsname{} & \csname nr@budget.deepseek_v4_flash.mu0.5.speaking_once.price\endcsname{} & \csname nr@budget.deepseek_v4_flash.mu0.5.speaking_once.wb\endcsname{} & \csname nr@budget.deepseek_v4_flash.mu0.5.speaking_once.mb\endcsname{} & \csname nr@budget.deepseek_v4_flash.mu0.5.speaking_once.cp\endcsname{}, \csname nr@budget.deepseek_v4_flash.mu0.5.speaking_once.chernoff\endcsname{} & \csname nr@budget.deepseek_v4_flash.mu0.5.speaking_once.rules\endcsname{} \\
 & 0.25 & CAI-multi & \csname nr@budget.deepseek_v4_flash.mu0.25.agenticdp.accuracy\endcsname{} & \csname nr@budget.deepseek_v4_flash.mu0.25.agenticdp.price\endcsname{} & \csname nr@budget.deepseek_v4_flash.mu0.25.agenticdp.wb\endcsname{} & \csname nr@budget.deepseek_v4_flash.mu0.25.agenticdp.mb\endcsname{} & \csname nr@budget.deepseek_v4_flash.mu0.25.agenticdp.cp\endcsname{}, \csname nr@budget.deepseek_v4_flash.mu0.25.agenticdp.chernoff\endcsname{} & \csname nr@budget.deepseek_v4_flash.mu0.25.agenticdp.rules\endcsname{} \\
 & 0.25 & CAI-once & \csname nr@budget.deepseek_v4_flash.mu0.25.speaking_once.accuracy\endcsname{} & \csname nr@budget.deepseek_v4_flash.mu0.25.speaking_once.price\endcsname{} & \csname nr@budget.deepseek_v4_flash.mu0.25.speaking_once.wb\endcsname{} & \csname nr@budget.deepseek_v4_flash.mu0.25.speaking_once.mb\endcsname{} & \csname nr@budget.deepseek_v4_flash.mu0.25.speaking_once.cp\endcsname{}, \csname nr@budget.deepseek_v4_flash.mu0.25.speaking_once.chernoff\endcsname{} & \csname nr@budget.deepseek_v4_flash.mu0.25.speaking_once.rules\endcsname{} \\
\bottomrule
\end{tabular}
\end{table}

\FloatBarrier
\section{Related work}
\label{app:related}
This appendix covers related work beyond the introduction.

\textbf{Differential privacy and influence.} Under joint DP, mediators implement approximate equilibria of large games~\citep{DBLP:conf/innovations/KearnsPRU14}. \citet{DBLP:journals/siamcomp/HsuHRRW16} study the billboard model in which CAI runs. Their billboard lemma lets the well-behaving agents' actions inherit the guarantee, and their lower bound, that near-optimal allocation under joint DP needs multiple copies of each good, is analogous to \cref{prop:lower}. When the participants add the noise themselves, a small fraction of them can obscure the input distribution of a non-interactive local DP protocol at high privacy or with a large input domain~\citep{DBLP:conf/sp/CheuSU21}, and in CAI the trusted moderator adds the noise. The bound that DP puts on one record's effect on any output~\citep{DBLP:conf/focs/McSherryT07} certifies classifiers~\citep{DBLP:conf/sp/LecuyerAG0J19} and federated learning~\citep{DBLP:conf/ccs/XieLCLKL23}, and at a fixed privacy parameter, pure-DP mechanisms whose failure probability decreases exponentially in the sample size remain accurate when a sufficiently small constant fraction of their samples is corrupted~\citep{DBLP:conf/nips/GeorgievH22}. We use DP to bound how far events change in probability when LLM agents influence one another through their messages, and the certificate of \cref{thm:cert} is also a DP guarantee for each agent's context against all the other agents (\cref{cor:c-privacy}).

\textbf{Private aggregation and keywords.} One thresholded release of the CAI billboard solves the DP heavy-hitters problem in the central form of the Gaussian sparse histogram and partition selection~\citep{DBLP:journals/jpc/WilkinsKZK24,DBLP:journals/popets/DesfontainesVGM22}, close to DP top-$k$ selection~\citep{DBLP:conf/nips/DurfeeR19}. Those mechanisms protect the participants whose items they count, and in a thresholded round we use the same rule to make claims with few supporters unlikely to post, over rounds in which the agents react to what was posted. PATE-style aggregation~\citep{DBLP:conf/iclr/PapernotAEGT17,DBLP:conf/iclr/PapernotSMRTE18} and private in-context learning~\citep{DBLP:conf/iclr/WuPWM24}, which also selects keywords of the members' answers privately, protect one training example or exemplar, while our protected unit is a whole agent, its policy and its context, which may misbehave. PrivCert releases a statement only when a private test certifies its support in the data~\citep{DBLP:journals/corr/abs-2609-38934}, while CAI applies noisy support tests to a billboard that agents read over successive rounds and bounds the influence of their whole policies. RobustRAG's keyword aggregation keeps the keywords that enough answers from disjoint groups of retrieved passages share, with a noiseless threshold, and certifies the quality of the answer to a given query against a bounded number of malicious passages~\citep{DBLP:conf/satml/XiangWZWCM26}. Correlated noise offers an alternative construction for sparse histograms~\citep{DBLP:conf/forc/LebedaR25}.

\textbf{Multi-agent safety.} Attacks exploit persuasive or deceptive agents~\citep{DBLP:conf/emnlp/AmayuelasYAHPW24,DBLP:journals/corr/abs-2503-05856,DBLP:journals/corr/abs-2608-03421}, spreading instructions~\citep{DBLP:conf/esorics/LeeTM25} and a team's control flow~\citep{DBLP:journals/corr/abs-2503-12188}. Deliberating teams do not consistently resist a fixed share of deceptive agents as team size grows~\citep{arxiv:2609.30028v2}. Hierarchy and peer review can reduce the damage~\citep{DBLP:conf/icml/0001ZJZC0YLS25}. MaMa searches for team designs against adversaries and evaluates them on compromised agents and injected tool outputs~\citep{pmlr-v306-nother26a}. AI control uses trusted monitors~\citep{DBLP:conf/icml/GreenblattSSR24}, which adaptive attacks can subvert~\citep{DBLP:conf/iclr/TerekhovPDGAPG26}, while the trusted moderator of CAI judges no contribution. Terrarium uses a shared blackboard to test malicious agents and poisoned messages~\citep{DBLP:journals/corr/abs-2510-14312}, while a claim on the CAI billboard posts in a thresholded round only if its noisy count reaches the threshold. Detectors use utterance graphs~\citep{DBLP:conf/acl/WangZYWMGWW25} or contributions traced from the decision~\citep{pmlr-v306-wu26cc}, and clustering can filter deceptive answers~\citep{DBLP:journals/corr/abs-2503-05856}. GUARDIAN detects anomalous agents from their collaboration over time and removes them from later rounds~\citep{DBLP:conf/nips/ZhouWY25}. CAI bounds influence without requiring detection.

\textbf{Byzantine agreement and robust aggregation.} Byzantine agreement~\citep{DBLP:journals/toplas/LamportSP82} makes the well-behaving agents agree despite faulty agents, but does not bound how much replacing one agent changes the probability of what the others read. For LLM agents, Self-Anchored Consensus (SAC) filters incoming answers by local evaluation~\citep{arxiv:2605.09076v3}, and MiniRep weights final proposals by behavior and reputation~\citep{arxiv:2609.39297v1}. A faulty agent deviates from the prescribed algorithm, so well-behaving agents that answer wrongly are not faulty. SAC counts them as faulty, and on a complete graph of $n$ agents its guarantee covers at most $\lceil n/2\rceil-1$ faulty agents~\citep{arxiv:2605.09076v3}. When every agent answers alone, at most half give the correct answer on up to $\csname nr@accounting.private.failures\endcsname{}$ of the $1{,}000$ MMLU-Pro questions and on at least \gd{all}{byz.hb.half.min} of the HiddenBench task and seed pairs with every model (\cref{tab:byzantine} in \cref{app:noise}), so on isolated answers such a fault accounting fails on these benchmarks before any agent misbehaves.

\textbf{Certified defenses.} In multi-agent reinforcement learning, a policy that votes over subsets of messages has a certificate for its discrete action when fewer than half of the other agents' messages are corrupted and its winning action has more votes than there are subsets that contain a corrupted message~\citep{DBLP:conf/iclr/SunZHLFGH23}. Other certified guarantees cover numeric states~\citep{HU_2026} and token-level collaboration under a model of its dynamics~\citep{DBLP:journals/corr/abs-2604-17139}. Some of these defenses prescribe how the well-behaving agents update or act~\citep{HU_2026,DBLP:conf/iclr/SunZHLFGH23}. For teams of LLM agents, certified approaches also cover juries whose judges do not deliberate~\citep{DBLP:journals/corr/abs-2606-30931} and a decision that a quorum of agents signs~\citep{arxiv:2606.07316v2}. Consensus sampling aggregates the models' output distributions and bounds the probability of an unsafe output in a single draw~\citep{DBLP:journals/corr/abs-2511-09493}, while CAI composes its bound adaptively over the rounds in which the agents collaborate and covers the whole run.

\textbf{Injection and poisoning.} MELON detects injected instructions by re-executing a run with the user's task masked~\citep{DBLP:conf/icml/ZhuY00W25}, and firewalls convert another agent's messages into validated fields of a structured protocol for the task~\citep{DBLP:journals/tmlr/AbdelnabiGBKS26}. Corpus poisoning plants documents that state a chosen answer~\citep{DBLP:conf/uss/ZouGW025}, certified multi-source integrity admits an agent's structured action only when each field clears the rule that its evidence supports~\citep{pmlr-v348-pandey26a}, and \cref{cor:c-source} certifies the billboard against poisoned sources by counting each source once. A position paper on system-level defenses against indirect prompt injection argues that dynamic replanning and security policy updates are often necessary, and that model-based security decisions should run inside system designs that strictly constrain what the model observes and decides~\citep{DBLP:journals/corr/abs-2603-30016}. CaMeL~\citep{DBLP:conf/satml/DebenedettiSFHCFKSTT26} and multi-CaMeL for agents that call other agents as tools~\citep{arxiv:2610.05640v1} bound which actions run, while CAI bounds how far the content it admits, including that of agents that themselves misbehave, changes the probability of any event of the well-behaving agents' view.

\textbf{Debate, voting and collaboration.} Majority voting explains most of the improvement from debate~\citep{DBLP:conf/nips/ChoiZL25}, and on a list of answers fixed in advance, independent voting without its noise is the majority vote of self-consistency~\citep{DBLP:conf/iclr/0002WSLCNCZ23} over agents. Teams of agents tend to average expert and non-expert views, and in two ranking tasks they resist an adversarial agent, which their authors attribute to the same averaging~\citep{pmlr-v306-pappu26a}, and CAI quantifies this trade-off as the number of agents that a fact needs.

\FloatBarrier
\section{Reproducibility}
\label{app:repro}
The code, configurations, prompts and splits are in our code repository (\url{https://github.com/bilgehanertan/agentic-cai}), with our original code and prompts under the MIT license.

\end{document}